\PassOptionsToPackage{pagenumbers}{cvpr}
\def\CleanCopy{}
\documentclass[10pt,twocolumn,letterpaper]{article}

\usepackage{cvpr}

\PassOptionsToPackage{nameinlink}{cleveref}
\AtEndPreamble{%
  \crefname{figure}{Figure}{Figures}\Crefname{figure}{Figure}{Figures}%
  \crefname{table}{Table}{Tables}\Crefname{table}{Table}{Tables}%
  \crefname{equation}{Equation}{Equations}\Crefname{equation}{Equation}{Equations}%
  \creflabelformat{equation}{#2#1#3}%
  \crefname{section}{Section}{Sections}\Crefname{section}{Section}{Sections}%
  \crefname{appendix}{Appendix}{Appendices}\Crefname{appendix}{Appendix}{Appendices}%
}

\usepackage{caption}
\usepackage{microtype}
\usepackage{multirow}
\usepackage{array}
\usepackage{tikz}
\usetikzlibrary{arrows.meta,positioning,calc,fit,backgrounds,shadows}

\newcommand{\name}{Waifu2D\xspace}
\newcommand{\figpath}{figures}
\newcommand{\loopnote}[1]{\emph{Harness loop:} #1}
\newcommand{\partA}{Asset Preparation\xspace}
\newcommand{\partB}{Rendering \& Simulation\xspace}
\newcommand{\cname}[1]{\textsc{#1}}
\DeclareMathOperator{\clip}{clip}
\DeclareMathOperator{\erode}{erode}
\DeclareMathOperator{\sgn}{sgn}

\definecolor{cvprblue}{rgb}{0.21,0.49,0.74}
\definecolor{tagllm}{HTML}{D9822B}
\definecolor{tagimg}{HTML}{8E5BB5}
\definecolor{tagvid}{HTML}{2A9D8F}
\definecolor{tagcode}{HTML}{5C6773}
\definecolor{partA}{HTML}{C8643B}
\definecolor{partB}{HTML}{2F6FA8}
\definecolor{stmark}{HTML}{E4572E}
\usepackage{soul}
\newif\ifshowchanges \showchangestrue
\ifdefined\CleanCopy\showchangesfalse\fi
\definecolor{chgold}{RGB}{255,196,196}
\definecolor{chgnew}{RGB}{190,236,190}

\soulregister{\cite}{7}
\soulregister{\cref}{7}
\soulregister{\cname}{7}

\soulregister{\eg}{0}
\soulregister{\Cref}{7}
\soulregister{\checkmark}{0}
\usepackage[pagebackref,breaklinks,colorlinks,allcolors=cvprblue]{hyperref}

\def\confName{CVPR}
\def\confYear{2027}

\newcommand{\papertitle}{Waifu2D: We Animate Illustrations For You}
\newcommand{\firstauthorname}{Hanke Chen}
\newcommand{\secondauthorname}{Bo Zhu}
\newcommand{\paperbyline}{%
  \firstauthorname\textsuperscript{1,2}\qquad \secondauthorname\textsuperscript{1}\\
  \textsuperscript{1}Georgia Institute of Technology\qquad \textsuperscript{2}Neko, Inc.\\
  {\small\ttfamily hanke@gatech.edu,\enspace hanke@neko.tech\qquad bo.zhu@gatech.edu}%
}
\title{\papertitle}
\author{\paperbyline}
\iftoggle{cvprfinal}{\hypersetup{pdftitle={\papertitle},pdfauthor={\firstauthorname, \secondauthorname}}}{}

\usepackage{placeins}
\makeatletter
\newcommand{\arxivfigure}[2][]{%
  \@ifundefined{arxivfigure@#2}{\PackageError{arxiv-figures}{Unknown figure #2}{}%
  }{\@nameuse{arxivfigure@#2}{#1}}}
\@namedef{arxivfigure@figures/abl/eye_ds_m0_3.jpg}#1{\includegraphics[#1]{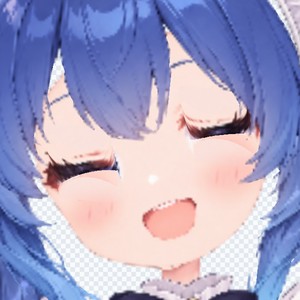}}
\@namedef{arxivfigure@figures/abl/eye_ds_m1_3.jpg}#1{\includegraphics[#1]{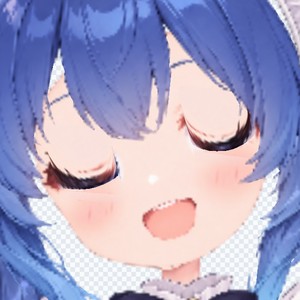}}
\@namedef{arxivfigure@figures/abl/eye_ds_m2_3.jpg}#1{\includegraphics[#1]{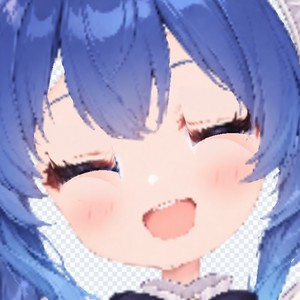}}
\@namedef{arxivfigure@figures/abl/eye_ds_m3_3.jpg}#1{\includegraphics[#1]{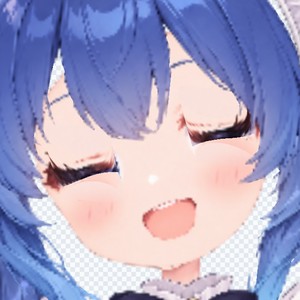}}
\@namedef{arxivfigure@figures/abl/eye_ds_sq_3.jpg}#1{\includegraphics[#1]{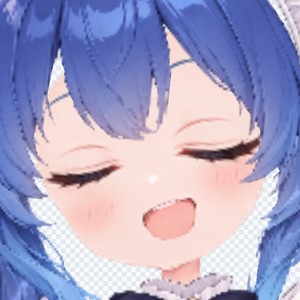}}
\@namedef{arxivfigure@figures/abl/eye_reader_m0_3.jpg}#1{\includegraphics[#1]{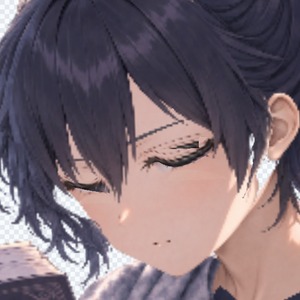}}
\@namedef{arxivfigure@figures/abl/eye_reader_m1_3.jpg}#1{\includegraphics[#1]{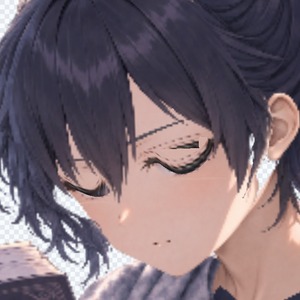}}
\@namedef{arxivfigure@figures/abl/eye_reader_m2_3.jpg}#1{\includegraphics[#1]{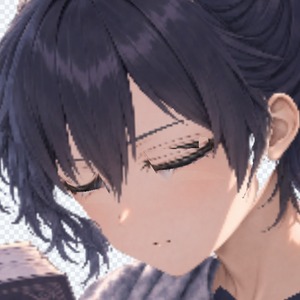}}
\@namedef{arxivfigure@figures/abl/eye_reader_m3_3.jpg}#1{\includegraphics[#1]{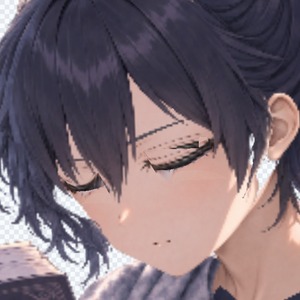}}
\@namedef{arxivfigure@figures/abl/eye_reader_sq_3.jpg}#1{\includegraphics[#1]{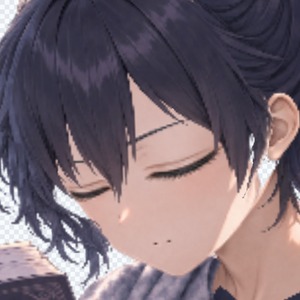}}
\@namedef{arxivfigure@figures/abl/eye_wine_m0_3.jpg}#1{\includegraphics[#1]{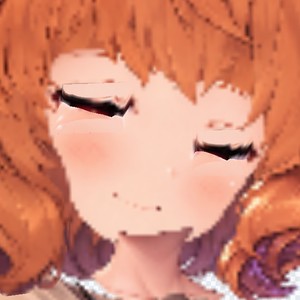}}
\@namedef{arxivfigure@figures/abl/eye_wine_m1_3.jpg}#1{\includegraphics[#1]{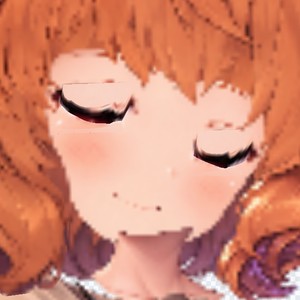}}
\@namedef{arxivfigure@figures/abl/eye_wine_m2_3.jpg}#1{\includegraphics[#1]{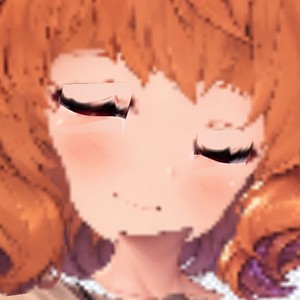}}
\@namedef{arxivfigure@figures/abl/eye_wine_m3_3.jpg}#1{\includegraphics[#1]{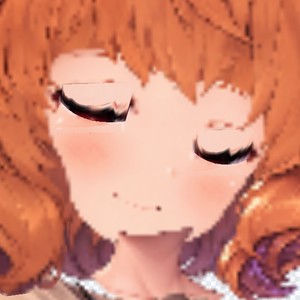}}
\@namedef{arxivfigure@figures/abl/eye_wine_sq_3.jpg}#1{\includegraphics[#1]{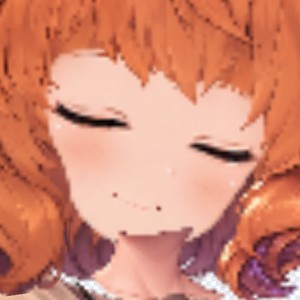}}
\@namedef{arxivfigure@figures/abl/head_fine_cozy_0.jpg}#1{\includegraphics[#1]{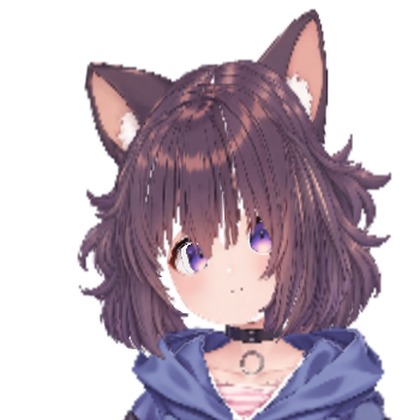}}
\@namedef{arxivfigure@figures/abl/head_fine_cozy_1.jpg}#1{\includegraphics[#1]{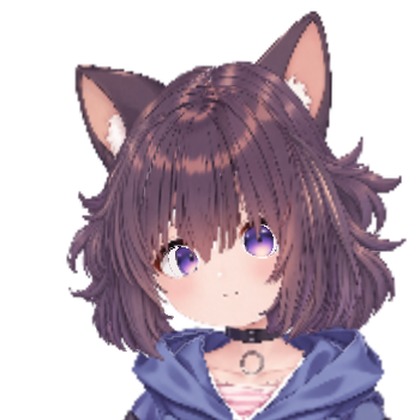}}
\@namedef{arxivfigure@figures/abl/head_fine_cozy_2.jpg}#1{\includegraphics[#1]{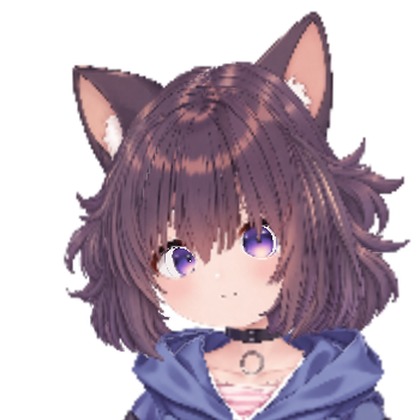}}
\@namedef{arxivfigure@figures/abl/head_fine_ds_0.jpg}#1{\includegraphics[#1]{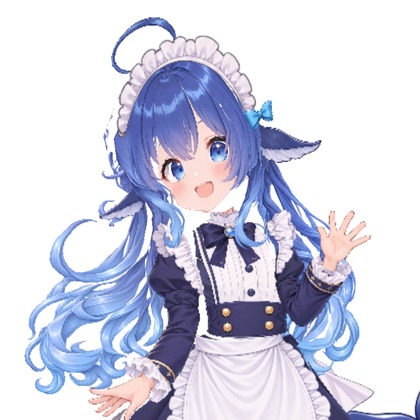}}
\@namedef{arxivfigure@figures/abl/head_fine_ds_1.jpg}#1{\includegraphics[#1]{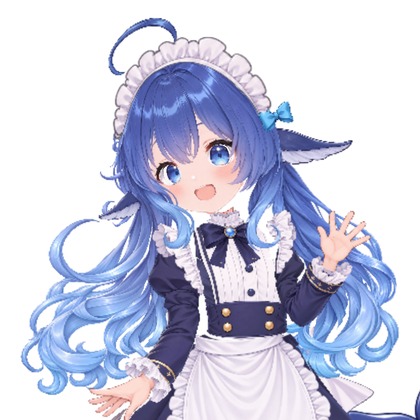}}
\@namedef{arxivfigure@figures/abl/head_fine_ds_2.jpg}#1{\includegraphics[#1]{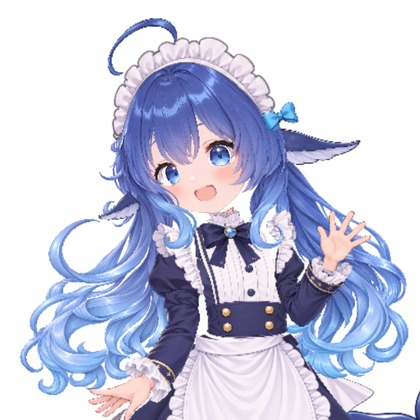}}
\@namedef{arxivfigure@figures/abl/head_fine_wine_0.jpg}#1{\includegraphics[#1]{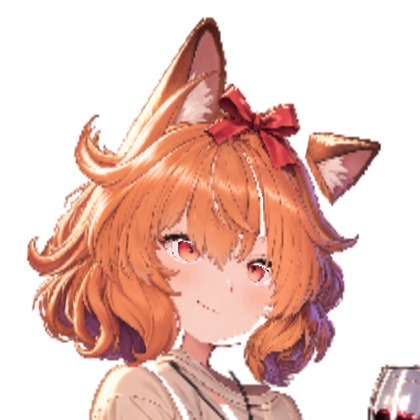}}
\@namedef{arxivfigure@figures/abl/head_fine_wine_1.jpg}#1{\includegraphics[#1]{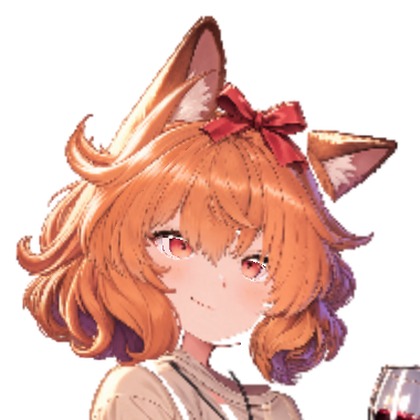}}
\@namedef{arxivfigure@figures/abl/head_fine_wine_2.jpg}#1{\includegraphics[#1]{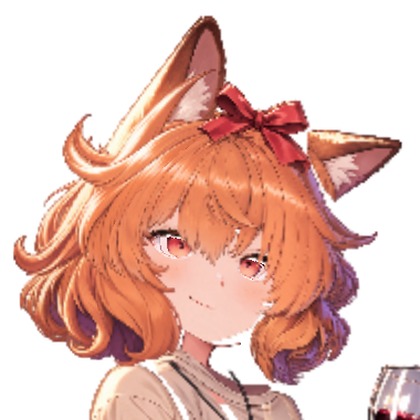}}
\@namedef{arxivfigure@figures/blend_wine_blend.png}#1{\includegraphics[#1]{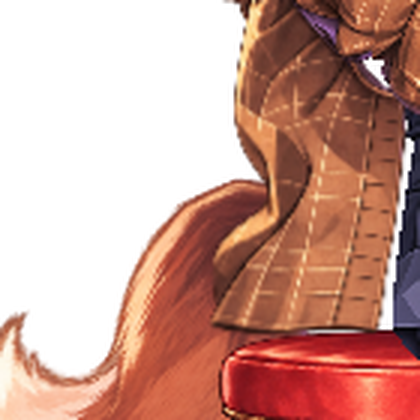}}
\@namedef{arxivfigure@figures/blend_wine_params.png}#1{\includegraphics[#1]{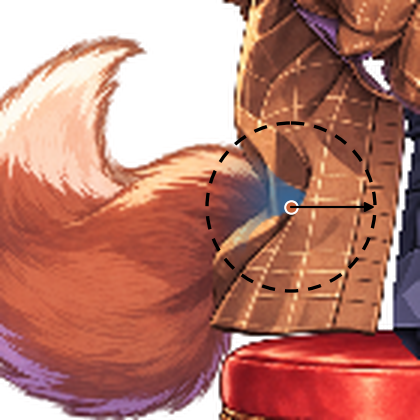}}
\@namedef{arxivfigure@figures/blend_wine_rigid.png}#1{\includegraphics[#1]{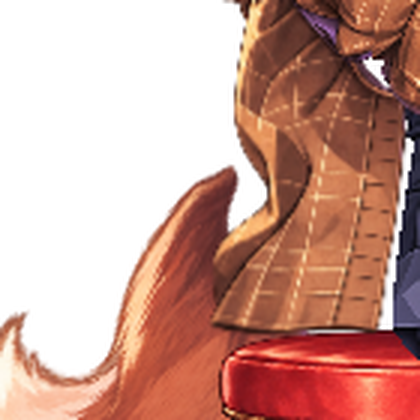}}
\@namedef{arxivfigure@figures/brush_colorbar.png}#1{\includegraphics[#1]{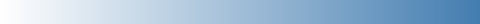}}
\@namedef{arxivfigure@figures/brush_wine_applied.png}#1{\includegraphics[#1]{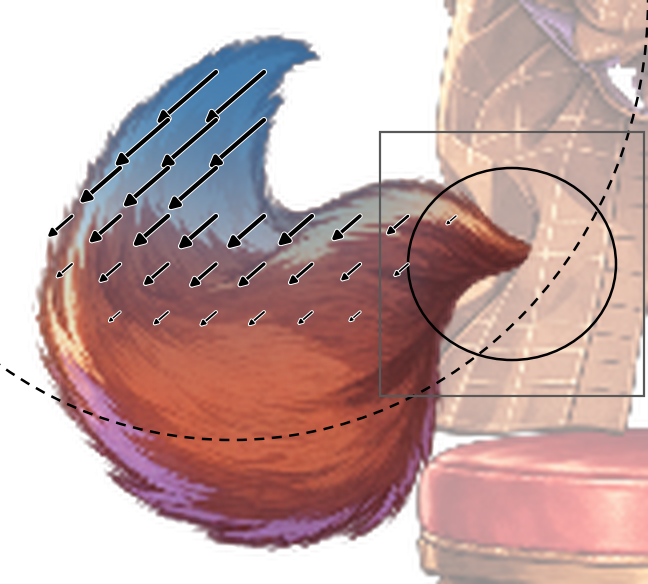}}
\@namedef{arxivfigure@figures/brush_wine_applied_zoom.png}#1{\includegraphics[#1]{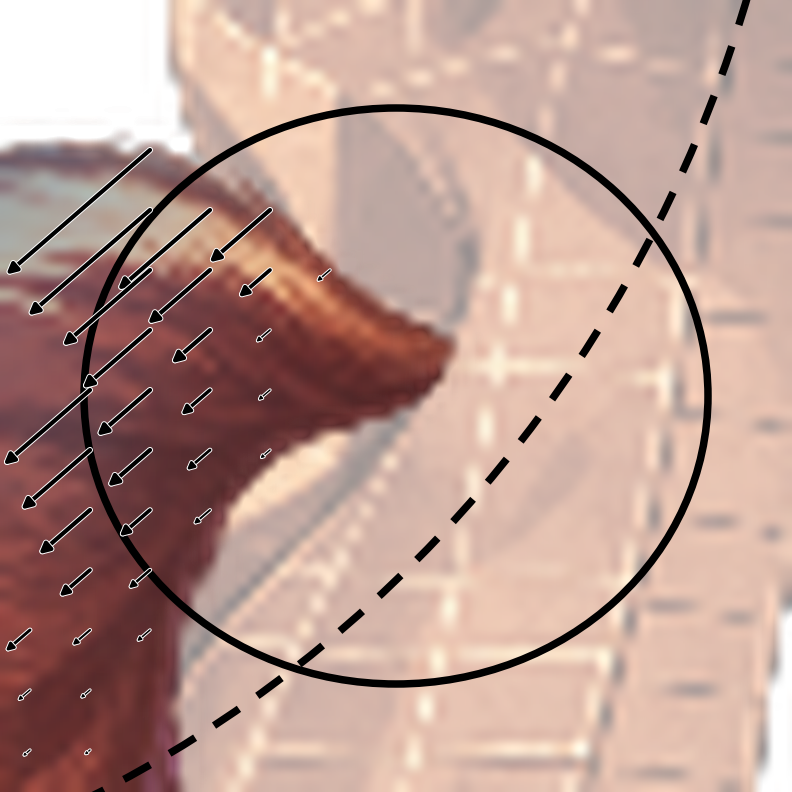}}
\@namedef{arxivfigure@figures/brush_wine_w.png}#1{\includegraphics[#1]{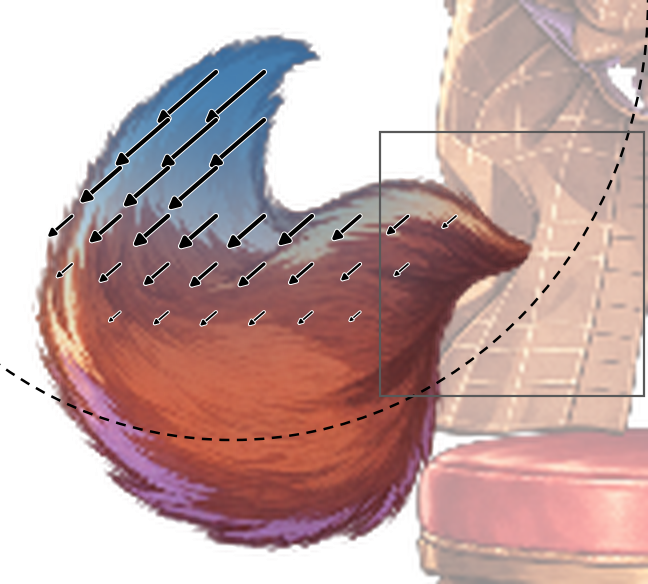}}
\@namedef{arxivfigure@figures/brush_wine_w_zoom.png}#1{\includegraphics[#1]{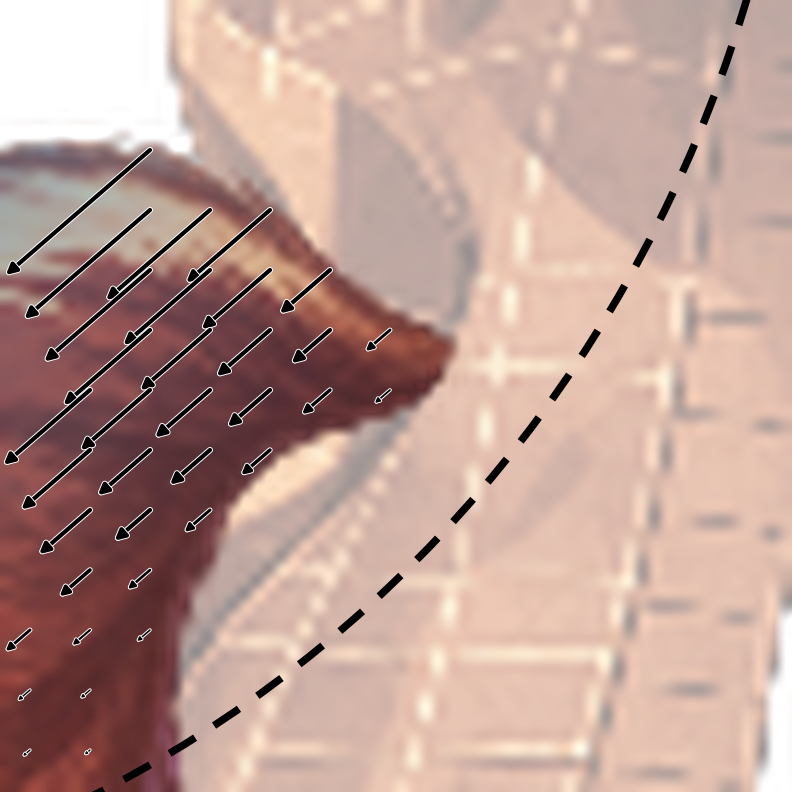}}
\@namedef{arxivfigure@figures/brush_wine_wpin.png}#1{\includegraphics[#1]{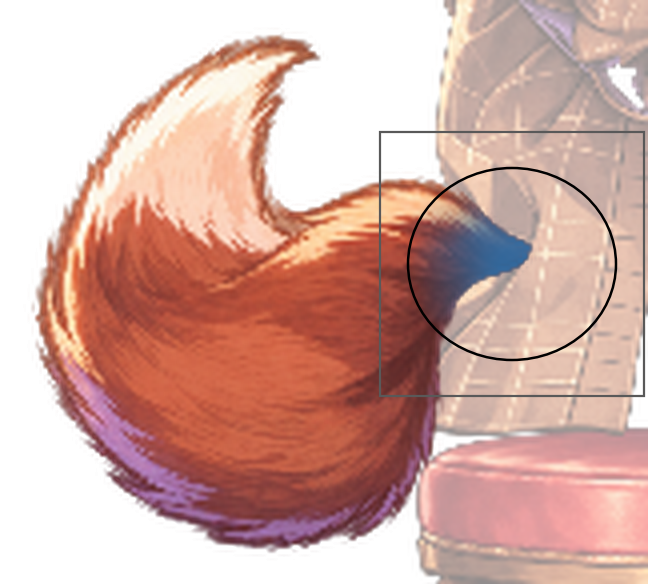}}
\@namedef{arxivfigure@figures/brush_wine_wpin_zoom.png}#1{\includegraphics[#1]{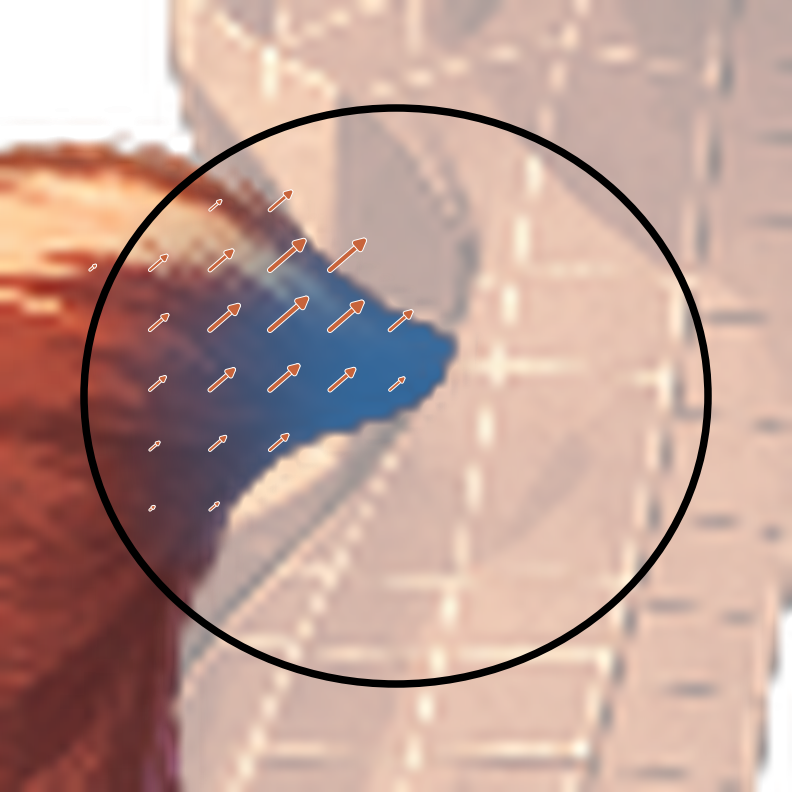}}
\@namedef{arxivfigure@figures/comp_in1.jpg}#1{\includegraphics[#1]{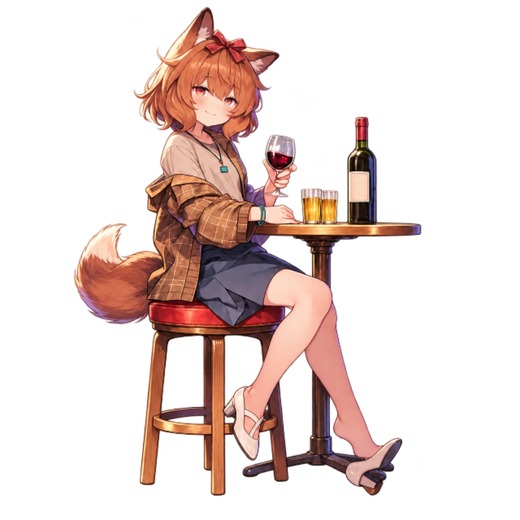}}
\@namedef{arxivfigure@figures/comp_in2.jpg}#1{\includegraphics[#1]{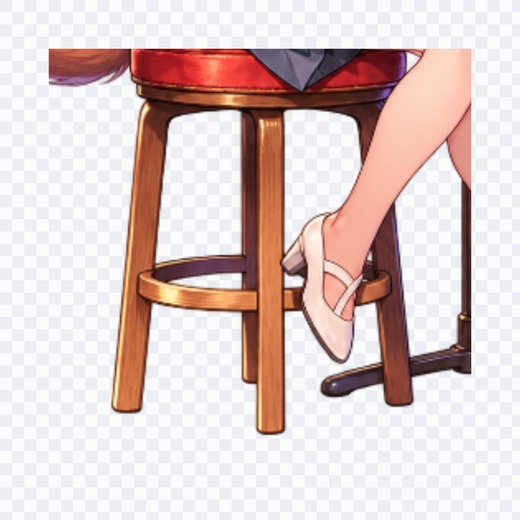}}
\@namedef{arxivfigure@figures/comp_in3.jpg}#1{\includegraphics[#1]{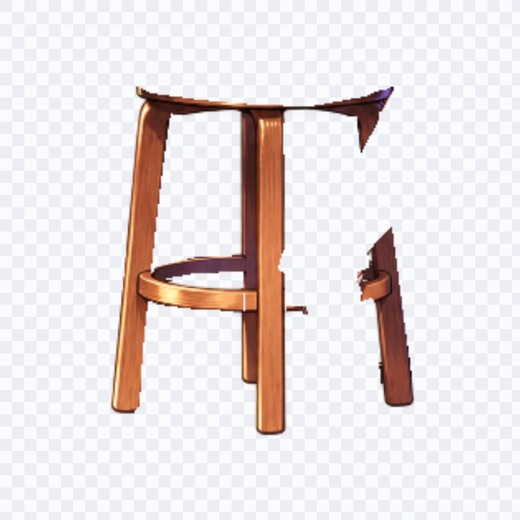}}
\@namedef{arxivfigure@figures/comp_in4.jpg}#1{\includegraphics[#1]{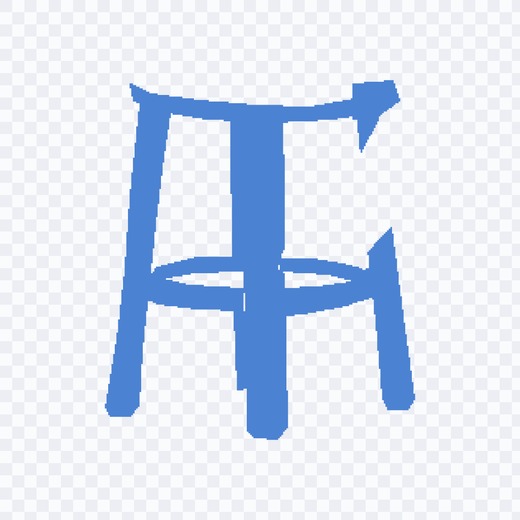}}
\@namedef{arxivfigure@figures/comp_raw.jpg}#1{\includegraphics[#1]{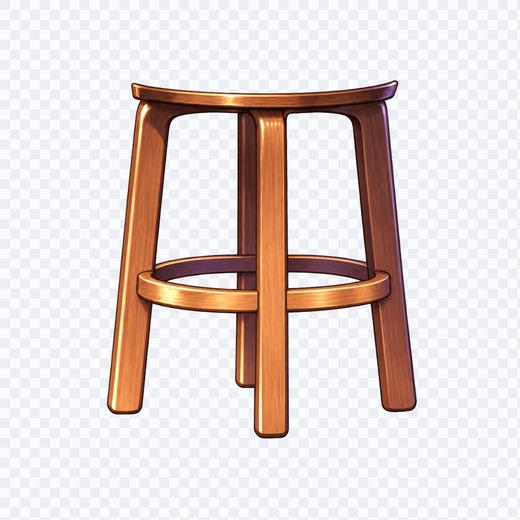}}
\@namedef{arxivfigure@figures/comp_regions.jpg}#1{\includegraphics[#1]{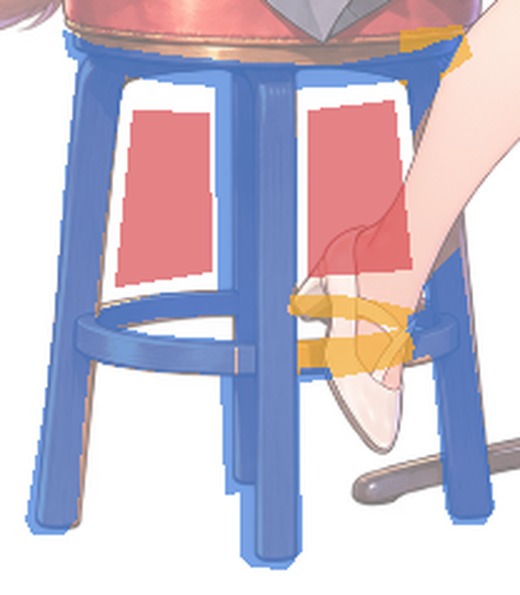}}
\@namedef{arxivfigure@figures/dsprite_cozycat_0.png}#1{\includegraphics[#1]{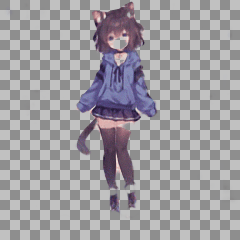}}
\@namedef{arxivfigure@figures/dsprite_cozycat_1.png}#1{\includegraphics[#1]{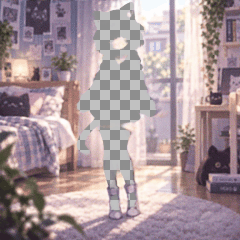}}
\@namedef{arxivfigure@figures/dsprite_ds_0.png}#1{\includegraphics[#1]{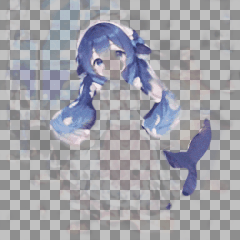}}
\@namedef{arxivfigure@figures/dsprite_ds_1.png}#1{\includegraphics[#1]{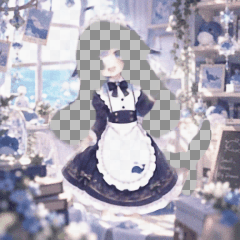}}
\@namedef{arxivfigure@figures/dsprite_greencat_0.png}#1{\includegraphics[#1]{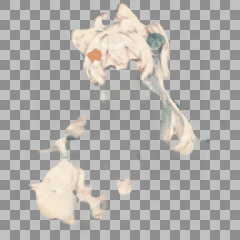}}
\@namedef{arxivfigure@figures/dsprite_greencat_1.png}#1{\includegraphics[#1]{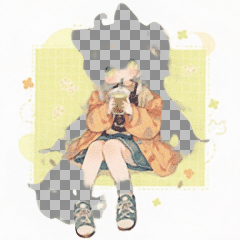}}
\@namedef{arxivfigure@figures/dsprite_hongwen_0.png}#1{\includegraphics[#1]{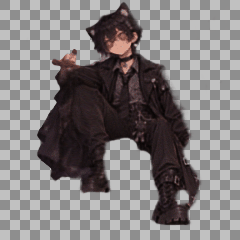}}
\@namedef{arxivfigure@figures/dsprite_hongwen_1.png}#1{\includegraphics[#1]{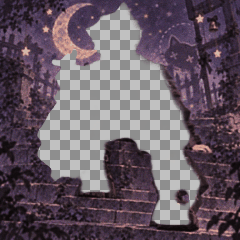}}
\@namedef{arxivfigure@figures/dsprite_kokebook_0.png}#1{\includegraphics[#1]{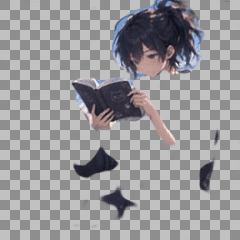}}
\@namedef{arxivfigure@figures/dsprite_kokebook_1.png}#1{\includegraphics[#1]{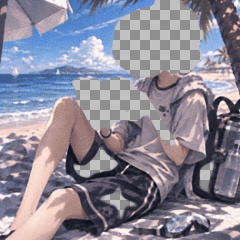}}
\@namedef{arxivfigure@figures/dsprite_kokebow_0.png}#1{\includegraphics[#1]{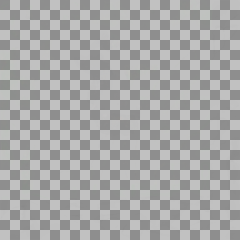}}
\@namedef{arxivfigure@figures/dsprite_kokebow_1.png}#1{\includegraphics[#1]{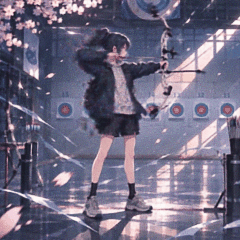}}
\@namedef{arxivfigure@figures/dsprite_tiracoding_0.png}#1{\includegraphics[#1]{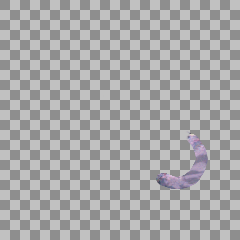}}
\@namedef{arxivfigure@figures/dsprite_tiracoding_1.png}#1{\includegraphics[#1]{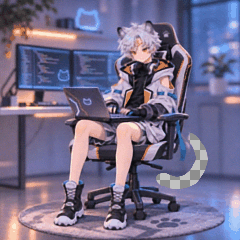}}
\@namedef{arxivfigure@figures/dsprite_winecat_0.png}#1{\includegraphics[#1]{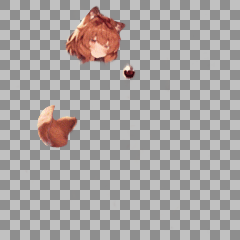}}
\@namedef{arxivfigure@figures/dsprite_winecat_1.png}#1{\includegraphics[#1]{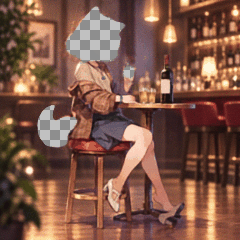}}
\@namedef{arxivfigure@figures/exploded_cozy-cat.jpg}#1{\includegraphics[#1]{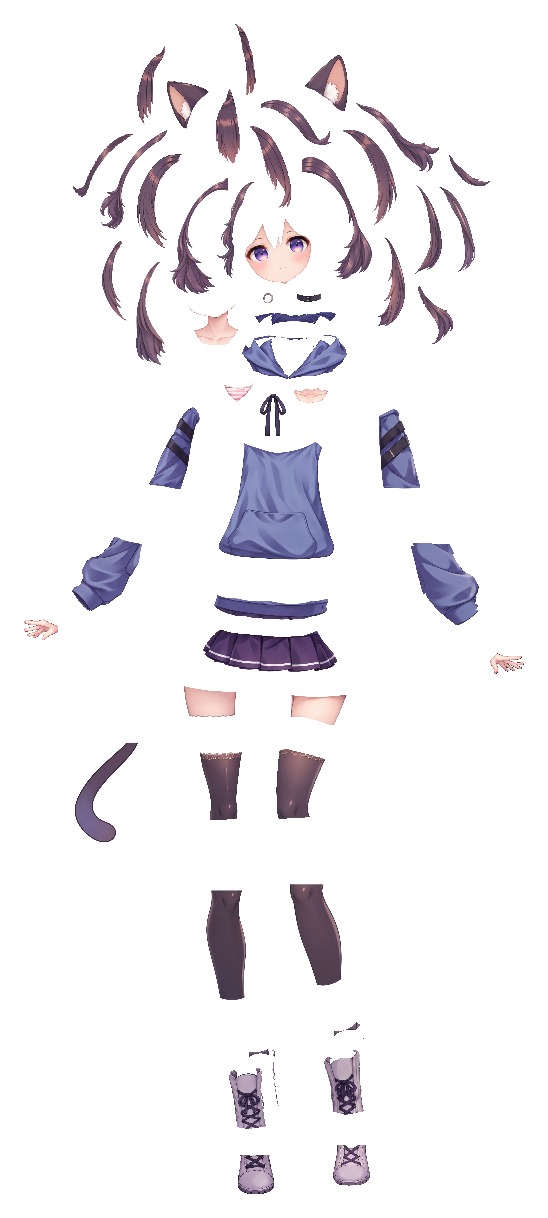}}
\@namedef{arxivfigure@figures/exploded_ds.jpg}#1{\includegraphics[#1]{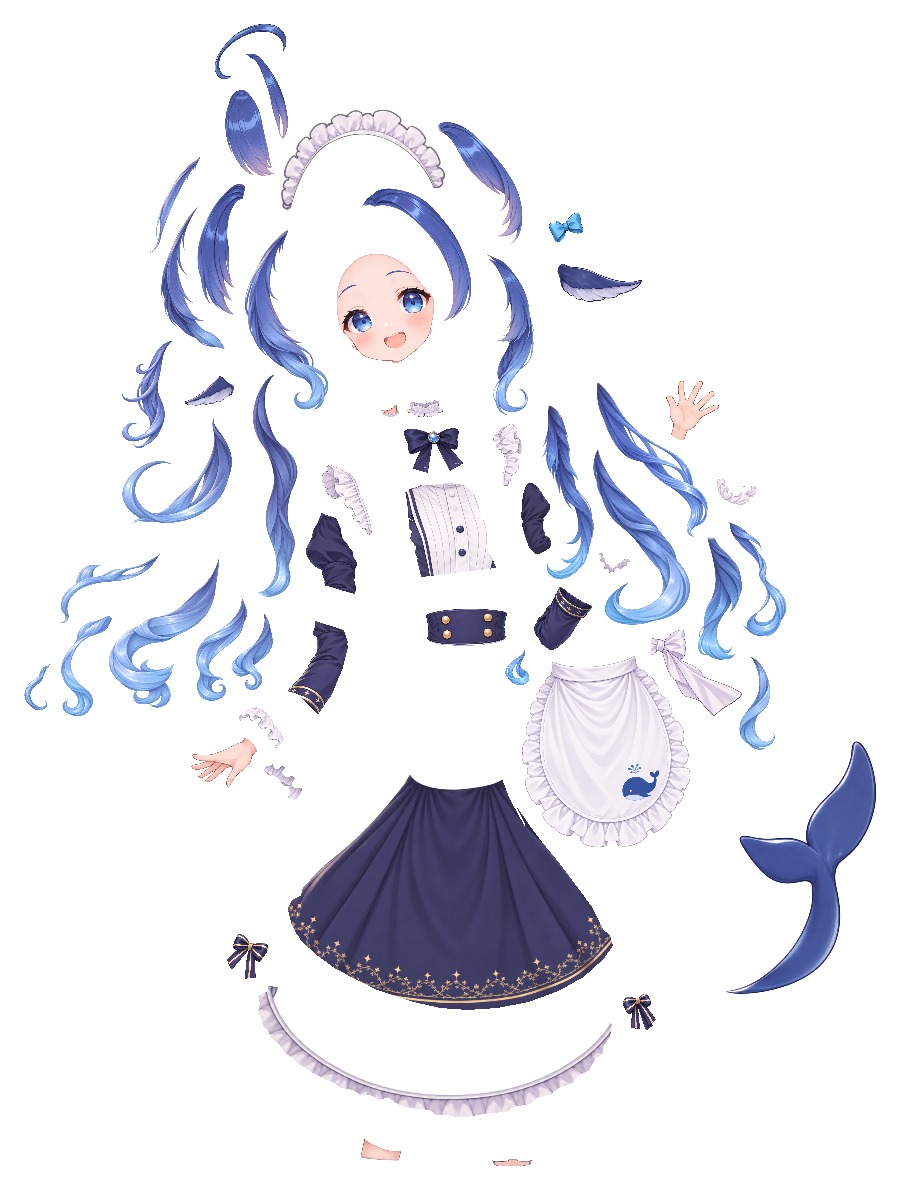}}
\@namedef{arxivfigure@figures/exploded_green-cat.jpg}#1{\includegraphics[#1]{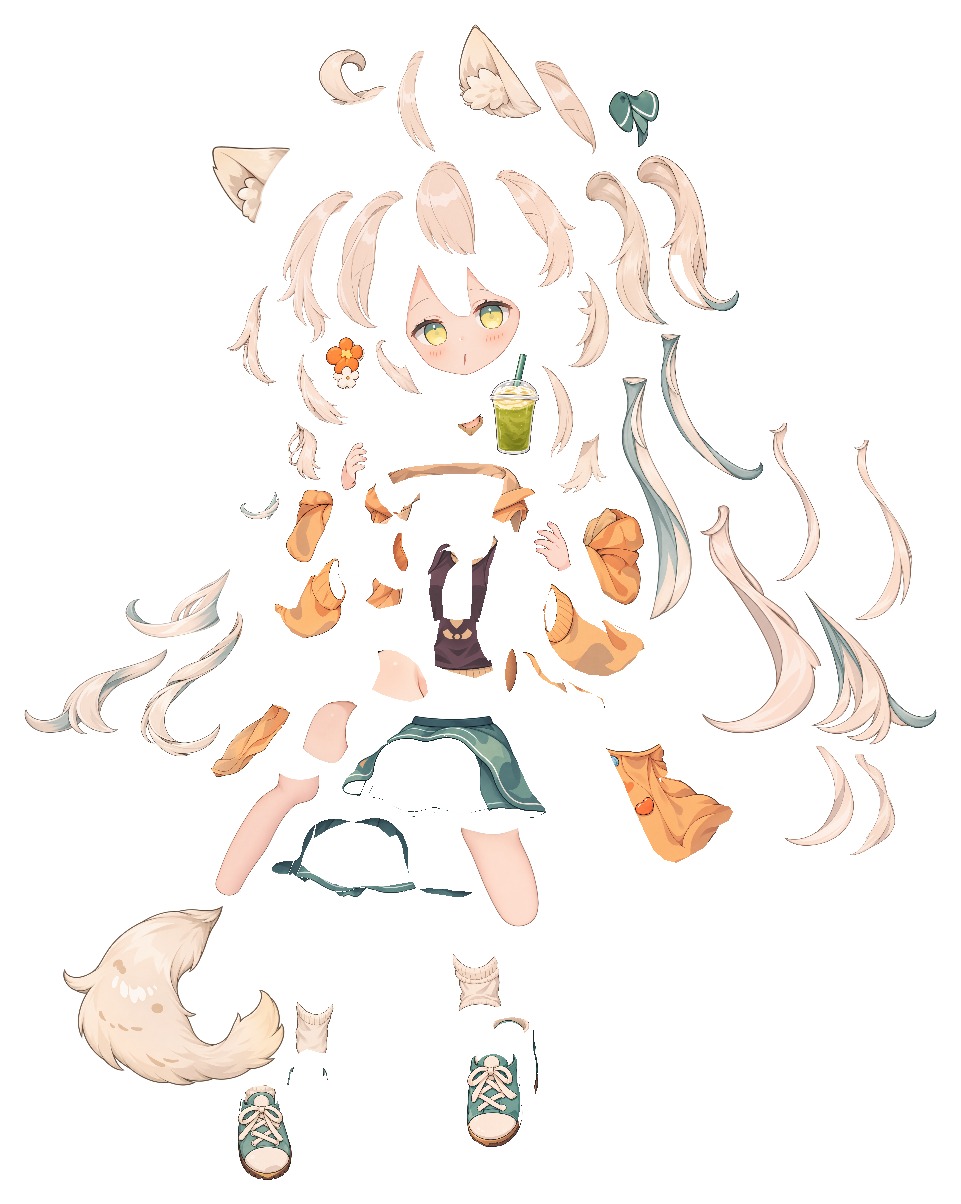}}
\@namedef{arxivfigure@figures/exploded_hongwen.jpg}#1{\includegraphics[#1]{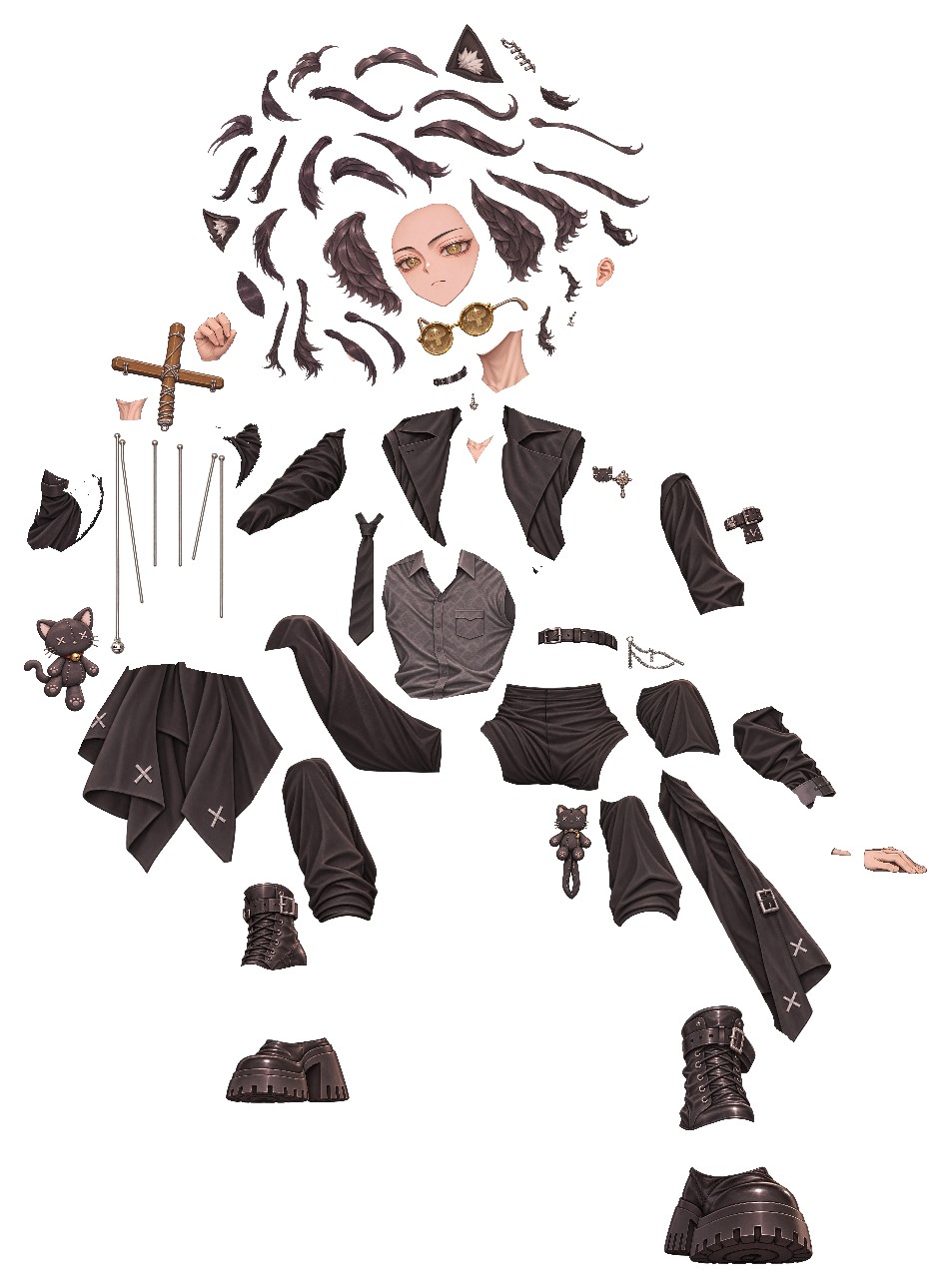}}
\@namedef{arxivfigure@figures/exploded_koke-book.jpg}#1{\includegraphics[#1]{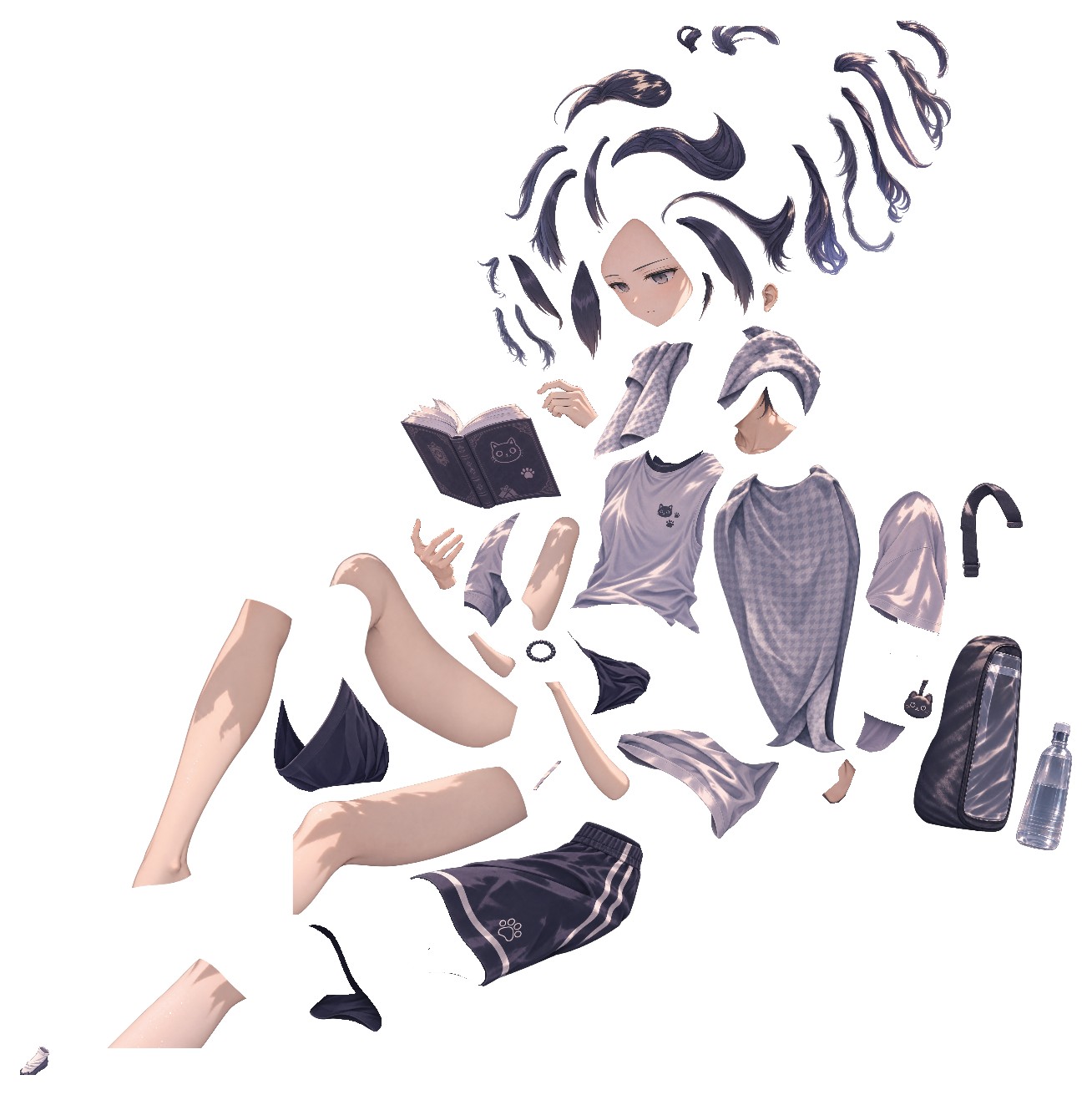}}
\@namedef{arxivfigure@figures/exploded_koke-bow.jpg}#1{\includegraphics[#1]{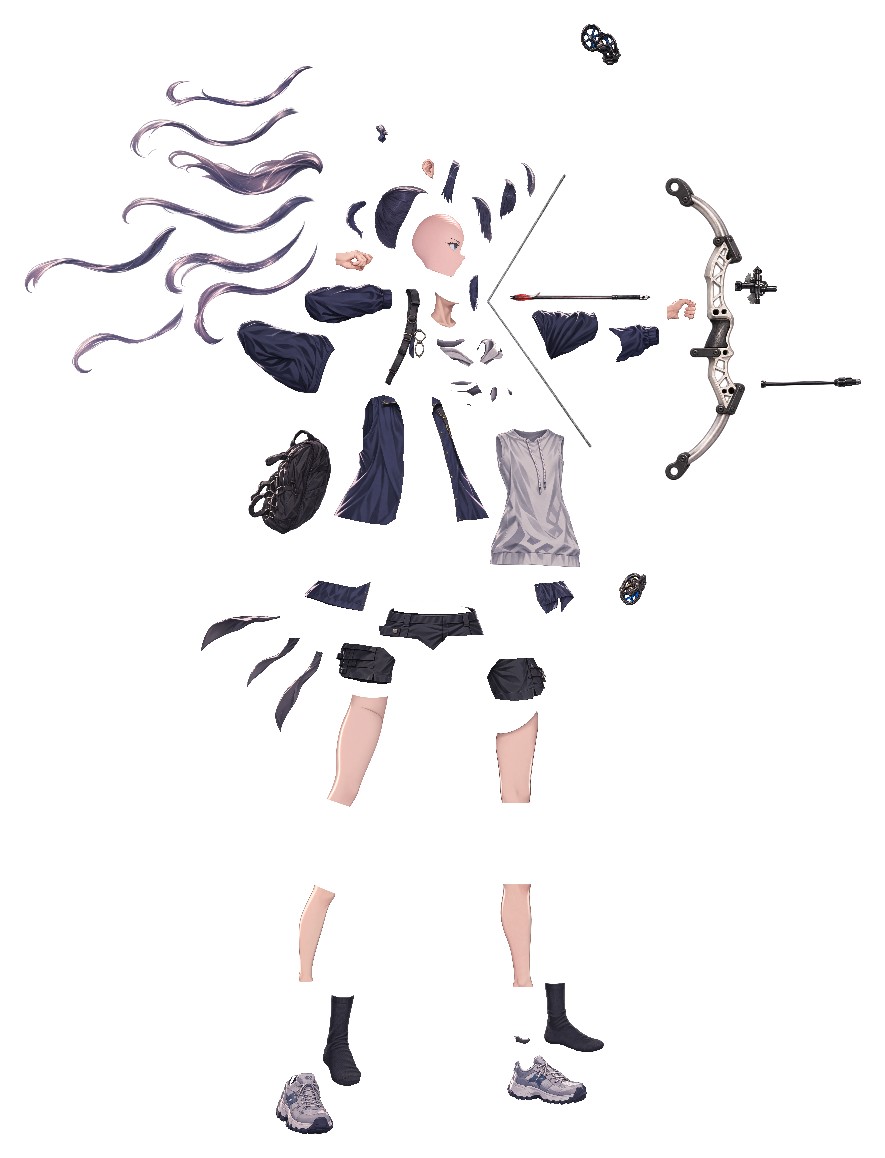}}
\@namedef{arxivfigure@figures/exploded_st_cozy-cat.jpg}#1{\includegraphics[#1]{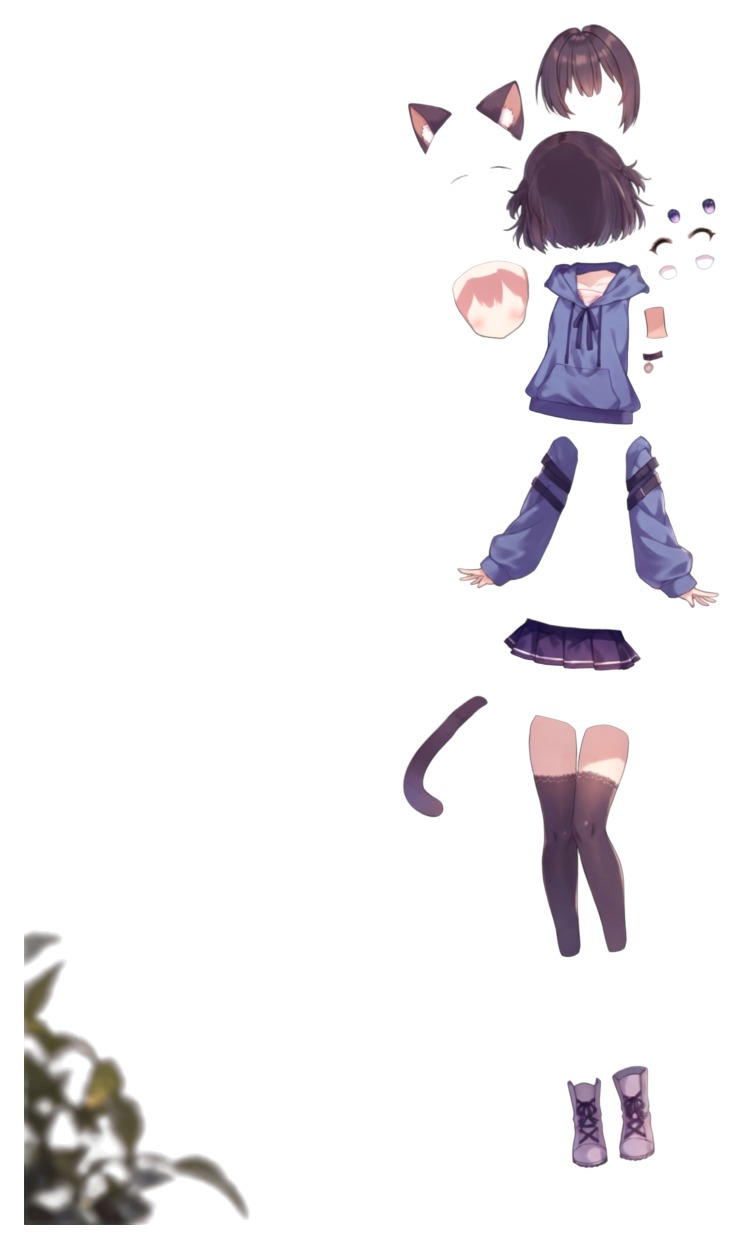}}
\@namedef{arxivfigure@figures/exploded_st_ds.jpg}#1{\includegraphics[#1]{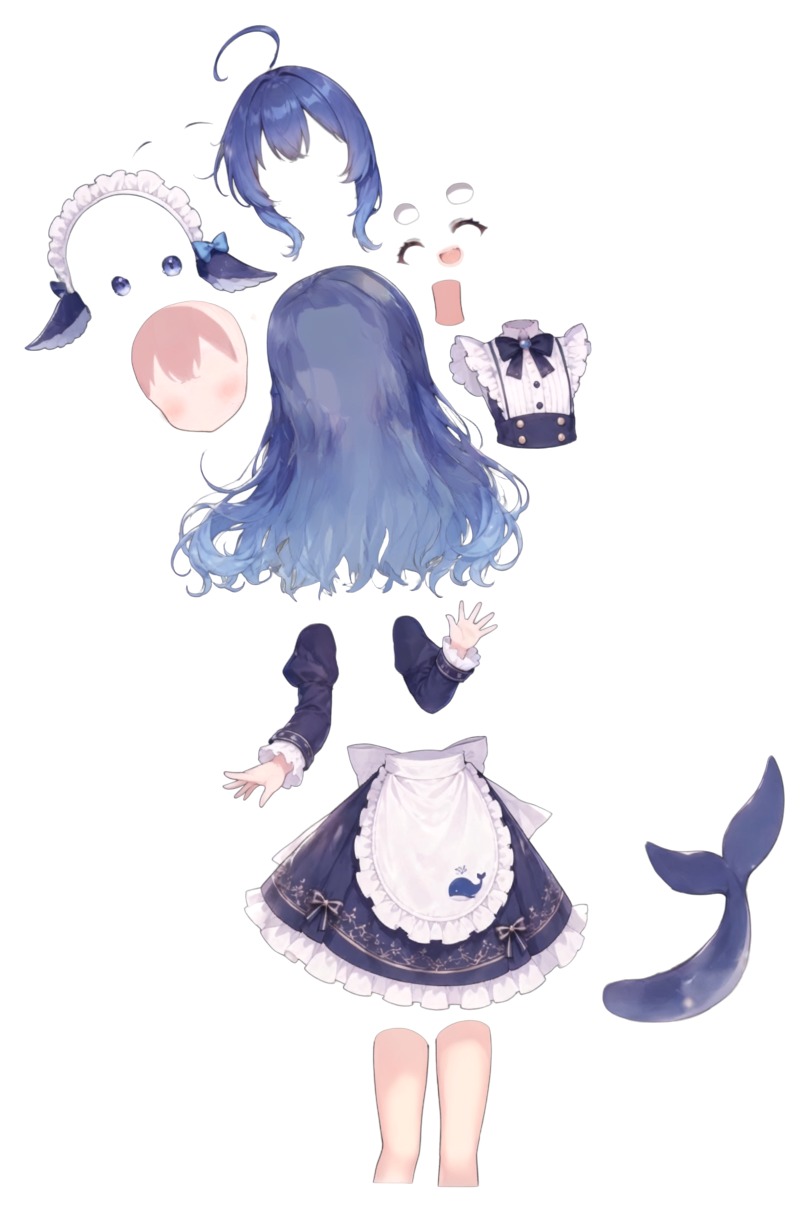}}
\@namedef{arxivfigure@figures/exploded_st_green-cat.jpg}#1{\includegraphics[#1]{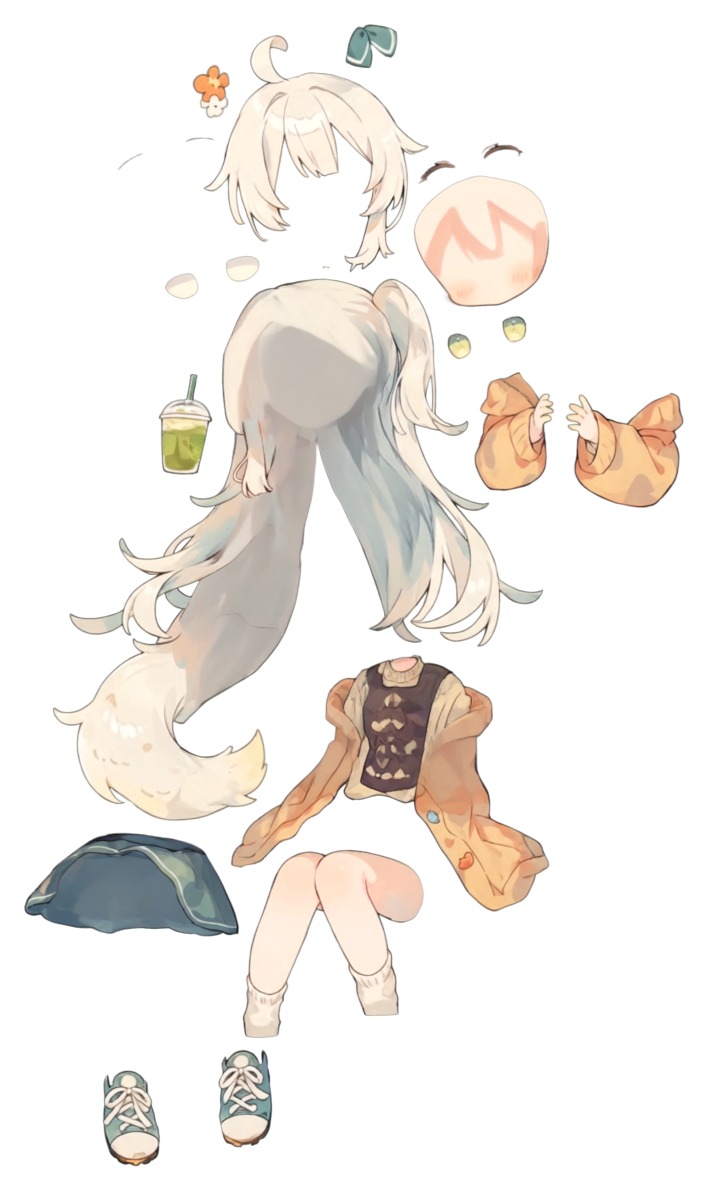}}
\@namedef{arxivfigure@figures/exploded_st_hongwen.jpg}#1{\includegraphics[#1]{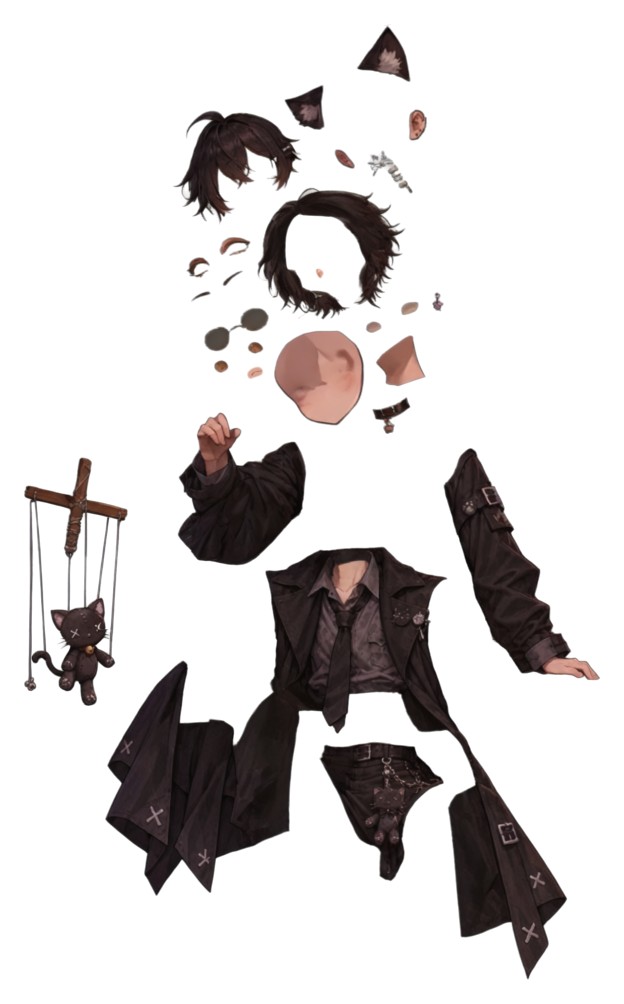}}
\@namedef{arxivfigure@figures/exploded_st_koke-book.jpg}#1{\includegraphics[#1]{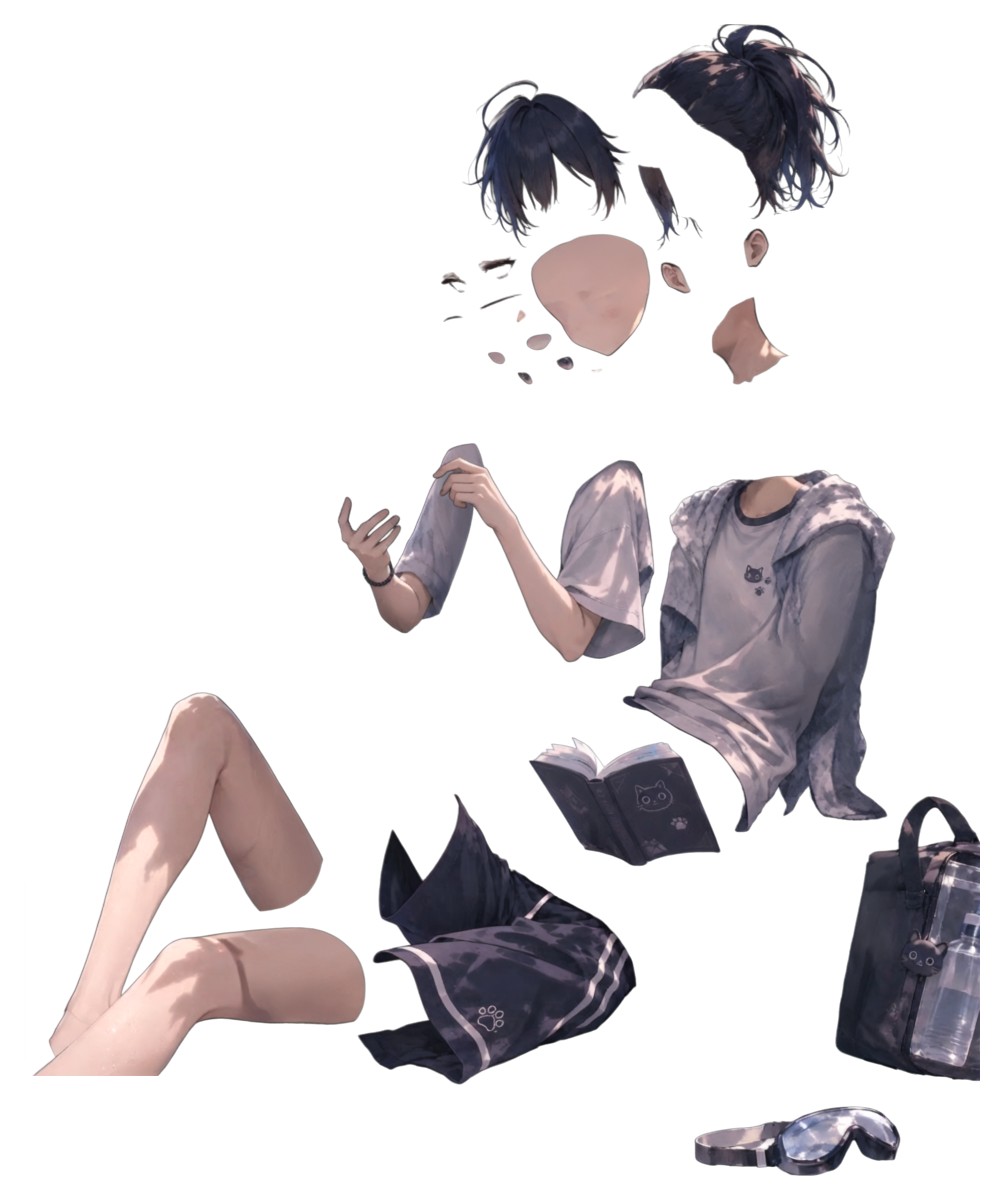}}
\@namedef{arxivfigure@figures/exploded_st_koke-bow.jpg}#1{\includegraphics[#1]{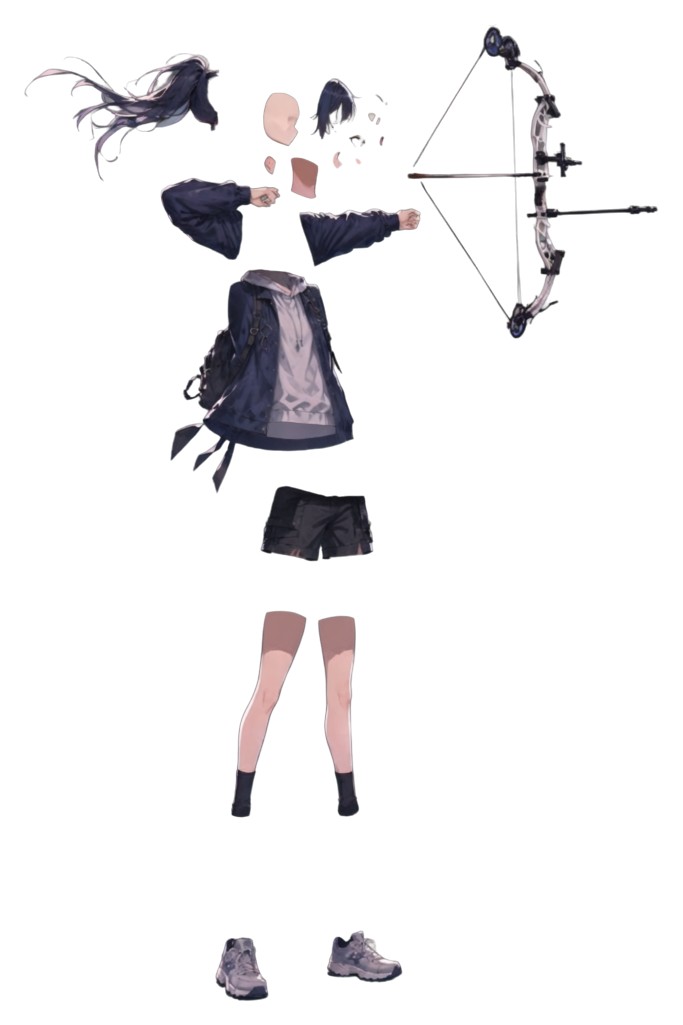}}
\@namedef{arxivfigure@figures/exploded_st_tira-coding.jpg}#1{\includegraphics[#1]{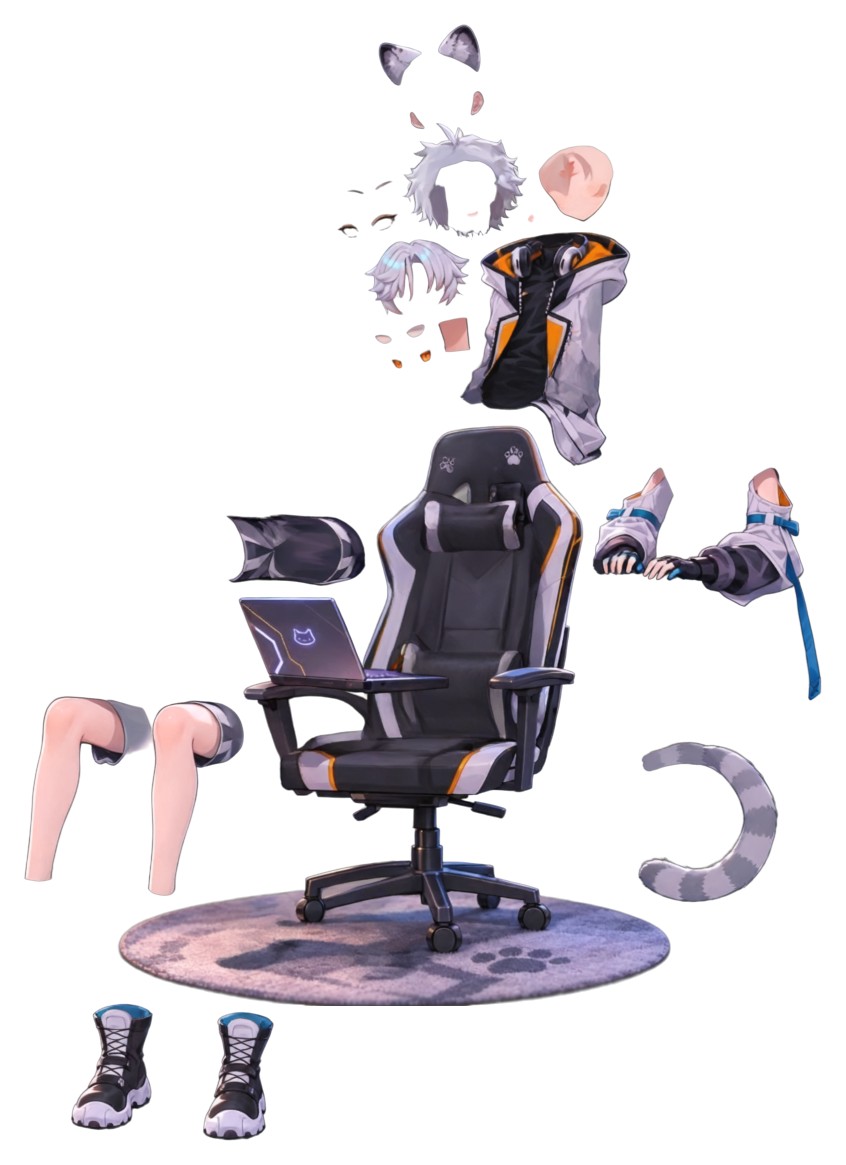}}
\@namedef{arxivfigure@figures/exploded_st_wine-cat.jpg}#1{\includegraphics[#1]{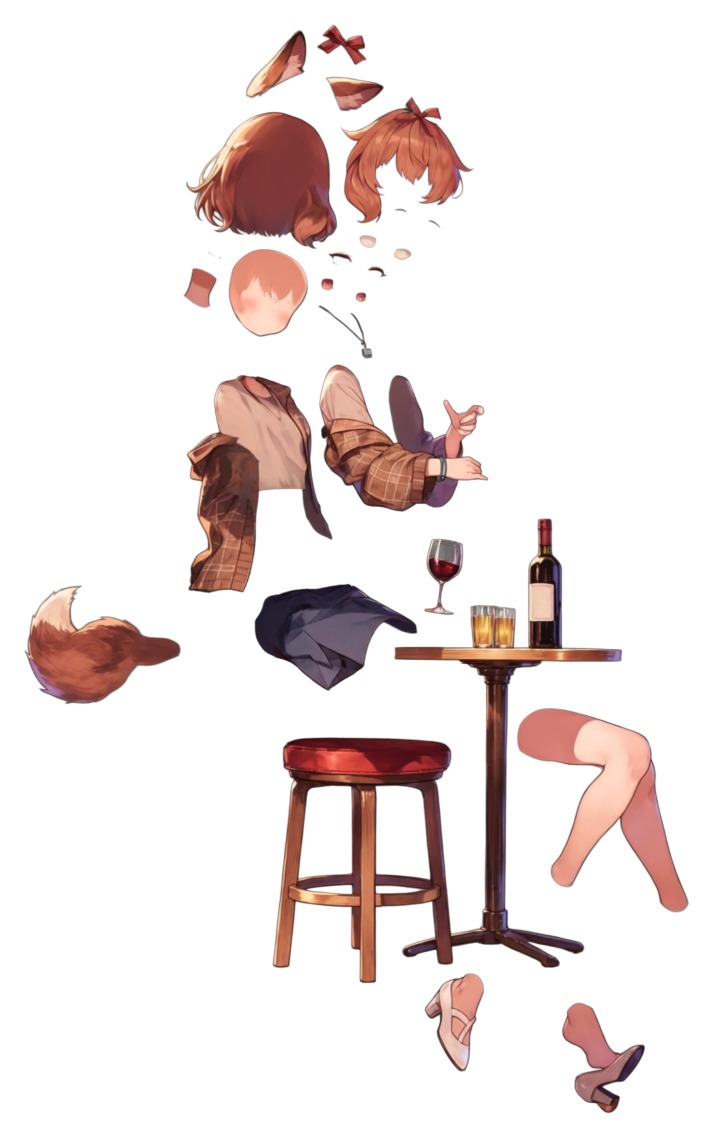}}
\@namedef{arxivfigure@figures/exploded_tira-coding.jpg}#1{\includegraphics[#1]{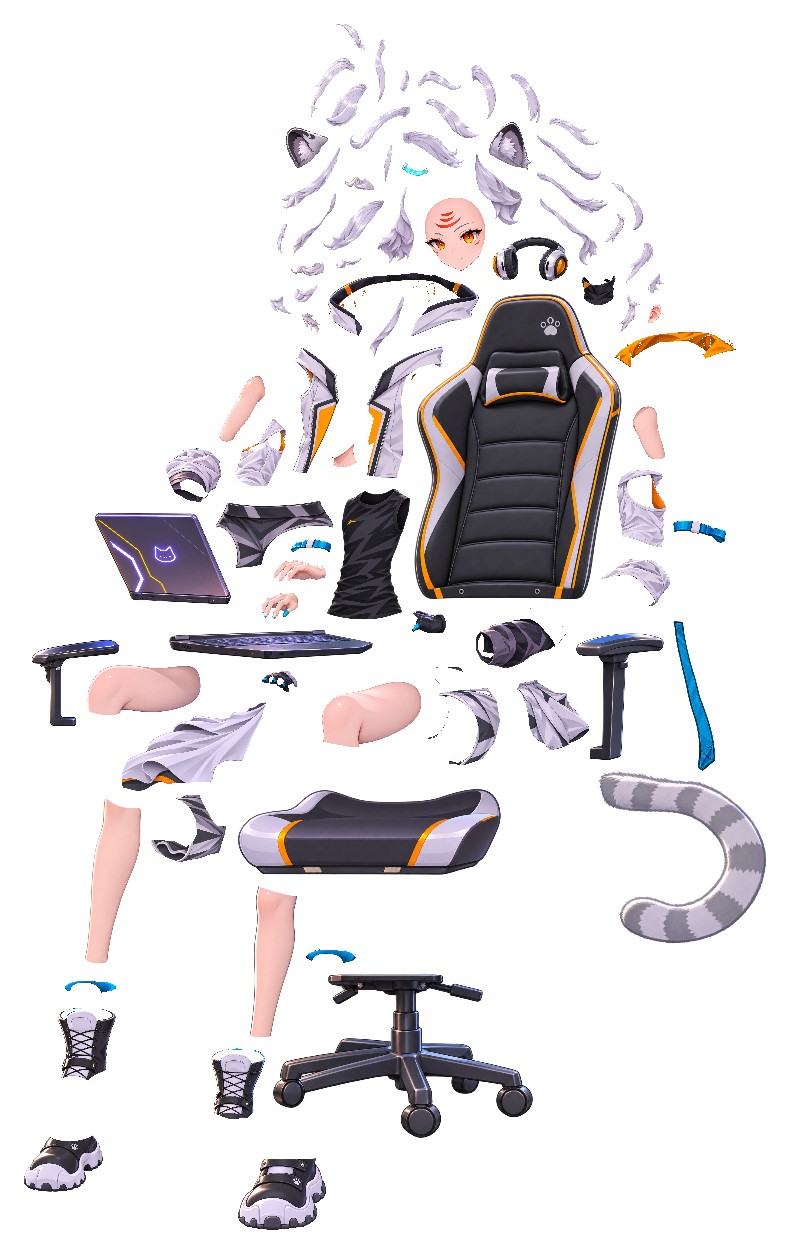}}
\@namedef{arxivfigure@figures/exploded_wine-cat.jpg}#1{\includegraphics[#1]{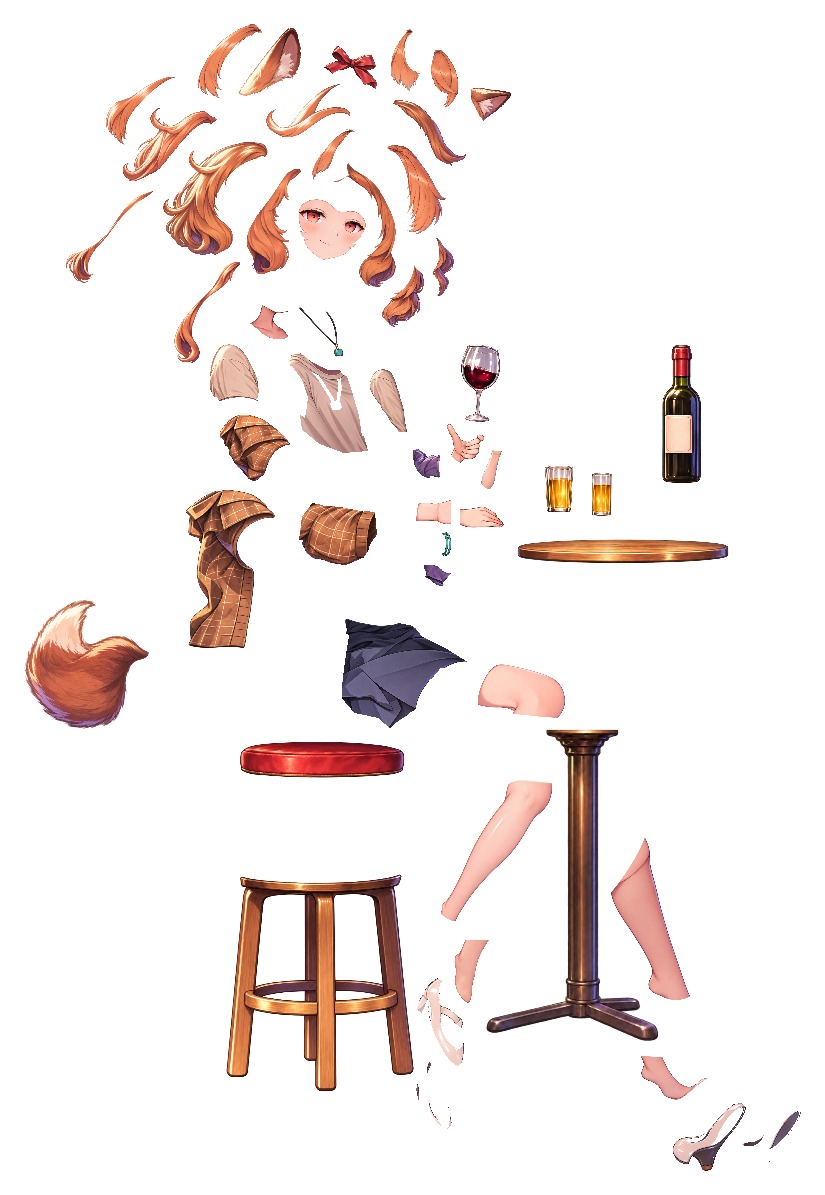}}
\@namedef{arxivfigure@figures/eye_exploded.jpg}#1{\includegraphics[#1]{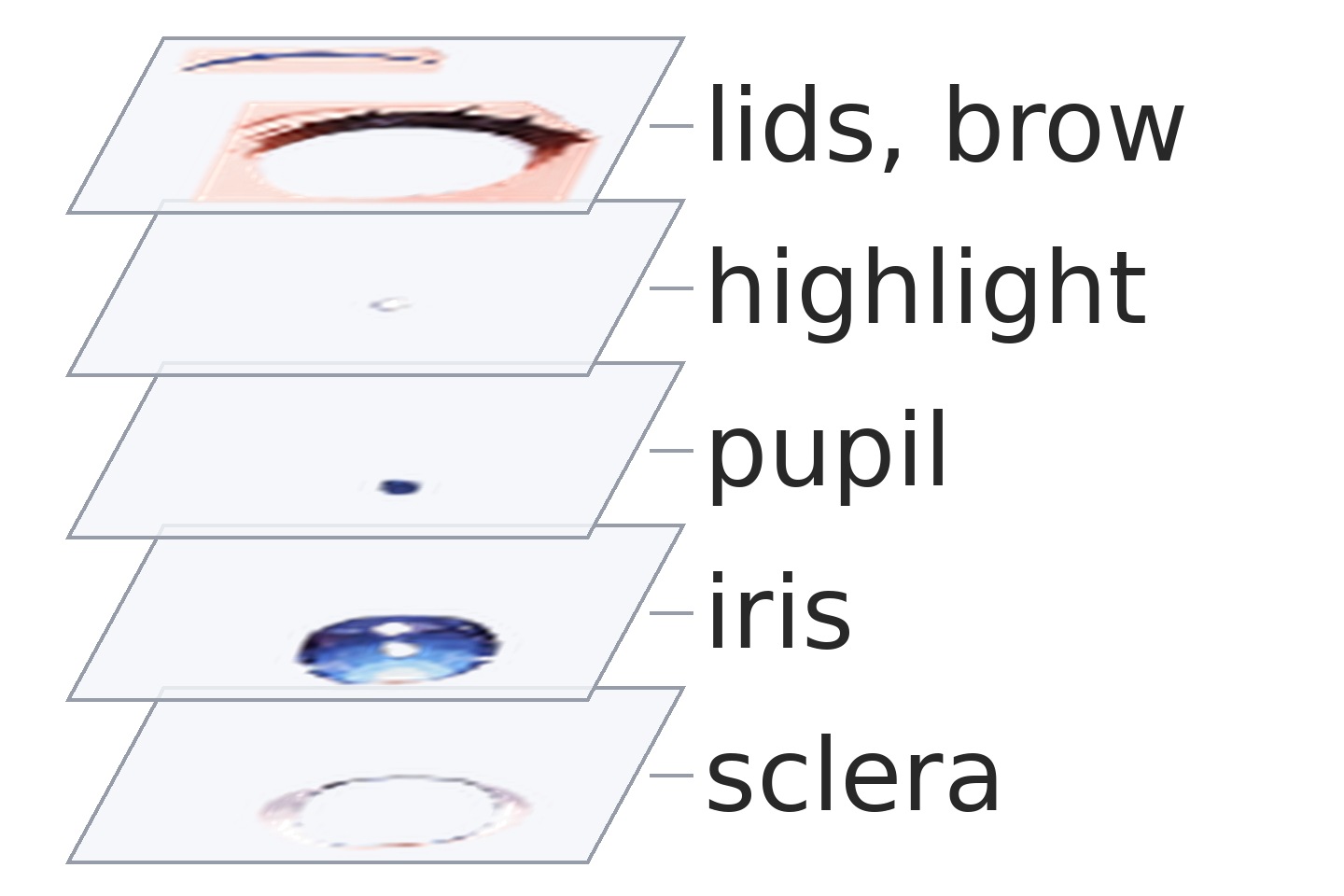}}
\@namedef{arxivfigure@figures/eye_generated.jpg}#1{\includegraphics[#1]{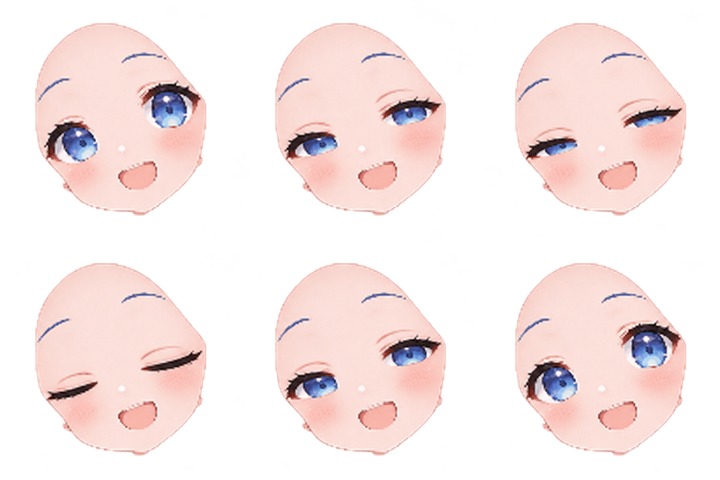}}
\@namedef{arxivfigure@figures/eye_holes.jpg}#1{\includegraphics[#1]{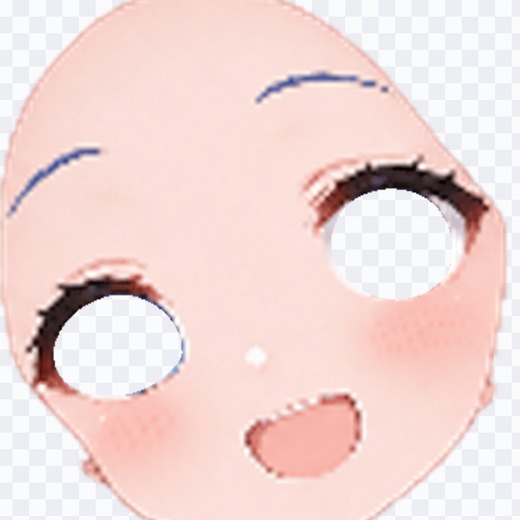}}
\@namedef{arxivfigure@figures/eye_label.jpg}#1{\includegraphics[#1]{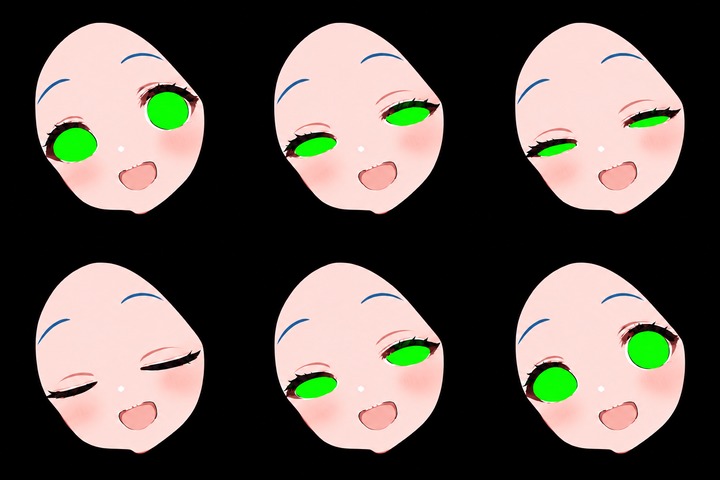}}
\@namedef{arxivfigure@figures/eye_template.jpg}#1{\includegraphics[#1]{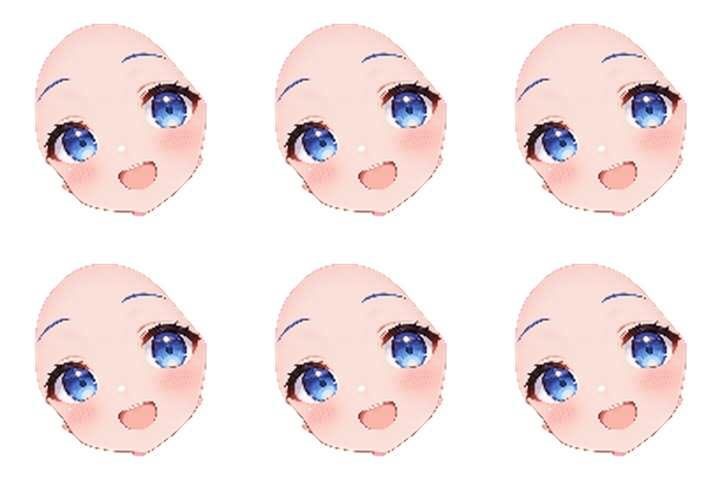}}
\@namedef{arxivfigure@figures/facecap/ds_blink06.jpg}#1{\includegraphics[#1]{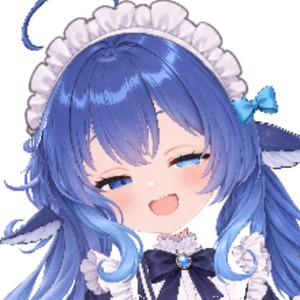}}
\@namedef{arxivfigure@figures/facecap/ds_blink1.jpg}#1{\includegraphics[#1]{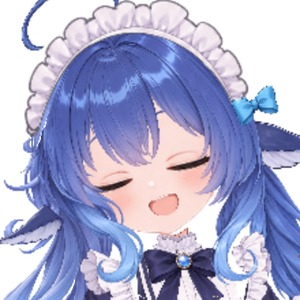}}
\@namedef{arxivfigure@figures/facecap/ds_front.jpg}#1{\includegraphics[#1]{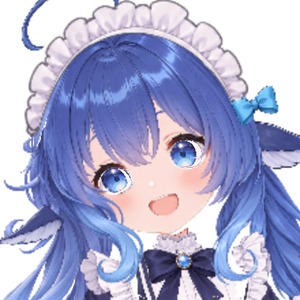}}
\@namedef{arxivfigure@figures/facecap/ds_yaw-15-up.jpg}#1{\includegraphics[#1]{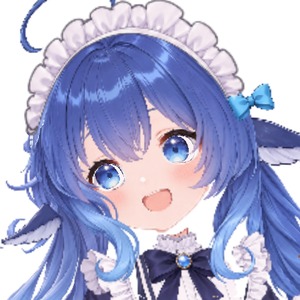}}
\@namedef{arxivfigure@figures/facecap/ds_yaw-20-down-blink1.jpg}#1{\includegraphics[#1]{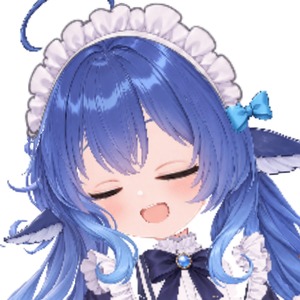}}
\@namedef{arxivfigure@figures/facecap/ds_yaw-30.jpg}#1{\includegraphics[#1]{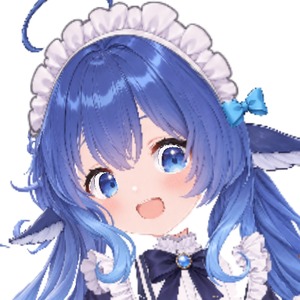}}
\@namedef{arxivfigure@figures/facecap/ds_yaw15-down.jpg}#1{\includegraphics[#1]{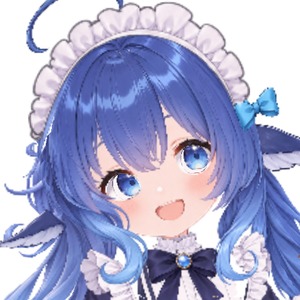}}
\@namedef{arxivfigure@figures/facecap/ds_yaw30.jpg}#1{\includegraphics[#1]{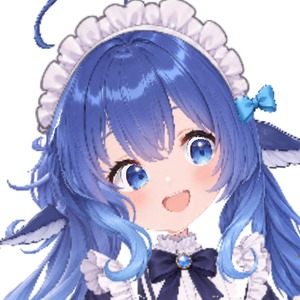}}
\@namedef{arxivfigure@figures/facecap/face_blink06.jpg}#1{\includegraphics[#1]{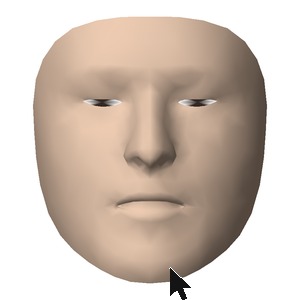}}
\@namedef{arxivfigure@figures/facecap/face_blink1.jpg}#1{\includegraphics[#1]{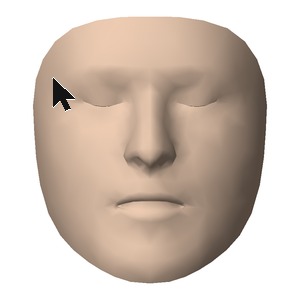}}
\@namedef{arxivfigure@figures/facecap/face_front.jpg}#1{\includegraphics[#1]{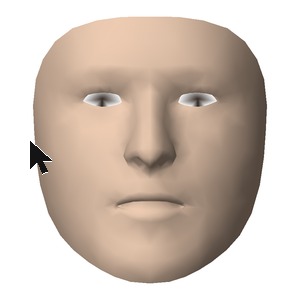}}
\@namedef{arxivfigure@figures/facecap/face_yaw-15-up.jpg}#1{\includegraphics[#1]{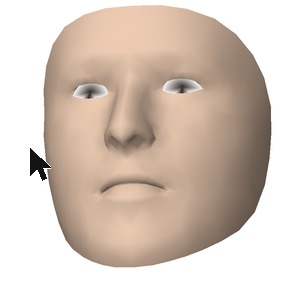}}
\@namedef{arxivfigure@figures/facecap/face_yaw-20-down-blink1.jpg}#1{\includegraphics[#1]{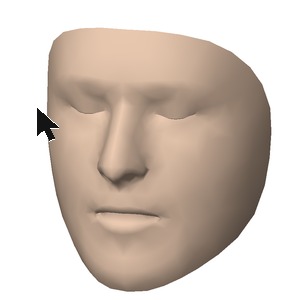}}
\@namedef{arxivfigure@figures/facecap/face_yaw-30.jpg}#1{\includegraphics[#1]{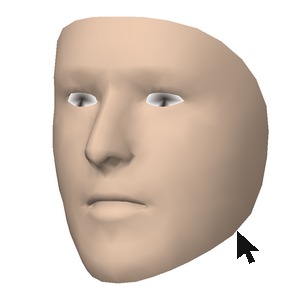}}
\@namedef{arxivfigure@figures/facecap/face_yaw15-down.jpg}#1{\includegraphics[#1]{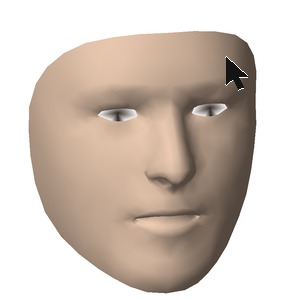}}
\@namedef{arxivfigure@figures/facecap/face_yaw30.jpg}#1{\includegraphics[#1]{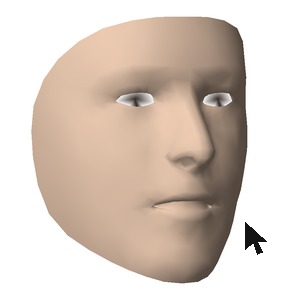}}
\@namedef{arxivfigure@figures/fxloop/r01_head.jpg}#1{\includegraphics[#1]{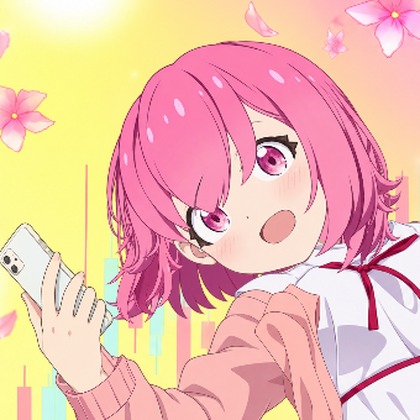}}
\@namedef{arxivfigure@figures/fxloop/r02_head.jpg}#1{\includegraphics[#1]{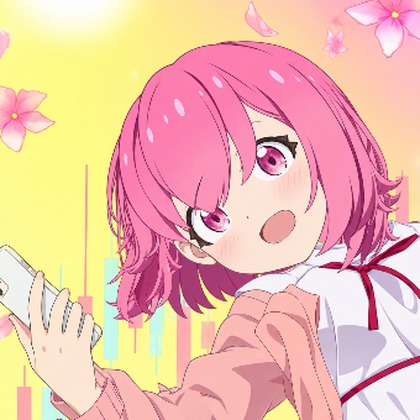}}
\@namedef{arxivfigure@figures/fxloop/r04_head.jpg}#1{\includegraphics[#1]{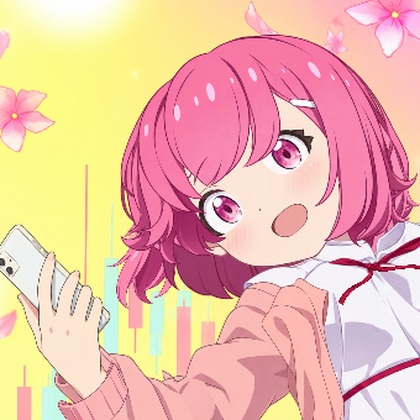}}
\@namedef{arxivfigure@figures/fxloop/r07_head.jpg}#1{\includegraphics[#1]{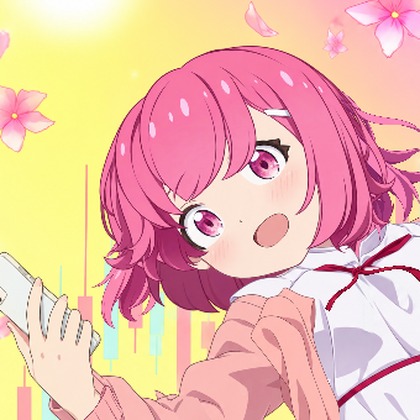}}
\@namedef{arxivfigure@figures/fxloop/r10_head.jpg}#1{\includegraphics[#1]{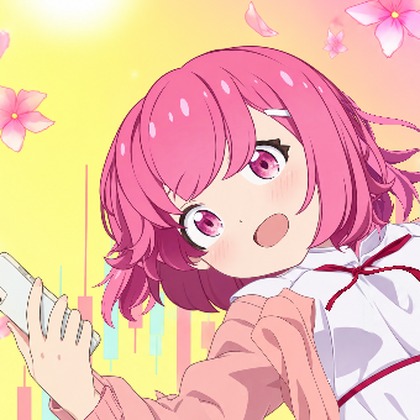}}
\@namedef{arxivfigure@figures/fxloop/video_head.jpg}#1{\includegraphics[#1]{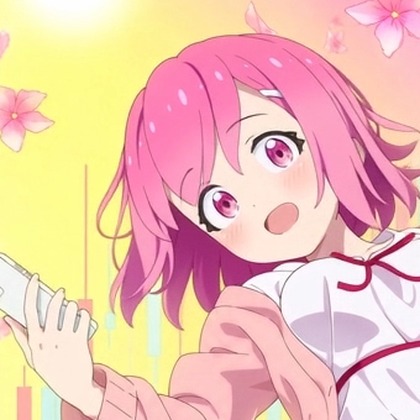}}
\@namedef{arxivfigure@figures/hair/hair_ds_coarse_0051.jpg}#1{\includegraphics[#1]{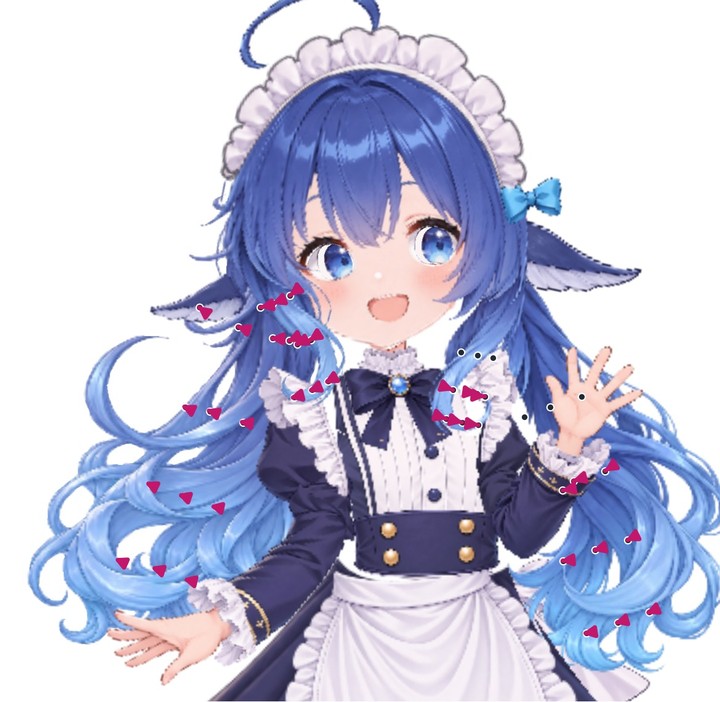}}
\@namedef{arxivfigure@figures/hair/hair_ds_coarse_0229.jpg}#1{\includegraphics[#1]{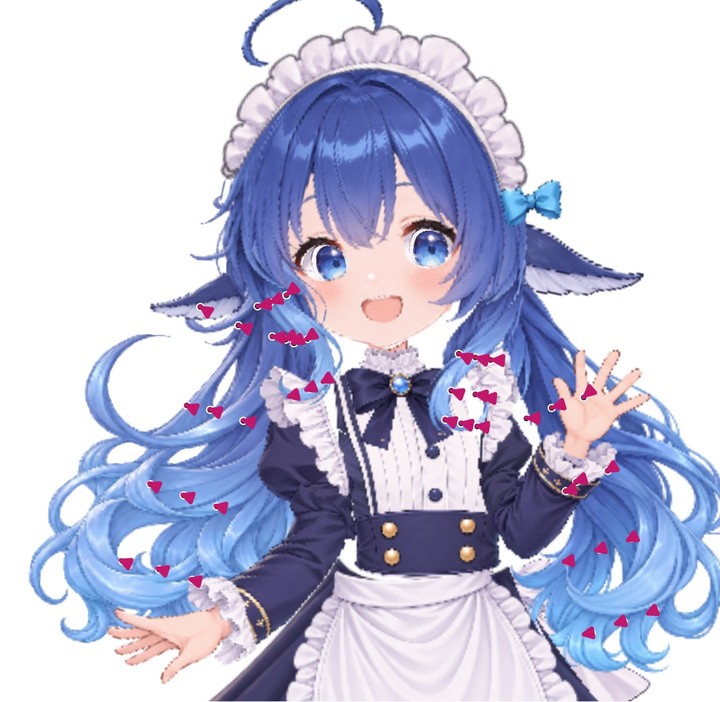}}
\@namedef{arxivfigure@figures/hair/hair_ds_coarse_0447.jpg}#1{\includegraphics[#1]{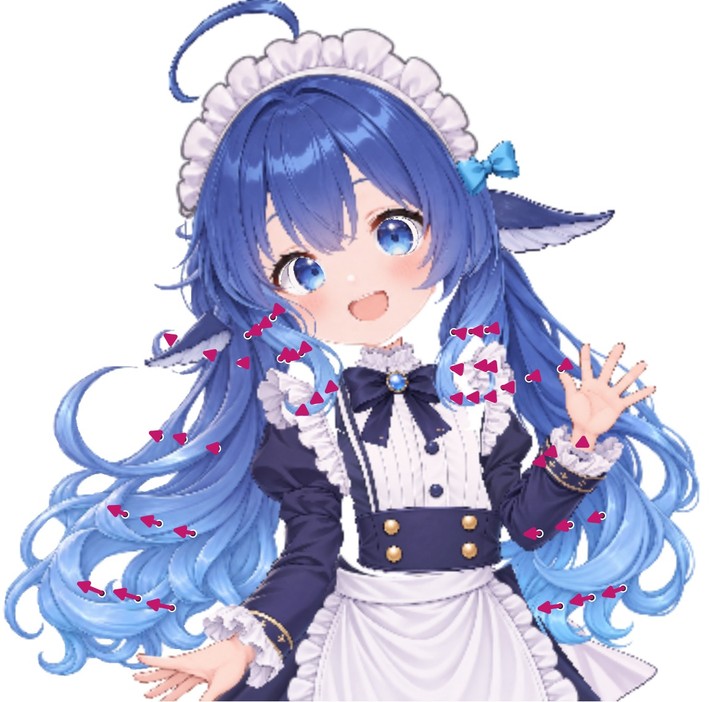}}
\@namedef{arxivfigure@figures/hair/hair_ds_fine_0051.jpg}#1{\includegraphics[#1]{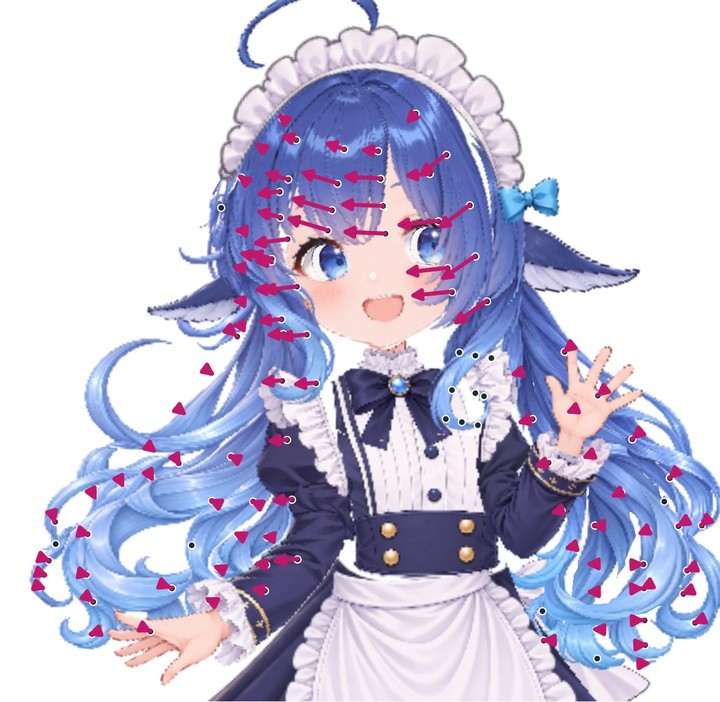}}
\@namedef{arxivfigure@figures/hair/hair_ds_fine_0229.jpg}#1{\includegraphics[#1]{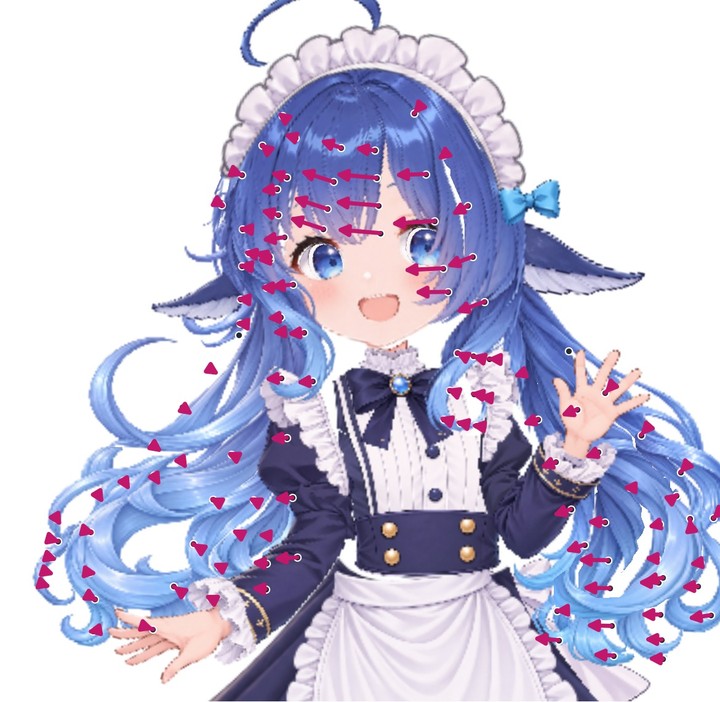}}
\@namedef{arxivfigure@figures/hair/hair_ds_fine_0447.jpg}#1{\includegraphics[#1]{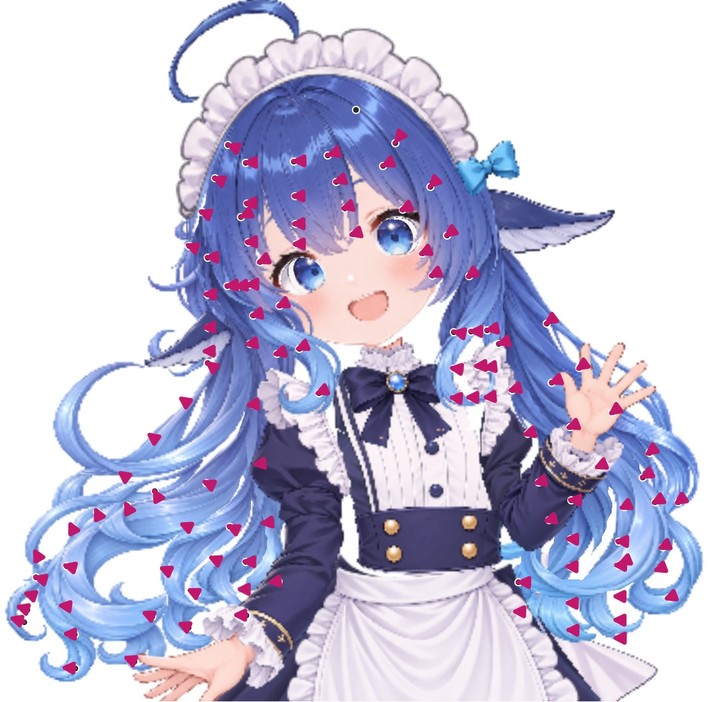}}
\@namedef{arxivfigure@figures/hair/hair_wine-cat_coarse_0049.jpg}#1{\includegraphics[#1]{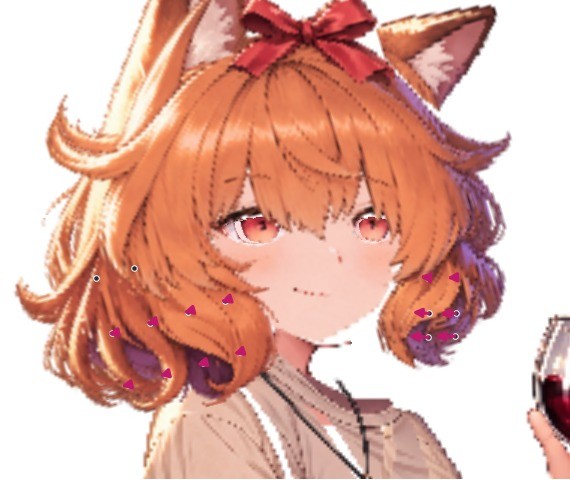}}
\@namedef{arxivfigure@figures/hair/hair_wine-cat_coarse_0230.jpg}#1{\includegraphics[#1]{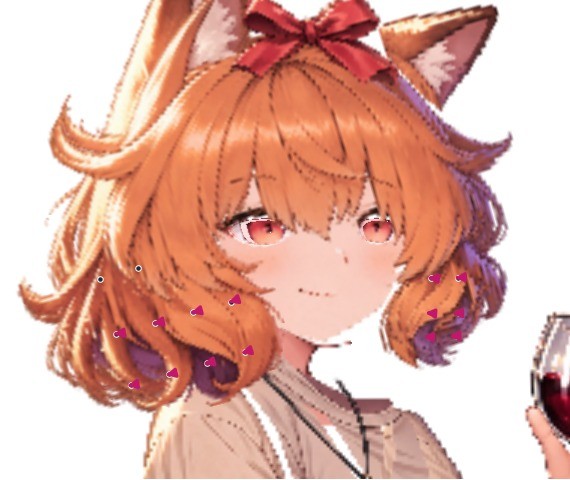}}
\@namedef{arxivfigure@figures/hair/hair_wine-cat_coarse_0424.jpg}#1{\includegraphics[#1]{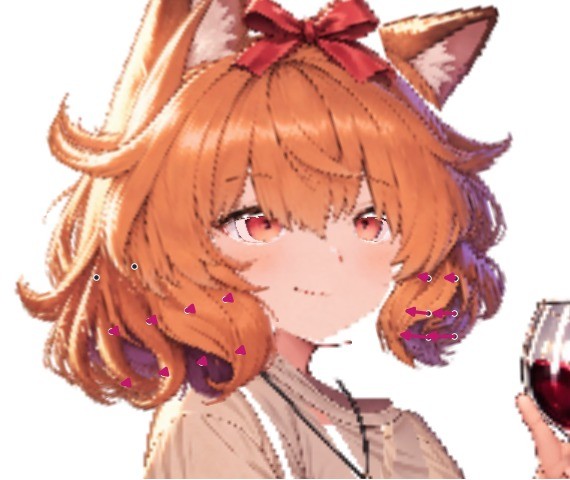}}
\@namedef{arxivfigure@figures/hair/hair_wine-cat_fine_0049.jpg}#1{\includegraphics[#1]{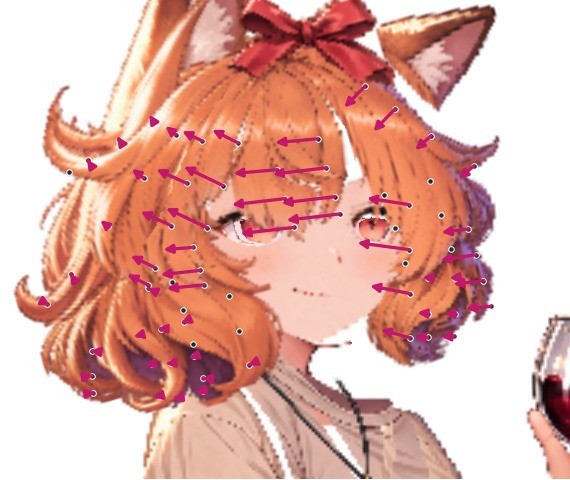}}
\@namedef{arxivfigure@figures/hair/hair_wine-cat_fine_0230.jpg}#1{\includegraphics[#1]{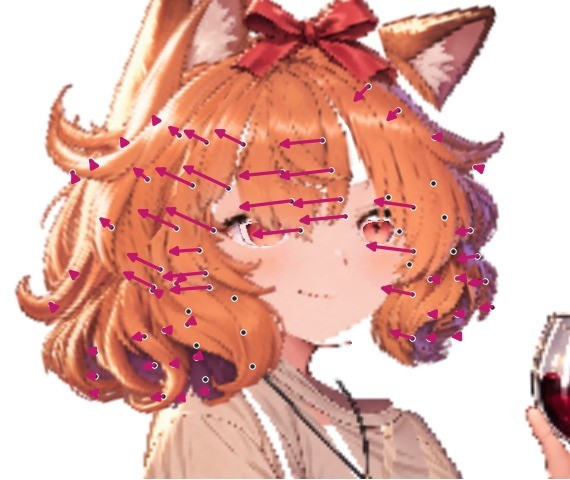}}
\@namedef{arxivfigure@figures/hair/hair_wine-cat_fine_0424.jpg}#1{\includegraphics[#1]{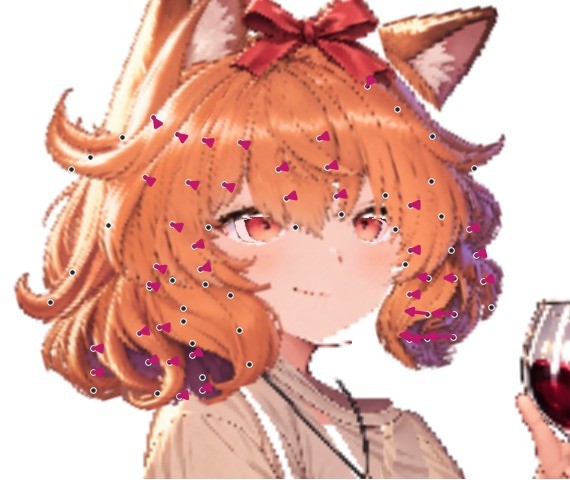}}
\@namedef{arxivfigure@figures/illus_ds.jpg}#1{\includegraphics[#1]{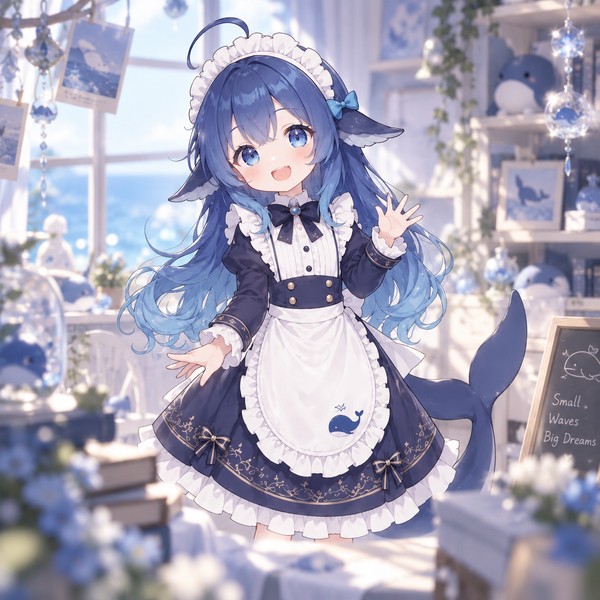}}
\@namedef{arxivfigure@figures/noharness/cozy-cat_frame0.jpg}#1{\includegraphics[#1]{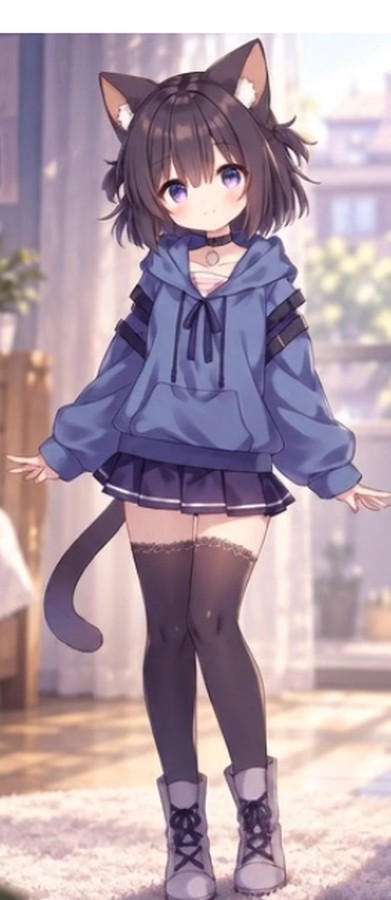}}
\@namedef{arxivfigure@figures/noharness/cozy-cat_head.jpg}#1{\includegraphics[#1]{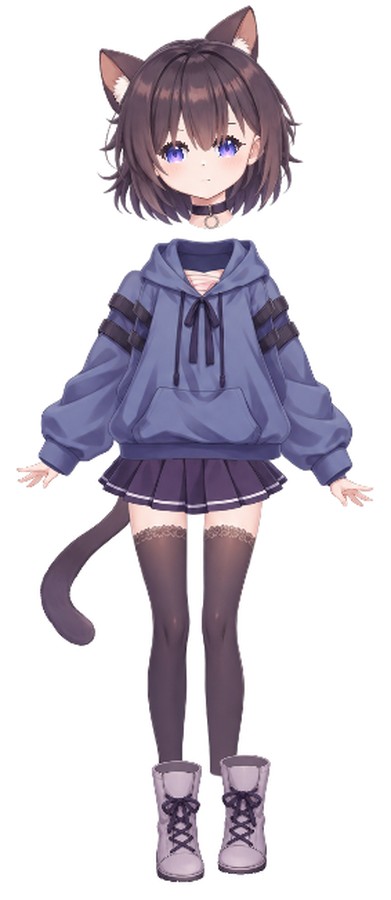}}
\@namedef{arxivfigure@figures/noharness/cozy-cat_rest.jpg}#1{\includegraphics[#1]{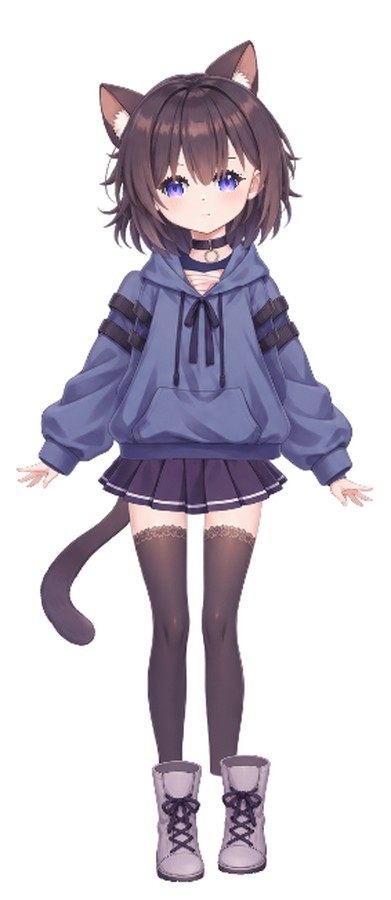}}
\@namedef{arxivfigure@figures/noharness/cozy-cat_turn_left.jpg}#1{\includegraphics[#1]{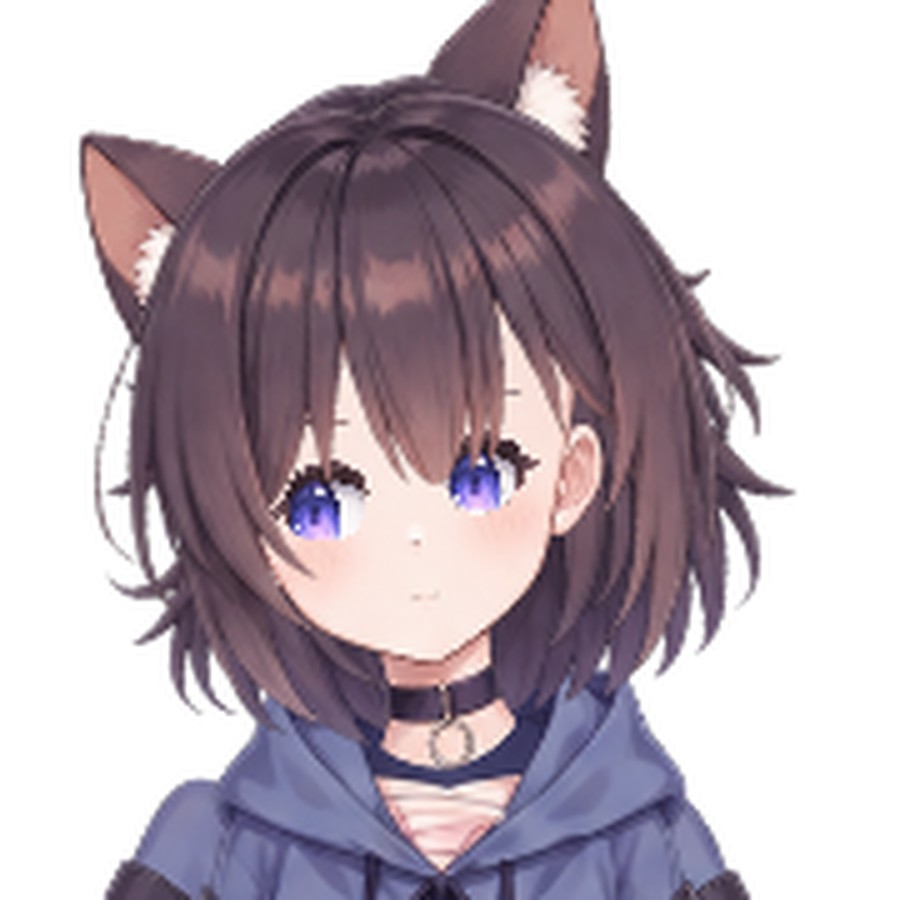}}
\@namedef{arxivfigure@figures/noharness/cozy-cat_turn_right.jpg}#1{\includegraphics[#1]{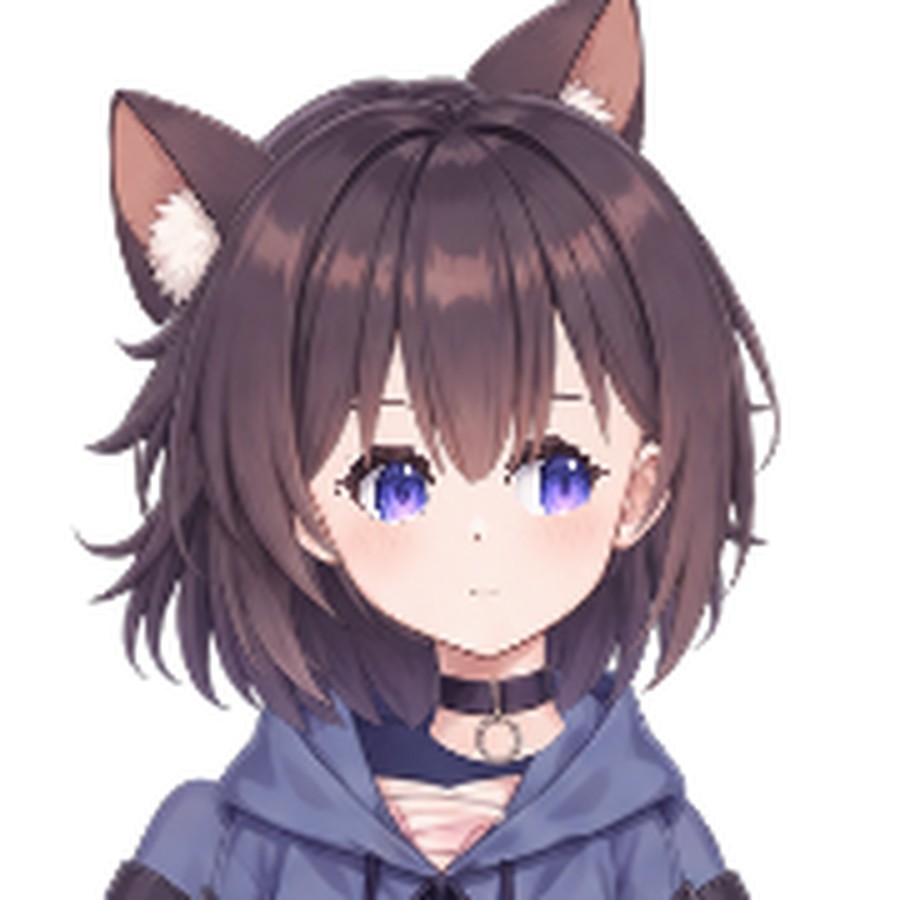}}
\@namedef{arxivfigure@figures/noharness/cozy-cat_wrist.jpg}#1{\includegraphics[#1]{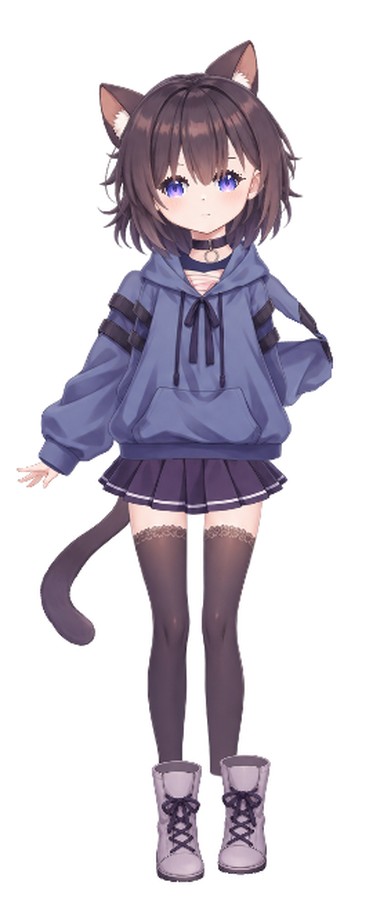}}
\@namedef{arxivfigure@figures/noharness/cozy_eyes_nh.jpg}#1{\includegraphics[#1]{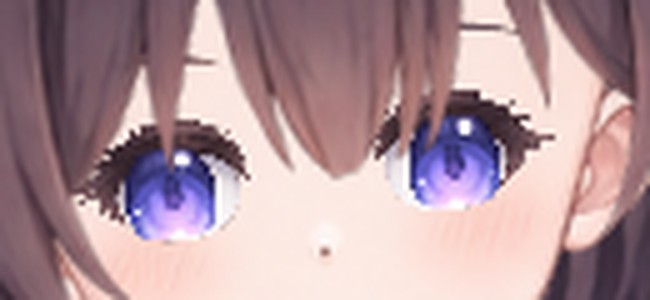}}
\@namedef{arxivfigure@figures/noharness/cozy_eyes_orig.jpg}#1{\includegraphics[#1]{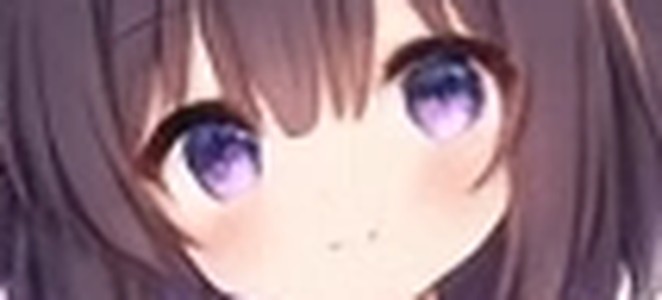}}
\@namedef{arxivfigure@figures/noharness/ds_cloth.jpg}#1{\includegraphics[#1]{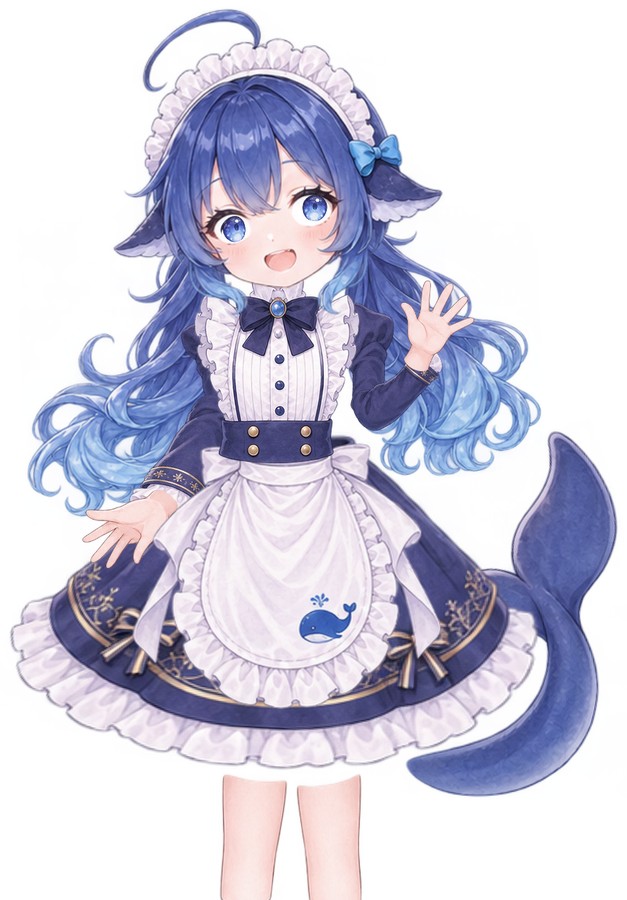}}
\@namedef{arxivfigure@figures/noharness/ds_frame0.jpg}#1{\includegraphics[#1]{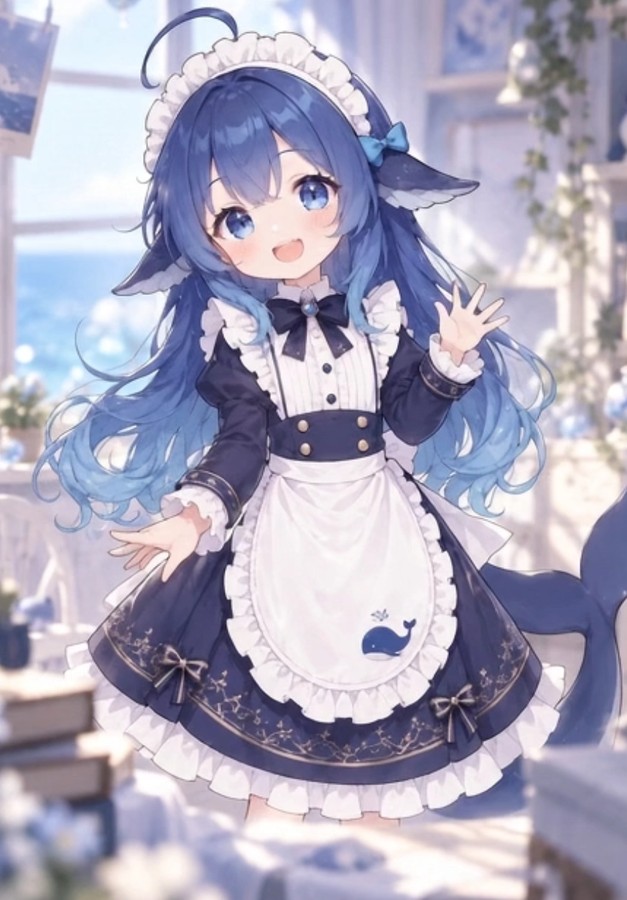}}
\@namedef{arxivfigure@figures/noharness/ds_rest.jpg}#1{\includegraphics[#1]{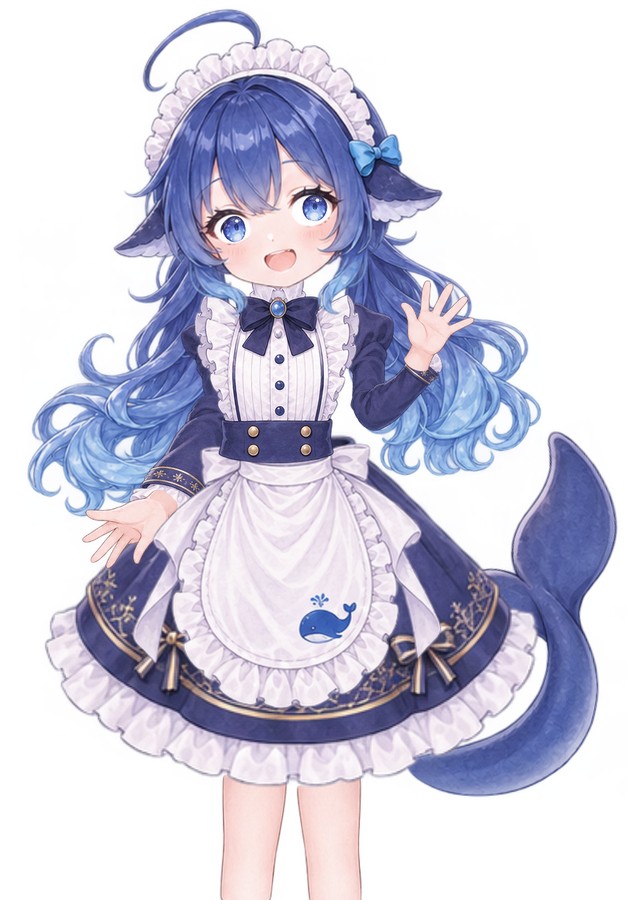}}
\@namedef{arxivfigure@figures/noharness/ds_turn_left.jpg}#1{\includegraphics[#1]{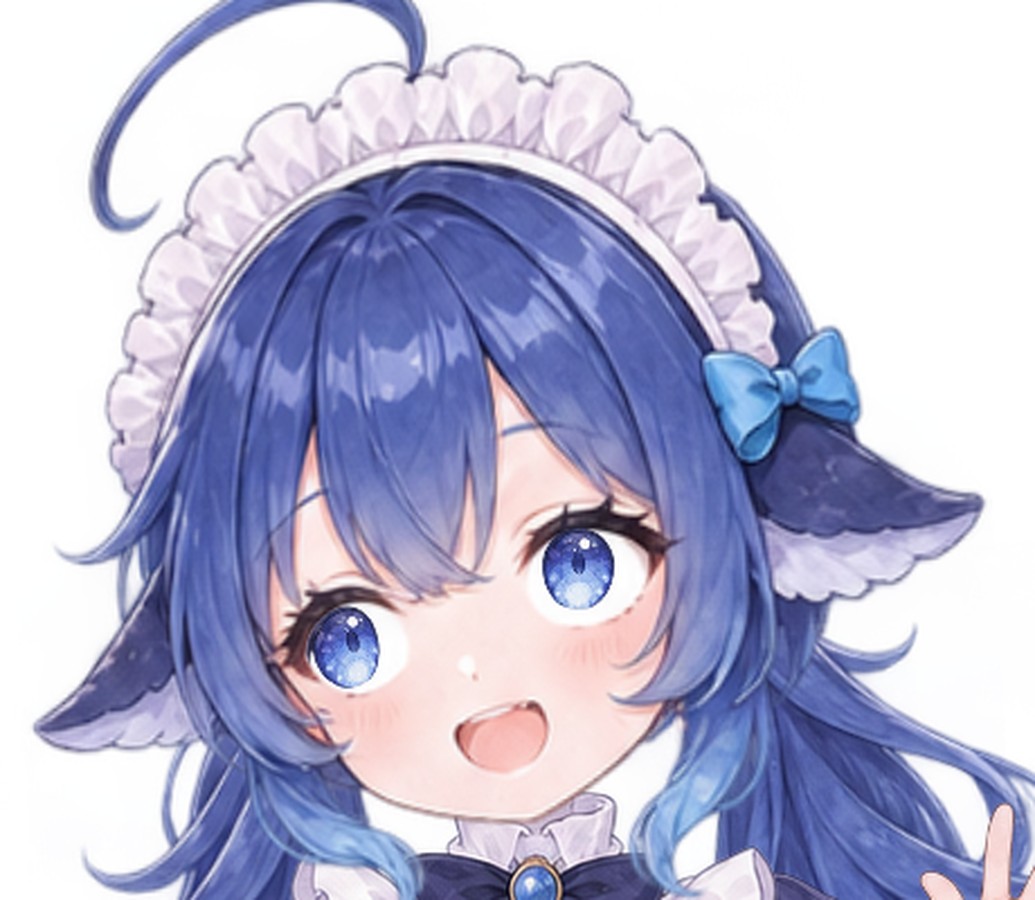}}
\@namedef{arxivfigure@figures/noharness/ds_turn_right.jpg}#1{\includegraphics[#1]{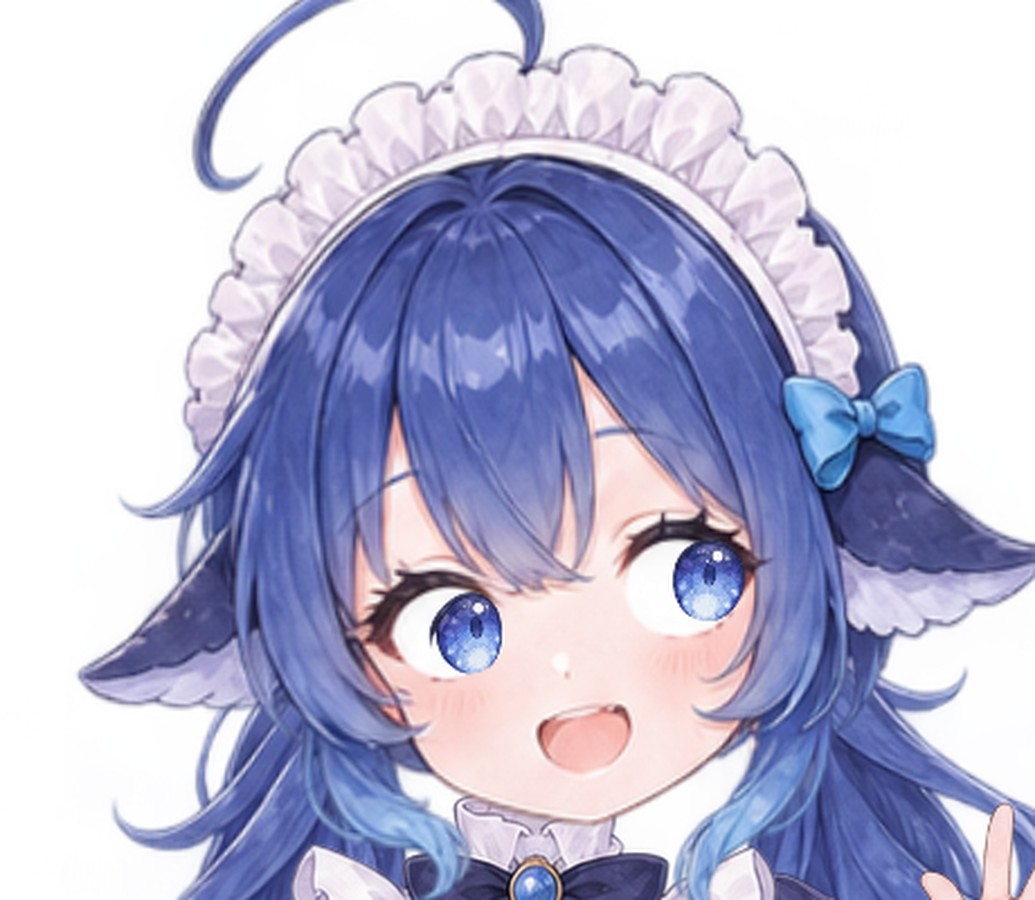}}
\@namedef{arxivfigure@figures/noharness/ds_wrist.jpg}#1{\includegraphics[#1]{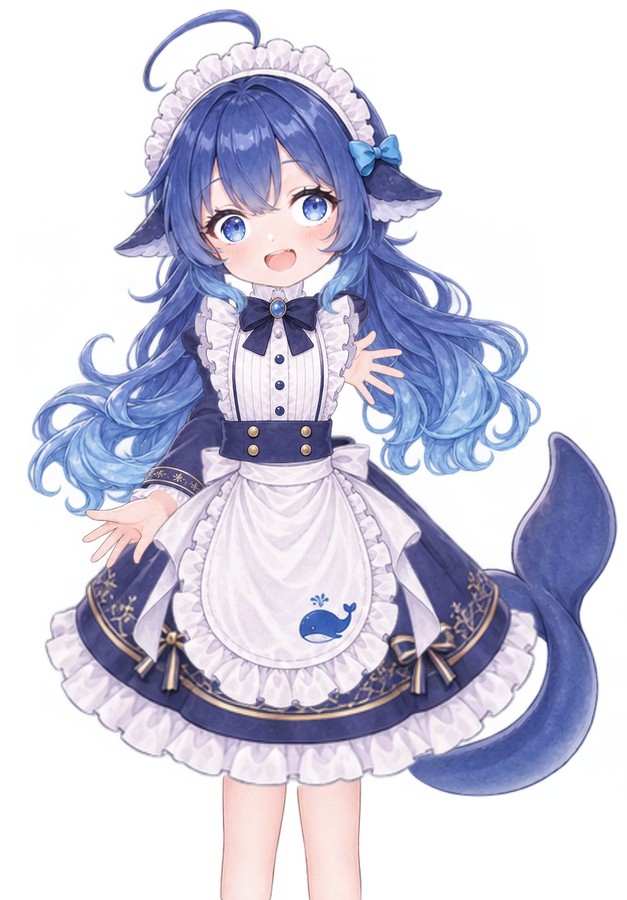}}
\@namedef{arxivfigure@figures/noharness/exploded_cozy-cat.jpg}#1{\includegraphics[#1]{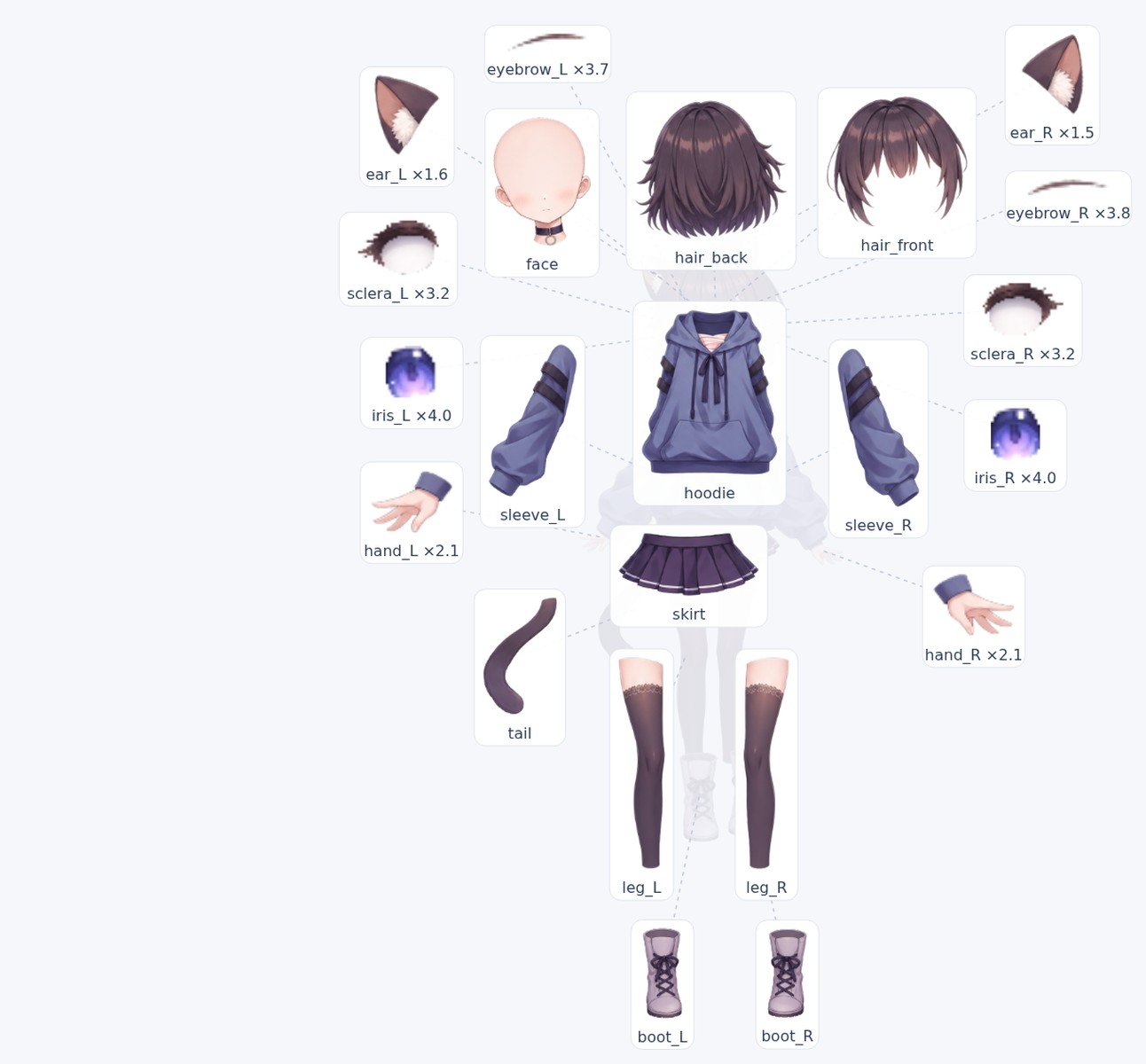}}
\@namedef{arxivfigure@figures/noharness/exploded_ds.jpg}#1{\includegraphics[#1]{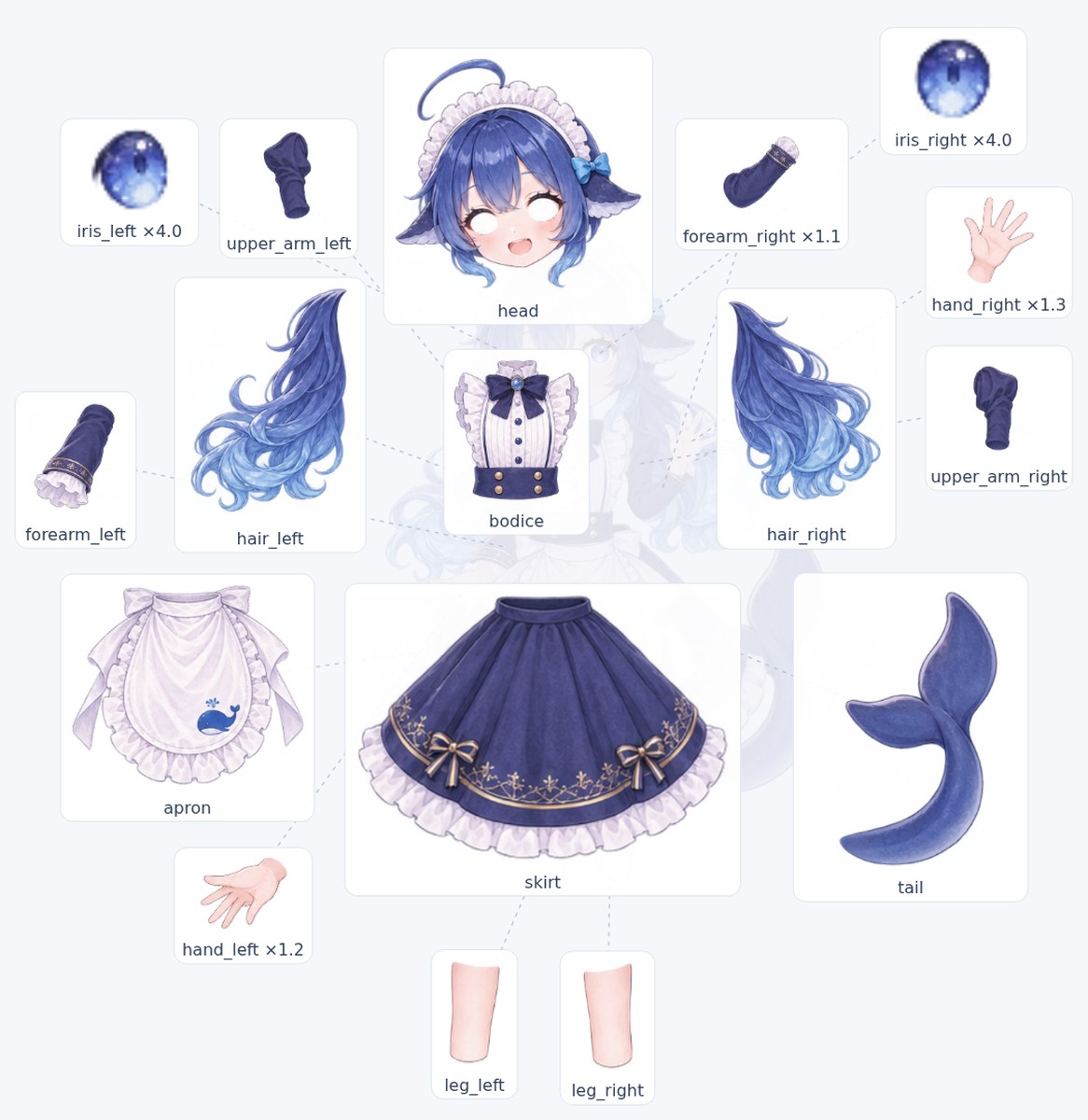}}
\@namedef{arxivfigure@figures/noharness/exploded_green-cat.jpg}#1{\includegraphics[#1]{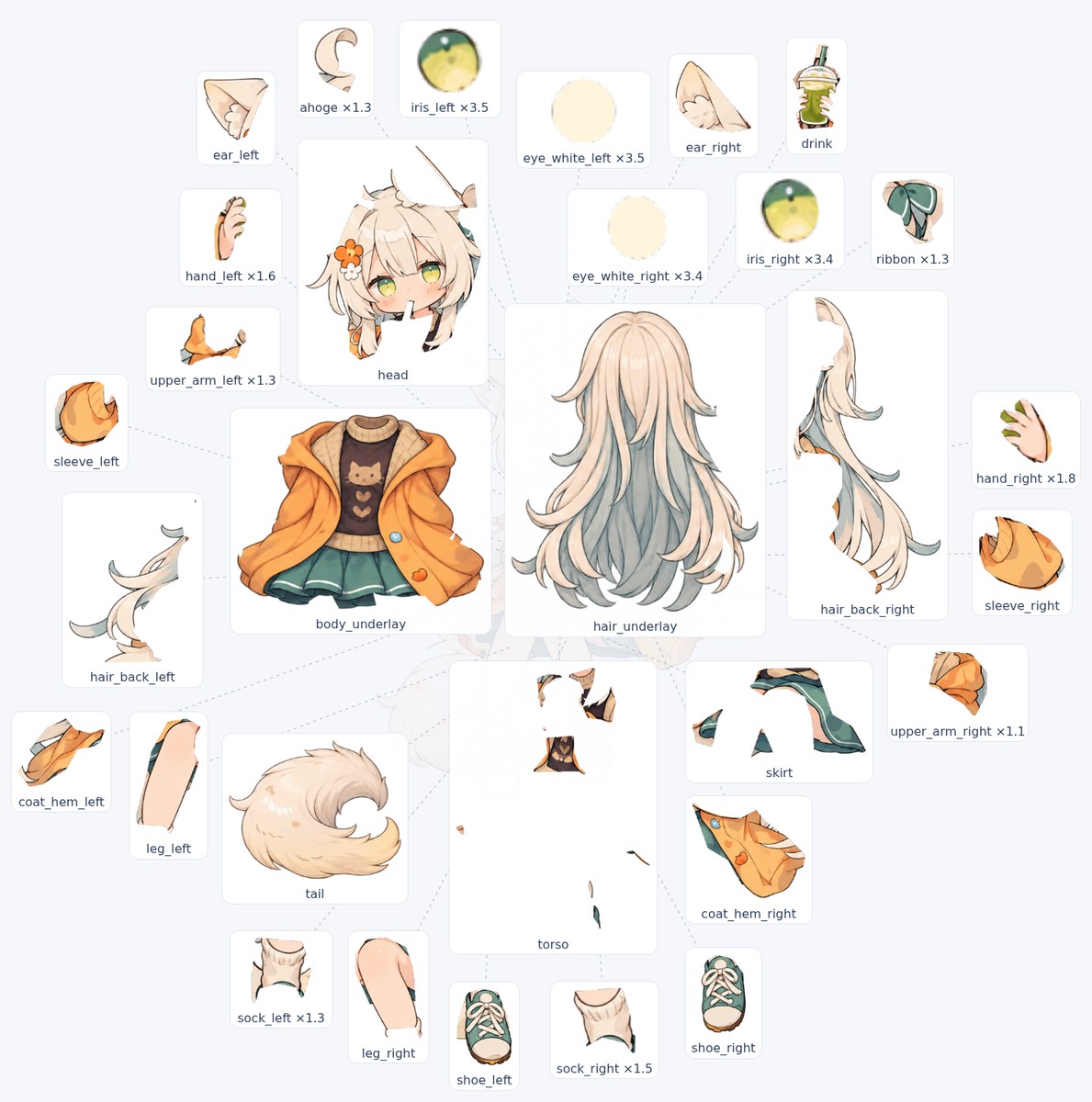}}
\@namedef{arxivfigure@figures/noharness/exploded_hongwen.jpg}#1{\includegraphics[#1]{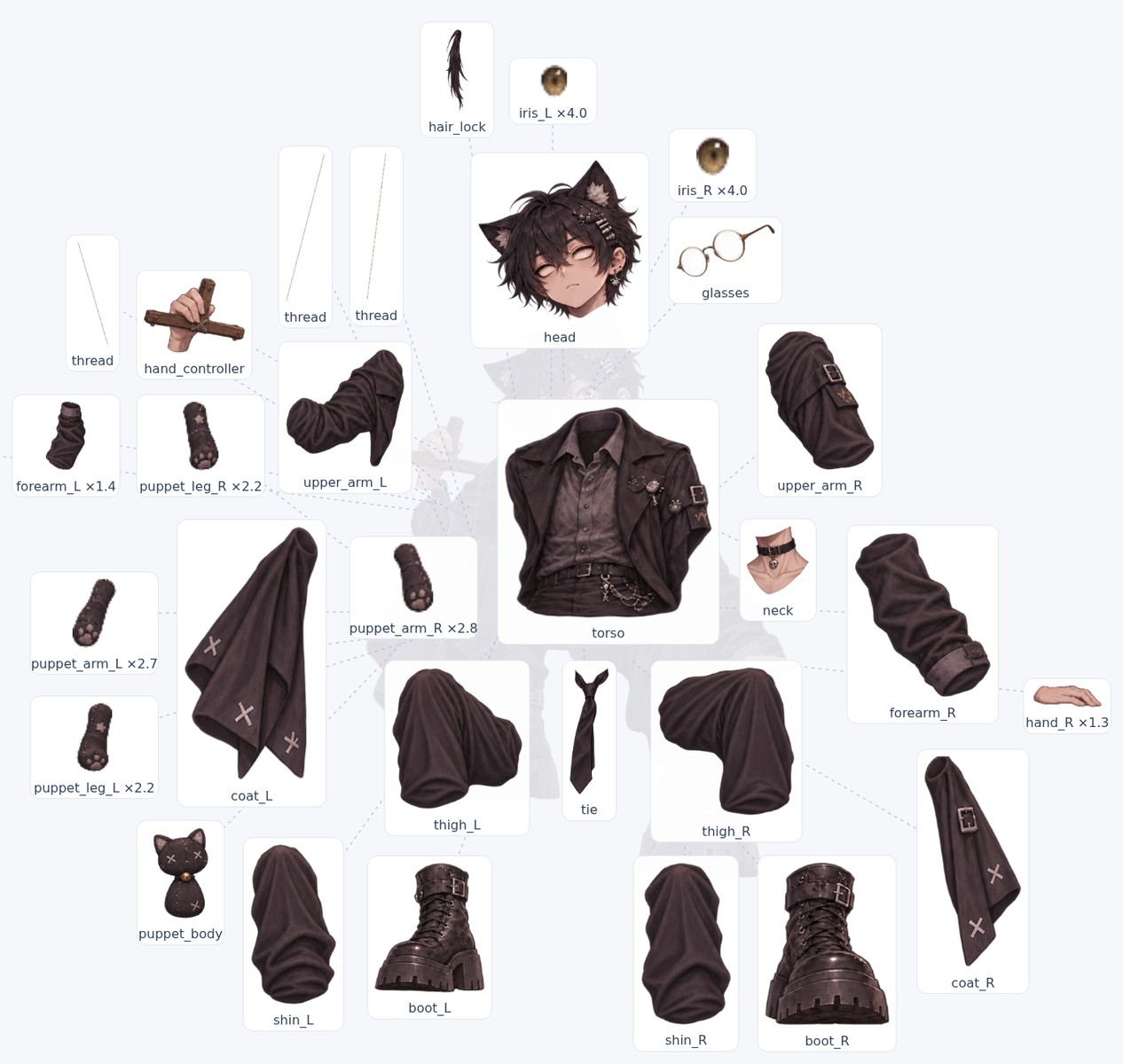}}
\@namedef{arxivfigure@figures/noharness/exploded_koke-book.jpg}#1{\includegraphics[#1]{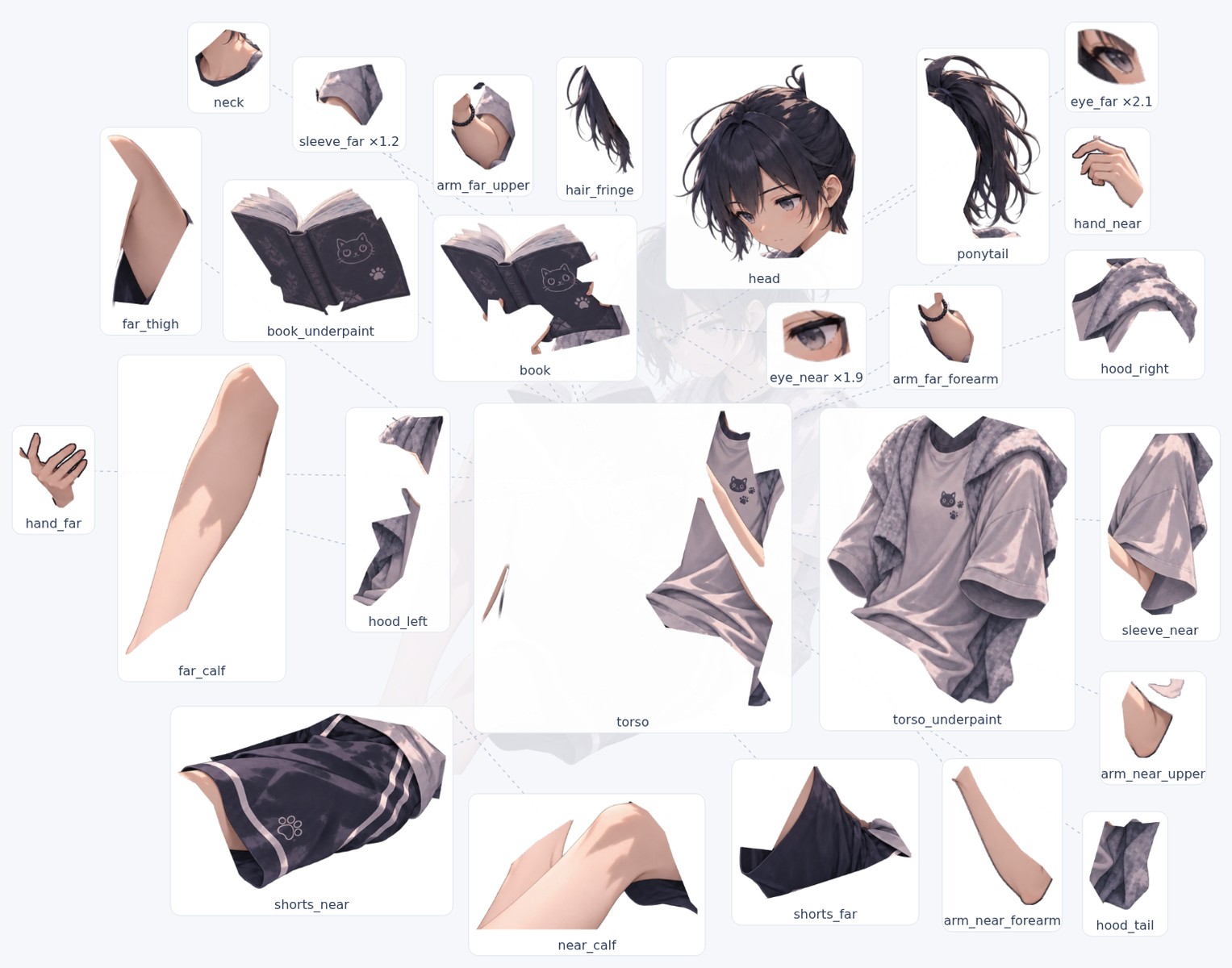}}
\@namedef{arxivfigure@figures/noharness/exploded_koke-bow.jpg}#1{\includegraphics[#1]{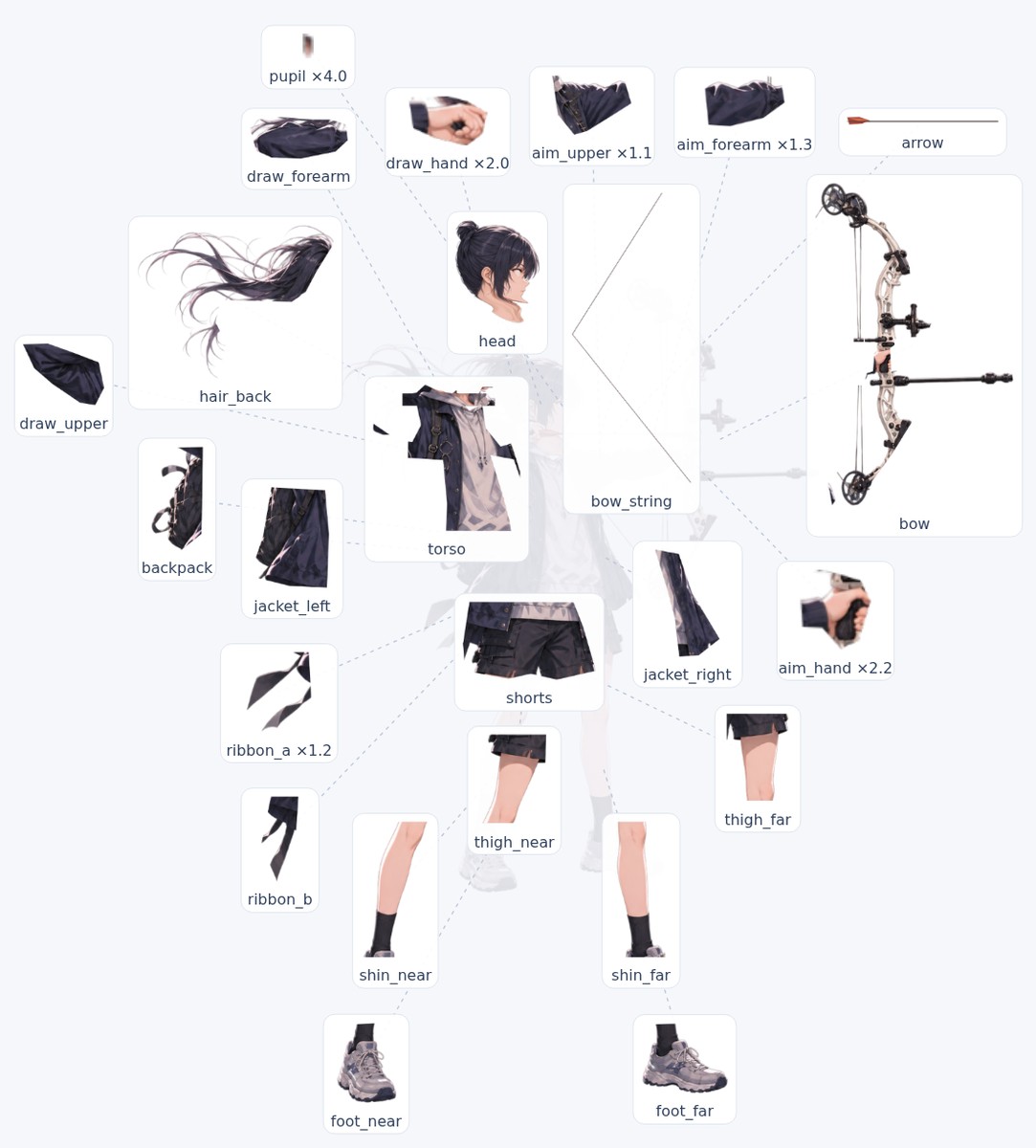}}
\@namedef{arxivfigure@figures/noharness/exploded_tira-coding.jpg}#1{\includegraphics[#1]{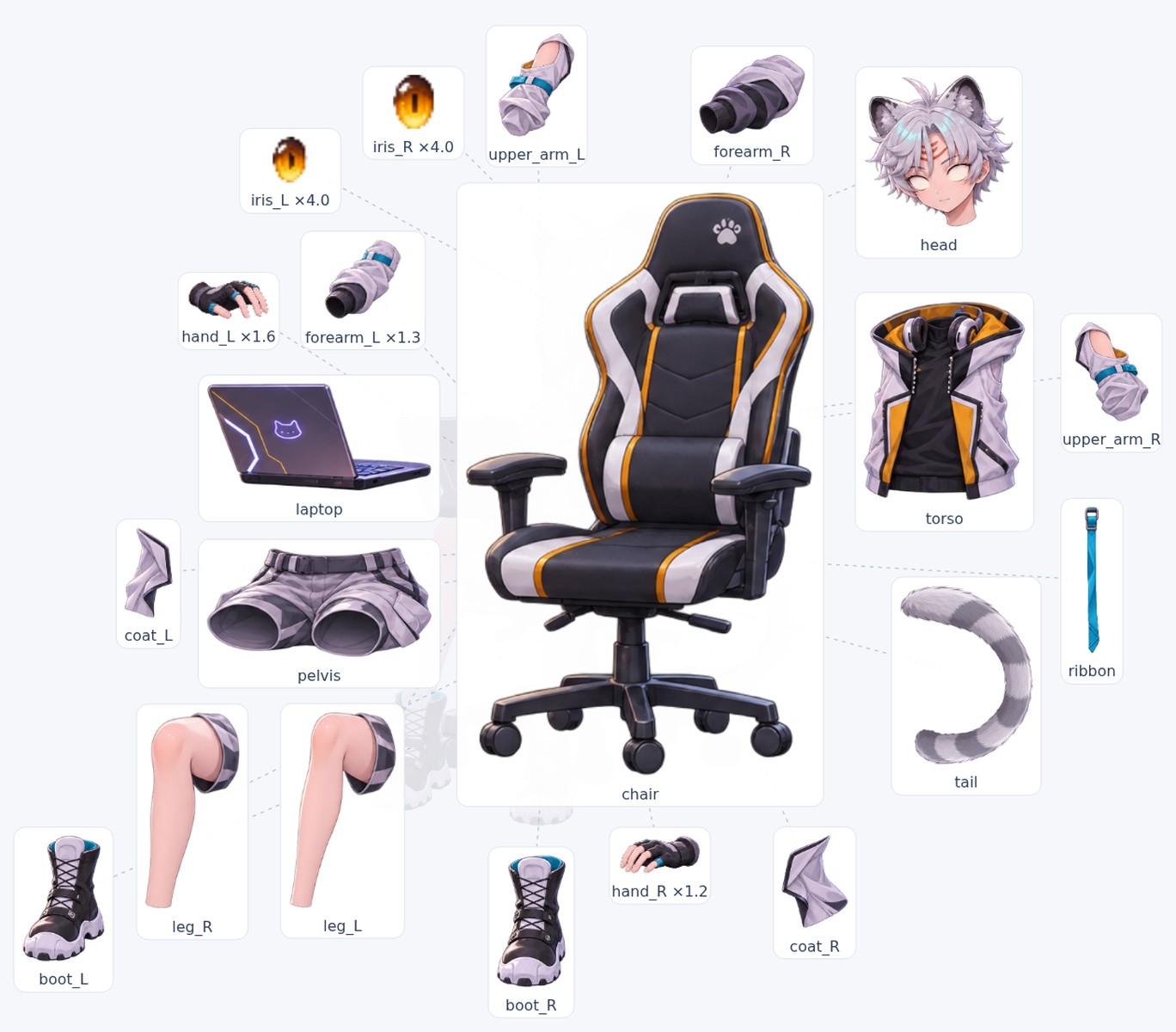}}
\@namedef{arxivfigure@figures/noharness/exploded_wine-cat.jpg}#1{\includegraphics[#1]{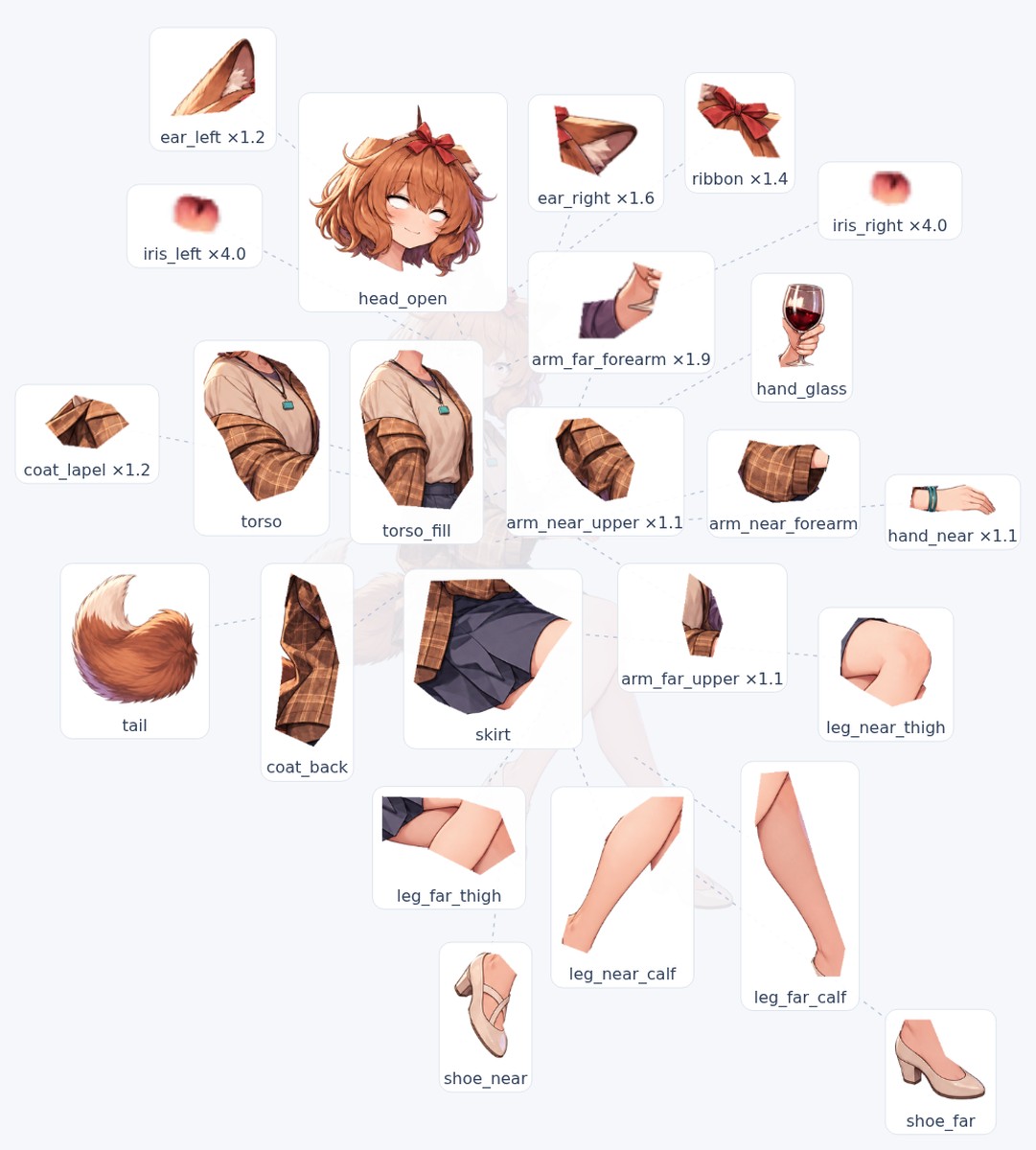}}
\@namedef{arxivfigure@figures/noharness/green-cat_cloth.jpg}#1{\includegraphics[#1]{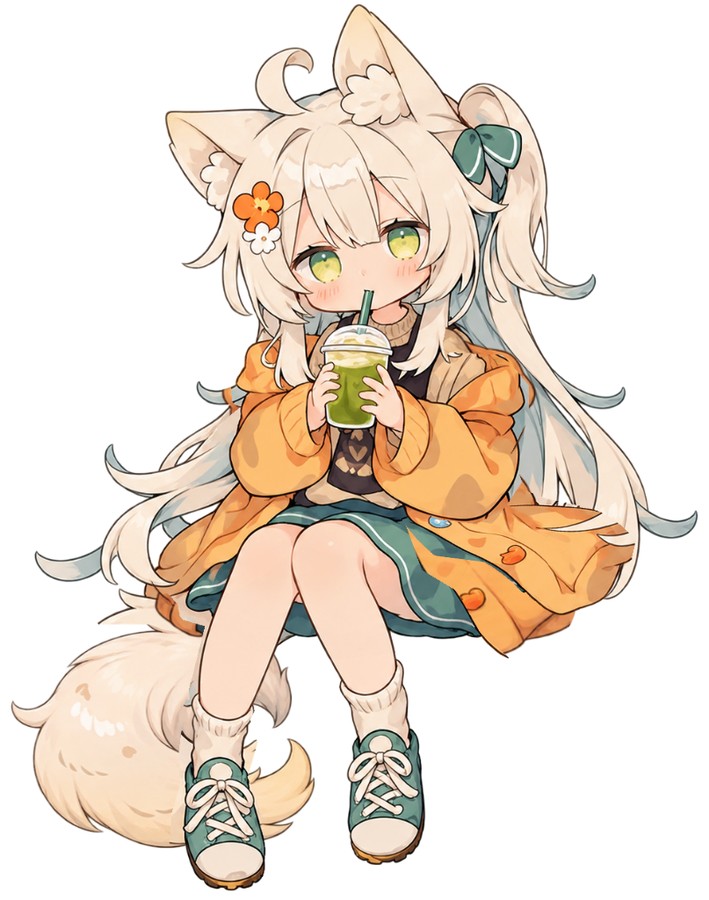}}
\@namedef{arxivfigure@figures/noharness/green-cat_frame0.jpg}#1{\includegraphics[#1]{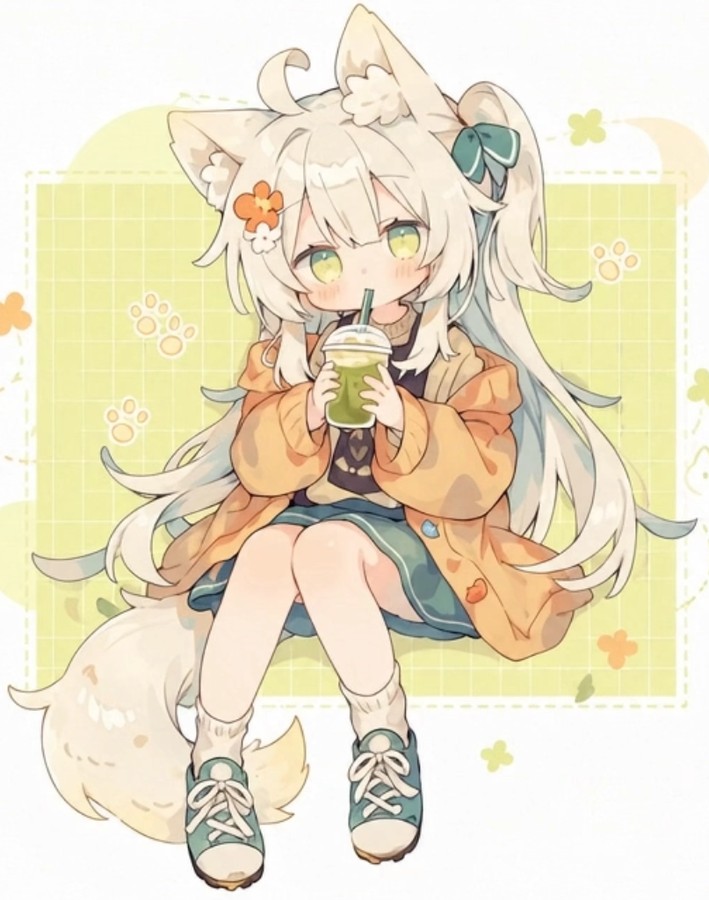}}
\@namedef{arxivfigure@figures/noharness/green-cat_rest.jpg}#1{\includegraphics[#1]{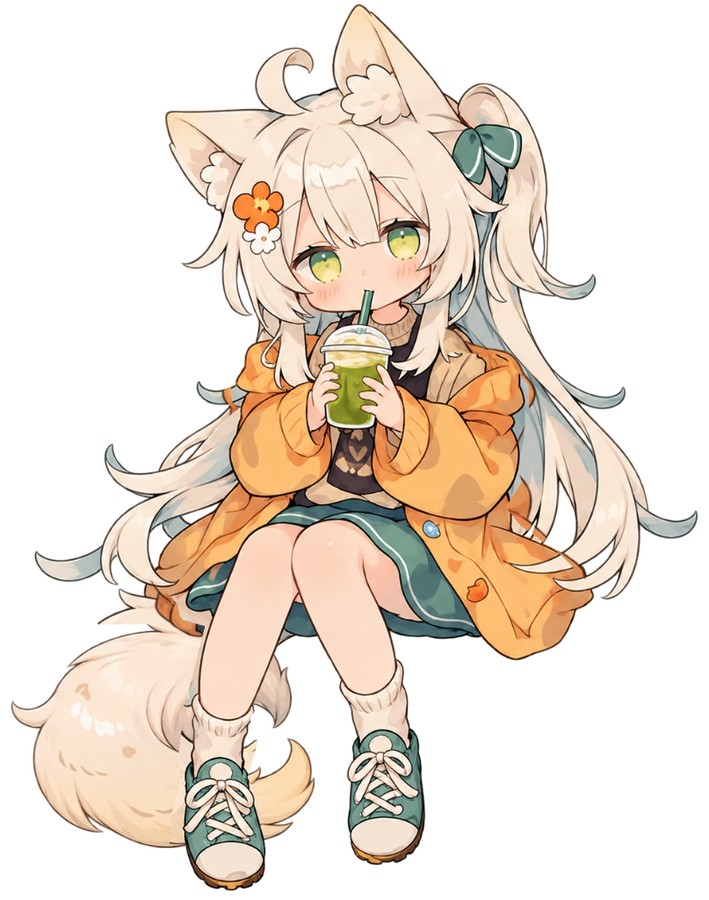}}
\@namedef{arxivfigure@figures/noharness/green-cat_turn_left.jpg}#1{\includegraphics[#1]{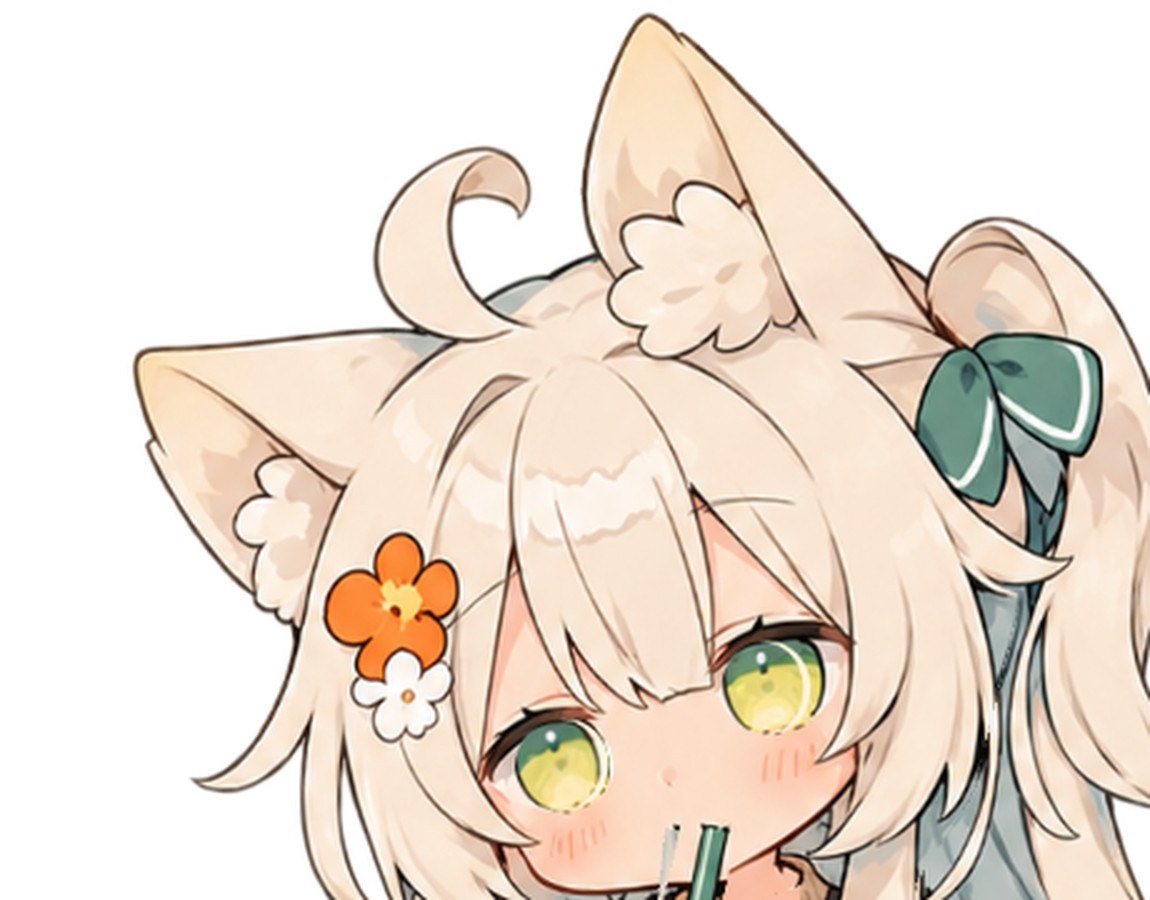}}
\@namedef{arxivfigure@figures/noharness/green-cat_turn_right.jpg}#1{\includegraphics[#1]{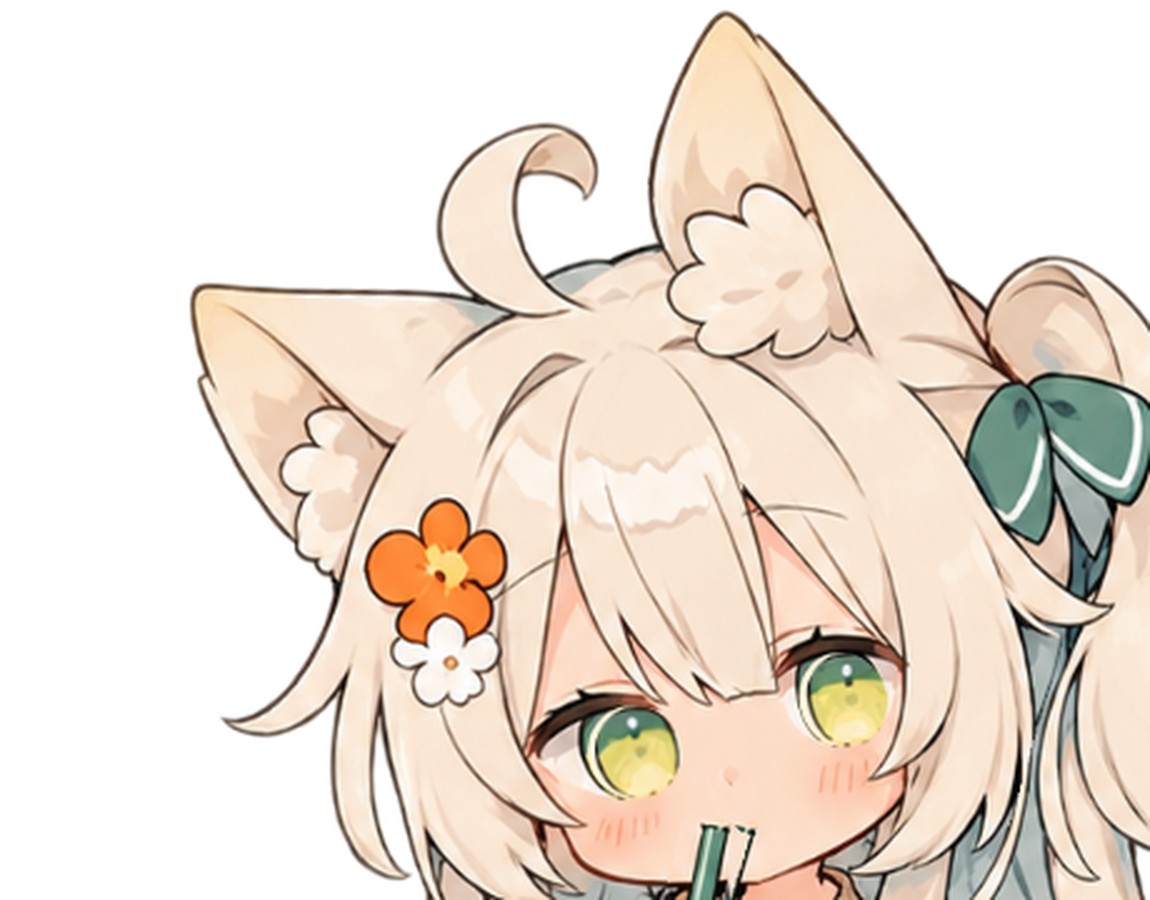}}
\@namedef{arxivfigure@figures/noharness/green-cat_wrist.jpg}#1{\includegraphics[#1]{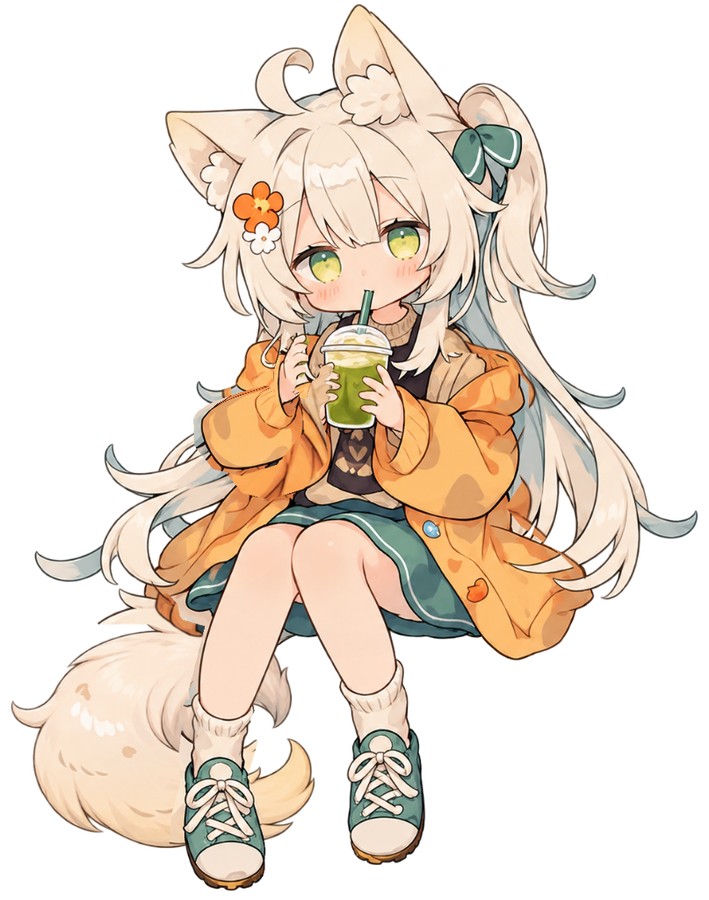}}
\@namedef{arxivfigure@figures/noharness/hongwen_cloth.jpg}#1{\includegraphics[#1]{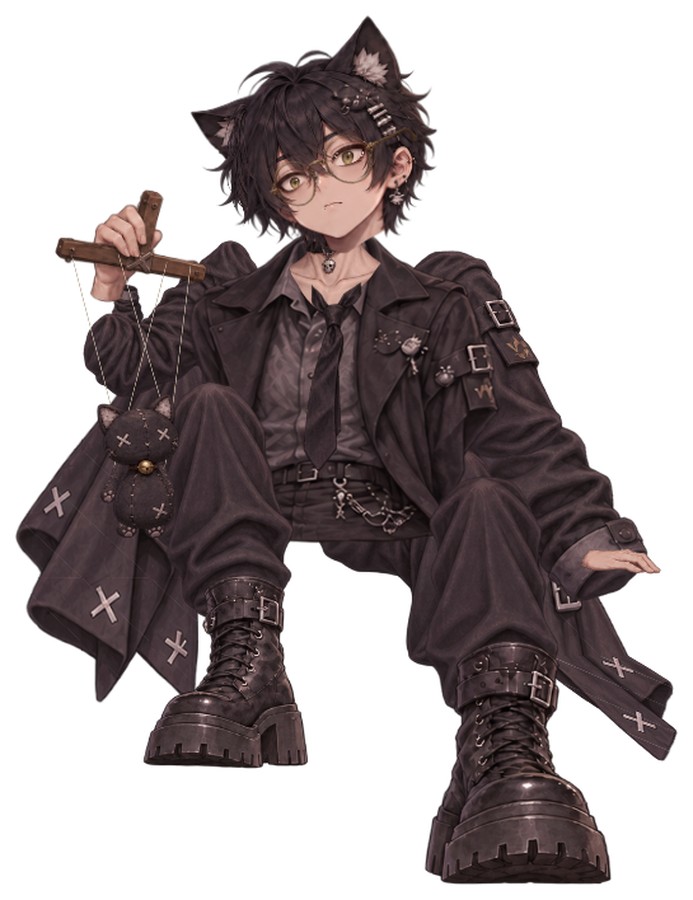}}
\@namedef{arxivfigure@figures/noharness/hongwen_frame0.jpg}#1{\includegraphics[#1]{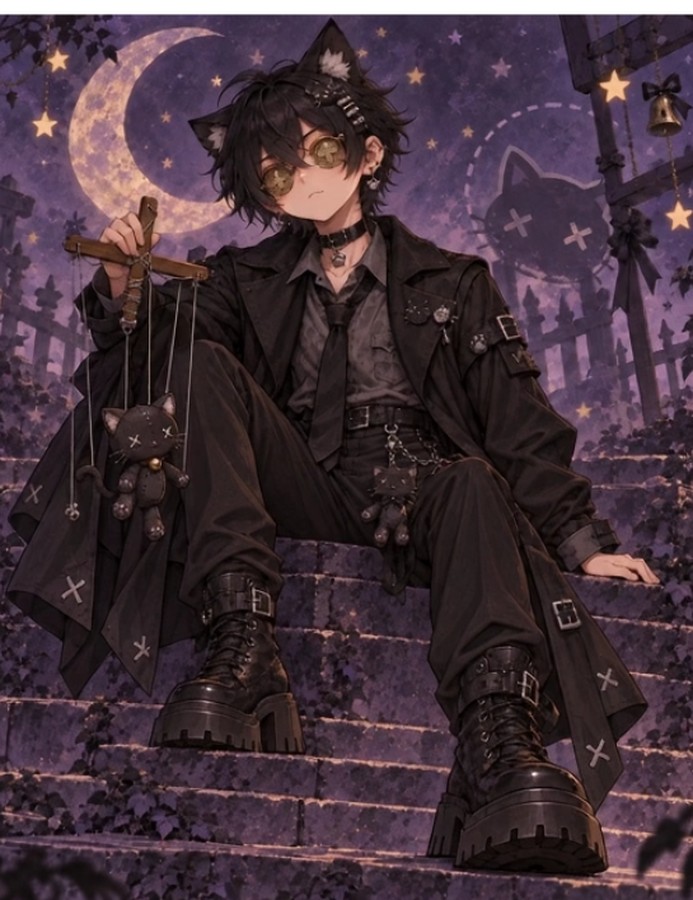}}
\@namedef{arxivfigure@figures/noharness/hongwen_rest.jpg}#1{\includegraphics[#1]{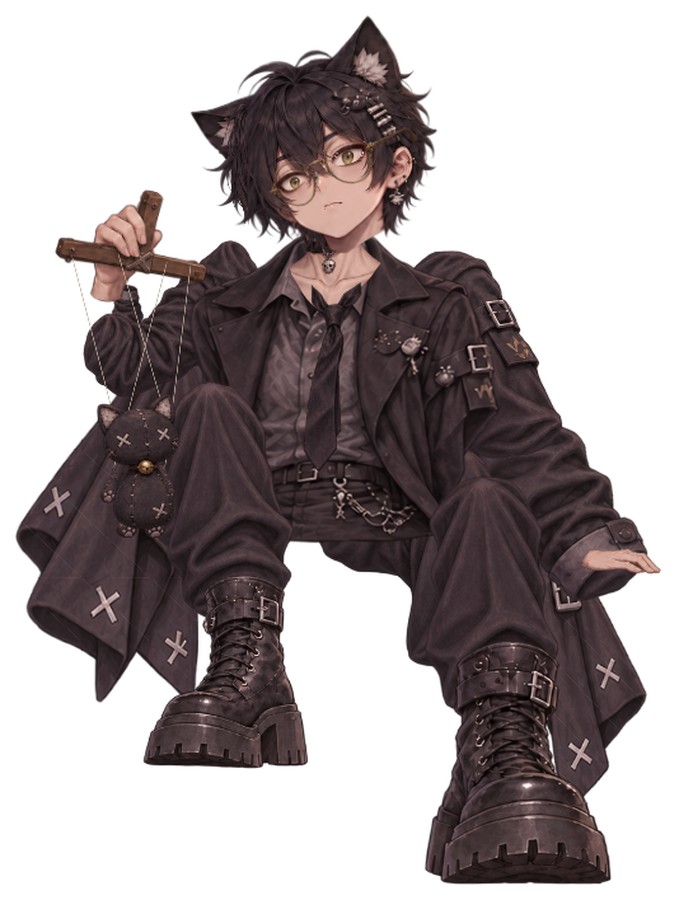}}
\@namedef{arxivfigure@figures/noharness/hongwen_turn_left.jpg}#1{\includegraphics[#1]{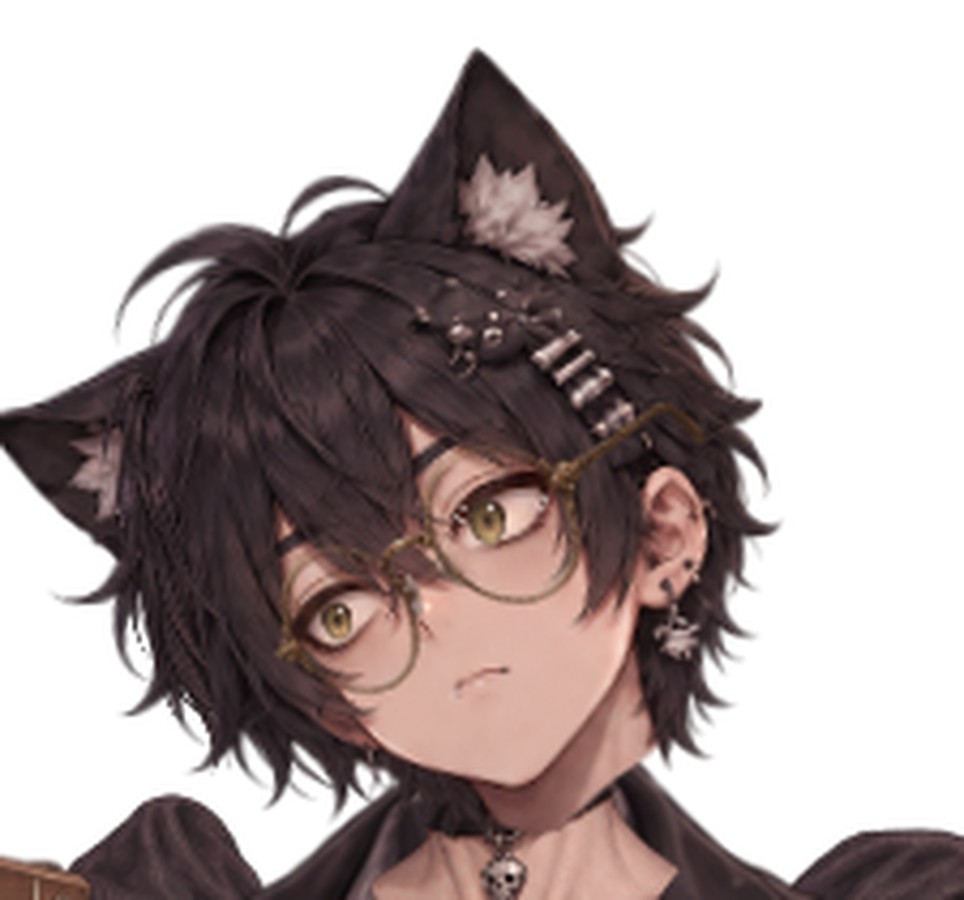}}
\@namedef{arxivfigure@figures/noharness/hongwen_turn_right.jpg}#1{\includegraphics[#1]{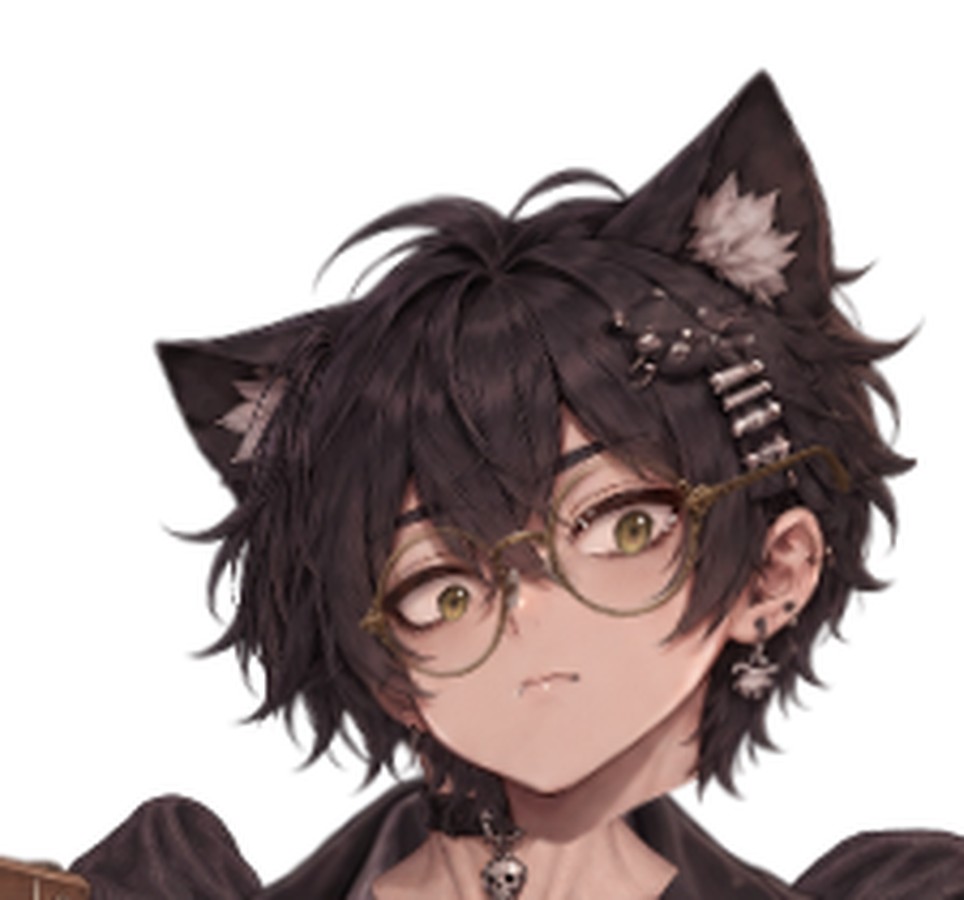}}
\@namedef{arxivfigure@figures/noharness/hongwen_wrist.jpg}#1{\includegraphics[#1]{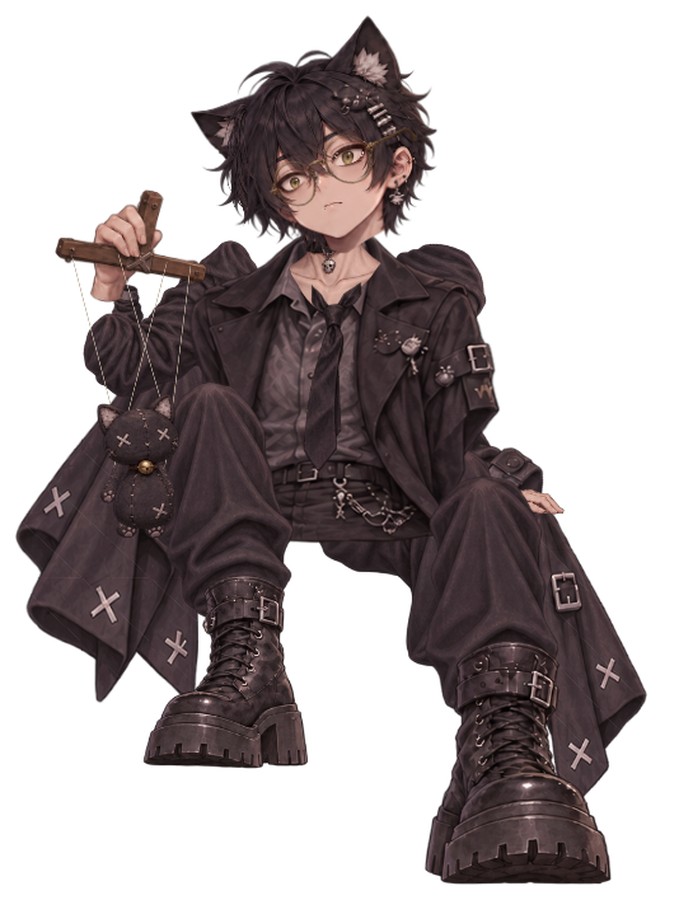}}
\@namedef{arxivfigure@figures/noharness/koke-book_cloth.jpg}#1{\includegraphics[#1]{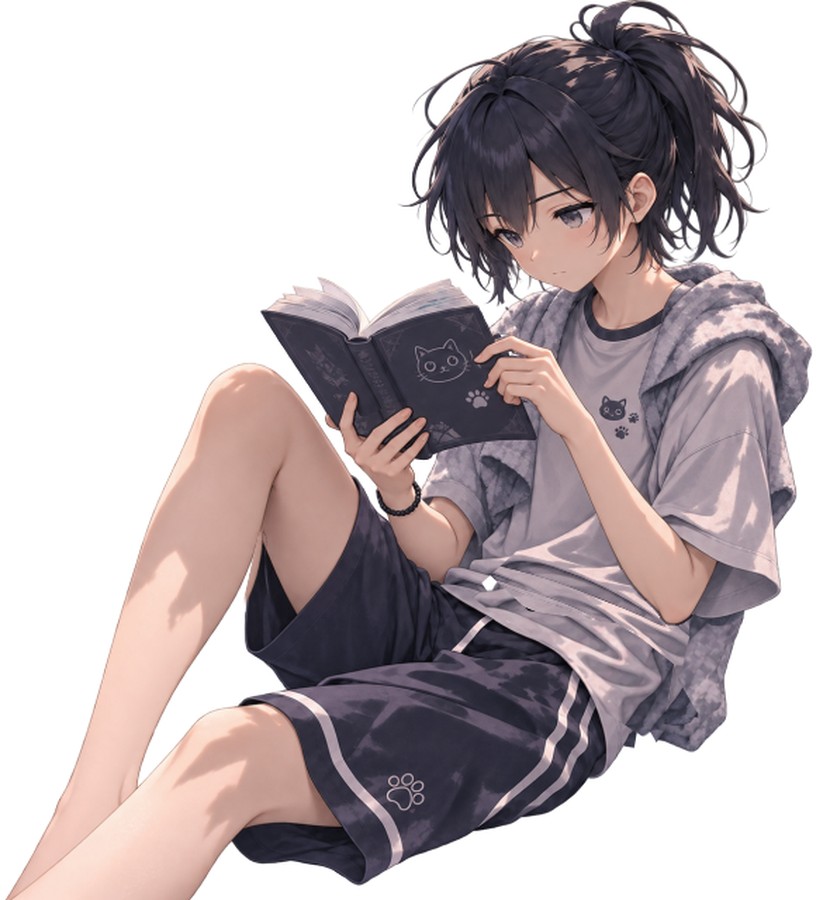}}
\@namedef{arxivfigure@figures/noharness/koke-book_frame0.jpg}#1{\includegraphics[#1]{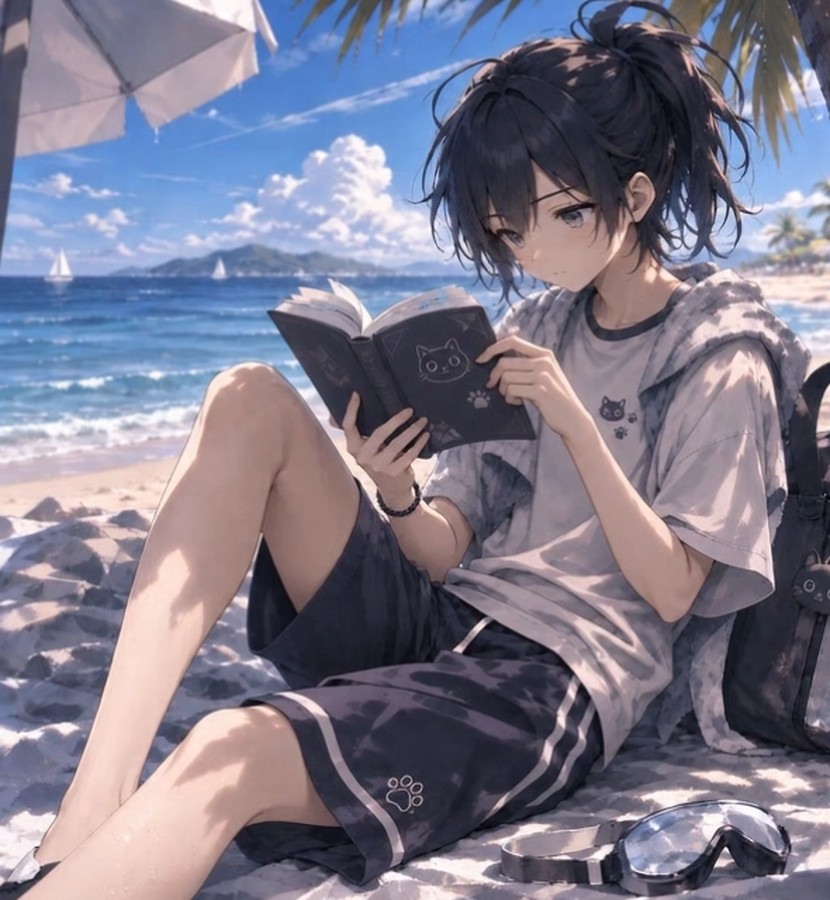}}
\@namedef{arxivfigure@figures/noharness/koke-book_rest.jpg}#1{\includegraphics[#1]{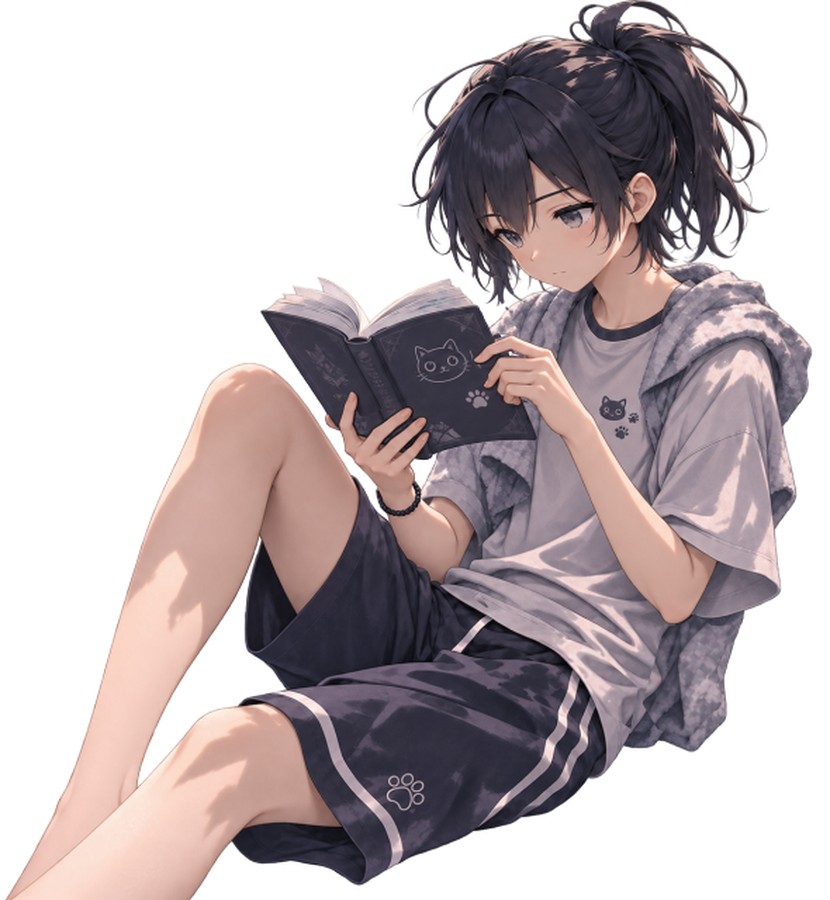}}
\@namedef{arxivfigure@figures/noharness/koke-book_turn_left.jpg}#1{\includegraphics[#1]{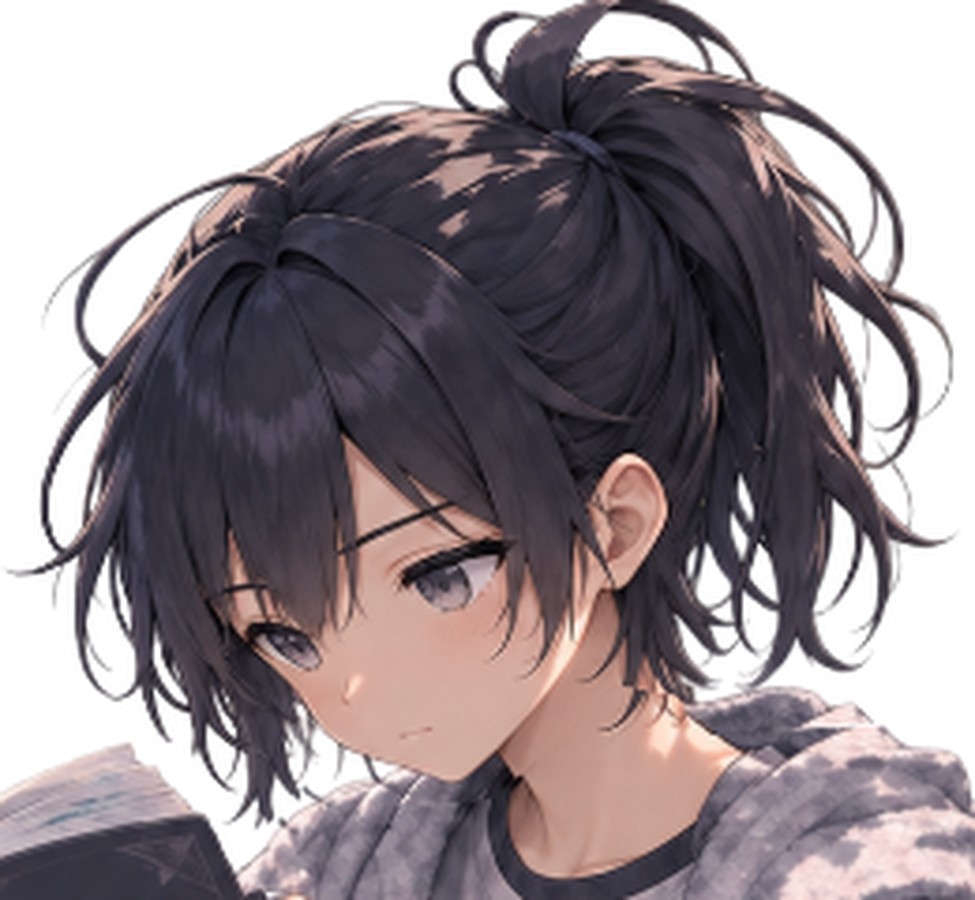}}
\@namedef{arxivfigure@figures/noharness/koke-book_turn_right.jpg}#1{\includegraphics[#1]{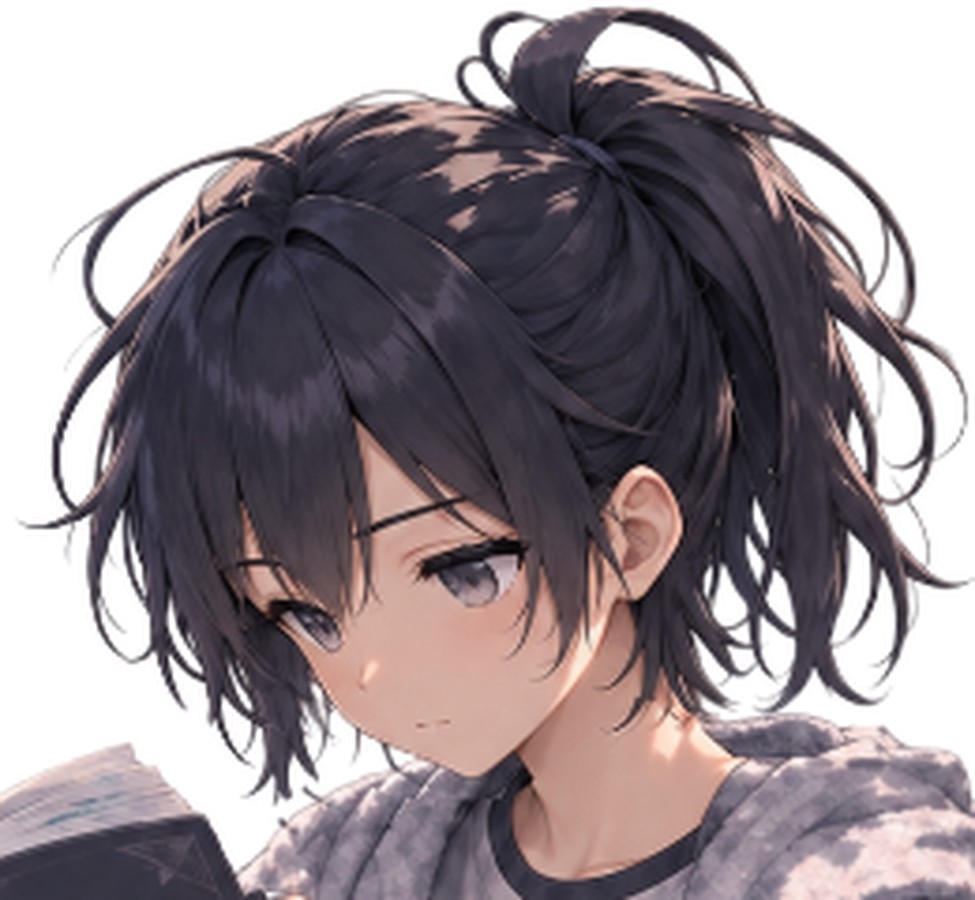}}
\@namedef{arxivfigure@figures/noharness/koke-book_wrist.jpg}#1{\includegraphics[#1]{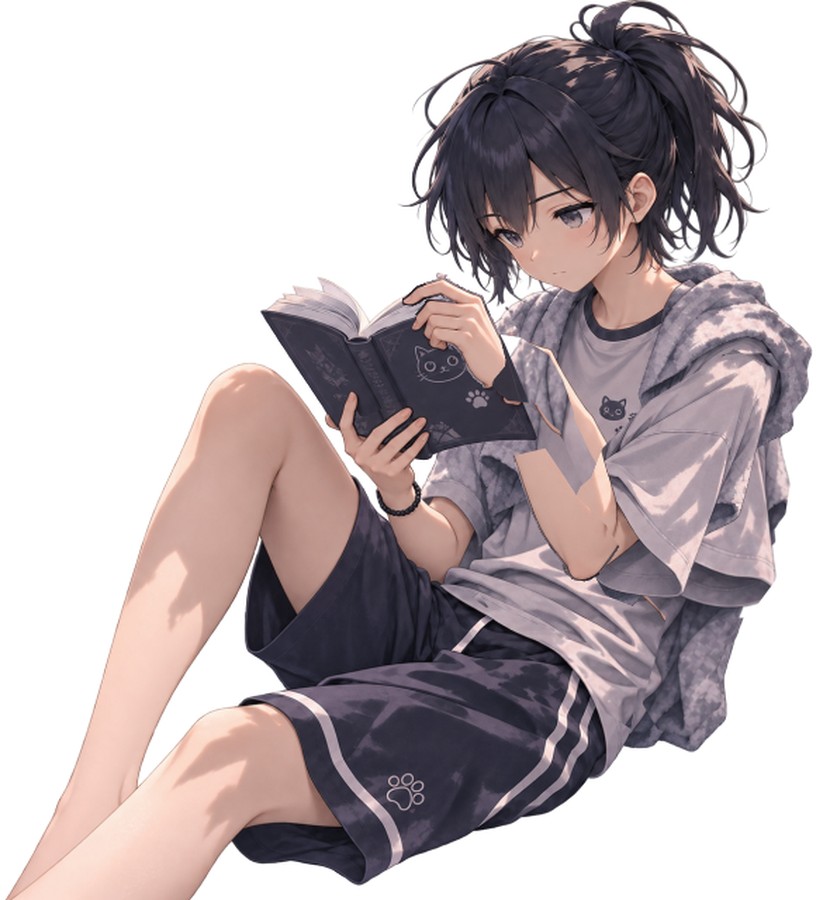}}
\@namedef{arxivfigure@figures/noharness/koke-bow_cloth.jpg}#1{\includegraphics[#1]{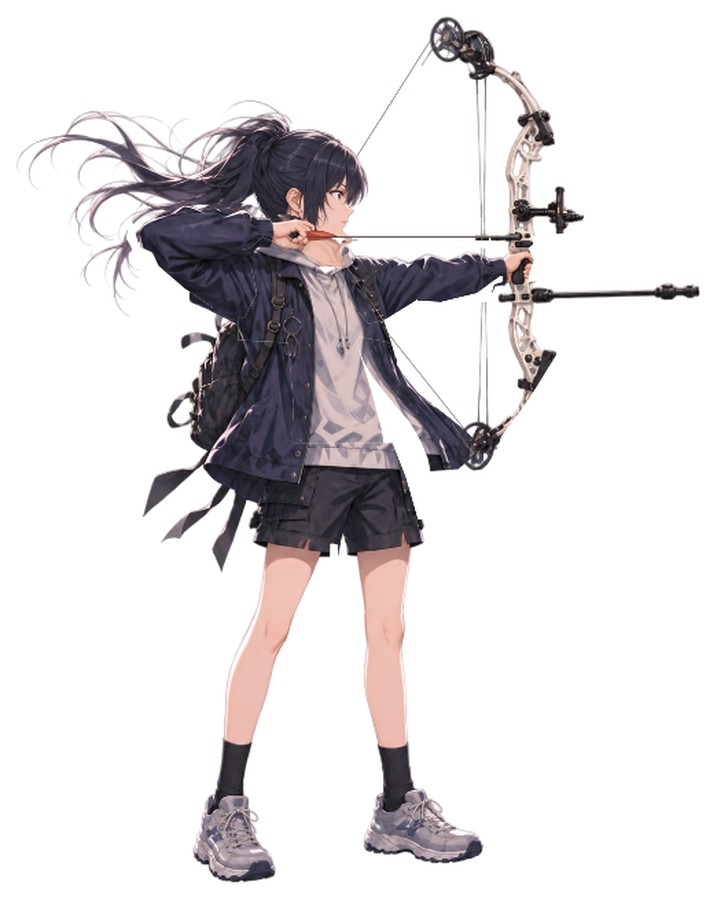}}
\@namedef{arxivfigure@figures/noharness/koke-bow_frame0.jpg}#1{\includegraphics[#1]{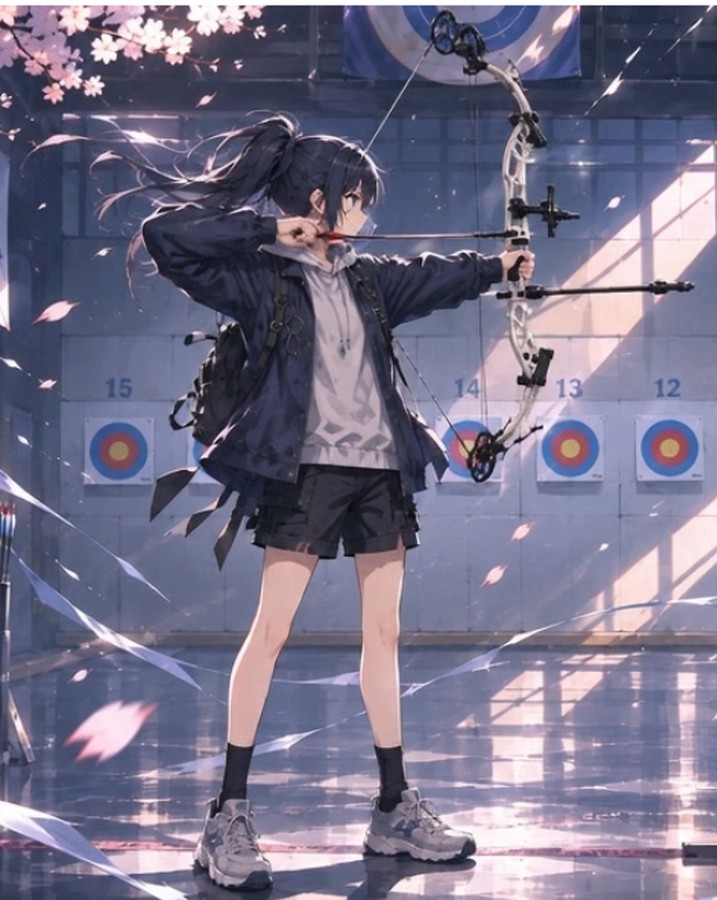}}
\@namedef{arxivfigure@figures/noharness/koke-bow_rest.jpg}#1{\includegraphics[#1]{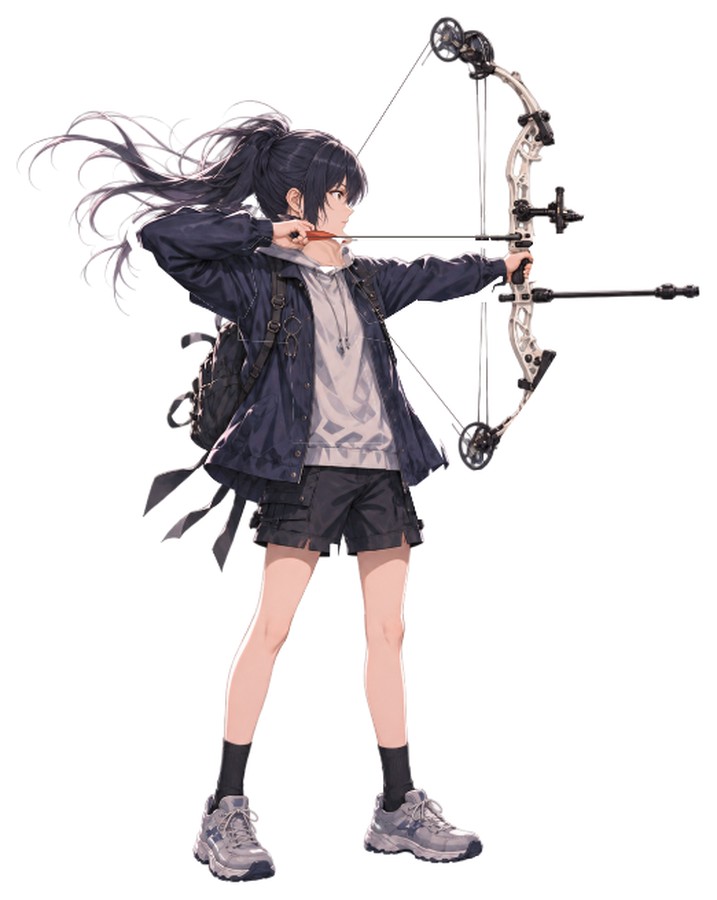}}
\@namedef{arxivfigure@figures/noharness/koke-bow_turn_left.jpg}#1{\includegraphics[#1]{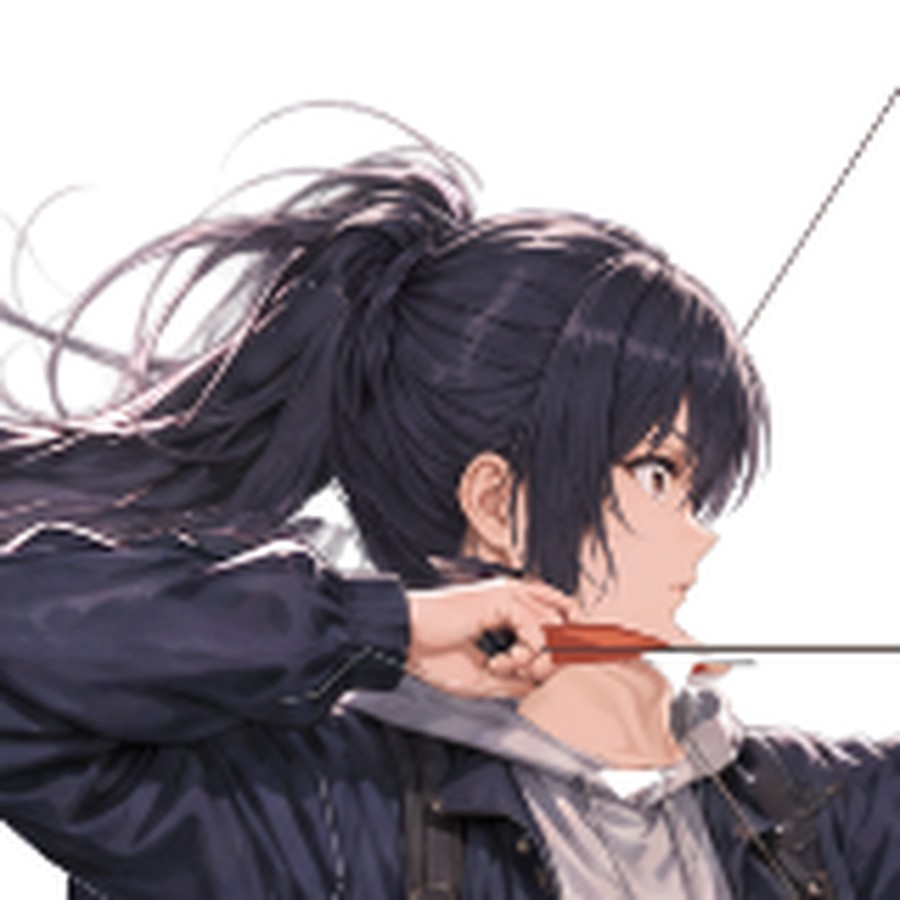}}
\@namedef{arxivfigure@figures/noharness/koke-bow_turn_right.jpg}#1{\includegraphics[#1]{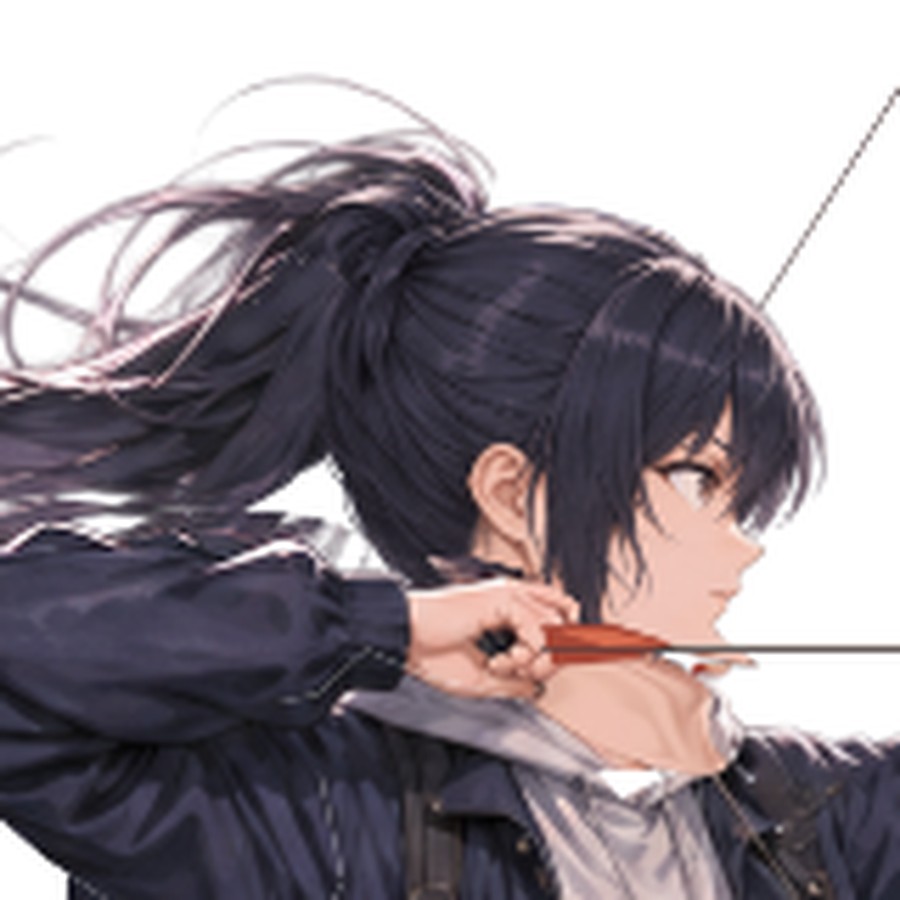}}
\@namedef{arxivfigure@figures/noharness/koke-bow_wrist.jpg}#1{\includegraphics[#1]{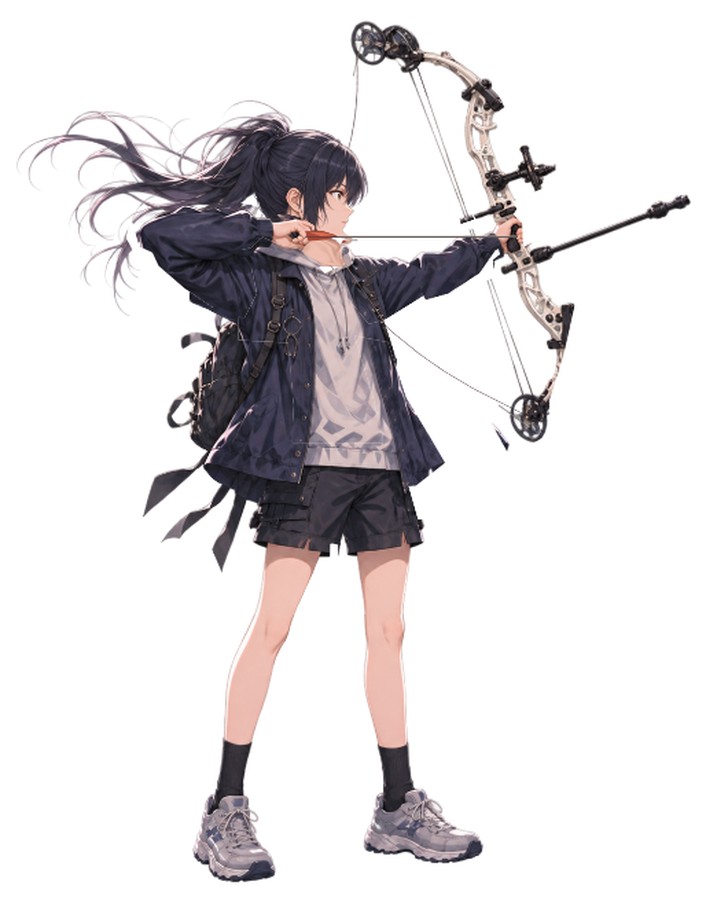}}
\@namedef{arxivfigure@figures/noharness/tira-coding_cloth.jpg}#1{\includegraphics[#1]{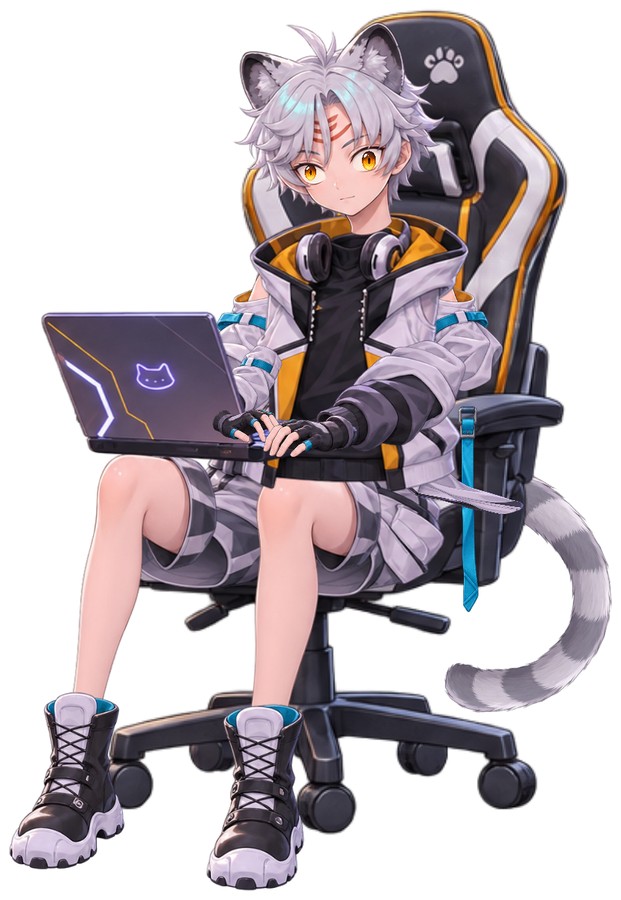}}
\@namedef{arxivfigure@figures/noharness/tira-coding_frame0.jpg}#1{\includegraphics[#1]{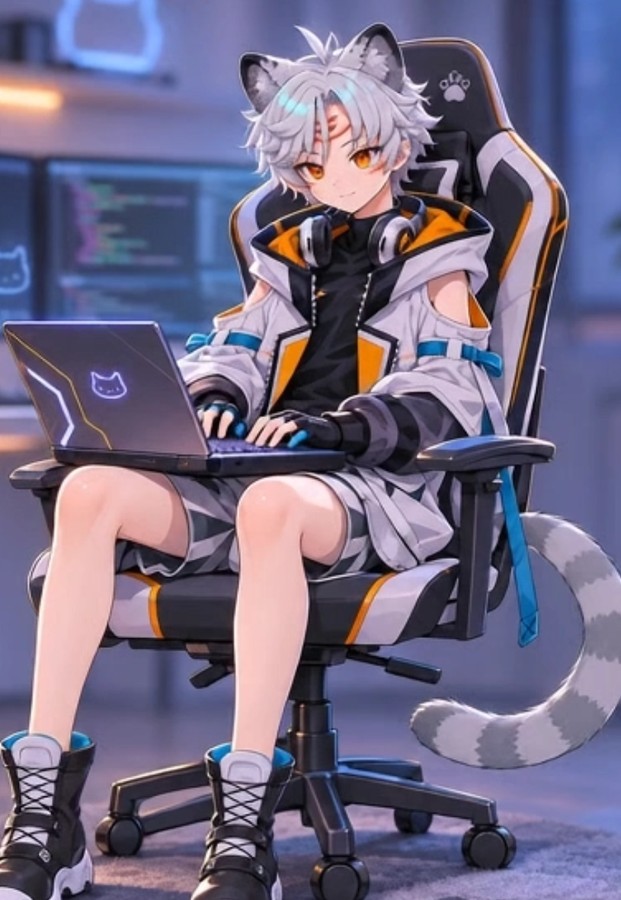}}
\@namedef{arxivfigure@figures/noharness/tira-coding_rest.jpg}#1{\includegraphics[#1]{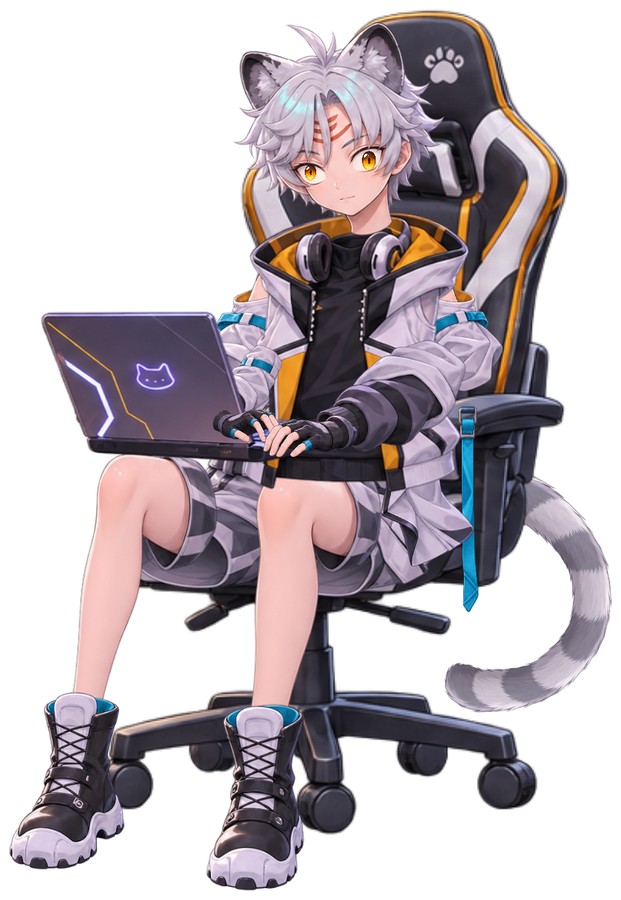}}
\@namedef{arxivfigure@figures/noharness/tira-coding_turn_left.jpg}#1{\includegraphics[#1]{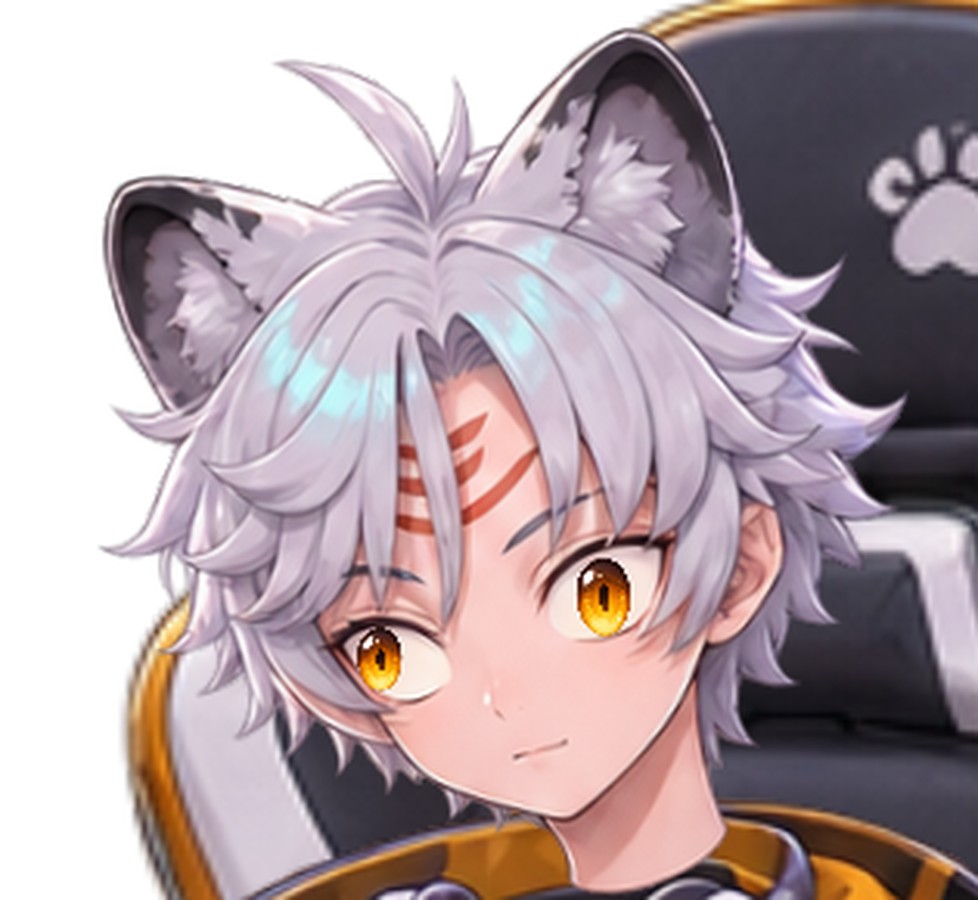}}
\@namedef{arxivfigure@figures/noharness/tira-coding_turn_right.jpg}#1{\includegraphics[#1]{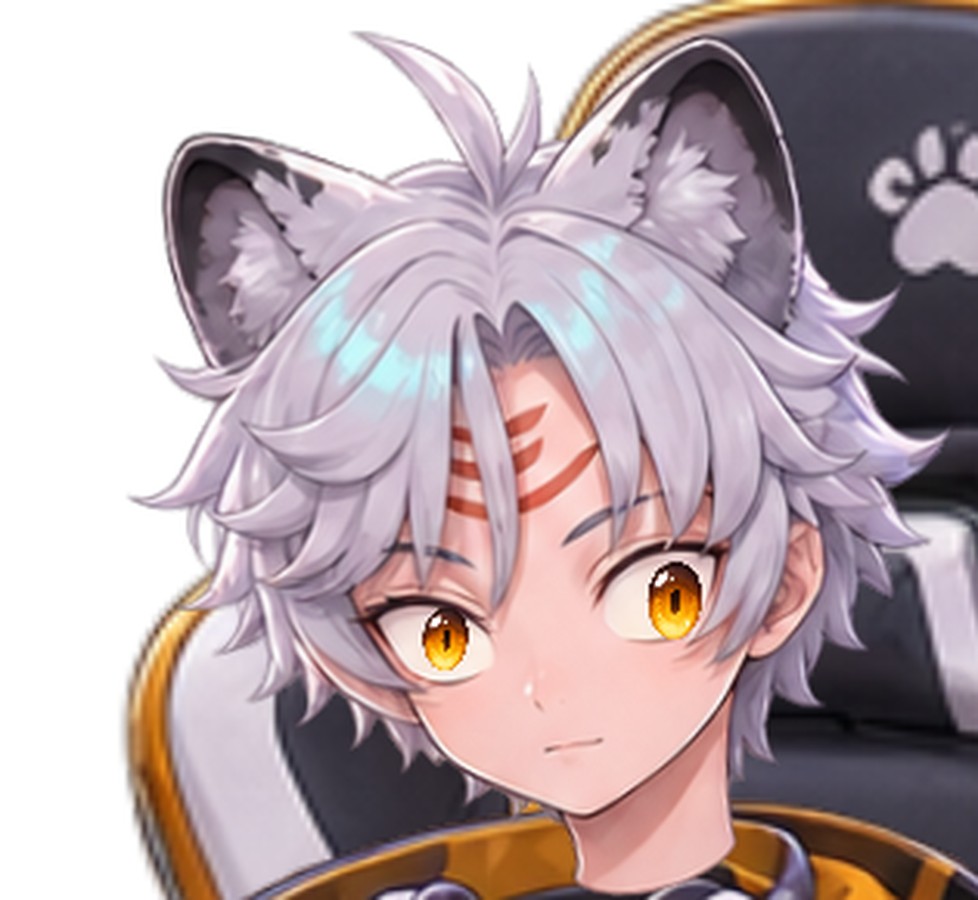}}
\@namedef{arxivfigure@figures/noharness/tira-coding_wrist.jpg}#1{\includegraphics[#1]{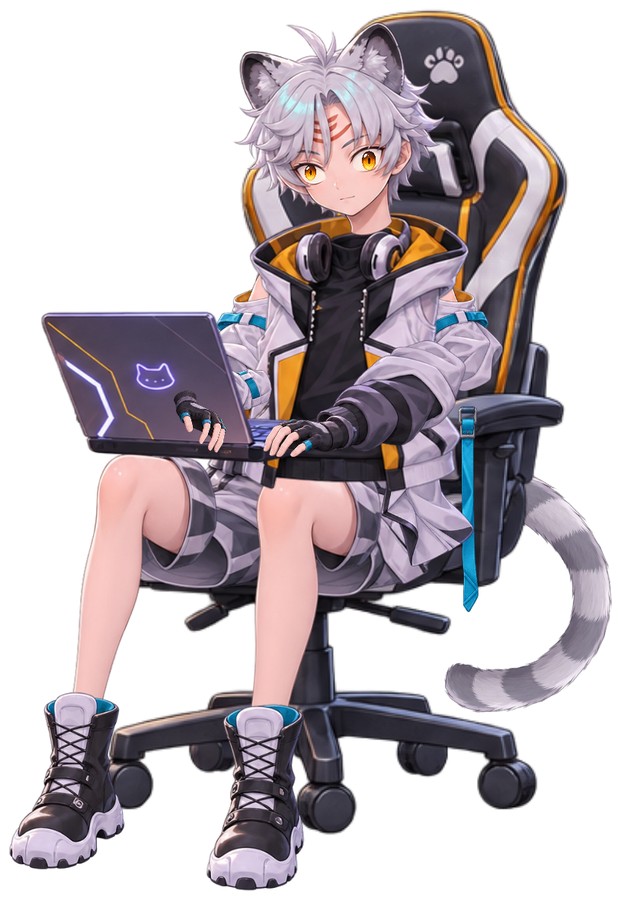}}
\@namedef{arxivfigure@figures/noharness/wine-cat_cloth.jpg}#1{\includegraphics[#1]{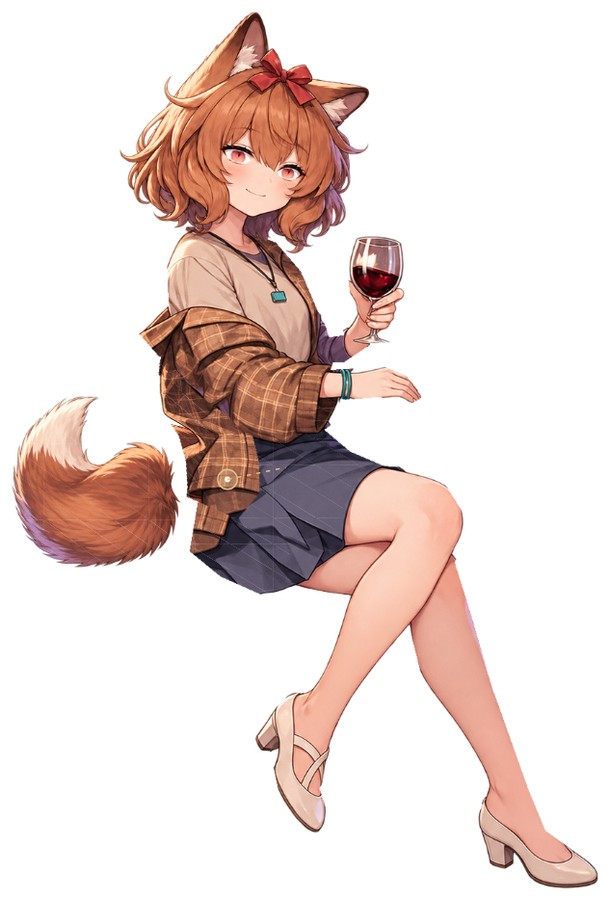}}
\@namedef{arxivfigure@figures/noharness/wine-cat_frame0.jpg}#1{\includegraphics[#1]{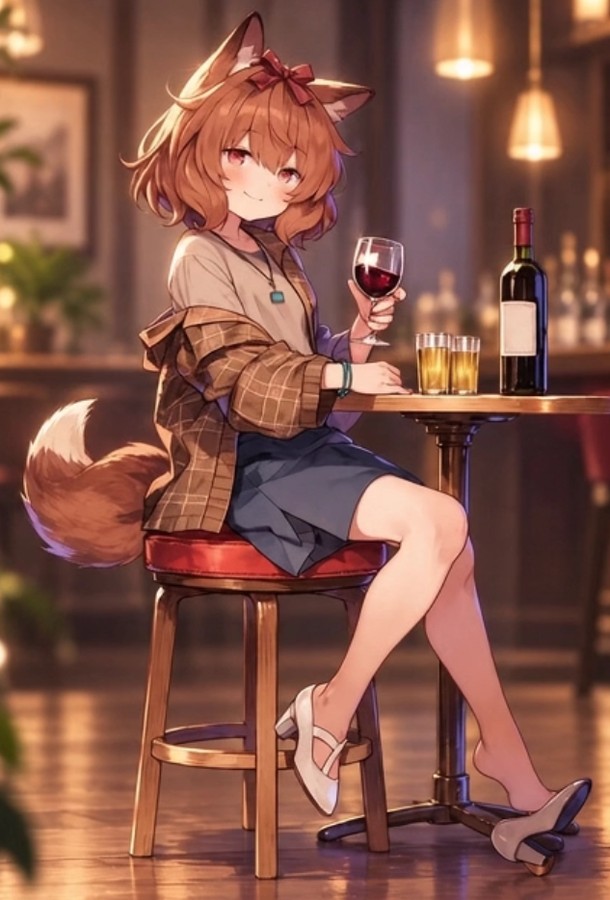}}
\@namedef{arxivfigure@figures/noharness/wine-cat_rest.jpg}#1{\includegraphics[#1]{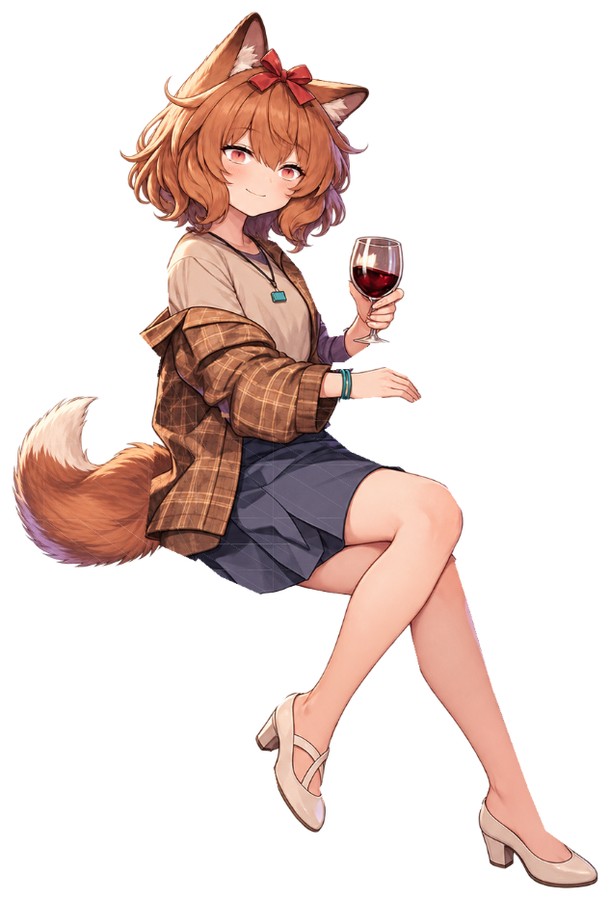}}
\@namedef{arxivfigure@figures/noharness/wine-cat_turn_left.jpg}#1{\includegraphics[#1]{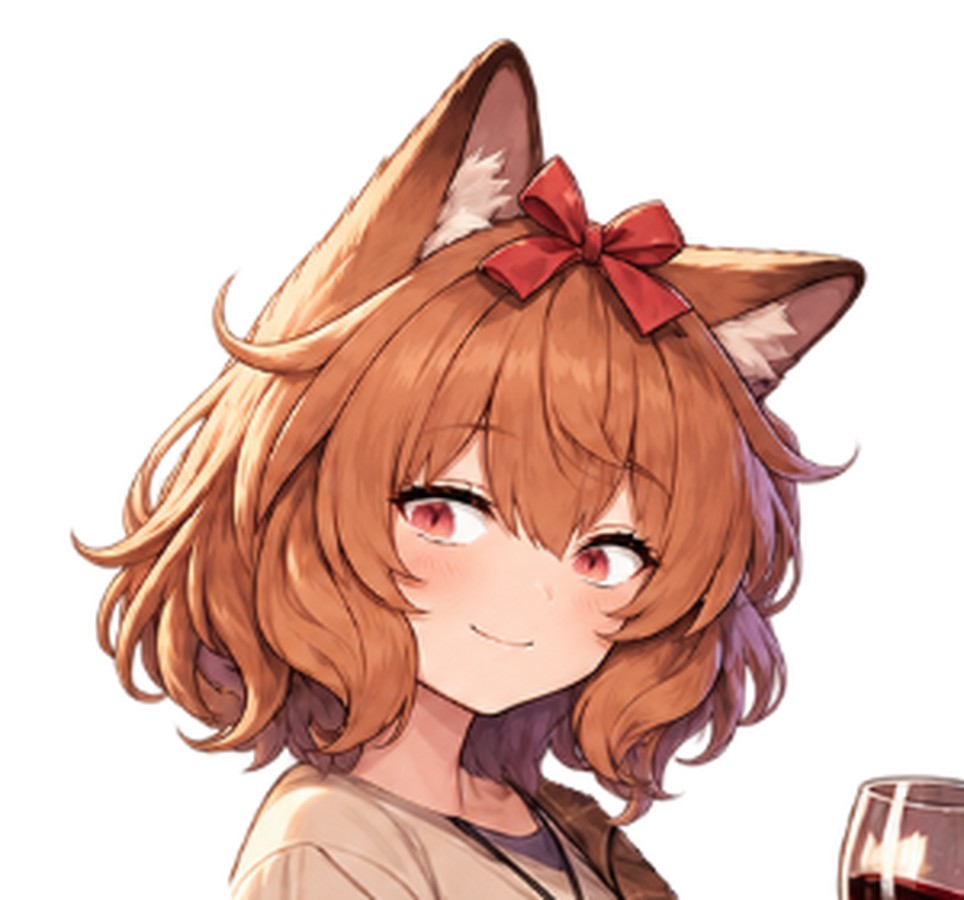}}
\@namedef{arxivfigure@figures/noharness/wine-cat_turn_right.jpg}#1{\includegraphics[#1]{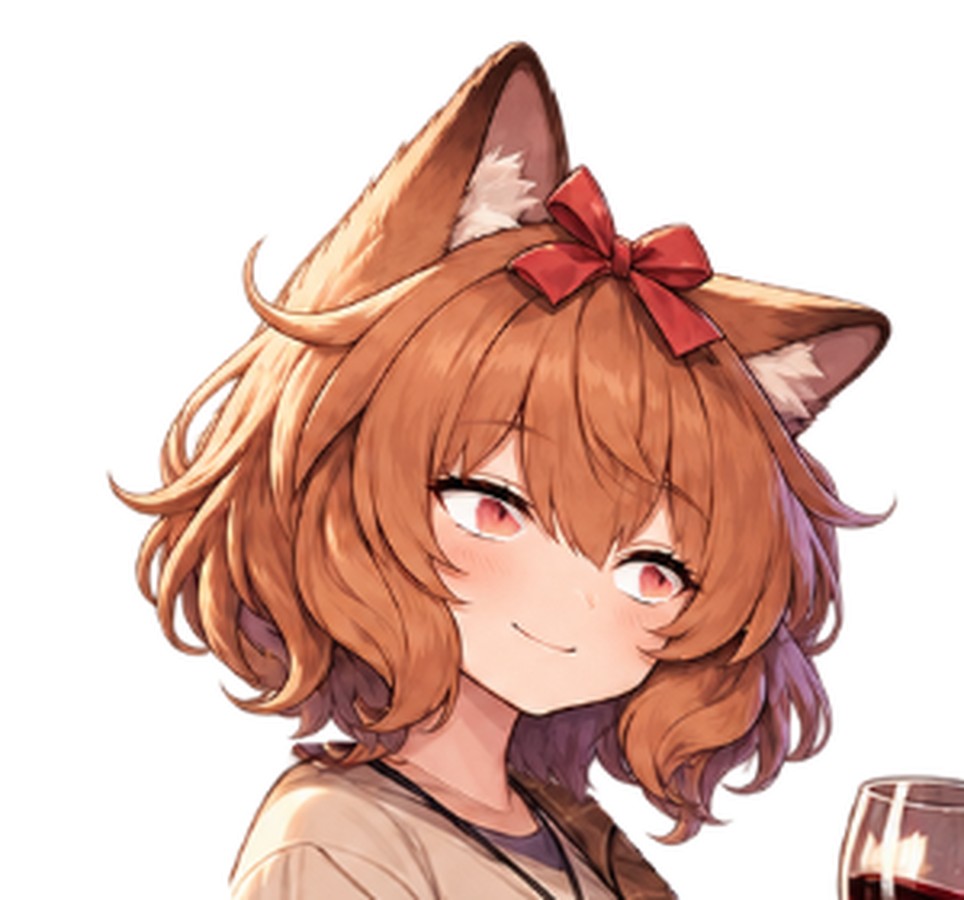}}
\@namedef{arxivfigure@figures/noharness/wine-cat_wrist.jpg}#1{\includegraphics[#1]{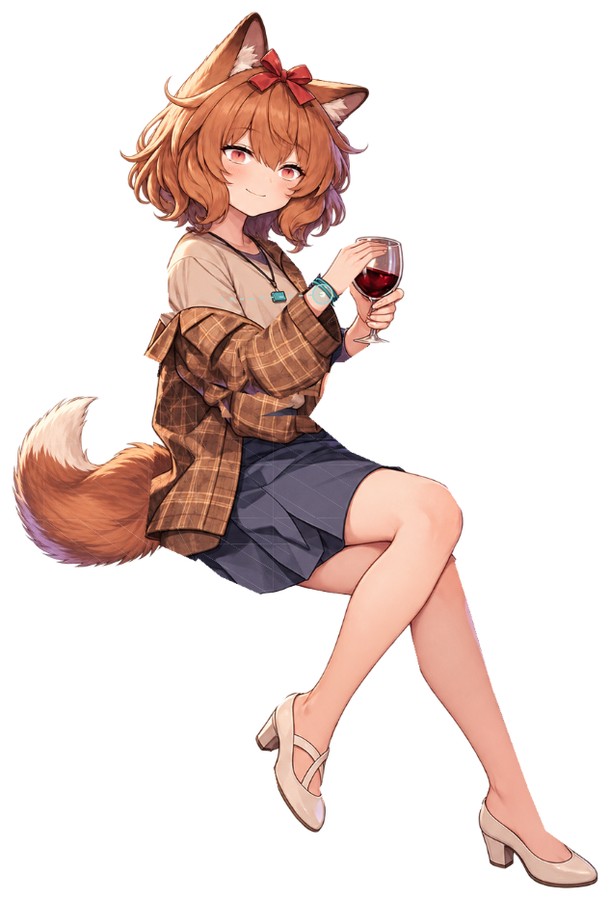}}
\@namedef{arxivfigure@figures/open_annot.jpg}#1{\includegraphics[#1]{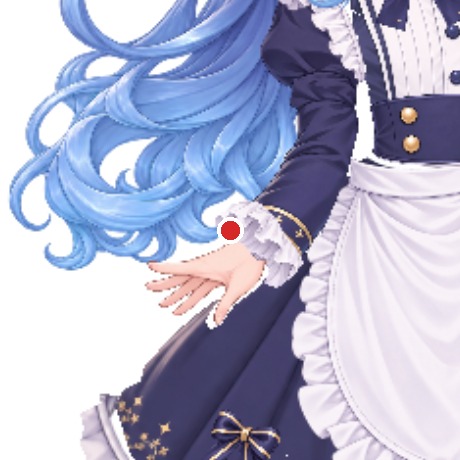}}
\@namedef{arxivfigure@figures/open_back.jpg}#1{\includegraphics[#1]{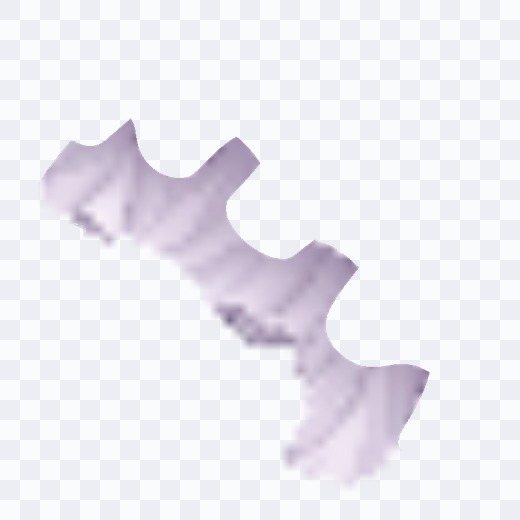}}
\@namedef{arxivfigure@figures/open_board2.jpg}#1{\includegraphics[#1]{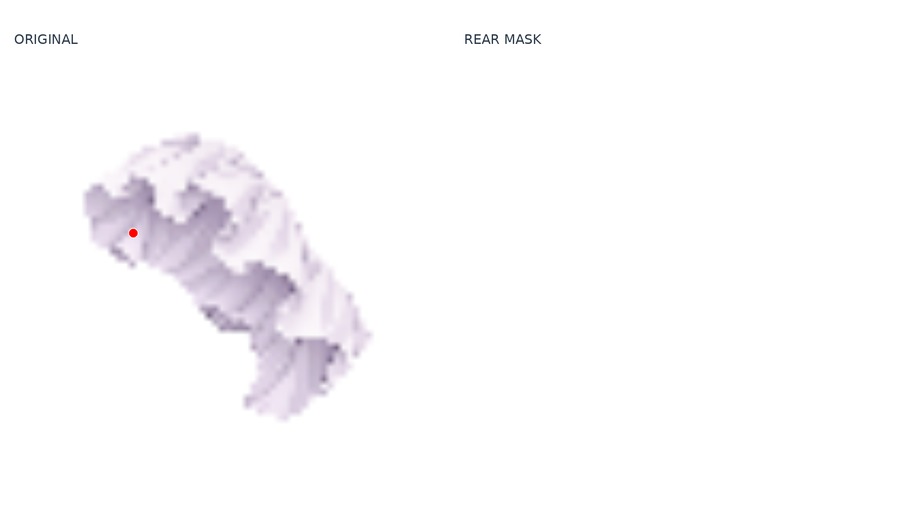}}
\@namedef{arxivfigure@figures/open_front.jpg}#1{\includegraphics[#1]{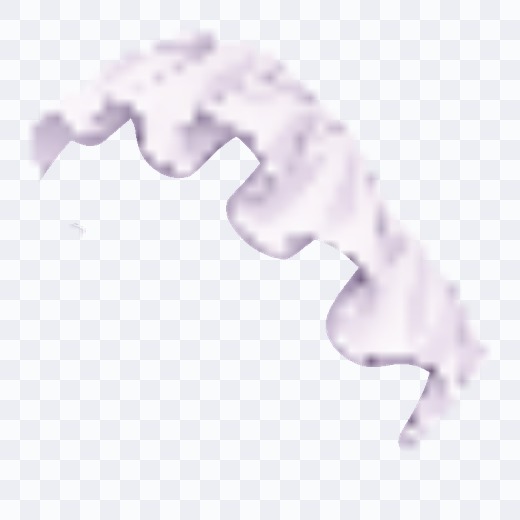}}
\@namedef{arxivfigure@figures/open_label.jpg}#1{\includegraphics[#1]{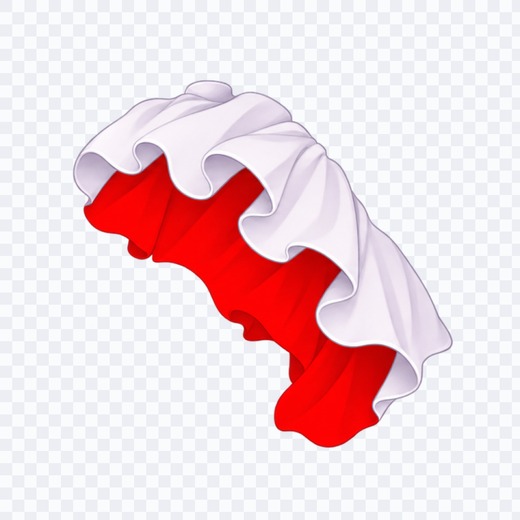}}
\@namedef{arxivfigure@figures/open_raw.jpg}#1{\includegraphics[#1]{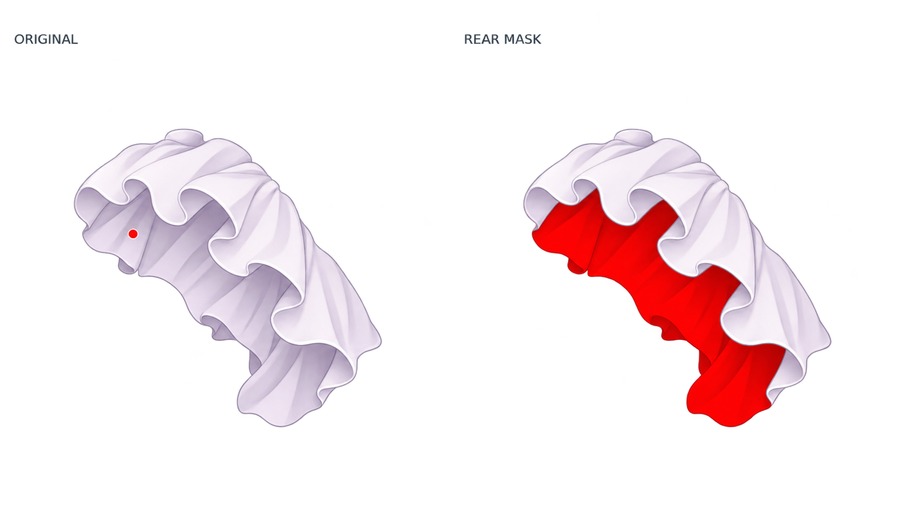}}
\@namedef{arxivfigure@figures/opening_cond/full_example1.jpg}#1{\includegraphics[#1]{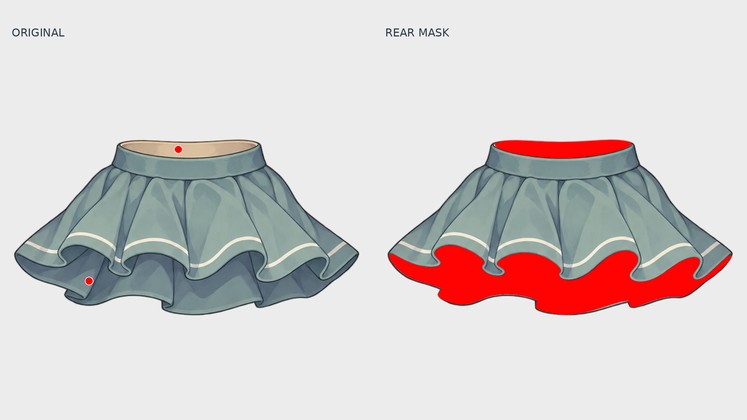}}
\@namedef{arxivfigure@figures/opening_cond/full_example2.jpg}#1{\includegraphics[#1]{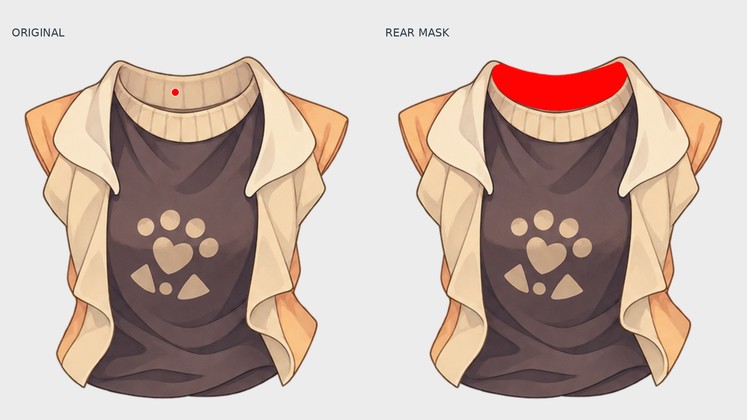}}
\@namedef{arxivfigure@figures/opening_cond/full_returned.jpg}#1{\includegraphics[#1]{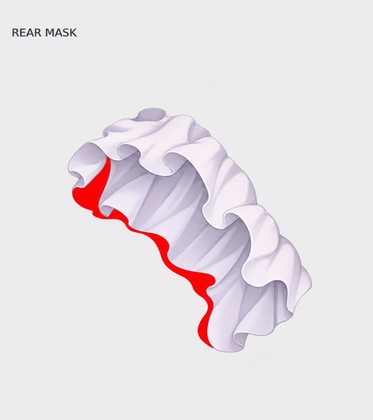}}
\@namedef{arxivfigure@figures/opening_cond/full_target.jpg}#1{\includegraphics[#1]{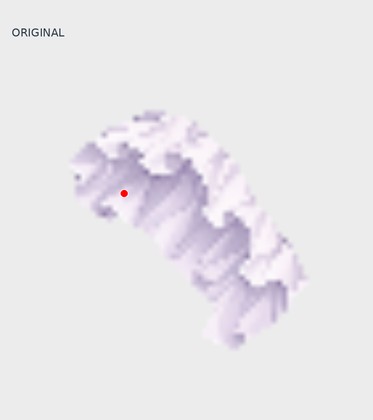}}
\@namedef{arxivfigure@figures/opening_cond/no_examples_returned.jpg}#1{\includegraphics[#1]{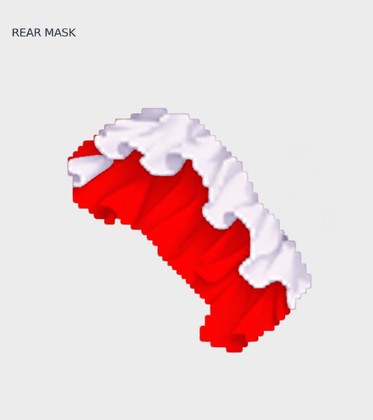}}
\@namedef{arxivfigure@figures/opening_cond/no_examples_target.jpg}#1{\includegraphics[#1]{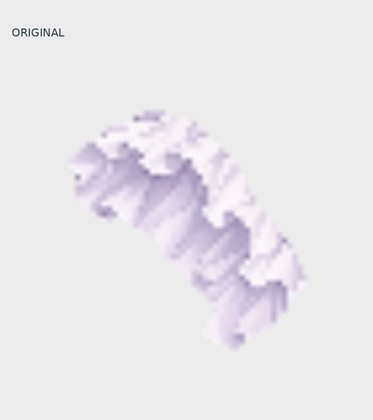}}
\@namedef{arxivfigure@figures/opening_cond/no_points_example1.jpg}#1{\includegraphics[#1]{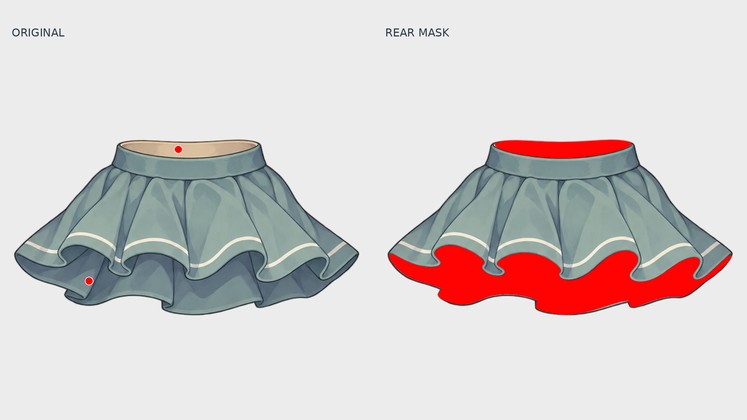}}
\@namedef{arxivfigure@figures/opening_cond/no_points_example2.jpg}#1{\includegraphics[#1]{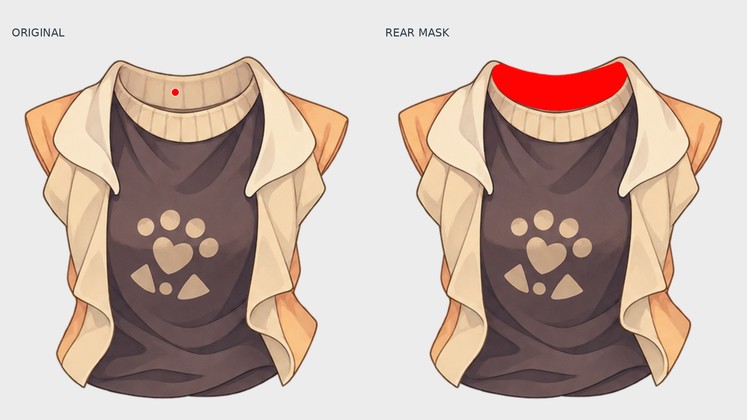}}
\@namedef{arxivfigure@figures/opening_cond/no_points_returned.jpg}#1{\includegraphics[#1]{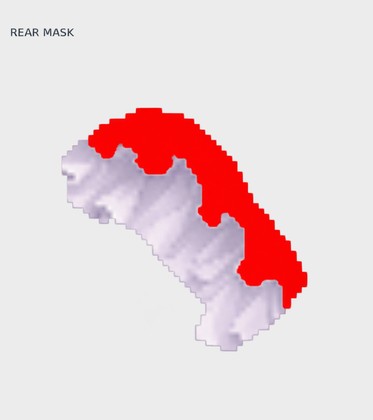}}
\@namedef{arxivfigure@figures/opening_cond/no_points_target.jpg}#1{\includegraphics[#1]{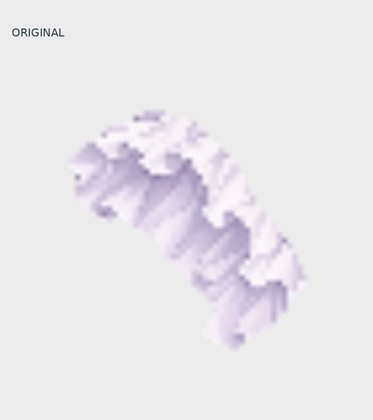}}
\@namedef{arxivfigure@figures/ours_full_cozy-cat.jpg}#1{\includegraphics[#1]{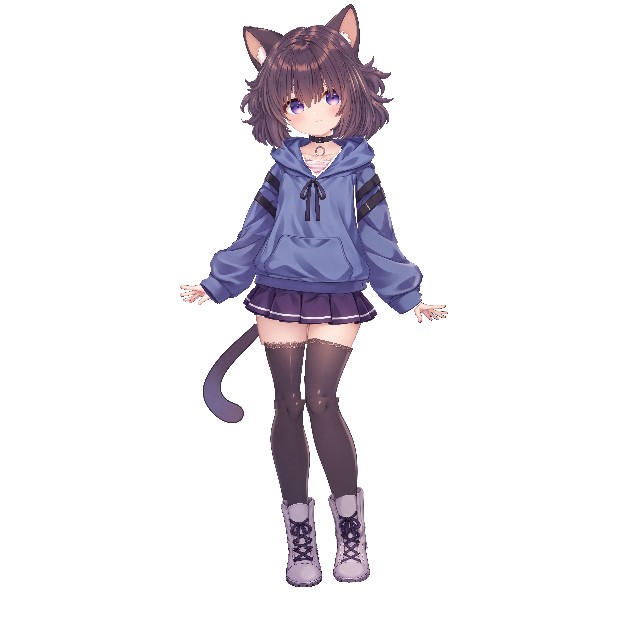}}
\@namedef{arxivfigure@figures/ours_full_ds.jpg}#1{\includegraphics[#1]{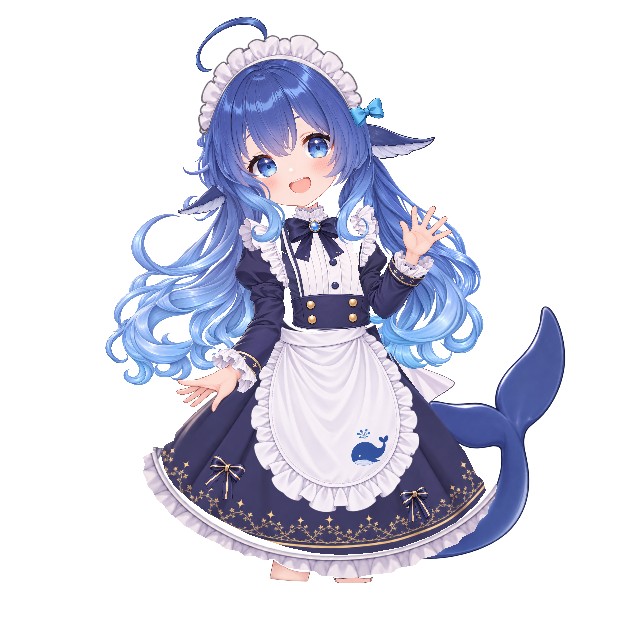}}
\@namedef{arxivfigure@figures/ours_full_green-cat.jpg}#1{\includegraphics[#1]{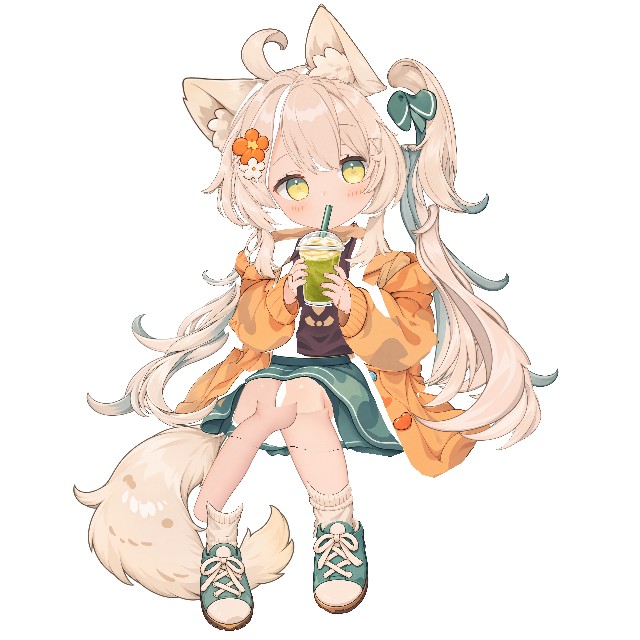}}
\@namedef{arxivfigure@figures/ours_full_hongwen.jpg}#1{\includegraphics[#1]{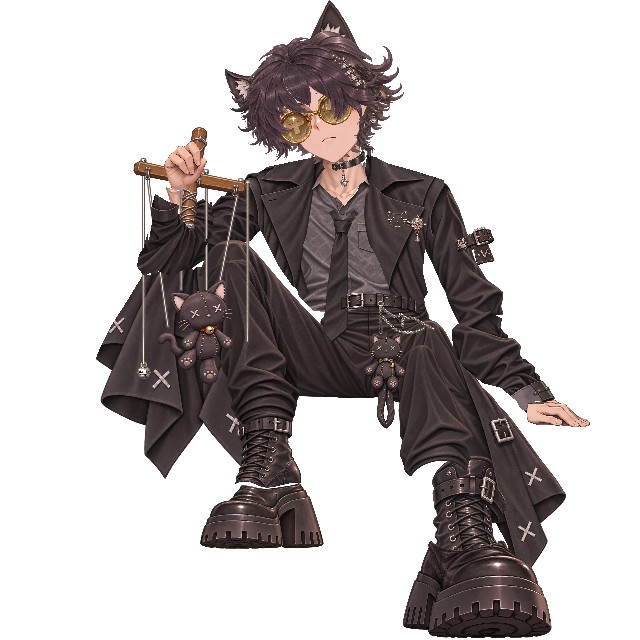}}
\@namedef{arxivfigure@figures/ours_full_koke-book.jpg}#1{\includegraphics[#1]{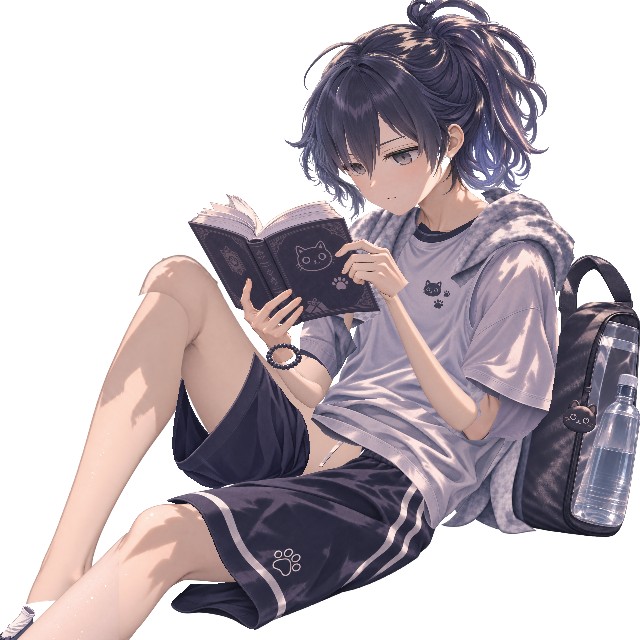}}
\@namedef{arxivfigure@figures/ours_full_koke-bow.jpg}#1{\includegraphics[#1]{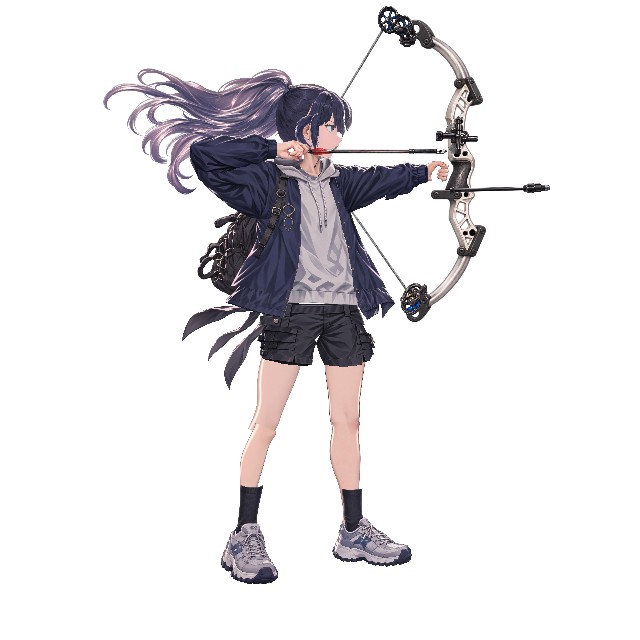}}
\@namedef{arxivfigure@figures/ours_full_tira-coding.jpg}#1{\includegraphics[#1]{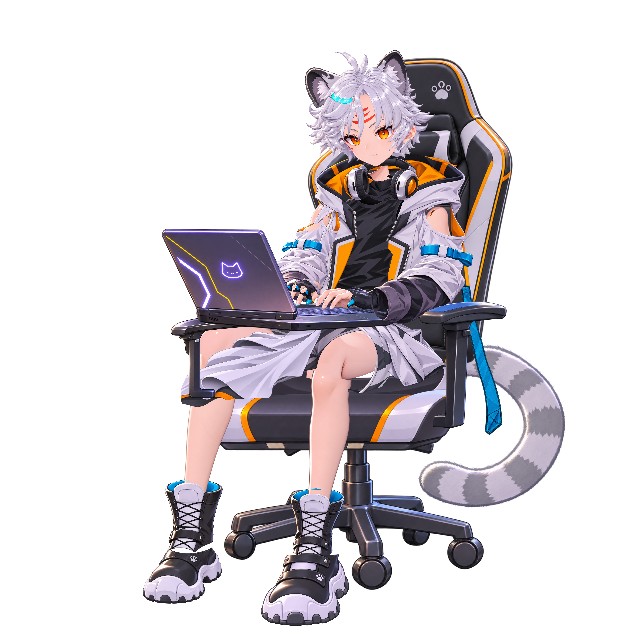}}
\@namedef{arxivfigure@figures/ours_full_wine-cat.jpg}#1{\includegraphics[#1]{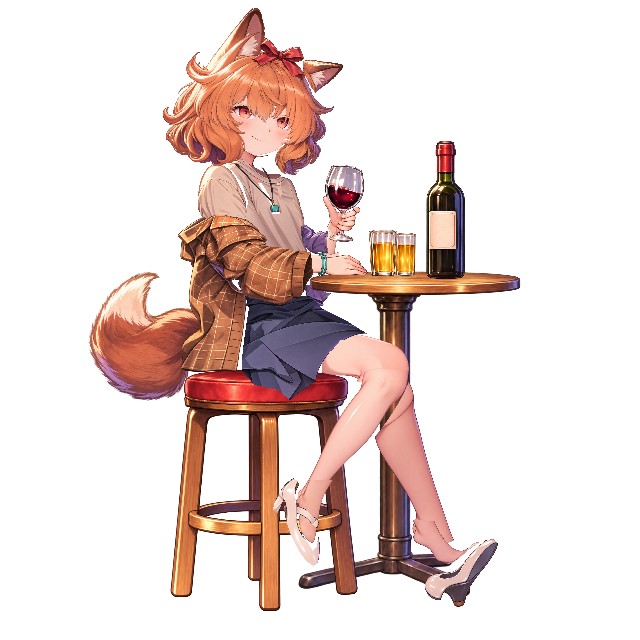}}
\@namedef{arxivfigure@figures/overview2/eyes.jpg}#1{\includegraphics[#1]{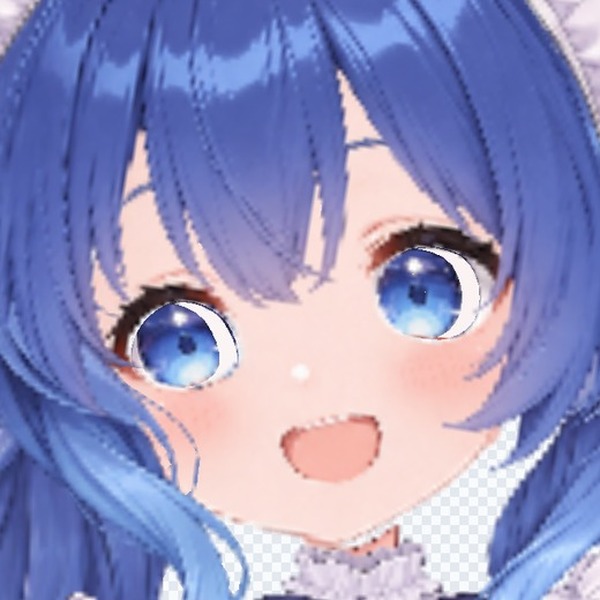}}
\@namedef{arxivfigure@figures/overview2/head.jpg}#1{\includegraphics[#1]{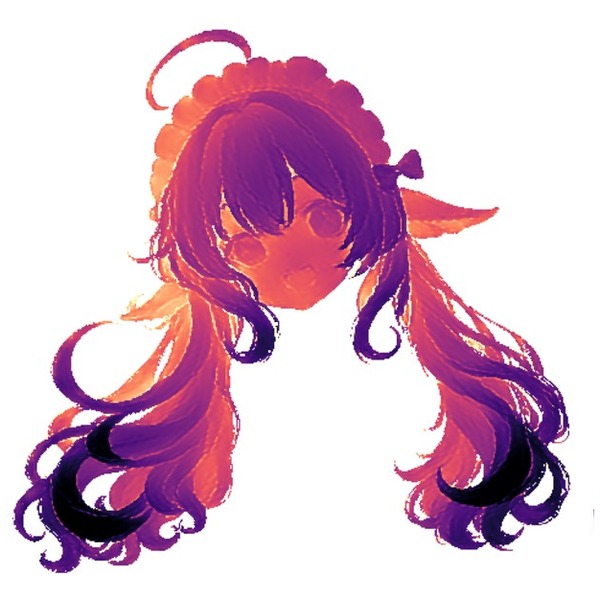}}
\@namedef{arxivfigure@figures/overview2/openings.jpg}#1{\includegraphics[#1]{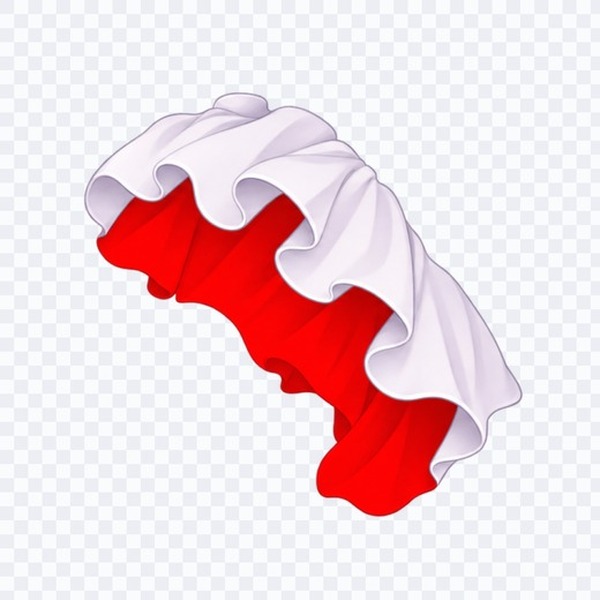}}
\@namedef{arxivfigure@figures/overview2/out_ds.jpg}#1{\includegraphics[#1]{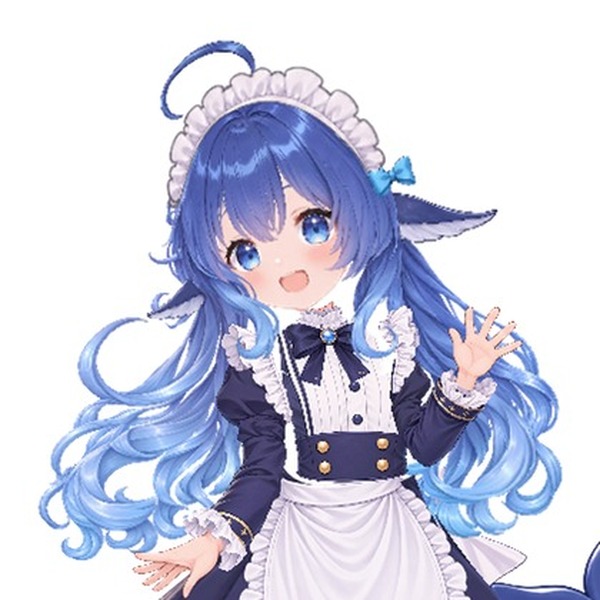}}
\@namedef{arxivfigure@figures/overview2/out_wine.jpg}#1{\includegraphics[#1]{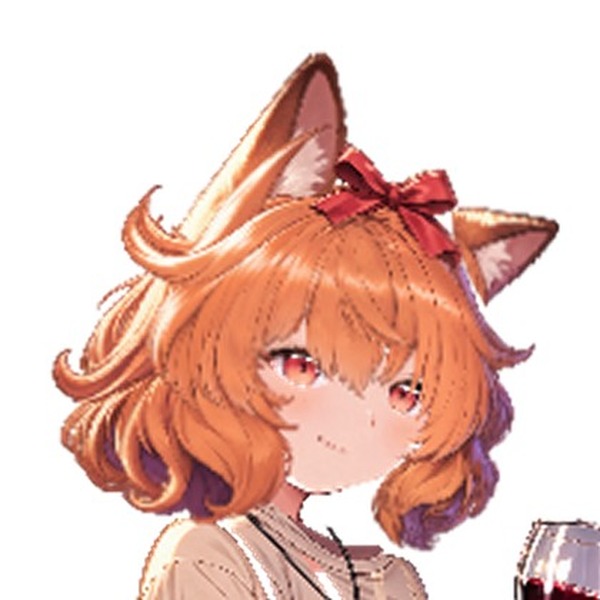}}
\@namedef{arxivfigure@figures/overview2/parts.jpg}#1{\includegraphics[#1]{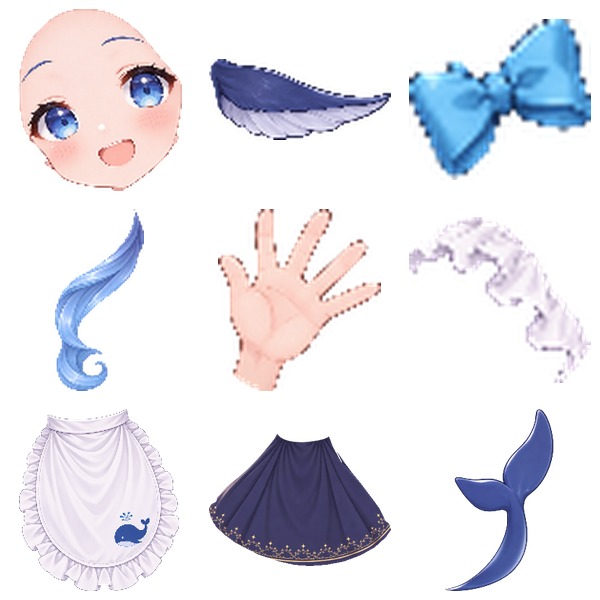}}
\@namedef{arxivfigure@figures/overview2/physics.jpg}#1{\includegraphics[#1]{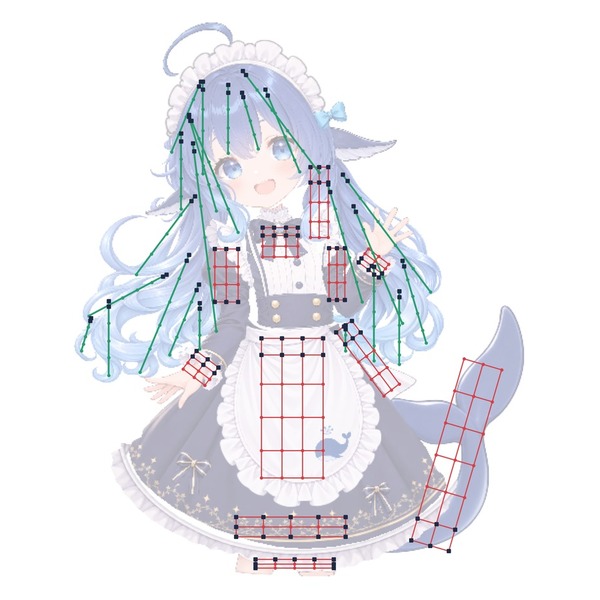}}
\@namedef{arxivfigure@figures/overview2/residual.jpg}#1{\includegraphics[#1]{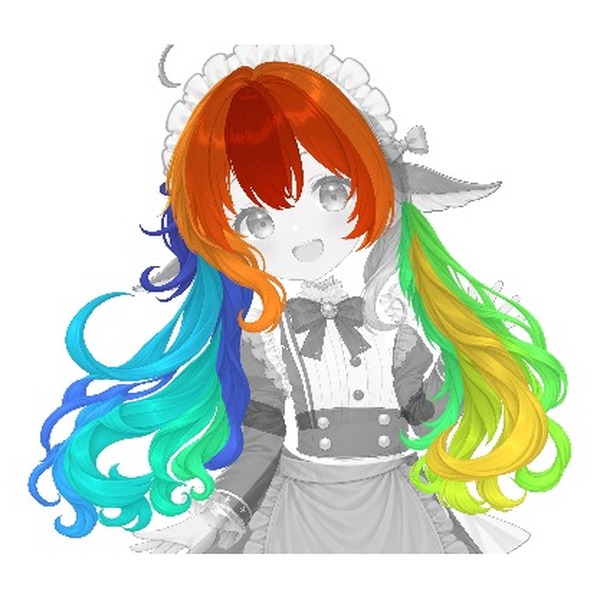}}
\@namedef{arxivfigure@figures/overview2/rig.jpg}#1{\includegraphics[#1]{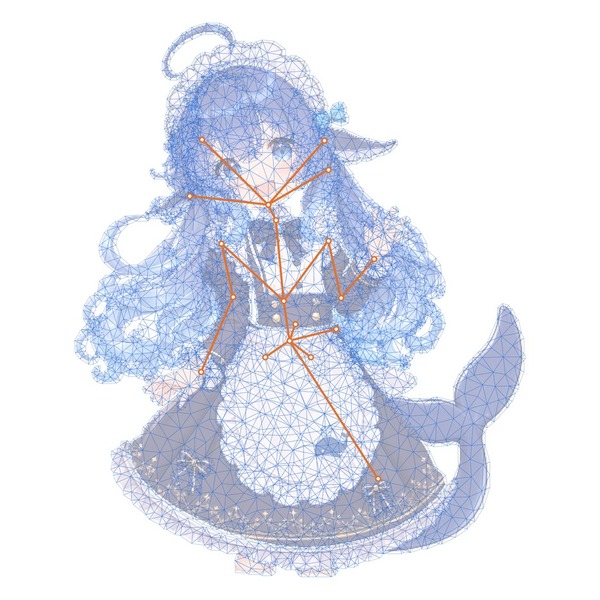}}
\@namedef{arxivfigure@figures/overview2/skeletal.jpg}#1{\includegraphics[#1]{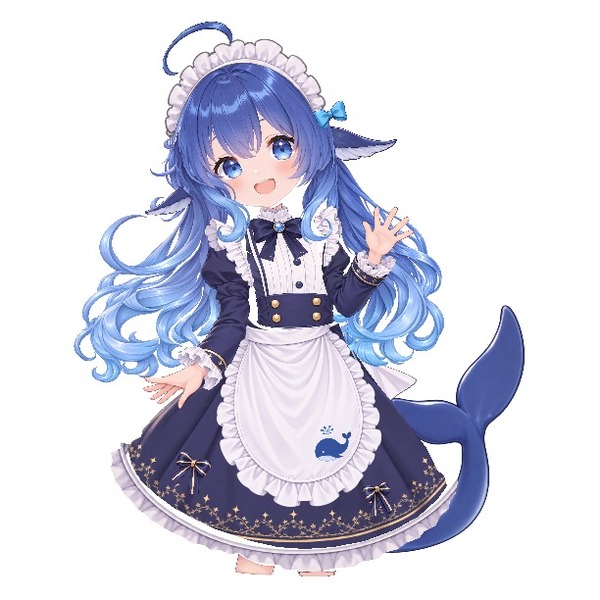}}
\@namedef{arxivfigure@figures/overview2/turn.jpg}#1{\includegraphics[#1]{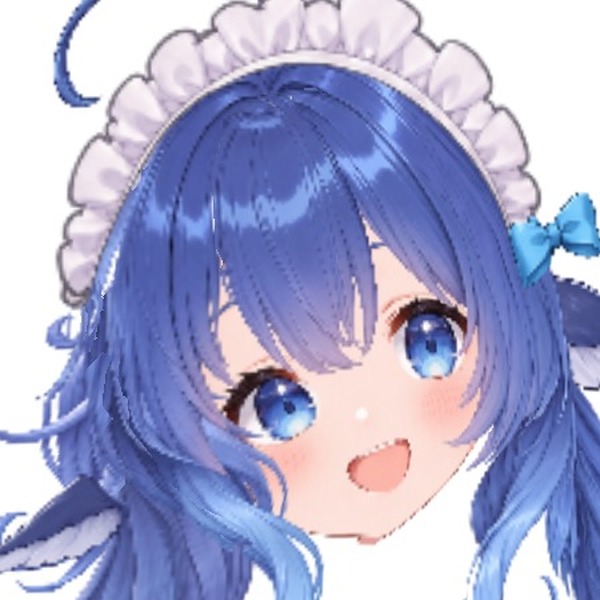}}
\@namedef{arxivfigure@figures/overview2/video.jpg}#1{\includegraphics[#1]{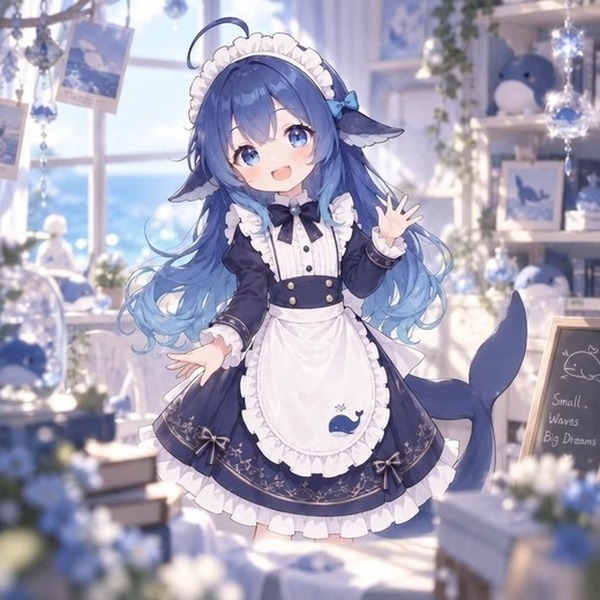}}
\@namedef{arxivfigure@figures/refine_error.pdf}#1{\includegraphics[#1]{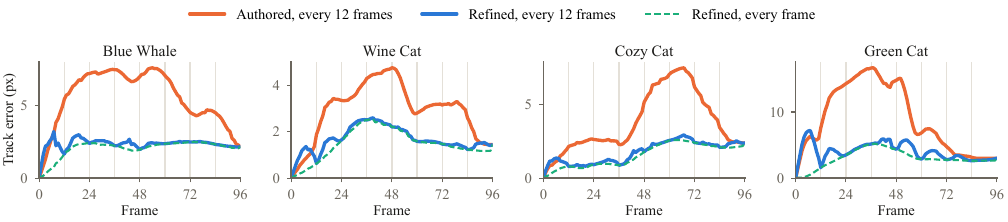}}
\@namedef{arxivfigure@figures/st_asm_full_cozy-cat.jpg}#1{\includegraphics[#1]{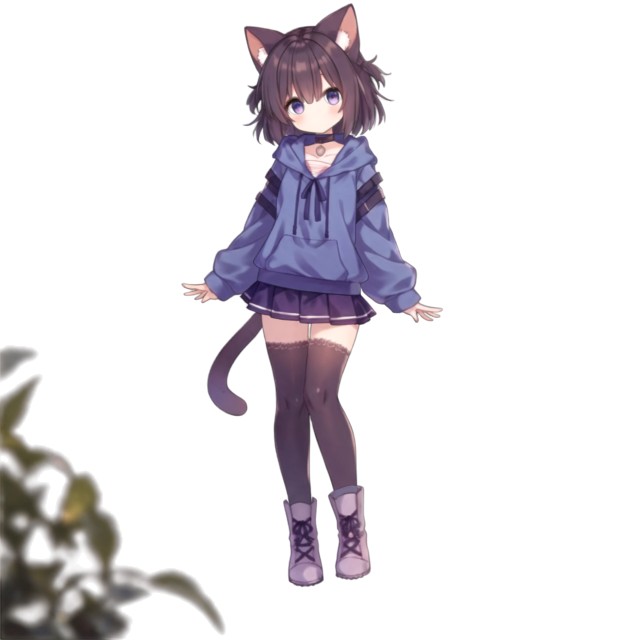}}
\@namedef{arxivfigure@figures/st_asm_full_ds.jpg}#1{\includegraphics[#1]{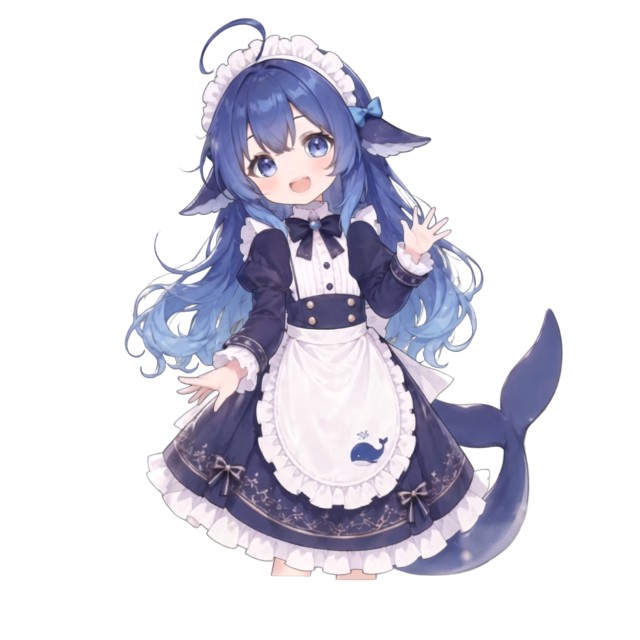}}
\@namedef{arxivfigure@figures/st_asm_full_green-cat.jpg}#1{\includegraphics[#1]{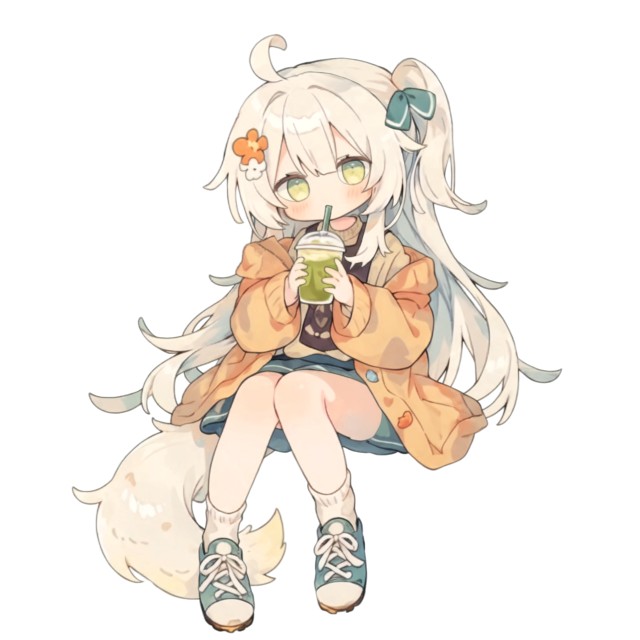}}
\@namedef{arxivfigure@figures/st_asm_full_hongwen.jpg}#1{\includegraphics[#1]{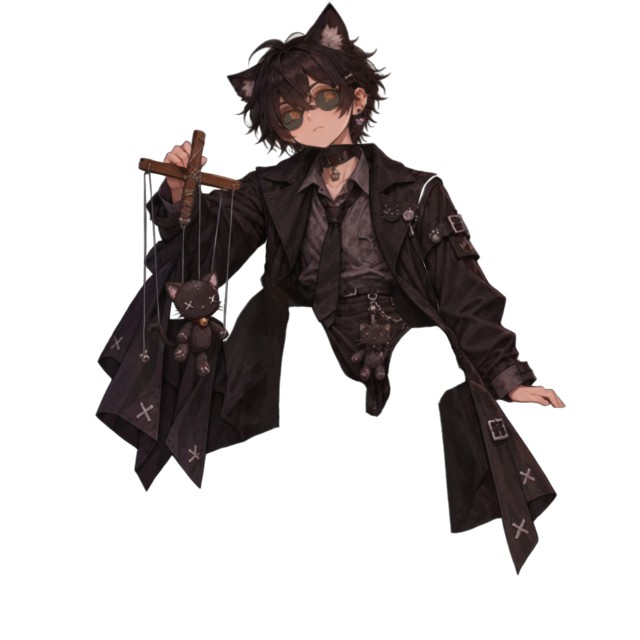}}
\@namedef{arxivfigure@figures/st_asm_full_koke-book.jpg}#1{\includegraphics[#1]{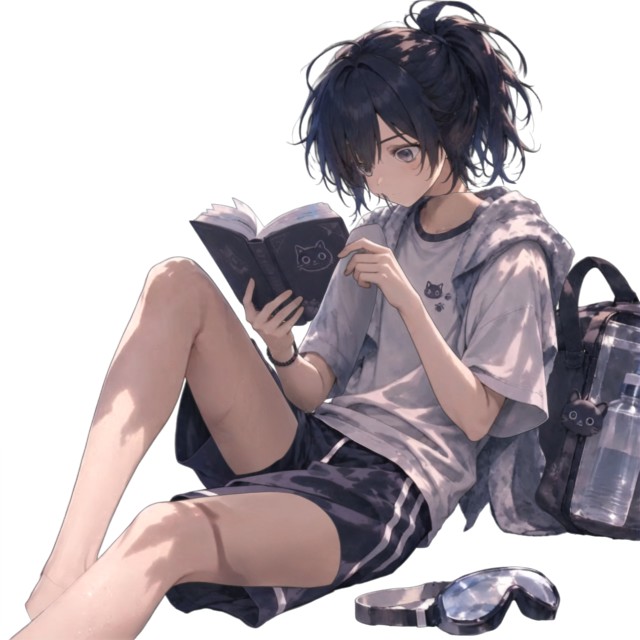}}
\@namedef{arxivfigure@figures/st_asm_full_koke-bow.jpg}#1{\includegraphics[#1]{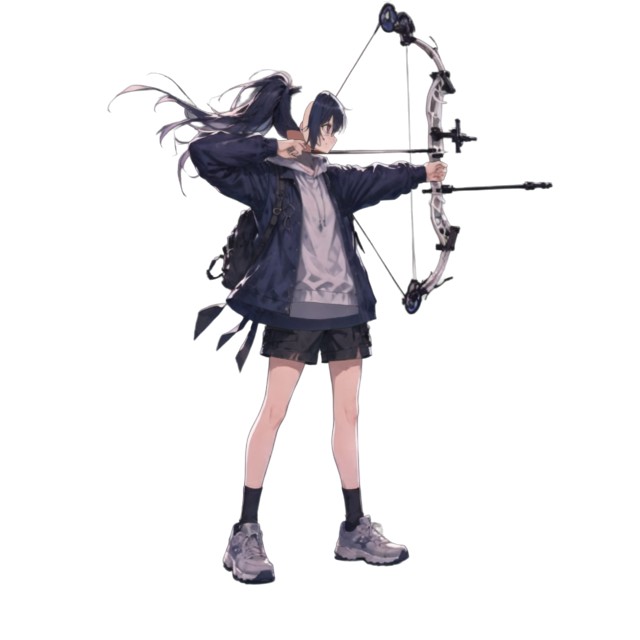}}
\@namedef{arxivfigure@figures/st_asm_full_tira-coding.jpg}#1{\includegraphics[#1]{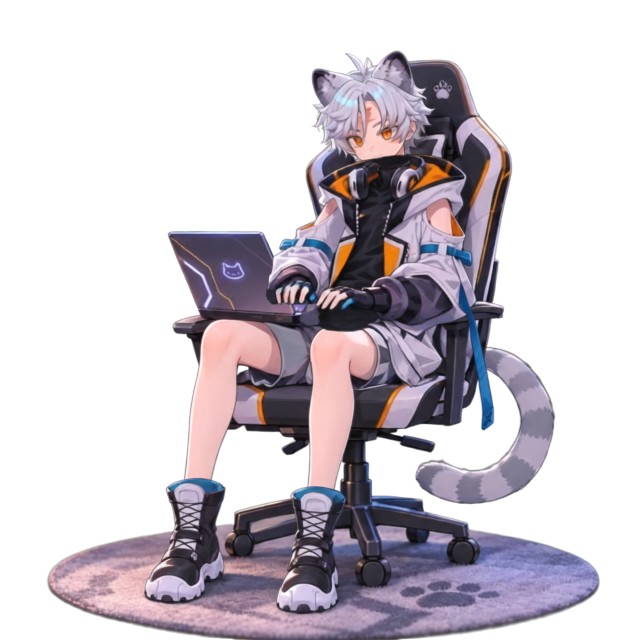}}
\@namedef{arxivfigure@figures/st_asm_full_wine-cat.jpg}#1{\includegraphics[#1]{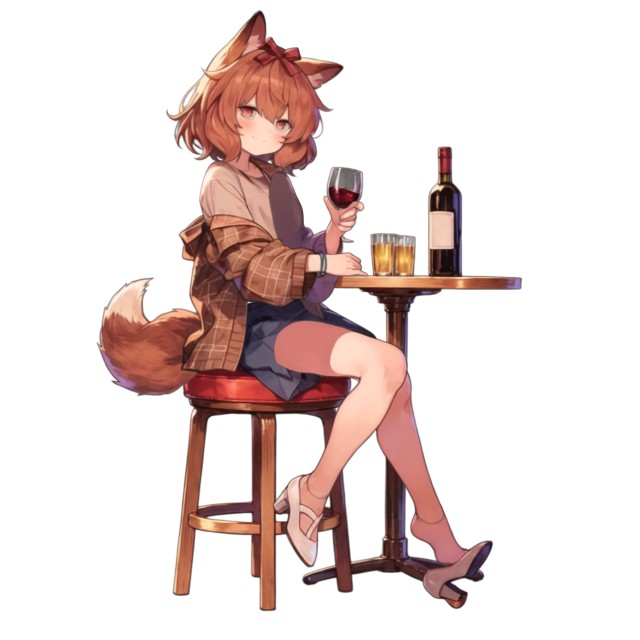}}
\@namedef{arxivfigure@figures/st_orig_full_cozy-cat.jpg}#1{\includegraphics[#1]{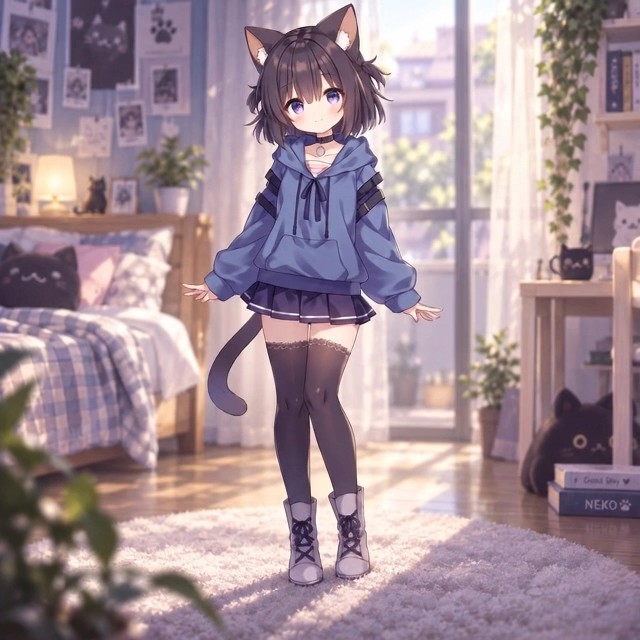}}
\@namedef{arxivfigure@figures/st_orig_full_ds.jpg}#1{\includegraphics[#1]{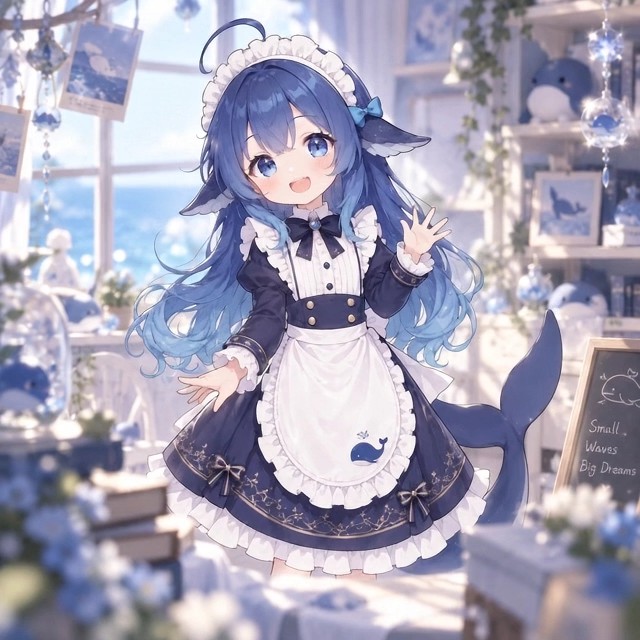}}
\@namedef{arxivfigure@figures/st_orig_full_green-cat.jpg}#1{\includegraphics[#1]{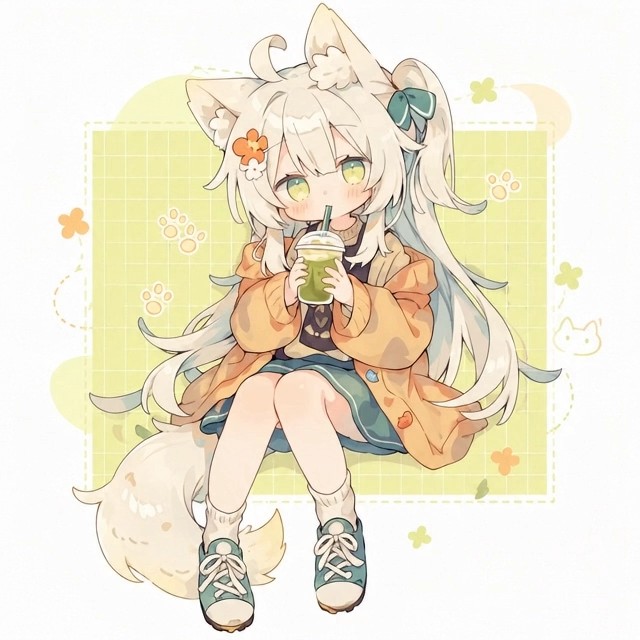}}
\@namedef{arxivfigure@figures/st_orig_full_hongwen.jpg}#1{\includegraphics[#1]{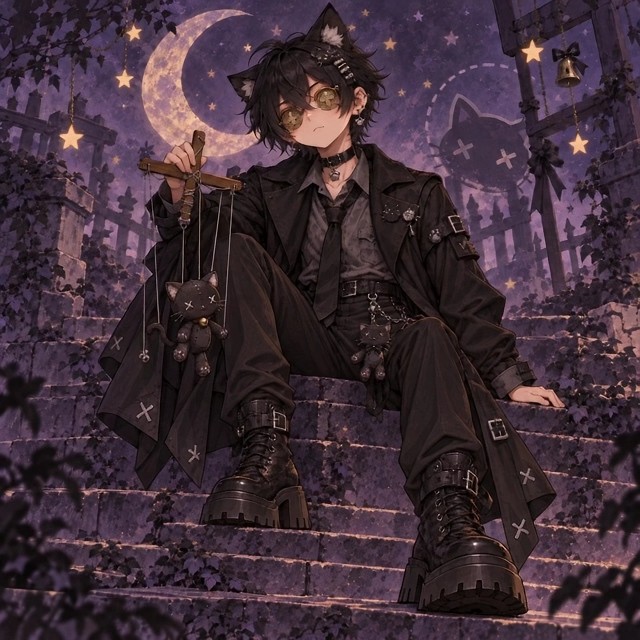}}
\@namedef{arxivfigure@figures/st_orig_full_koke-book.jpg}#1{\includegraphics[#1]{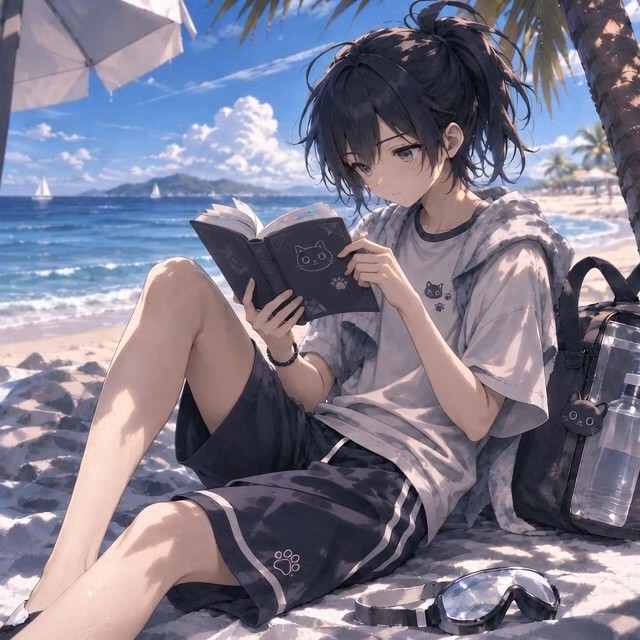}}
\@namedef{arxivfigure@figures/st_orig_full_koke-bow.jpg}#1{\includegraphics[#1]{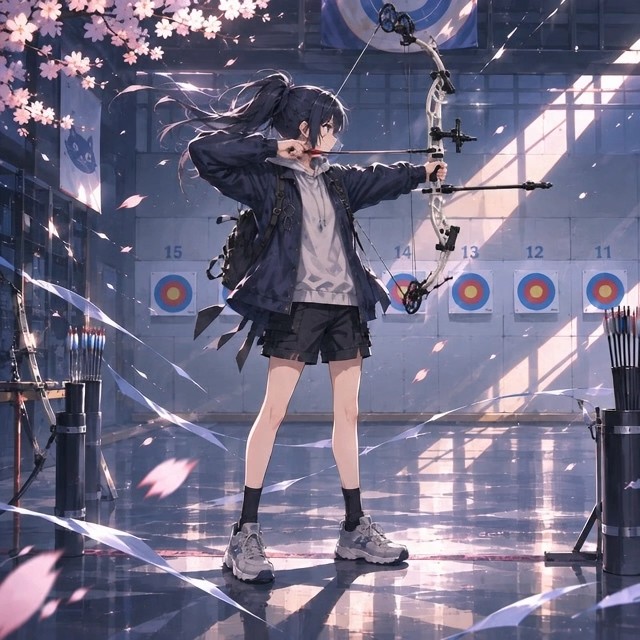}}
\@namedef{arxivfigure@figures/st_orig_full_tira-coding.jpg}#1{\includegraphics[#1]{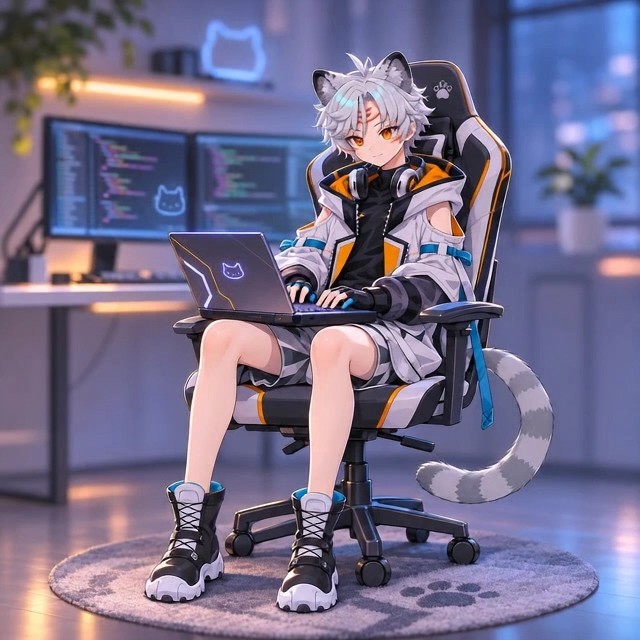}}
\@namedef{arxivfigure@figures/st_orig_full_wine-cat.jpg}#1{\includegraphics[#1]{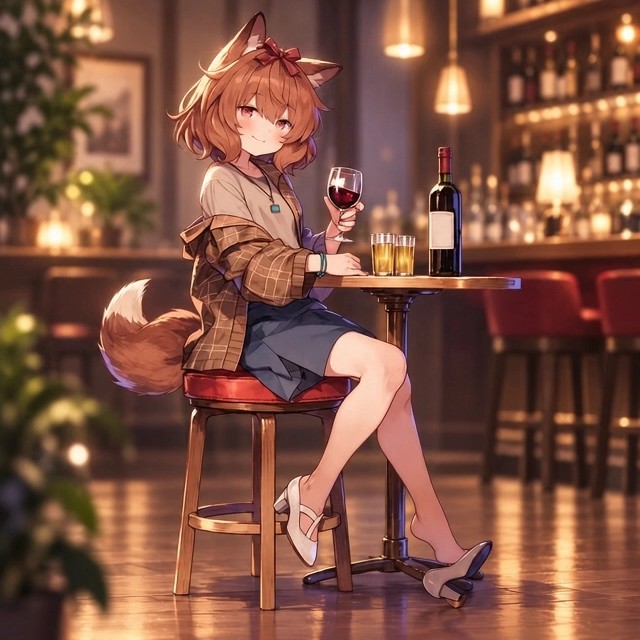}}
\@namedef{arxivfigure@figures/teaser2/anim-0.jpg}#1{\includegraphics[#1]{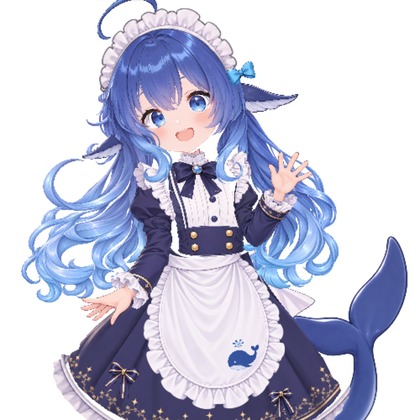}}
\@namedef{arxivfigure@figures/teaser2/anim-1.jpg}#1{\includegraphics[#1]{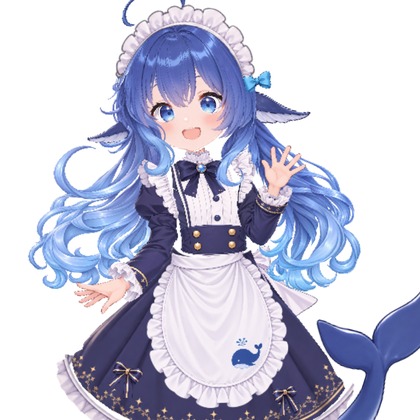}}
\@namedef{arxivfigure@figures/teaser2/anim-2.jpg}#1{\includegraphics[#1]{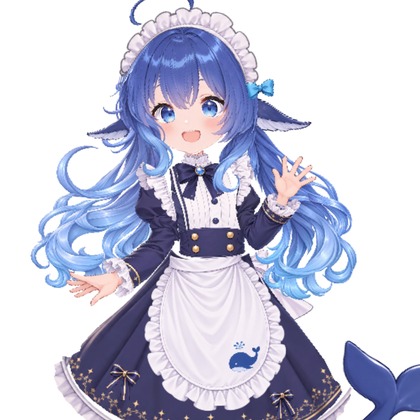}}
\@namedef{arxivfigure@figures/teaser2/anim-3.jpg}#1{\includegraphics[#1]{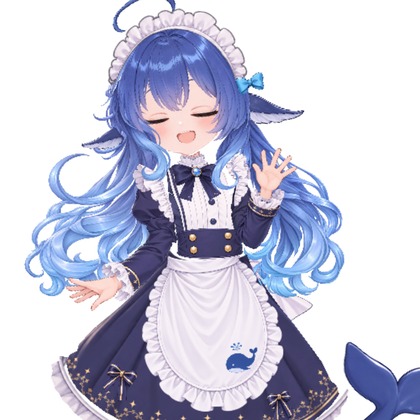}}
\@namedef{arxivfigure@figures/teaser2/anim-4.jpg}#1{\includegraphics[#1]{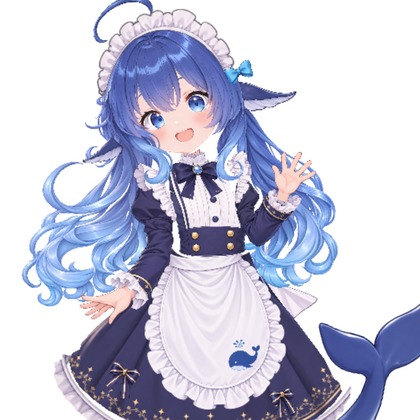}}
\@namedef{arxivfigure@figures/teaser2/blink-0.jpg}#1{\includegraphics[#1]{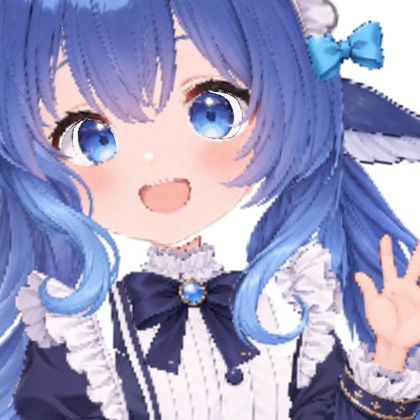}}
\@namedef{arxivfigure@figures/teaser2/blink-1.jpg}#1{\includegraphics[#1]{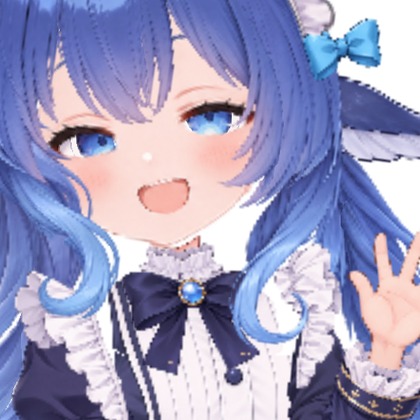}}
\@namedef{arxivfigure@figures/teaser2/blink-2.jpg}#1{\includegraphics[#1]{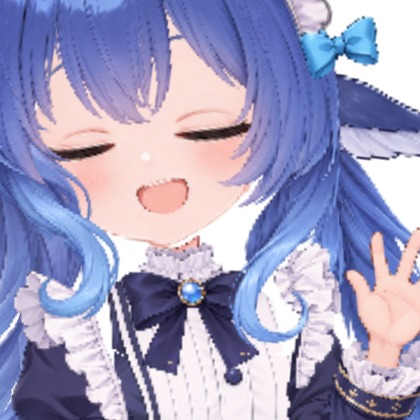}}
\@namedef{arxivfigure@figures/teaser2/blink-3.jpg}#1{\includegraphics[#1]{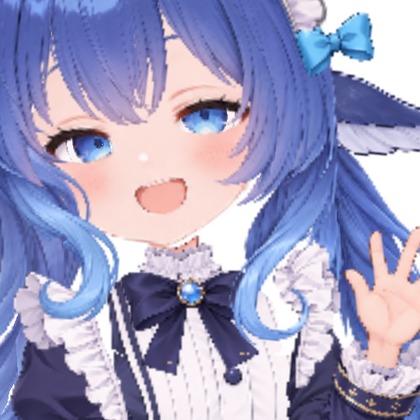}}
\@namedef{arxivfigure@figures/teaser2/blink-4.jpg}#1{\includegraphics[#1]{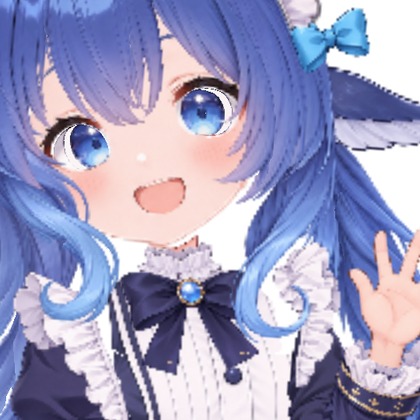}}
\@namedef{arxivfigure@figures/teaser2/gust-0.jpg}#1{\includegraphics[#1]{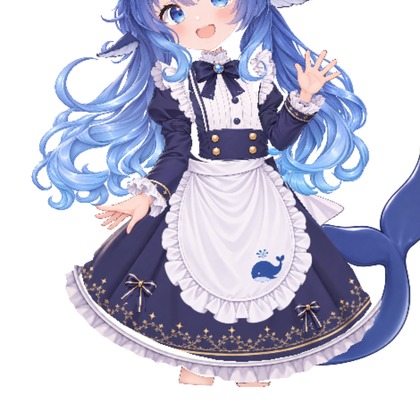}}
\@namedef{arxivfigure@figures/teaser2/gust-1.jpg}#1{\includegraphics[#1]{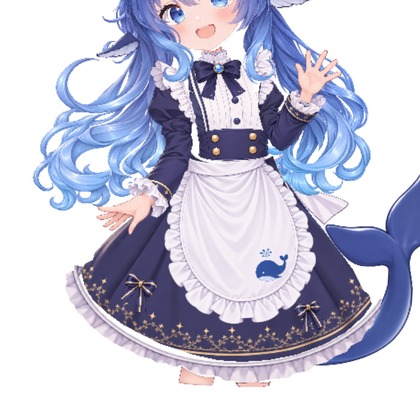}}
\@namedef{arxivfigure@figures/teaser2/gust-2.jpg}#1{\includegraphics[#1]{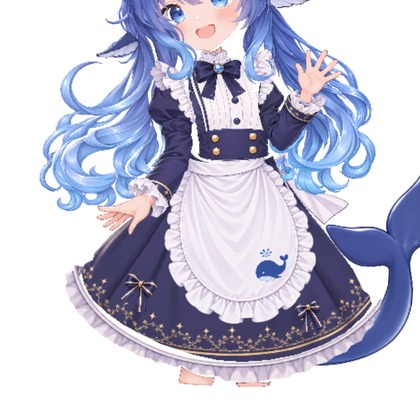}}
\@namedef{arxivfigure@figures/teaser2/gust-3.jpg}#1{\includegraphics[#1]{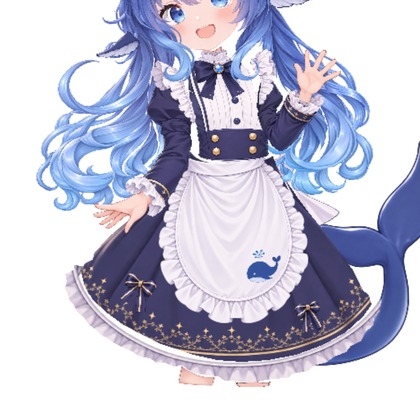}}
\@namedef{arxivfigure@figures/teaser2/gust-4.jpg}#1{\includegraphics[#1]{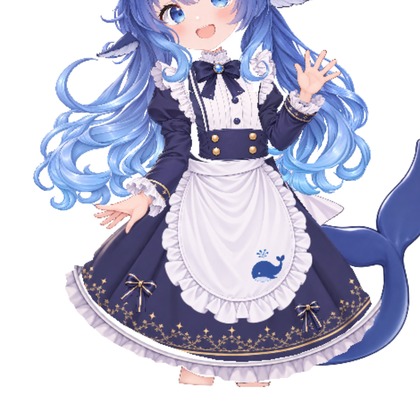}}
\@namedef{arxivfigure@figures/teaser2/ik-0.jpg}#1{\includegraphics[#1]{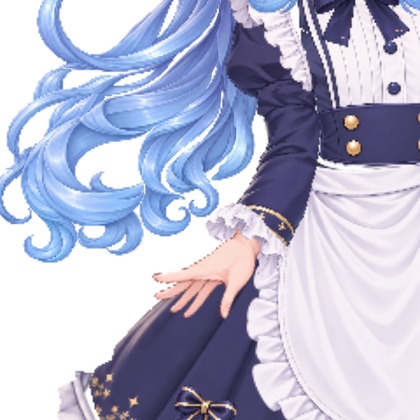}}
\@namedef{arxivfigure@figures/teaser2/ik-1.jpg}#1{\includegraphics[#1]{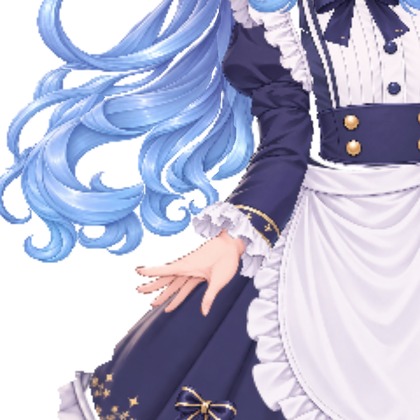}}
\@namedef{arxivfigure@figures/teaser2/ik-2.jpg}#1{\includegraphics[#1]{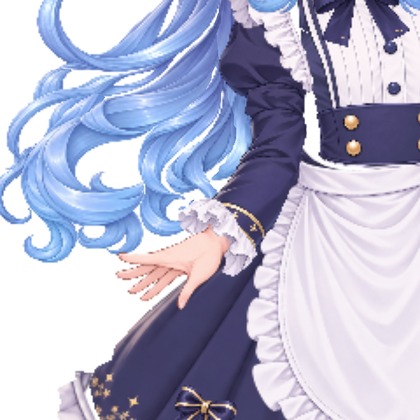}}
\@namedef{arxivfigure@figures/teaser2/ik-3.jpg}#1{\includegraphics[#1]{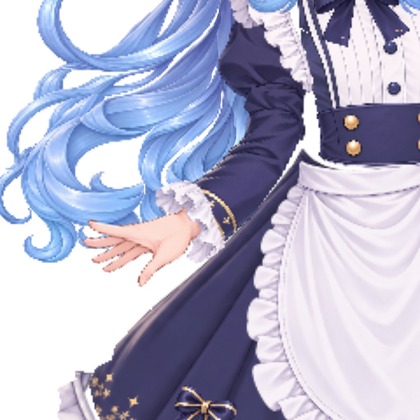}}
\@namedef{arxivfigure@figures/teaser2/ik-4.jpg}#1{\includegraphics[#1]{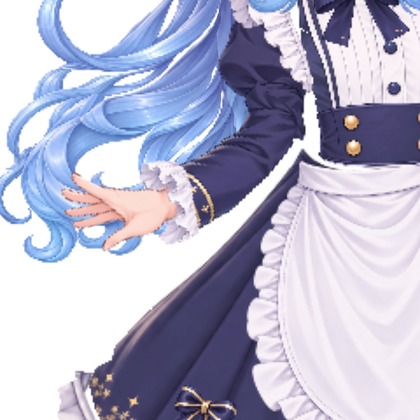}}
\@namedef{arxivfigure@figures/teaser2/parts.jpg}#1{\includegraphics[#1]{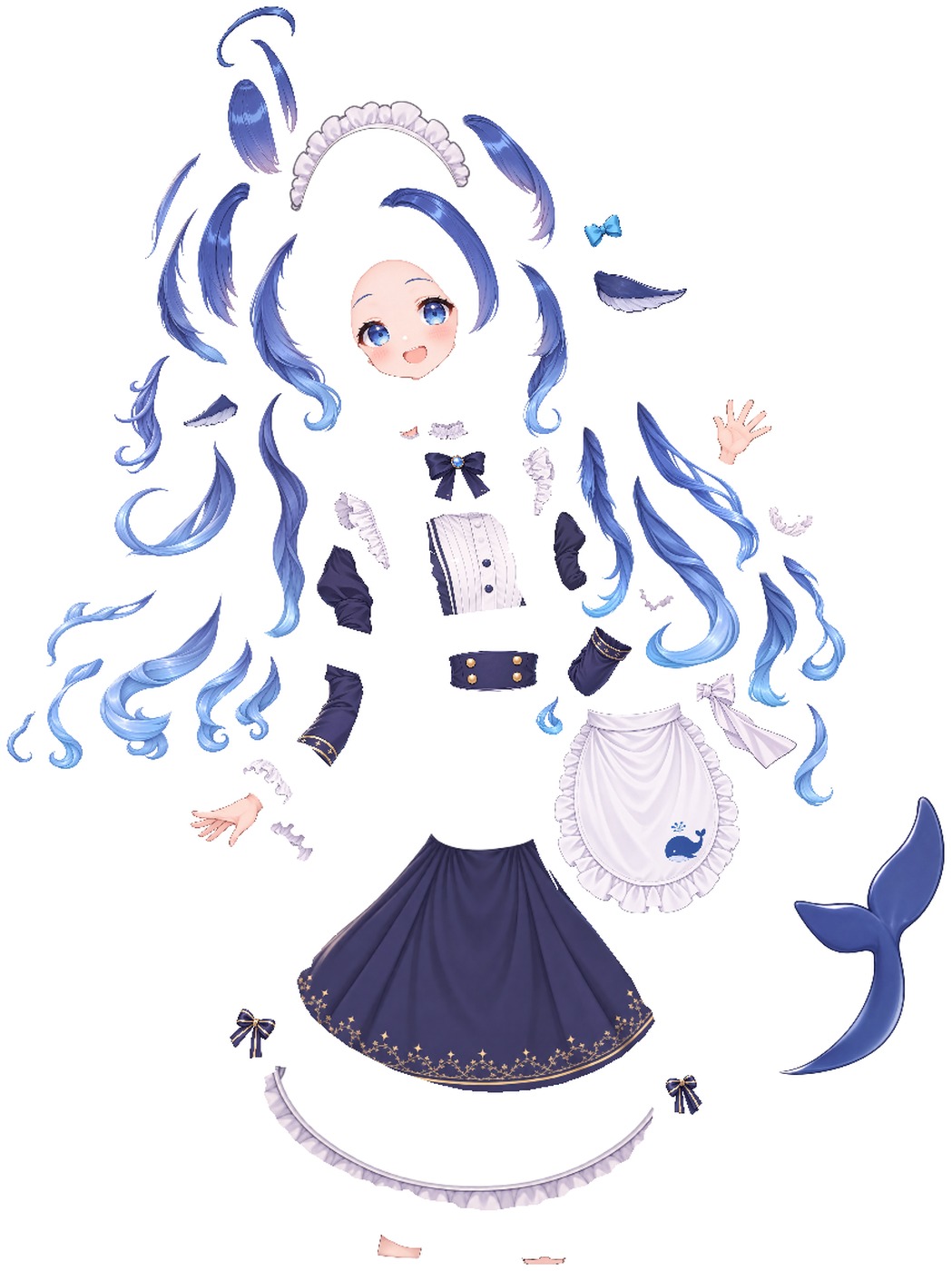}}
\@namedef{arxivfigure@figures/teaser2/shake-0.jpg}#1{\includegraphics[#1]{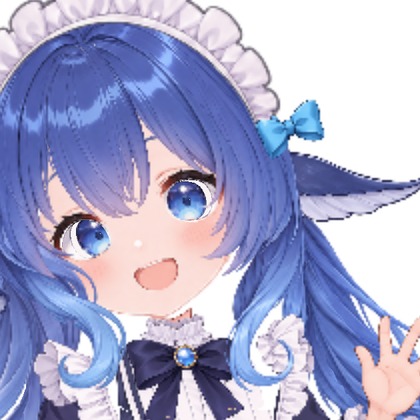}}
\@namedef{arxivfigure@figures/teaser2/shake-1.jpg}#1{\includegraphics[#1]{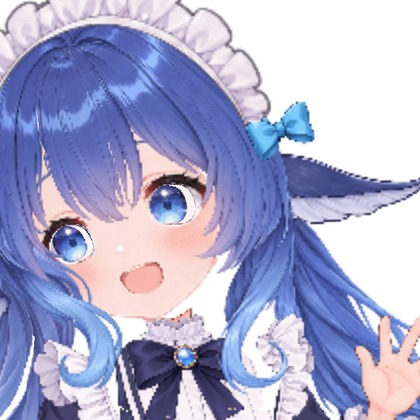}}
\@namedef{arxivfigure@figures/teaser2/shake-2.jpg}#1{\includegraphics[#1]{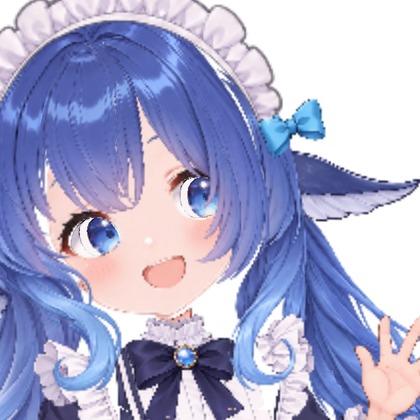}}
\@namedef{arxivfigure@figures/teaser2/shake-3.jpg}#1{\includegraphics[#1]{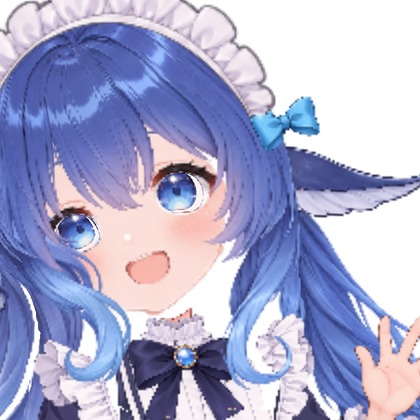}}
\@namedef{arxivfigure@figures/teaser2/shake-4.jpg}#1{\includegraphics[#1]{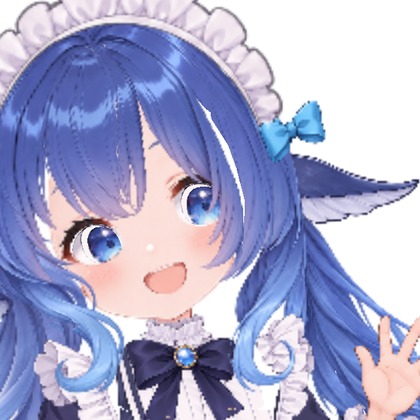}}
\@namedef{arxivfigure@figures/teaser2/video_000.jpg}#1{\includegraphics[#1]{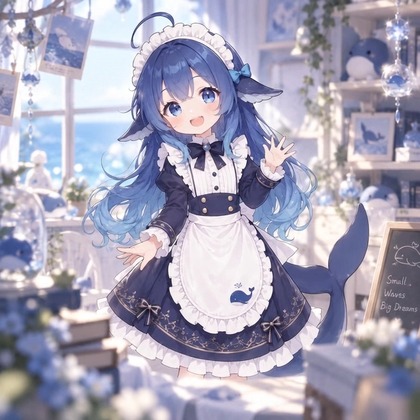}}
\@namedef{arxivfigure@figures/teaser2/video_024.jpg}#1{\includegraphics[#1]{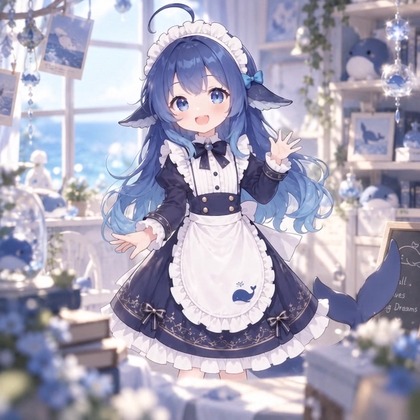}}
\@namedef{arxivfigure@figures/teaser2/video_047.jpg}#1{\includegraphics[#1]{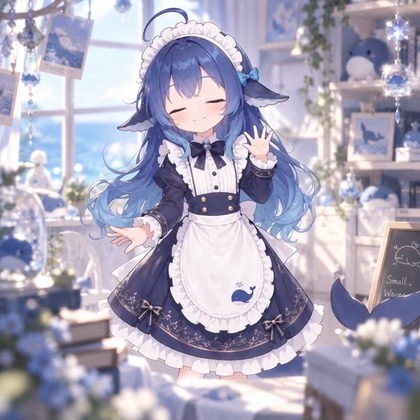}}
\@namedef{arxivfigure@figures/teaser2/video_072.jpg}#1{\includegraphics[#1]{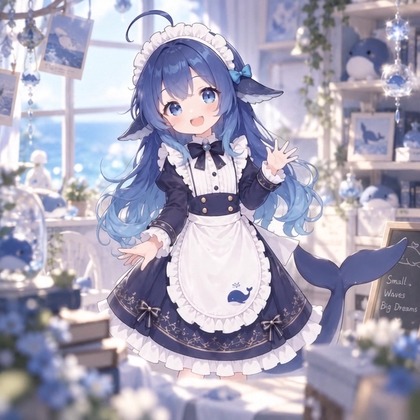}}
\makeatother

\begin{document}
\twocolumn[{\maketitle\newcommand{\tzi}[2]{\arxivfigure[#1]{\figpath/#2}}
\begin{minipage}{\textwidth}
\centering
\resizebox{\textwidth}{!}{%
\begin{tikzpicture}[x=1in,y=1in,
  im/.style={inner sep=0pt},
  hd/.style={font=\sffamily\bfseries\fontsize{7.5}{8}\selectfont,anchor=south west,inner sep=1pt},
  rowt/.style={font=\sffamily\bfseries\fontsize{6.5}{7}\selectfont,inner sep=0pt,text=partB!85!black},
  rows/.style={font=\sffamily\fontsize{5.2}{6}\selectfont,inner sep=0pt,text=black!60,text width=0.62in,align=left},
  kw/.style={font=\sffamily\bfseries\fontsize{5.2}{6}\selectfont,fill=partA,text=white,inner sep=1.4pt,rounded corners=1.5pt},
  pbox/.style={draw=partA,line width=0.7pt,rounded corners=1pt},
  pchip/.style={font=\sffamily\bfseries\fontsize{5.4}{6}\selectfont,fill=white,draw=partA,text=partA!80!black,line width=0.5pt,inner sep=1.3pt,rounded corners=1.5pt},
  plead/.style={partA,line width=0.5pt},
  flow/.style={line width=1.1pt,-{Stealth[length=5pt,width=5pt]}}]
\useasboundingbox (0,-0.02) rectangle (6.875,2.78);
\draw[black!35,line width=0.8pt] (0.02,2.62) -- (1.32,2.62);
\draw[partA,line width=0.8pt] (1.45,2.62) -- (3.50,2.62);
\draw[partB,line width=0.8pt] (3.62,2.62) -- (6.86,2.62);
\node[hd,text=black!60] at (0.02,2.64) {Input};
\node[hd,text=partA] at (1.45,2.64) {Asset Preparation: 57 layers};
\node[hd,text=partB] at (3.62,2.64) {Rendering \& Simulation: playback and real-time interaction};
\node[im,drop shadow={opacity=0.25,shadow xshift=1pt,shadow yshift=-1pt}] (in) at (0.66,1.98) {\tzi{width=1.06in}{illus_ds.jpg}};
\draw[flow,black!40] (0.66,1.42) -- (0.66,1.25) node[midway,right,font=\sffamily\fontsize{5.2}{6}\selectfont,text=black!60,xshift=1pt] {image-to-video model};
\newcommand{\vf}[4]{\begin{scope}\clip[rounded corners=2pt] (#1,#2) rectangle ++(0.52,0.52);\node[im,anchor=south west] at (#1,#2) {\tzi{width=0.52in}{teaser2/video_#3.jpg}};\end{scope}
  \draw[black!25,line width=0.4pt,rounded corners=2pt] (#1,#2) rectangle ++(0.52,0.52);\node[kw,anchor=south west] at ($(#1,#2)+(0.025,0.025)$) {#4};}
\vf{0.10}{0.60}{000}{sway}\vf{0.66}{0.60}{024}{wave}
\vf{0.10}{0.04}{047}{blink}\vf{0.66}{0.04}{072}{tail swing}
\node[font=\sffamily\fontsize{5.2}{6}\selectfont,text=black!60,anchor=north west,inner sep=0pt] at (0.10,1.215) {generated video};
\draw[flow,partA] (1.22,0.33) -- (1.50,0.33);
\node[im,anchor=south west] (pt) at (1.5,0.04) {\tzi{height=2.42in}{teaser2/parts.jpg}};
\draw[pbox] (2.156,1.722) rectangle (2.383,1.98);\node[pchip,anchor=south east] (c) at (2.008,2.121) {face};\draw[plead] (c.south east) -- (2.156,1.851);
\draw[pbox] (2.619,1.85) rectangle (2.819,1.959);\node[pchip,anchor=south west] (c) at (2.842,2.049) {fin ear};\draw[plead] (c.south west) -- (2.719,1.959);
\draw[pbox] (1.862,1.013) rectangle (1.991,1.26);\node[pchip,anchor=south] (c) at (1.89,1.335) {hair strand};\draw[plead] (c.south) -- (1.927,1.26);
\draw[pbox] (1.952,0.806) rectangle (2.106,1.03);\node[pchip,anchor=north] (c) at (1.79,0.645) {cuff: rear\,+\,near};\draw[plead] (c.north) -- (2.029,0.806);
\draw[pbox] (2.973,0.399) rectangle (3.312,0.958);\node[pchip,anchor=south] (c) at (3.132,1.105) {tail};\draw[plead] (c.south) -- (3.142,0.958);
\draw[flow,partB] (3.40,1.30) -- (3.60,1.30);
\newcommand{\tile}[4]{\begin{scope}\clip[rounded corners=2pt] (#1,#2) rectangle ++(0.47,0.47);
  \node[im,anchor=south west] at (#1,#2) {\tzi{width=0.47in}{teaser2/#3.jpg}};
  \begin{scope}[shift={(#1,#2)},x=0.47in,y=0.47in]#4\end{scope}\end{scope}
  \draw[black!22,line width=0.4pt,rounded corners=2pt] (#1,#2) rectangle ++(0.47,0.47);}
\newcommand{\tg}[1]{\node[font=\sffamily\fontsize{4.6}{5}\selectfont,fill=white,fill opacity=0.85,text opacity=1,inner sep=0.8pt,rounded corners=1pt,anchor=south west,text=black!70] at (0.03,0.03) {#1};}
\newcommand{\ptr}[2]{\draw[white,line width=1.8pt,-{Stealth[length=3.6pt]}] (#1) -- (#2);\draw[stmark,line width=0.8pt,-{Stealth[length=3pt]}] (#1) -- (#2);\fill[stmark] (#1) circle (0.03);}
\newcommand{\iktarget}[2]{\draw[stmark,line width=0.5pt,dash pattern=on 1.2pt off 1pt] (#1) -- (#2);\draw[white,line width=1.4pt] (#2) circle (0.045);\draw[stmark,line width=0.7pt] (#2) circle (0.045);}
\newcommand{\look}[2]{\draw[white,line width=1.8pt,-{Stealth[length=3.6pt]}] (0.85-0.07*#1,0.85-0.07*#2) -- ++(0.14*#1,0.14*#2);\draw[stmark,line width=0.8pt,-{Stealth[length=3pt]}] (0.85-0.07*#1,0.85-0.07*#2) -- ++(0.14*#1,0.14*#2);}
\definecolor{resc}{HTML}{F5A623}\newcommand{\res}[2]{\draw[black!55,line width=1.4pt,-{Stealth[length=2.8pt]}] (#1) -- (#2);\draw[resc,line width=0.75pt,-{Stealth[length=2.3pt]}] (#1) -- (#2);\fill[black!70] (#1) circle (0.013);}
\newcommand{\windarrow}[1]{\begin{scope}[shift={(0.5+0.32*#1,0.9)}]\foreach \yy in {0,-0.07}\draw[white,line width=1.6pt,-{Stealth[length=3pt]}] (-0.13*#1,\yy) -- (0.07*#1,\yy);\foreach \yy in {0,-0.07}\draw[stmark,line width=0.7pt,-{Stealth[length=2.6pt]}] (-0.13*#1,\yy) -- (0.07*#1,\yy);\end{scope}}
\newcommand{\lookc}{\draw[white,line width=1.6pt] (0.85,0.85) circle (0.035);\draw[stmark,line width=0.7pt] (0.85,0.85) circle (0.035);}
\node[rowt,anchor=north west] at (3.62,2.46) {Animation};
\node[rows,anchor=north west] at (3.62,2.33) {follows the video};
\tile{4.28}{2.03}{anim-0}{\tg{0\,s}}
\tile{4.78}{2.03}{anim-1}{\tg{0.75\,s}}
\tile{5.28}{2.03}{anim-2}{\tg{1.5\,s}}
\tile{5.78}{2.03}{anim-3}{\tg{2\,s}}
\tile{6.28}{2.03}{anim-4}{\tg{3\,s}}
\node[rowt,anchor=north west] at (3.62,1.935) {Gust};
\node[rows,anchor=north west] at (3.62,1.805) {hair, skirt and tail sway};
\tile{4.28}{1.505}{gust-0}{\tg{calm}}
\tile{4.78}{1.505}{gust-1}{\res{0.749,0.474}{0.801,0.505}\res{0.481,0.293}{0.542,0.282}\res{0.625,0.817}{0.728,0.834}\windarrow{1}\tg{gust}}
\tile{5.28}{1.505}{gust-2}{\res{0.749,0.474}{0.801,0.505}\res{0.481,0.293}{0.542,0.282}\res{0.625,0.817}{0.718,0.831}\res{0.308,0.878}{0.381,0.884}\res{0.369,0.749}{0.438,0.762}\res{0.095,0.567}{0.171,0.555}\res{0.155,0.515}{0.233,0.517}\res{0.245,0.779}{0.296,0.747}\res{0.263,0.624}{0.328,0.603}\res{0.286,0.561}{0.355,0.538}\res{0.352,0.574}{0.427,0.582}\res{0.704,0.677}{0.765,0.7}\res{0.852,0.701}{0.893,0.734}\res{0.844,0.59}{0.914,0.616}\res{0.669,0.571}{0.727,0.579}\res{0.73,0.582}{0.799,0.588}\res{0.786,0.542}{0.855,0.548}\res{0.791,0.632}{0.848,0.66}\res{0.383,0.875}{0.454,0.895}\res{0.43,0.828}{0.487,0.855}\res{0.606,0.957}{0.66,0.995}\res{0.353,0.955}{0.424,0.96}\res{0.564,0.96}{0.623,0.988}\res{0.408,1}{0.482,1.005}\windarrow{1}\tg{hold}}
\tile{5.78}{1.505}{gust-3}{\res{0.745,0.471}{0.689,0.445}\res{0.48,0.294}{0.42,0.308}\res{0.587,0.817}{0.485,0.836}\windarrow{-1}\tg{gust}}
\tile{6.28}{1.505}{gust-4}{\tg{calm}}
\node[rowt,anchor=north west] at (3.62,1.41) {Hand drag};
\node[rows,anchor=north west] at (3.62,1.28) {arm follows by IK};
\tile{4.28}{0.98}{ik-0}{\iktarget{0.52,0.335}{0.679,0.36}}
\tile{4.78}{0.98}{ik-1}{\iktarget{0.479,0.342}{0.429,0.11}}
\tile{5.28}{0.98}{ik-2}{\tg{rest}}
\tile{5.78}{0.98}{ik-3}{\iktarget{0.354,0.411}{0.304,0.36}}
\tile{6.28}{0.98}{ik-4}{\iktarget{0.292,0.487}{0.179,0.61}}
\node[rowt,anchor=north west] at (3.62,0.885) {Blink};
\node[rows,anchor=north west] at (3.62,0.755) {generated eyelids};
\tile{4.28}{0.455}{blink-0}{}
\tile{4.78}{0.455}{blink-1}{}
\tile{5.28}{0.455}{blink-2}{}
\tile{5.78}{0.455}{blink-3}{}
\tile{6.28}{0.455}{blink-4}{}
\node[rowt,anchor=north west] at (3.62,0.36) {Head shake};
\node[rows,anchor=north west] at (3.62,0.23) {bangs lag, gaze follows};
\tile{4.28}{-0.07}{shake-0}{\tg{rest}}
\tile{4.78}{-0.07}{shake-1}{\res{0.117,0.35}{0.183,0.377}\res{0.603,0.413}{0.688,0.482}\res{0.473,0.47}{0.586,0.523}\res{0.294,0.524}{0.426,0.567}\res{0.155,0.556}{0.26,0.56}\look{-1}{0}\tg{left}}
\tile{5.28}{-0.07}{shake-2}{\res{0.081,0.264}{0.003,0.257}\res{0.001,0.694}{-0.065,0.725}\res{0.146,0.236}{0.051,0.218}\res{0.115,0.476}{-0.05,0.422}\res{0.643,0.422}{0.517,0.309}\res{0.085,0.527}{-0.059,0.537}\res{0.533,0.486}{0.361,0.43}\res{0.362,0.542}{0.174,0.508}\res{0.215,0.573}{0.025,0.591}\look{1}{0}\tg{right}}
\tile{5.78}{-0.07}{shake-3}{\res{0.064,0.269}{0.146,0.286}\res{0.123,0.242}{0.263,0.291}\res{0.124,0.373}{0.283,0.45}\res{0.561,0.545}{0.638,0.606}\res{0.052,0.537}{0.227,0.549}\res{0.492,0.5}{0.641,0.579}\res{0.312,0.551}{0.488,0.624}\res{0.168,0.581}{0.354,0.596}\look{-1}{1}\tg{up left}}
\tile{6.28}{-0.07}{shake-4}{\res{0.084,0.252}{0.009,0.245}\res{0.004,0.68}{-0.099,0.733}\res{0.092,0.323}{-0.014,0.306}\res{0.119,0.458}{-0.029,0.409}\res{0.643,0.409}{0.557,0.369}\res{0.089,0.611}{-0.073,0.624}\res{0.489,0.584}{0.332,0.535}\res{0.345,0.594}{0.161,0.563}\res{0.219,0.554}{0.029,0.573}\look{1}{-1}\tg{down right}}
\end{tikzpicture}}
\captionsetup{hypcap=false}

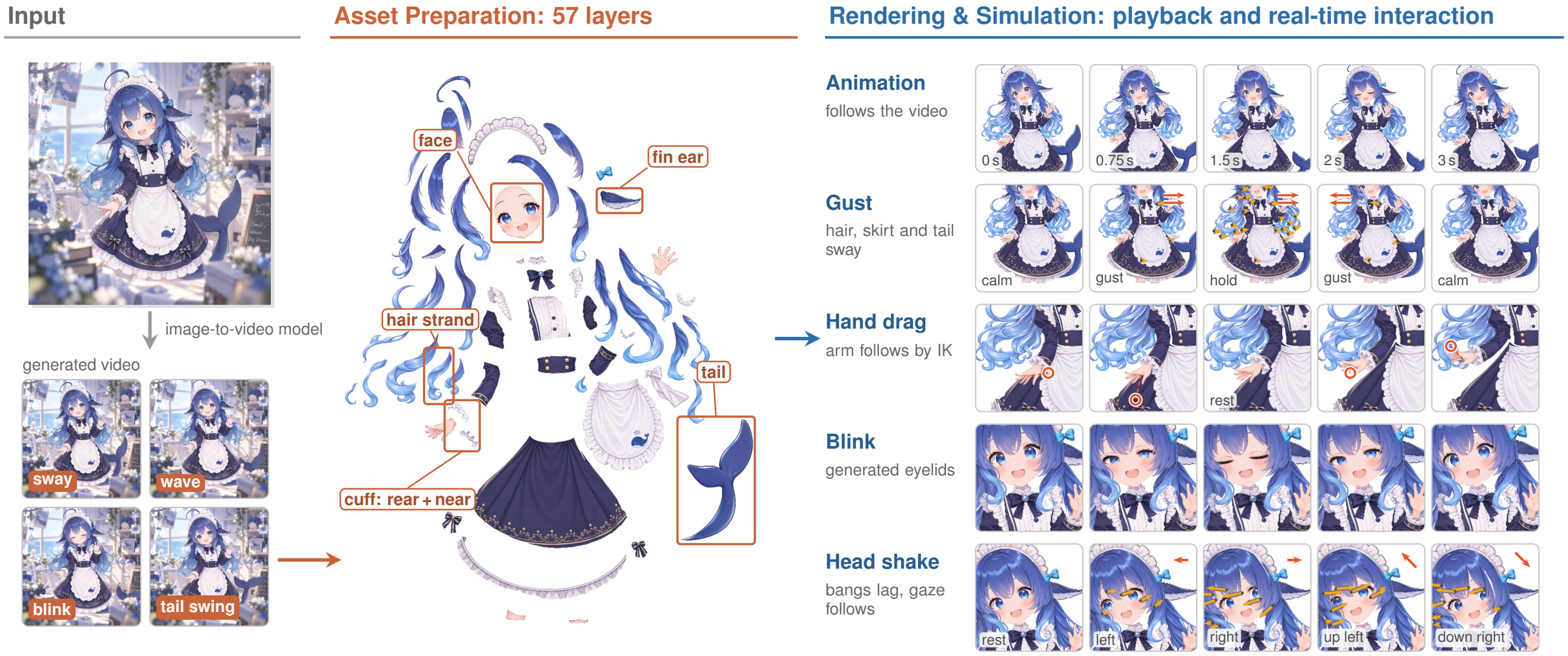
\captionof{figure}{\textbf{Waifu2D turns one illustration into an interactive 2D character.} An image-to-video model animates the illustration, and agents use that clip as a motion reference to build layered parts, a rig and physical parameters. A real-time runtime executes these assets, so the character follows the motion of the video and also responds to input the video never showed, such as wind, dragging and head turns that follow the cursor.}
\captionsetup{hypcap=true}
\label{fig:teaser}
\end{minipage}
}]

\begin{abstract}
In VTubing, visual novels and 2D games, illustrated characters are animated through hand-built rigs. An artist cuts the image into layers and keyframes how each deforms. Image-to-video models skip this labor but output fixed clips that cannot react to input. We present \name, an agentic system that turns one illustration into an executable, interactive 2D character by using a generated video as a motion reference. In \emph{Asset Preparation}, a harness has VLM and image-model agents build and repair layered textures, a rig and physical parameters until checks pass or a repeated failure reaches the limit, and \emph{Rendering \& Simulation} executes them in real time. The resulting characters follow the motion of the video and respond to interactions beyond it, including face capture. Unlike prior decomposition methods and an agent without our harness, Waifu2D keeps fine line art, completes hidden surfaces and moves naturally under interaction.
\end{abstract}

\begin{figure*}[t]
\centering
\newcommand{\ovi}[1]{\arxivfigure[width=0.74in]{\figpath/overview2/#1.jpg}}
\newcommand{\tg}[2]{\tikz[baseline=(t.base)]\node[fill=#1,text=white,font=\sffamily\bfseries\fontsize{4.3}{5}\selectfont,inner sep=1pt,rounded corners=0.8pt](t){#2};}
\resizebox{\textwidth}{!}{%
\begin{tikzpicture}[x=1in,y=1in,
  im/.style={inner sep=0pt},
  hd/.style={font=\sffamily\bfseries\fontsize{7.5}{8}\selectfont,anchor=south west,inner sep=1pt},
  hs/.style={font=\sffamily\fontsize{5.4}{6}\selectfont,anchor=south west,inner sep=1pt,text=black!55},
  ct/.style={font=\sffamily\bfseries\fontsize{5.6}{6.5}\selectfont,anchor=north,inner sep=0pt},
  cs/.style={font=\sffamily\fontsize{5}{6}\selectfont,anchor=north,inner sep=0pt,text=black!60},
  flow/.style={line width=0.9pt,-{Stealth[length=4pt,width=4pt]}},
  hn/.style={draw=partA!70,fill=white,rounded corners=2pt,inner sep=2pt,align=center,text width=0.62in,
    font=\sffamily\fontsize{5.2}{6}\selectfont},
  hl/.style={partA!85,line width=0.7pt,-{Stealth[length=3.2pt]}},
  chip/.style={draw=partB!70,text=partB!85!black,rounded corners=1.5pt,inner sep=1.3pt,font=\sffamily\fontsize{5}{6}\selectfont}]
\useasboundingbox (0,0.53) rectangle (6.875,3.06);
\newcommand{\card}[6]{\begin{scope}\clip[rounded corners=2.5pt] (#1,#2) rectangle ++(0.74,0.74);\node[im,anchor=south west] at (#1,#2) {\ovi{#3}};\end{scope}
  \draw[black!22,line width=0.4pt,rounded corners=2.5pt] (#1,#2) rectangle ++(0.74,0.74);
  \node[ct] at (#1+0.37,#2-0.05) {#4};\node[cs] at (#1+0.37,#2-0.15) {#5};
  \node[anchor=north,inner sep=0pt] at (#1+0.37,#2-0.245) {#6};}
\draw[partA,line width=0.8pt] (0.02,2.97) -- (6.86,2.97);
\node[hd,text=partA] (h1) at (0.02,2.99) {Asset Preparation};
\node[hs] at ($(h1.south east)+(0.05,0)$) {agents turn one illustration and its generated video into assets};
\begin{scope}[yshift=0.03in]
\card{0.04}{2.13}{video}{Motion reference}{video, reference $T$}{\tg{tagvid}{VIDEO}\,\tg{tagimg}{IMG}\,\tg{tagcode}{CODE}}
\card{0.89}{2.13}{parts}{Part layers}{inventory, completion}{\tg{tagllm}{VLM}\,\tg{tagimg}{IMG}\,\tg{tagcode}{CODE}}
\card{1.74}{2.13}{openings}{Garment openings}{rear and near cloth}{\tg{tagllm}{VLM}\,\tg{tagimg}{IMG}\,\tg{tagcode}{CODE}}
\card{2.59}{2.13}{rig}{Rig and keyframes}{bones, brushes, keys}{\tg{tagllm}{VLM}\,\tg{tagcode}{CODE}}
\card{3.44}{2.13}{physics}{Physical parameters}{cages, materials, joints}{\tg{tagllm}{VLM}\,\tg{tagcode}{CODE}}
\card{4.29}{2.13}{head}{Head and eye assets}{depth, hair, blinks}{\tg{tagllm}{VLM}\,\tg{tagimg}{IMG}\,\tg{tagcode}{CODE}}
\foreach \k in {0,...,4} \draw[flow,black!45] (0.04+0.85*\k+0.765,2.50) -- (0.04+0.85*\k+0.825,2.50);
\end{scope}
\begin{scope}[on background layer]
\fill[partA!6,rounded corners=4pt] (5.16,1.76) rectangle (6.86,2.92);
\end{scope}
\node[font=\sffamily\bfseries\fontsize{6}{7}\selectfont,text=partA,anchor=north west,inner sep=0pt] at (5.24,2.86) {Agentic harness};
\node[font=\sffamily\fontsize{5}{6}\selectfont,text=partA!80!black,anchor=north west,inner sep=0pt] at (5.24,2.76) {runs every module};
\tikzset{hb/.style={draw=partA!70,fill=white,rounded corners=2pt,text width=0.98in,align=center,minimum height=0.19in,inner sep=1pt,anchor=center,
  font=\sffamily\fontsize{5.4}{6}\selectfont}}
\node[hb] (ha) at (6.27,2.55) {\textbf{Agent} acts\enspace{\color{black!50}fresh context}};
\node[hb] (ht) at (6.27,2.24) {\textbf{Tools} run\enspace{\color{black!50}compile, render}};
\node[hb] (hc) at (6.27,1.93) {\textbf{Checks} verify\enspace{\color{black!50}tests, review}};
\draw[hl] (ha) -- (ht);\draw[hl] (ht) -- (hc);
\draw[hl,rounded corners=3pt] (hc.west) -- (5.60,1.93) -- (5.60,2.55) -- (ha.west);
\node[font=\sffamily\fontsize{4.8}{5.5}\selectfont,text=partA,rotate=90,anchor=south,inner sep=1.5pt] at (5.60,2.24) {fail: diagnostics};
\node[font=\sffamily\fontsize{4.8}{5.5}\selectfont,text=partA,anchor=north,inner sep=1pt] at (6.27,1.83) {pass: next module};
\begin{scope}[yshift=0.18in]
\draw[partB,line width=0.8pt] (0.02,1.47) -- (6.86,1.47);
\node[hd,text=partB] (h2) at (0.02,1.49) {Rendering \& Simulation};
\node[hs] at ($(h2.south east)+(0.05,0)$) {runtime code executes the assets and responds to input};
\end{scope}
\begin{scope}[yshift=0.20in]
\fill[partA!5,rounded corners=3pt] (0.04,0.54) rectangle (1.12,1.36);
\draw[partA!70,line width=0.6pt,rounded corners=3pt] (0.04,0.54) rectangle (1.12,1.36);
\node[font=\sffamily\bfseries\fontsize{6}{7}\selectfont,anchor=north west,inner sep=0pt,text=partA] at (0.10,1.29) {Assets};
\node[font=\fontsize{5}{6}\selectfont,anchor=north west,inner sep=0pt,align=left,text width=1in] at (0.10,1.15)
  {\textsf{\textbf{RGBA layers}}\\[-0.5pt]\textsf{\color{black!60}one PNG per part}\\[3pt]
   \texttt{scene.json}\\[-0.5pt]\textsf{\color{black!60}rig, keys, head, eyes}\\[3pt]
   \texttt{physics.json}\\[-0.5pt]\textsf{\color{black!60}cages, materials, joints}};
\card{1.32}{0.64}{skeletal}{Skeletal animation}{skinning, blending, IK}{}
\card{2.17}{0.64}{turn}{Head turn}{depth and 2D targets}{}
\card{3.02}{0.64}{eyes}{Blink and gaze}{foreground over eyeballs}{}
\card{3.87}{0.64}{residual}{Residual physics}{transport, XPBD, drag}{}
\draw[flow,black!45] (1.14,0.95) -- (1.30,0.95);
\draw[flow,black!45] (4.70,1.01) -- (4.94,1.01);
\begin{scope}\clip[rounded corners=2.5pt] (4.98,0.64) rectangle ++(0.74,0.74);\node[im,anchor=south west] at (4.98,0.64) {\ovi{out_ds}};\end{scope}
\draw[black!22,line width=0.4pt,rounded corners=2.5pt] (4.98,0.64) rectangle ++(0.74,0.74);
\begin{scope}\clip[rounded corners=2.5pt] (5.79,0.64) rectangle ++(0.74,0.74);\node[im,anchor=south west] at (5.79,0.64) {\ovi{out_wine}};\end{scope}
\draw[black!22,line width=0.4pt,rounded corners=2.5pt] (5.79,0.64) rectangle ++(0.74,0.74);
\node[ct] at (5.755,0.59) {Interactive character};
\node[anchor=north,inner sep=0pt] at (5.755,0.47) {\tikz[baseline]{\node[chip]{drag};}\,\tikz[baseline]{\node[chip]{IK};}\,\tikz[baseline]{\node[chip]{head and gaze};}\,\tikz[baseline]{\node[chip]{wind};}};
\end{scope}
\end{tikzpicture}}
\caption{\textbf{Overview.} Asset Preparation (top) turns one illustration and its generated video into assets through six modules. Tags name the producer of each module: a video model (VIDEO), an image model (IMG), VLM agents writing JSON (VLM) or fixed code (CODE). The agentic harness (top right) runs every module as a loop until its checks pass or a repeated failure reaches the limit. Rendering \& Simulation (bottom) is runtime code that executes the assets and responds to user input.}
\label{fig:overview}
\end{figure*}
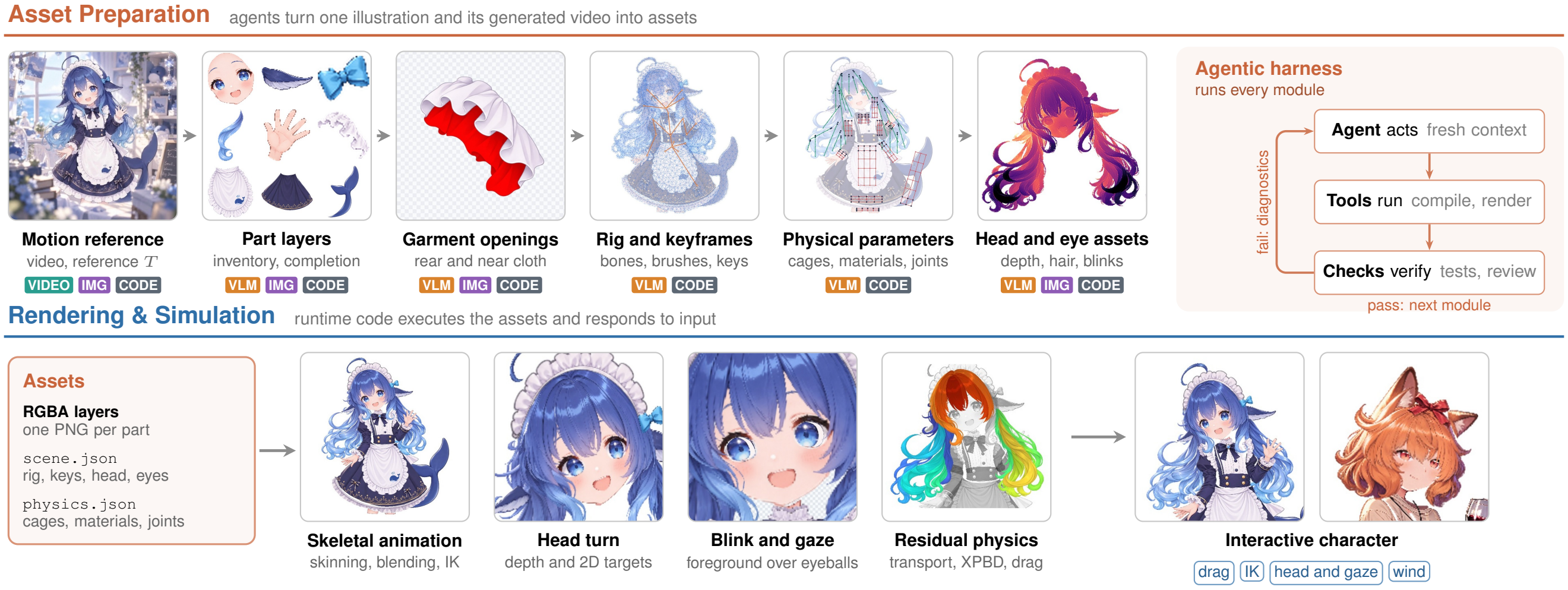

\section{Introduction}
\label{sec:intro}

Creators put anime illustrations into motion for VTubing, visual novels and 2D games and expect them to keep their original style and detail. The standard tool is Live2D~\cite{live2d}, in which an artist cuts the illustration into parts and specifies how each moves and deforms. This rigging is labor-intensive.

Image-to-video models such as Seedance~\cite{gao2025seedance,seedance25} synthesize realistic 2D animation, but each clip costs time and money and plays back as fixed frames. A real-time video model could drive a VTuber avatar from the performer's motion~\cite{yin2025causvid,huang2025selfforcing}. Its continuous inference is expensive, and stochastic sampling cannot guarantee the quality of every frame. Games need compact animation that artists can rework, which a layered rig provides and a rendered video does not.

Two recent systems automate steps of Live2D rigging. See-through~\cite{lin2026seethrough} decomposes an illustration into completed parts and infers their occlusion order over a closed set of up to 23 semantic categories. Bunraku~\cite{chen2026bunraku} builds an editable Live2D model by predicting mesh vertices at the extreme keyforms of each parameter, which the runtime blends linearly.

Production animation still poses six challenges. (1)~\emph{Open vocabulary:} elements outside predefined categories, such as tails, go missing (\cref{fig:layers}). (2)~\emph{Layer order:} an occlusion error puts a layer in front of what should cover it (\cref{fig:layers}). (3)~\emph{Duplication:} the same content appears in two layers and doubles when they move apart (\cref{fig:nh-parts}). (4)~\emph{Hallucination:} content absent from the drawing appears, such as a frontal body for a character turned to the side or newly drawn eyes (\cref{fig:nh-parts,fig:nh-drag}). (5)~\emph{Sharpness:} reconstruction-based decomposition blurs fine line art (\cref{tab:nr}). (6)~\emph{Nonlinear motion:} real movement follows curves, so linear blending between sparse keyforms looks unnatural (\cref{sec:supp-trajectory}).

Recent work explains observations as executable code for world models, articulated objects and physical twins (\cref{sec:related}). Waifu2D applies this idea to 2D characters as a \emph{video-to-simulator}. It uses a generated video as a motion reference to build layered textures, a rig, keyframes and physical parameters that an engine executes. Its goal is natural animation rather than a reconstruction of the video. The result follows the motion of the clip and simulates new events, such as a cursor pulling a strand of hair.

Current vision-language models (VLMs) cannot author usable animation in one pass, but a harness and auxiliary models close this gap. Waifu2D addresses the challenges in two parts (\cref{fig:overview}). In \emph{Asset Preparation}, (i)~VLM agents and diffusion models decide layering and order in a loop validated against the generated video, solving (1)--(4), and (ii)~multi-image conditioned diffusion generates each layer instead of matting or reconstruction, keeping it sharp~(5). (iii)~For nonlinear motion~(6), VLM agents write keyframes that follow the video, and smooth curves interpolate between them. \emph{Rendering \& Simulation} adds head turn, blink and gaze, and residual physics.  Our contributions are:
\begin{itemize}[leftmargin=*,itemsep=1pt,topsep=2pt]
\item An agentic harness that runs every module as an act, execute, verify and feedback loop over VLMs, image models and graphics tools (\cref{sec:harness}).
\item Video-guided Asset Preparation that turns one illustration and its motion reference into part layers, garment openings, a rig with keyframes, physical parameters, and head and eye assets (\cref{sec:assets}).
\item Interactive Rendering \& Simulation that executes these assets with skeletal animation, head turn, blink and gaze, and residual physics (\cref{sec:runtime}).
\item Interactive applications in which a cursor or face capture drives the character (\cref{fig:teaser,fig:supp-face}).

\end{itemize}

\section{Related Work}
\label{sec:related}

\paragraph{Traditional rigging workflows.}
In Live2D~\cite{live2d} and Spine~\cite{spine}, an artist cuts an illustration into layers, binds meshes to bones or deformers, and keyframes parameters such as head angle, which the runtime interpolates. 2.5D cartoon models~\cite{rivers2010cartoon} rotate a character by interpolating artist-drawn views placed in 3D, without building a mesh. These workflows offer precise control and real-time playback but require manual cutting, meshing and keyframing. Waifu2D builds the same layered rig automatically.

\paragraph{Neural decomposition and animation.}
Learning-based methods automate individual steps of this workflow.  See-through~\cite{lin2026seethrough} splits an anime illustration into completed semantic layers with drawing order and pseudo-depth, and Bunraku~\cite{chen2026bunraku} adds per-layer meshes and predicts vertex displacements at Live2D keyforms. Deformable Sprites~\cite{ye2022sprites} decomposes a video into a few layers, each a single texture with a per-frame deformation and mask. Animated Drawings~\cite{smith2023animated} retargets motion capture onto children's drawings, and DrawingSpinUp~\cite{zhou2024drawingspinup} lifts a character illustration to 3D for animation. Video models synthesize motion directly, from image-to-video models~\cite{gao2025seedance,wan2025} and cartoon interpolation~\cite{xing2024tooncrafter} to real-time portrait and streaming generation~\cite{guo2024liveportrait,kodaira2023streamdiffusion,yin2025causvid,huang2025selfforcing}. Compared with these methods, Waifu2D keeps the elements an illustration contains, each as a sharp layer at its drawn position. Its keyframes follow the curved trajectories of one generated video, and the resulting rig stays editable and runs interactively in real time.

\paragraph{From observations to executable models.}
Beyond animation, recent work converts observations into executable programs. Code world models express environment dynamics~\cite{dainese2024cwm,tang2024worldcoder,lehrach2026cwm}, Real2Code~\cite{mandi2025real2code} and Articulate-Anything~\cite{le2025articulate} rebuild articulated objects as simulator code, and Video2Game~\cite{xia2024video2game}, PhysTwin~\cite{jiang2025phystwin}, PhysDreamer~\cite{zhang2024physdreamer} and AKD~\cite{li2025akd} recover game scenes, deformable twins, materials and articulated motion from videos. Genie~\cite{bruce2024genie} instead learns an interactive world as a network. Similarly, Waifu2D converts a video into code that executes as an interactive character.

\paragraph{Agentic harnesses and iterative refinement.}
Writing such programs relies on agents that act through tools and revise their own output~\cite{yao2023react,shinn2023reflexion,madaan2023selfrefine,wang2024voyager}, and the agent--tool interface largely determines their performance~\cite{yang2024sweagent}. SceneCraft~\cite{hu2024scenecraft} and 3D-GPT~\cite{sun2023gpt3d} write code that builds 3D scenes. Waifu2D applies these designs to animation production.

\section{Method}
\label{sec:overview}

Waifu2D turns an illustrated character into an executable program in two parts (\cref{fig:overview}). \emph{Asset Preparation} (\cref{sec:assets}) builds RGBA layers and two JSON files in six modules. \emph{Rendering \& Simulation} (\cref{sec:runtime}) is fixed runtime code that executes them. The agentic harness (\cref{sec:harness}) runs every Asset Preparation module.

\subsection{Agentic harness}
\label{sec:harness}
Every module runs the same loop (\cref{fig:overview}, top right). \emph{Act:} an \emph{author}, a VLM agent started without history, receives inputs  and returns JSON that conforms to a schema. For pixel work, an image model paints from a prompt. \emph{Execute:} tools preflight the data, then compile, register and render it. \emph{Verify:} numeric checks inspect the original RGBA and geometry, and a \emph{reviewer} limited to the module's error categories compares renders with the reference or the video. \emph{Feedback:} on failure, a new author receives the error report, the previous output and labelled images, and repairs the result. The next module starts when the current one passes or a repeated failure reaches the limit (\cref{sec:supp-harness}).

\subsection{Part 1: \partA}
\label{sec:assets}

\subsubsection{Motion reference}
\label{sec:motion}
A 2D rig can reproduce only planar, layered motion, and an idle animation must loop. An image-to-video model generates a clip that starts and ends on the same illustration, prompted for Live2D-style motion. An image model redraws frame~0 on a transparent background as reference $T$. To align $T$ with frame~0, RANSAC~\cite{fischler1981ransac} fits a similarity transform to SIFT matches~\cite{lowe2004sift} between the two images. All later coordinates are pixels on the canvas of $T$. \loopnote{code checks the true alpha of $T$, and a reviewer compares $T$ with frame~0 for identity, framing, and duplicated or missing elements.}

\subsubsection{Part layers}
\label{sec:parts}
Parts must cover everything the illustration contains, including surfaces behind occluders. A VLM writes the inventory, and an image model completes each entry.

\paragraph{Part inventory.} One author writes the whole inventory (\cref{tab:inventory}): the bones and, for each semantic part, a material category, a motion owner, a draw order and three polygon sets on $T$. Visible polygons enclose the pixels the part shows ($R_{\text{visible}}$), completion polygons the hidden surface to generate ($R_{\text{completion}}$), and forbidden polygons the foreign artwork to exclude ($R_{\text{forbidden}}$). For a hand holding a cup, $R_{\text{visible}}$ is the exposed skin, $R_{\text{completion}}$ the fingers behind the cup and $R_{\text{forbidden}}$ the cup. Where two parts' visible regions intersect, the higher draw order owns the pixels. \loopnote{code rejects an inventory whose masks conflict or whose visible region holds no opaque source pixel, and a new author rewrites it.}

\begin{figure}[t]
\centering
\newcommand{\cimg}[1]{\arxivfigure[height=0.153\linewidth]{\figpath/#1}}
\newcommand{\clab}[2]{\shortstack{\tiny #1\\\tiny #2}}
\setlength{\tabcolsep}{0.5pt}
\renewcommand{\arraystretch}{0.5}
\begin{tikzpicture}[grp/.style={rounded corners=2pt,inner sep=1.5pt},
  gh/.style={font=\sffamily\bfseries\fontsize{5}{5.5}\selectfont,anchor=south west,inner sep=0.5pt}]
\node[grp,fill=partB!7,draw=partB!45] (in) {\begin{tabular}{cccc}
\cimg{comp_in1.jpg} & \cimg{comp_in2.jpg} & \cimg{comp_in3.jpg} & \cimg{comp_in4.jpg}\\[1pt]
\clab{(1) reference}{$T$} & \clab{(2) local}{crop} & \clab{(3) visible}{fragment} & \clab{(4) blue}{region}
\end{tabular}};
\node[grp,fill=partA!8,draw=partA!50,anchor=north west] (out) at ($(in.north east)+(2pt,0)$) {\begin{tabular}{cc}
\cimg{comp_regions.jpg} & \cimg{comp_raw.jpg}\\[1pt]
\clab{\strut}{regions} & \clab{model}{output}
\end{tabular}};
\node[gh,text=partB!85!black] at ($(in.north west)+(1pt,0.3pt)$) {Inputs to the image model};
\node[gh,text=partA!85!black] at ($(out.north west)+(1pt,0.3pt)$) {Regions and output};
\end{tikzpicture}
\caption{\textbf{Part completion} of a stool partly hidden by legs and shoes. Regions: blue $R_{\text{visible}}$, orange $R_{\text{completion}}$, red $R_{\text{forbidden}}$, hatched overlap. Given inputs (1)--(4), the image model returns the complete stool, which code places back on the canvas.}
\label{fig:completion}
\end{figure}
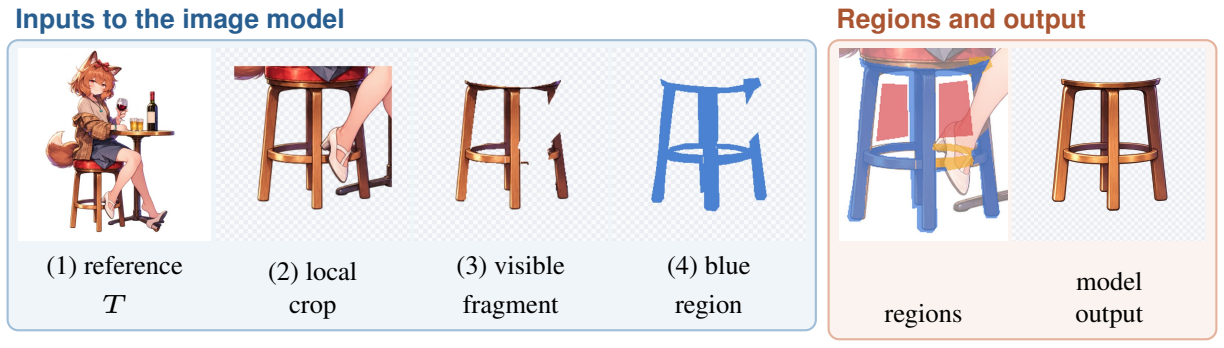

\paragraph{Part completion and placement.} Each part is generated from four inputs (\cref{fig:completion}): the full reference $T$, a zoomed crop of $T$, the visible fragment in its original colors, and the target region $(R_{\text{visible}}\cup R_{\text{completion}})\setminus R_{\text{forbidden}}$ in blue on a transparent background. The prompt names every other semantic part as an exclusion. Inverting the crop transform returns the output to the canvas. To refine its placement, RANSAC fits a similarity transform  to EfficientLoFTR~\cite{wang2024eloftr} matches between the returned image and the part's visible pixels in $T$. \loopnote{a reviewer inspects each part alone and in context, and a rejected part is regenerated with the reason and a board showing the previous attempt in place.}

\subsubsection{Garment openings}
\label{sec:openings}
\begin{figure}[t]
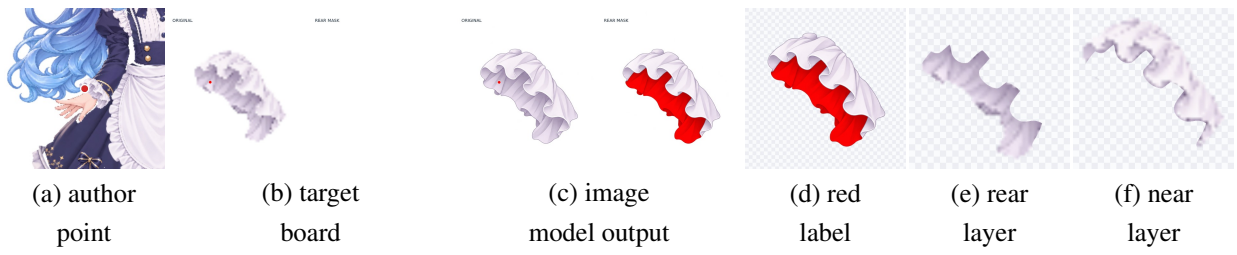

\centering
\newcommand{\oimg}[1]{\arxivfigure[height=0.127\linewidth]{\figpath/#1}}
\newcommand{\olab}[2]{\shortstack{\tiny #1\\\tiny #2}}
\setlength{\tabcolsep}{0.4pt}
\renewcommand{\arraystretch}{0.5}
\begin{tabular}{cccccc}
\oimg{open_annot.jpg} & \oimg{open_board2.jpg} & \oimg{open_raw.jpg} & \oimg{open_label.jpg} & \oimg{open_back.jpg} & \oimg{open_front.jpg}\\[1pt]
\olab{(a) author}{point} & \olab{(b) target}{board} & \olab{(c) image}{model output} & \olab{(d) red}{label} & \olab{(e) rear}{layer} & \olab{(f) near}{layer}
\end{tabular}
\caption{\textbf{Opening split} of a wrist frill. (a)~An author marks a point on the visible rear cloth in a render of the assembled parts. (b)~The target board shows the garment with this point and an empty rear-mask column, laid out like two paired examples. (c)~The image model paints the rear cloth pure red in that column. (d)~Code aligns the output with the original garment and thresholds the red into a label. (e,\,f)~Code cuts the original pixels along the label into the rear and near layers, which are disjoint and together equal the garment.}
\label{fig:opening}
\end{figure}

Animation can shift a hand relative to its sleeve. Occlusion then stays correct only with three layers, from back to front the sleeve's rear cloth, the hand and the sleeve's near cloth. The inventory (\cref{tab:inventory}) therefore marks such a garment and orders its rear layer below the parts that pass through it and its near layer above them. To split the garment, points from an author guide an image model to paint the rear cloth red, and code cuts the original pixels along that label (\cref{fig:opening}). \loopnote{both layers must be non-empty and pass a review of the split.}

\subsubsection{Rig and keyframes}
\label{sec:anim}
Motion must follow the video yet remain editable. The author therefore writes sparse, semantic controls (bones and brushes at keyframes), while code computes meshes, skin weights and curves. The author sees the assembled character, a grid of the video frames to follow and labeled part crops with their bounds, draw order and material. It outputs the skeleton (pivots, parents, joint blend radii), part owners, and local angles and translations at every keyframe, with zero first and last keyframes so the loop closes (fields in \cref{tab:anim}). Elliptical brushes add secondary motion. A brush with center $c_{\text{brush}}$, radii $r_{\text{brush}}$ and fixed hardness $h_{\text{hard}}$ weights a rest point $p$ by
\begin{equation}
w_{\text{brush}}(p)=1-S\!\left(\clip\!\Big(\tfrac{d_{\text{norm}}-h_{\text{hard}}}{1-h_{\text{hard}}},0,1\Big)\right),
\label{eq:brush}
\end{equation}
where $d_{\text{norm}}=\lVert (p-c_{\text{brush}})\oslash r_{\text{brush}}\rVert$ is the distance from the center in units of the radii ($\oslash$ divides element-wise),  and $S(t)=3t^2-2t^3$ is the smoothstep. Pins keep connections between layers intact, such as a hair root, by multiplying $w_{\text{brush}}$ by $(1-w_{\text{pin}})$, where $w_{\text{pin}}$ is \cref{eq:brush} for the pin's ellipse with a larger hardness (\cref{fig:supp-brush}).  \loopnote{code compiles the rig and renders every keyframe. A reviewer compares them with the matching video frames for trajectory direction and timing, mesh folds, broken attachments and occlusion. Geometry checks verify the rest pose and loop closure.}

\paragraph{Optional keyframe refinement.}
The authored rig places every part on frame~0 of the video and fixes which bones and brushes move. Matching the video then reduces to a small numerical problem over the keyframes, which an optional post-processing step solves. Optical flow~\cite{kroeger2016dis} tracks points on the character through the video, and each point is bound to the rest triangle that shows it at frame~0. At every keyframe, robust least squares adjusts the bone offsets and angles and the brush offsets so that the rendered points follow their tracks, starting from and staying close to the authored values (\cref{fig:supp-refine}). Meshes, weights, head turns and eye motion stay unchanged.

\subsubsection{Physical parameters}
\label{sec:physparams}
Material decides how hair and cloth respond, and an agent can judge it from the image. Stability is a numeric property that code can verify. A physics author sets the mass, damping, drag, stiffness, constraint compliances and offset limits of each material, a cage (a strand for hair and tails, a cloth grid for skirts) with pins for each soft part, and the inertia, limits, stiffness and damping of each joint for pose and reaction (\cref{tab:phys}). \loopnote{preflight checks value ranges, the motor stability bound $k_{\text{pose}}\Delta t^2+2c_{\text{pose}}\Delta t<4$, and, with the runtime binder, that every cage node lies on the mesh. A checker then plays the character and verifies idle exactness, pins, joint ranges, and that every handle can be dragged and settles.}

\subsubsection{Head and eye assets}
\label{sec:headassets}
We observe that a drawn head turning left, right, up or down moves its features nonlinearly, mostly because of the uneven relief of the face. We model this nonlinearity with per-layer depth. The runtime blends this depth with 2D targets (\cref{sec:head}). Before this module, coarse hair layers are refined into strands, which pass through the same completion and placement as other parts. Each strand gets its own mesh, depth, draw order and physics cage pinned at the root, so physics drives the tips during a head turn and each strand passes in front of or behind the face.  

\paragraph{Per-layer depth.} Marigold~V2~\cite{pavlovic2026marigoldv2} predicts relative depth $D_{\text{layer}}$ for each head layer and $D_{\text{composite}}$ for their composite. Each layer's depth is aligned to the composite where the layer is visible and converted to vertex depth in canvas pixels (\cref{sec:supp-depth}). The head author sets the relief span and face depth of this conversion and the turn offsets (\cref{tab:head}). \loopnote{a checker renders the turned head and requires a calibratable visible region for every layer.}

\begin{figure}[t]
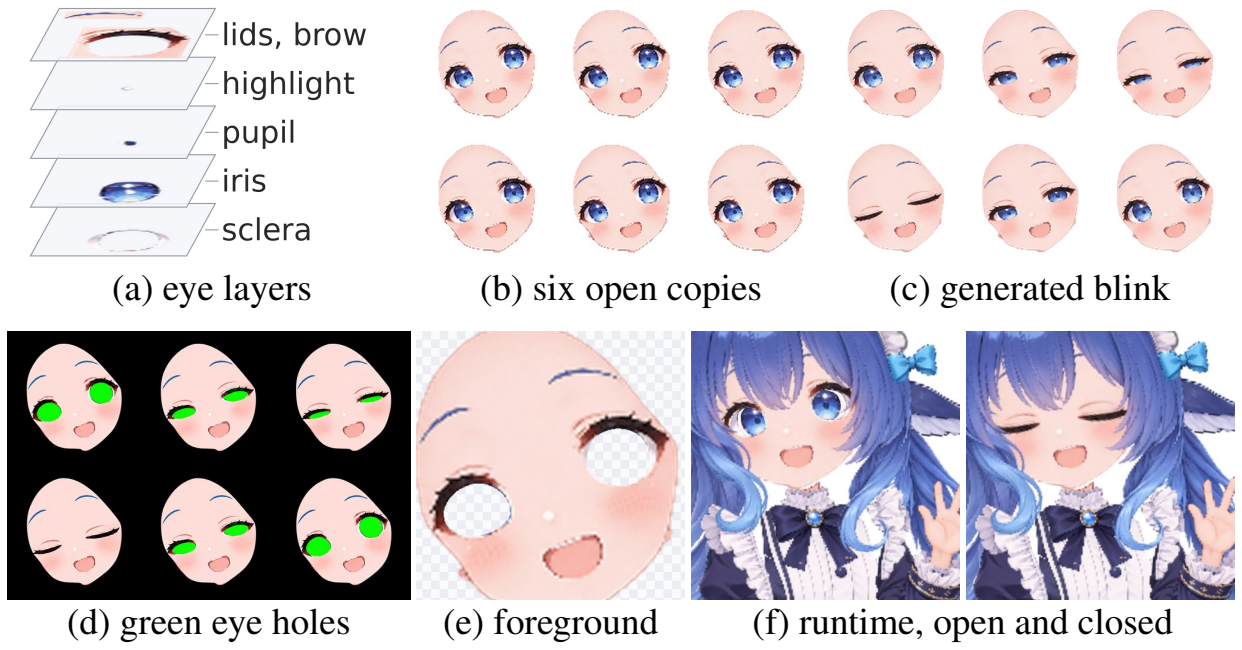

\centering
\newcommand{\eimg}[1]{\arxivfigure[height=0.213\linewidth]{\figpath/#1}}
\setlength{\tabcolsep}{0.6pt}
\renewcommand{\arraystretch}{0.5}
\begin{tabular}{ccc}
\eimg{eye_exploded.jpg} & \eimg{eye_template.jpg} & \eimg{eye_generated.jpg}\\
\scriptsize (a) eye layers & \scriptsize (b) six open copies & \scriptsize (c) generated blink
\end{tabular}\\[3pt]
\begin{tabular}{cccc}
\eimg{eye_label.jpg} & \eimg{eye_holes.jpg} & \eimg{teaser2/blink-0.jpg} & \eimg{teaser2/blink-2.jpg}\\
\scriptsize (d) green eye holes & \scriptsize (e) foreground & \multicolumn{2}{c}{\scriptsize (f) runtime, open and closed}
\end{tabular}
\caption{\textbf{Eyes.} (a)~An eye author outlines each eye, and code cuts the original pixels into layers below the lids that follow the gaze. (b)~Six open copies of the face fill one sheet. (c)~The image model redraws them as a blink. (d)~An editing model paints the eye holes green. (e)~Code clears the green and registers each frame to the face. (f)~At runtime the foreground covers the eyeballs.}
\label{fig:eyes}
\end{figure}

\paragraph{Eye assets.} Gaze moves the eyeballs inside the lids, and a blink covers them with closed lids the illustration never shows. We therefore split each eye into eyeball layers below and a blink foreground above. An eye author outlines each eye so that code cuts the original pixels into eyeball layers, and an image model redraws copies of the face as the foreground (\cref{fig:eyes}). The author writes eye closure as keyframes that time the foreground frames. \loopnote{checks read each frame's true alpha and confirm in the runtime that open eyes show the eyeballs and closed lids hide them.}

\subsection{Part 2: \partB}
\label{sec:runtime}
 At a fixed time step $\Delta t$, each frame applies the four steps below in turn.

\subsubsection{Skeletal animation}
\label{sec:skeleton}
\emph{Interpolation.}  Monotone cubic interpolation~\cite{fritsch1980monotone} produces smooth motion between keyframes without overshoot. \emph{Mesh and skinning.} Bones move each part through a mesh that follows the drawn lines and bends smoothly at joints. The contour and interior Canny~\cite{canny1986edge} lines of each texture supply edges for a constrained triangulation, and front and back layers share one mesh. Linear blend skinning moves each vertex with its bone relative to the rest pose. To keep the mesh connected across a joint, a vertex at distance $d_{\text{pivot}}$ from its bone's pivot follows that bone with weight $w_{\text{bone}}=S(\clip(d_{\text{pivot}}/r_{\text{blend}},0,1))$ and its parent with $1-w_{\text{bone}}$, where $r_{\text{blend}}$ is the joint's blend radius (\cref{fig:supp-blend}). A vertex $i$ moves from its rest position $p_i^{\text{rest}}$ by the keyframed offsets $\mathbf o_{\text{brush}}$ of its brushes, weighted as in \cref{eq:brush}, and its bones then move it,
\begin{align}
\hat p_i&=p_i^{\text{rest}}+\textstyle\sum_{\text{brushes}}w_{\text{brush}}(1-w_{\text{pin}})\,\mathbf o_{\text{brush}},\label{eq:brushoff}\\
p_i&=\textstyle\sum_b w_{ib}\,S_b\,\hat p_i,\label{eq:skin}
\end{align}
where $w_{ib}$ is the skin weight of bone $b$ ($w_{\text{bone}}$ or $1-w_{\text{bone}}$), and $S_b=W_b\,(W_b^{\text{rest}})^{-1}$ maps the rest pose of bone $b$ to its current pose through its world transforms $W_b^{\text{rest}}$ and $W_b$. The joint angles $\boldsymbol\theta$ and the root offset $\mathbf o_{\text{root}}$, a 2D translation of the root bone, determine every $W_b$. \emph{Blending user poses.}  A damped motor turns a dragged joint toward its edited angle, and inverse kinematics (IK) feeds the chain angles it solves to the same motor. The final local angle $\theta_{\text{local}}$ of a joint adds this user offset and the physics reaction $\theta_{\text{react}}$ to the animated angle and stays within the animation's range (\cref{sec:supp-motor}).

\subsubsection{Head turn}
\label{sec:head}
Depth alone makes a turn look mechanical, and 2D targets alone keep the face flat like a sheet of paper. We therefore compute two positions for every vertex and blend them. The 3D position $p_{\text{3D}}$ rotates the vertex $p=(x,y)$ and its depth $z$ about the pivot $p_{\text{pivot}}$, first by the rotation $R_{\text{yaw}}$ through the yaw angle $\theta_{\text{yaw}}$ and then by the rotation $R_{\text{pitch}}$ through the pitch angle $\theta_{\text{pitch}}$, and drops the depth. The 2D position $p_{\text{2D}}$ moves the vertex by offsets from the author. For each axis, the author decides where points of the face move at the reference angles $-\theta_{\text{ref}}$ and $+\theta_{\text{ref}}$, which gives every vertex the offsets $\Delta_-$ and $\Delta_+$ (\cref{sec:supp-turn}). A parabola through $\Delta_-$, $0$ and $\Delta_+$ then gives the offset $\Delta(\theta)$ at any angle $\theta$, written $\Delta_{\text{yaw}}$ and $\Delta_{\text{pitch}}$ for the two axes. It uses the angle in units of the reference angle, $u=\theta/\theta_{\text{ref}}$. The final position $p_{\text{turn}}$ takes the fraction $w_{\text{2D}}$ of the 2D position,
\begin{align}
p_{\text{3D}}&=\big[p_{\text{pivot}}+R_{\text{pitch}}R_{\text{yaw}}\big((p,z)-p_{\text{pivot}}\big)\big]_{xy},\\
p_{\text{2D}}&=p+\Delta_{\text{yaw}}(\theta_{\text{yaw}})+\Delta_{\text{pitch}}(\theta_{\text{pitch}}),\\
\Delta(\theta)&=t(u)\,\tfrac{\Delta_+-\Delta_-}{2}+t(u)^2\,\tfrac{\Delta_++\Delta_-}{2},\\
p_{\text{turn}}&=p_{\text{3D}}+w_{\text{2D}}\,\big(p_{\text{2D}}-p_{\text{3D}}\big),\qquad w_{\text{2D}}=0.8 .\label{eq:turn}
\end{align}
 Here $t(u)=u$ within the reference angles and saturates beyond them, so the 2D offsets stay bounded (\cref{sec:supp-turn}).  Like 2.5D cartoon models~\cite{rivers2010cartoon}, we rotate the 2D drawing directly, here with geometry from its monocular depth.

On head layers, the turn acts in the head bone's frame before that bone moves the vertex, and carries the motion of child bones and brushes (\cref{sec:supp-turn}).

\subsubsection{Blink and gaze}
\label{sec:eyes}
Eyeball layers shift toward the gaze target and are clipped to the socket. Above them, the runtime draws the blink-foreground frame nearest in time to the current blink phase, so a closed lid hides the eyeballs and an open eye shows the original pixels.

\subsubsection{Residual physics}
\label{sec:physics}

Hair and cloth already sway in the animation, so simulating them from rest would make them sway twice. We therefore simulate only the \emph{residual}, the difference from the animation. Complementary Dynamics~\cite{zhang2020complementary} restricts physics to motions the rig cannot express. We instead measure the residual from the animated mesh and carry it with the mesh's local deformation, so it also follows brush bends and head turns.

\emph{Simulated state.} Physics acts on the cage nodes of \cref{sec:physparams}. Each node sits on a triangle of the displayed mesh with fixed barycentric coordinates $\beta_1,\beta_2,\beta_3$, so its position follows the posed vertices $p_1,p_2,p_3$ of that triangle (\cref{eq:skin,eq:headskin}),
\begin{equation}
x=\beta_1p_1+\beta_2p_2+\beta_3p_3 .\label{eq:node}
\end{equation}
The simulation keeps a position $x_{\text{sim}}$ and a velocity $v_{\text{sim}}$ for each node. The two layers of a split garment share these nodes.

\emph{Inputs of a step.} Before each step, we compute two positions for every node with \cref{eq:node}. The first, $x_{\text{anim}}$, uses the animation alone, with the animated joint angles $\boldsymbol\theta_{\text{anim}}$ and zero offsets. The second, $x_{\text{target}}$, uses the animation plus the user's input, with the final joint angles $\boldsymbol\theta_{\text{local}}$ (\cref{eq:motor}), the root offset from dragging the root and the head offset from the head following the cursor.   Each step runs five stages in order.

\emph{1. Transport.} The residual is attached to the animated surface. When the surface rotates or stretches between frames, the residual must rotate and stretch with it. We measure this change on the node's triangle. The matrix $F_{\text{tri}}$ maps the triangle's edges $E=[p_2-p_1,\ p_3-p_1]$ in this frame to its edges $E_{\text{next}}$ in the next frame. Applying it to the residual and the velocity gives the predicted state $x_{\text{pred}},v_{\text{pred}}$, where $x_{\text{anim}}^{\text{next}}$ is the animated node position in the next frame,
\begin{equation}
\begin{gathered}
F_{\text{tri}}=E_{\text{next}}E^{-1},\qquad v_{\text{pred}}=F_{\text{tri}}v_{\text{sim}},\\
x_{\text{pred}}=x_{\text{anim}}^{\text{next}}+F_{\text{tri}}\big(x_{\text{sim}}-x_{\text{anim}}\big).
\end{gathered}\label{eq:transport}
\end{equation}

\emph{2. Forces.}  A spring of stiffness $k_{\text{shape}}$ pulls each node of mass $m$ toward $x_{\text{target}}$, damping $c_{\text{damp}}$ removes energy, and drag $c_{\text{drag}}$ couples the node to the wind. Generated videos usually already show gravity and wind, and the fitted animation keeps their effect. Physics adds no gravity and only a change of wind velocity $\Delta v_{\text{wind}}$,
\begin{equation}
\begin{aligned}
v_{\text{sim}}&\leftarrow e^{-c_{\text{damp}}\Delta t}v_{\text{pred}}+\Delta t\,k_{\text{shape}}\big(x_{\text{target}}-x_{\text{pred}}\big)\\
&\quad+\Delta t\,\tfrac{c_{\text{drag}}}{m}\big(\Delta v_{\text{wind}}-v_{\text{pred}}\big),\\
x_{\text{sim}}&\leftarrow x_{\text{pred}}+\Delta t\,v_{\text{sim}}.
\end{aligned}\label{eq:forces}
\end{equation}
When the user grabs a point and drags it, a damped spring between the cursor and that point adds a further force.

 \emph{3--5. Constraints, coupling and output.} XPBD~\cite{macklin2016xpbd} then restores the cage shape with rest values taken from the current targets, so that only the residual is corrected. Each update also moves the reaction angle $\theta_{\text{react}}$ of the joints, so pulling a strand turns the head or arm it hangs from. Each displayed vertex finally adds the offsets of its cage nodes to its target position (\cref{sec:supp-xpbd}).

Without input, $x_{\text{target}}=x_{\text{anim}}$. If $x_{\text{sim}}=x_{\text{anim}}$ and $v_{\text{sim}}=0$ at one step, transport carries the node exactly to $x_{\text{anim}}^{\text{next}}$, every force is zero and every constraint already holds, so the same is true at the next step. By induction the output equals the animation.

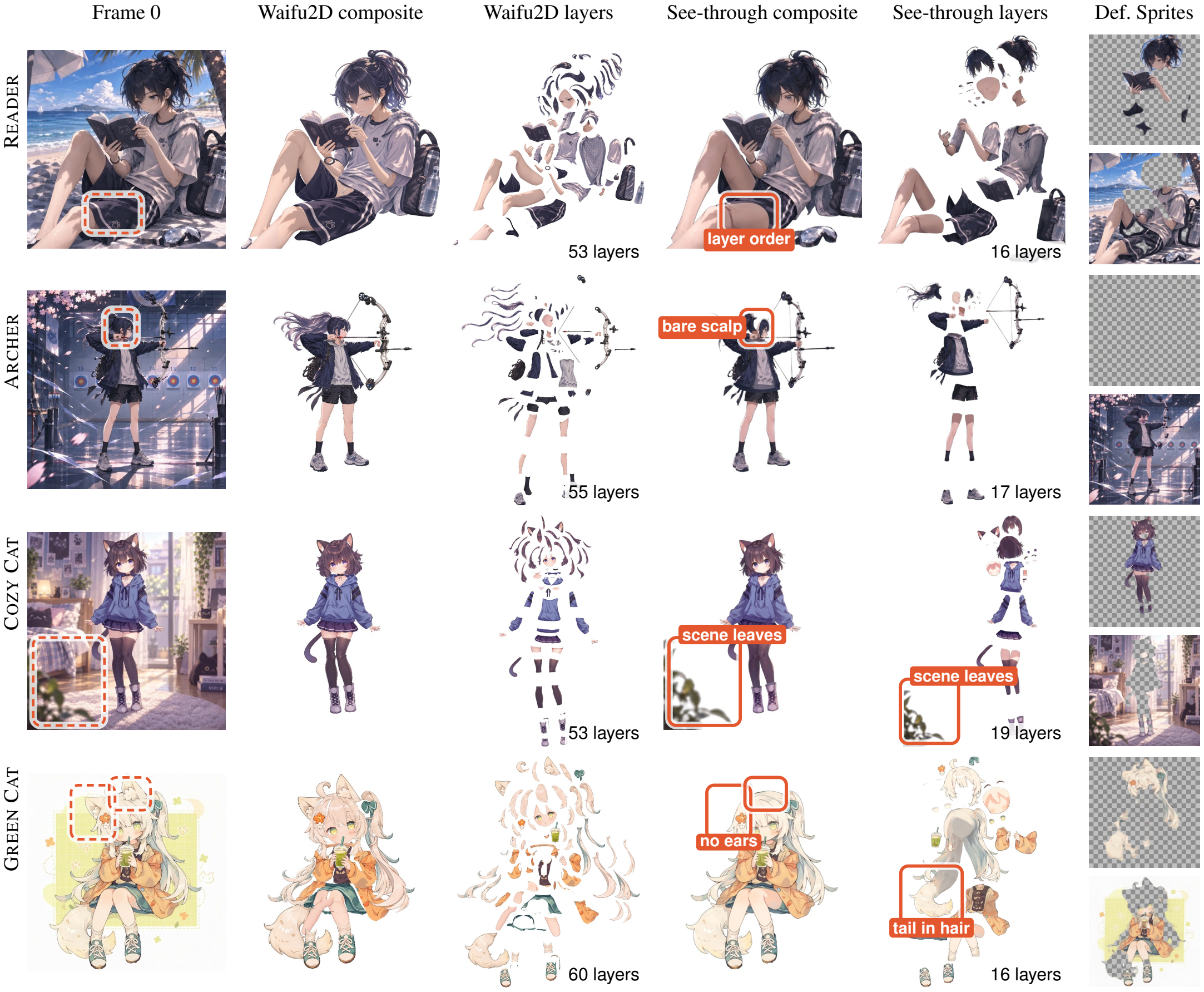
\begin{figure*}[t]
\centering
\setlength{\tabcolsep}{2pt}
\tikzset{stbad/.style={draw=stmark,line width=1.1pt},stref/.style={draw=stmark,line width=0.9pt,dash pattern=on 2.4pt off 1.6pt},
  sthalo/.style={draw=white,line width=2.6pt,opacity=0.8},
  sttag/.style={fill=stmark,text=white,font=\sffamily\bfseries\fontsize{5.5}{6}\selectfont,inner sep=1.3pt,rounded corners=1.2pt},
  stcount/.style={anchor=south east,font=\sffamily\fontsize{6}{7}\selectfont,inner sep=1.2pt,fill=white,fill opacity=0.85,text opacity=1,rounded corners=1pt}}
\newcommand{\stim}[4]{\begin{tikzpicture}[baseline=(cell.center)]
  \node[inner sep=0,minimum width=0.927in,minimum height=1.123in,anchor=south west] (cell) at (0,0) {};
  \node[inner sep=0] (img) at (cell.center) {\arxivfigure[width=0.927in,height=1.123in,keepaspectratio]{\figpath/#1.jpg}};
  \begin{scope}[shift={(img.south west)},x={($(img.south east)-(img.south west)$)},y={($(img.north west)-(img.south west)$)}]\begin{scope}\clip (0,0) rectangle (1,1);#2\end{scope}\begin{pgfinterruptboundingbox}#3\end{pgfinterruptboundingbox}\end{scope}
  #4\end{tikzpicture}}
\newcommand{\bad}[4]{\pgfmathsetmacro\stxa{max(#1-#3,0.075)}\pgfmathsetmacro\stya{max(#2-#4,0.07)}\pgfmathsetmacro\stxb{min(#1+#3,0.925)}\pgfmathsetmacro\styb{min(#2+#4,0.93)}\draw[sthalo,rounded corners=2.5pt] ([shift={(-3pt,-3pt)}]\stxa,\stya) rectangle ([shift={(3pt,3pt)}]\stxb,\styb);\draw[stbad,rounded corners=2.5pt] ([shift={(-3pt,-3pt)}]\stxa,\stya) rectangle ([shift={(3pt,3pt)}]\stxb,\styb);}
\newcommand{\refm}[4]{\pgfmathsetmacro\stxa{max(#1-#3,0.075)}\pgfmathsetmacro\stya{max(#2-#4,0.07)}\pgfmathsetmacro\stxb{min(#1+#3,0.925)}\pgfmathsetmacro\styb{min(#2+#4,0.93)}\draw[sthalo,rounded corners=2.5pt] ([shift={(-3pt,-3pt)}]\stxa,\stya) rectangle ([shift={(3pt,3pt)}]\stxb,\styb);\draw[stref,rounded corners=2.5pt] ([shift={(-3pt,-3pt)}]\stxa,\stya) rectangle ([shift={(3pt,3pt)}]\stxb,\styb);}
\newcommand{\sttagm}[3]{\node[sttag,#1] at (#2) {#3};}
\newcommand{\dspc}[1]{\begin{tikzpicture}[baseline=(cell.center)]
  \node[inner sep=0,minimum width=0.558in,minimum height=1.123in,anchor=south west] (cell) at (0,0) {};
  \node[inner sep=0,anchor=north] at ($(cell.north)+(0,-0.025in)$) {\arxivfigure[width=0.517in]{\figpath/dsprite_#1_0.png}};
  \node[inner sep=0,anchor=south] at ($(cell.south)+(0,0.025in)$) {\arxivfigure[width=0.517in]{\figpath/dsprite_#1_1.png}};\end{tikzpicture}}
\newcommand{\cnt}[1]{\node[stcount] at ($(cell.south east)+(-1.5pt,1.5pt)$) {#1 layers};}
\newcommand{\row}[9]{\rotatebox{90}{\scriptsize #2} & \stim{st_orig_full_#1}{#5}{}{} & \stim{ours_full_#1}{}{}{} & \stim{exploded_#1}{}{}{\cnt{#3}} & \stim{st_asm_full_#1}{#6}{#7}{} & \stim{exploded_st_#1}{#8}{#9}{\cnt{#4}}}
\setlength{\tabcolsep}{1.5pt}
\begin{tabular}{@{}cc@{\hspace{5pt}}cc@{\hspace{5pt}}cc@{\hspace{5pt}}c@{}}
 & \scriptsize Frame 0 & \scriptsize Waifu2D composite & \scriptsize Waifu2D layers & \scriptsize See-through composite & \scriptsize See-through layers & \scriptsize Def.\ Sprites\\
\row{koke-book}{\cname{Reader}}{53}{16}{\refm{0.433}{0.177}{0.097}{0.053}}{\bad{0.433}{0.177}{0.097}{0.053}}{\sttagm{anchor=north}{0.433,0.105}{layer order}}{}{} & \dspc{kokebook}\\[3pt]
\row{koke-bow}{\cname{Archer}}{55}{17}{\refm{0.4708296875}{0.812834375}{0.036171875}{0.046328125}}{\bad{0.4708296875}{0.812834375}{0.036171875}{0.046328125}}{\sttagm{anchor=east}{0.422359375,0.812834375}{bare scalp}}{}{} & \dspc{kokebow}\\[3pt]
\row{cozy-cat}{\cname{Cozy Cat}}{53}{19}{\refm{0.1483125}{0.203}{0.19563125}{0.219}}{\bad{0.1483125}{0.203}{0.19563125}{0.219}}{\sttagm{anchor=south west}{0.075,0.43}{scene leaves}}{\bad{0.181}{0.135}{0.175}{0.128}}{\sttagm{anchor=south west}{0.075,0.27}{scene leaves}} & \dspc{cozycat}\\[3pt]
\row{green-cat}{\cname{Green Cat}}{60}{16}{\refm{0.33100625}{0.8}{0.06588125}{0.091}\refm{0.51595}{0.93}{0.05953125}{0.075}}{\bad{0.33100625}{0.8}{0.06588125}{0.091}\bad{0.51595}{0.93}{0.05953125}{0.075}}{\sttagm{anchor=north}{0.33100625,0.695}{no ears}}{\bad{0.229}{0.4}{0.152}{0.088}}{\sttagm{anchor=north}{0.229,0.312}{tail in hair}} & \dspc{greencat}
\end{tabular}
\caption{\textbf{Layer decomposition} of four characters. Solid boxes mark See-through errors, and dashed boxes mark the same regions in frame 0. See-through draws the thigh of \cname{Reader} over the shorts, leaves the scalp of \cname{Archer} bare, adds leaves from the scene of \cname{Cozy Cat}, drops the ears of \cname{Green Cat} and merges its tail into the hair. The two layers of Deformable Sprites~\cite{ye2022sprites} (last column) split pixels by motion, not into the semantic parts that rigging needs. \cref{fig:supp-layers} shows the other four characters.}
\label{fig:layers}
\end{figure*}

\section{Experiments}
\label{sec:exp}

We evaluate Waifu2D on eight characters, \cname{Blue Whale}, \cname{Wine Cat}, \cname{Cozy Cat}, \cname{Green Cat}, \cname{Reader}, \cname{Archer}, \cname{Coder} and \cname{Puppeteer}, each animated from its own generated video. 

\subsection{Implementation details}
\label{sec:exp-impl}
Every author and reviewer is gpt-6-astra at maximum reasoning effort, the image model is gpt-image-2, and videos come from Seedance~2.5~\cite{seedance25}. Each generated video lasts 4\,s at $640{\times}640$ and 24\,fps. Keyframes sit every 12 frames, and physics steps at $\Delta t=1/120$\,s. All input illustrations are generated by diffusion models.  \cref{sec:supp-impl} lists the remaining settings.

\subsection{Comparison}
\label{sec:exp-compare}
\paragraph{Layer decomposition.}
Waifu2D decomposes the characters into more and sharper layers than See-through~\cite{lin2026seethrough} (\cref{tab:nr}). CLIP-IQA~\cite{wang2023clipiqa} and Q-Align~\cite{wu2024qalign} rate our assembled characters higher on every score. See-through also draws a thigh over the shorts, leaves a scalp bare, adds leaves from the scene and drops ears (\cref{fig:layers,fig:supp-layers}). 

\begin{table}[t]
\centering
\footnotesize
\setlength{\tabcolsep}{4pt}
\begin{tabular}{@{}lcc@{}}
\toprule
Metric & See-through~\cite{lin2026seethrough} & \name\\
\midrule
Layers per character & 17.5 & 60.6\\
Laplacian variance, parts (median)\,$\uparrow$ & 0.040 & \textbf{0.272}\\
Laplacian variance, assembled\,$\uparrow$ & 0.091 & \textbf{0.500}\\
CLIP-IQA aesthetics\,$\uparrow$ & 0.808 & \textbf{0.845}\\
CLIP-IQA cleanliness\,$\uparrow$ & 0.777 & \textbf{0.860}\\
Q-Align quality (1--5)\,$\uparrow$ & 4.01 & \textbf{4.22}\\
Q-Align aesthetics (1--5)\,$\uparrow$ & 3.21 & \textbf{3.52}\\
\bottomrule
\end{tabular}
\caption{\textbf{Part quality comparison} averaged over the eight characters. The Laplacian variance of luminance measures sharpness, and CLIP-IQA~\cite{wang2023clipiqa} and Q-Align~\cite{wu2024qalign} rate quality and aesthetics.}
\label{tab:nr}
\end{table}

\paragraph{Video reconstruction.}
Because the video is only a motion reference, the renders of Waifu2D differ from it (\cref{tab:video}). Most of the difference comes from appearance, because the parts are regenerated from the redrawn reference {$T$}. Sparse keyframes approximate the motion, yet the animated rig stays closer to the video than its own frame~0 held still. Deformable Sprites~\cite{ye2022sprites} optimizes its layers to reproduce the video and matches it closely. Its layers, however, group pixels by motion, such as a head and book against the rest of the frame, and keep almost a whole character in one layer (\cref{fig:layers}). Without semantic parts, occlusion order or completed hidden surfaces, these layers cannot be rigged, posed or simulated for further animation.

\begin{table}[t]
\centering
\footnotesize
\setlength{\tabcolsep}{4pt}
\begin{tabular}{@{}lccc@{}}
\toprule
Method & PSNR\,$\uparrow$ & SSIM~\cite{wang2004ssim}\,$\uparrow$ & LPIPS~\cite{zhang2018lpips}\,$\downarrow$\\
\midrule
Deformable Sprites~\cite{ye2022sprites} & \textbf{23.88} & \textbf{0.822} & \textbf{0.091}\\
\name & \underline{13.30} & \underline{0.354} & \underline{0.212}\\
\name, frame~0 held & 12.80 & 0.331 & 0.237\\
Without harness & 11.15 & 0.194 & 0.306\\
\bottomrule
\end{tabular}
\caption{\textbf{Video reconstruction} averaged over \cname{Blue Whale}, \cname{Wine Cat}, \cname{Cozy Cat} and \cname{Green Cat} inside SAM~2~\cite{ravi2025sam2} masks of the character. The held row repeats frame~0 of Waifu2D for every frame. Bold marks the best result and underline the second best.}
\label{tab:video}
\end{table}

\paragraph{Without harness.}
The same model without our harness receives the video and is asked for parts, animation and an interactive page. Almost every resulting character has coarse and duplicated parts with foreign pixels, rigid motion, parts that tear when dragged and flat head turns (\cref{fig:nh-parts,fig:nh-drag}), and it reconstructs the video worse (\cref{tab:video,tab:refine}). An agent that checks and revises its own character for ten rounds in one context also stops improving after the first round (\cref{sec:supp-rounds}).

\begin{figure*}[t]
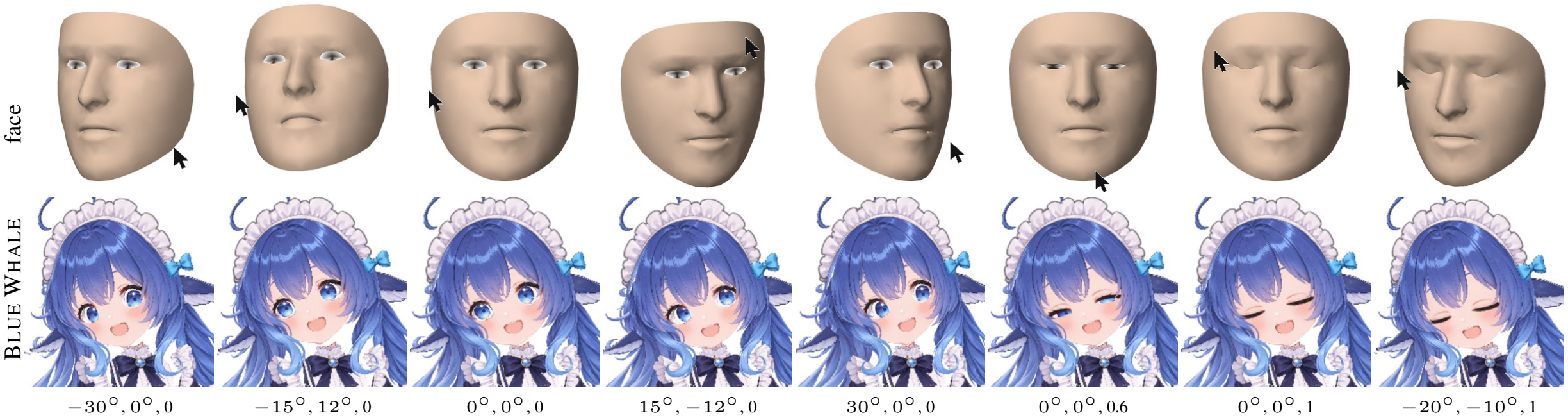

\centering
\newcommand{\fci}[1]{\arxivfigure[width=0.112\textwidth]{\figpath/facecap/#1.jpg}}
\newcommand{\fcl}[3]{\makebox[0.112\textwidth]{\tiny $#1^\circ$, $#2^\circ$, #3}}
\setlength{\tabcolsep}{0.5pt}
\renewcommand{\arraystretch}{0.5}
\begin{tabular}{c cccccccc}
\rotatebox{90}{\scriptsize\hspace{2.0em}face} & \fci{face_yaw-30} & \fci{face_yaw-15-up} & \fci{face_front} & \fci{face_yaw15-down} & \fci{face_yaw30} & \fci{face_blink06} & \fci{face_blink1} & \fci{face_yaw-20-down-blink1}\\
\rotatebox{90}{\scriptsize\hspace{1.1em}\cname{Blue Whale}} & \fci{ds_yaw-30} & \fci{ds_yaw-15-up} & \fci{ds_front} & \fci{ds_yaw15-down} & \fci{ds_yaw30} & \fci{ds_blink06} & \fci{ds_blink1} & \fci{ds_yaw-20-down-blink1}\\[1pt]
 & \fcl{-30}{0}{0} & \fcl{-15}{12}{0} & \fcl{0}{0}{0} & \fcl{15}{-12}{0} & \fcl{30}{0}{0} & \fcl{0}{0}{0.6} & \fcl{0}{0}{1} & \fcl{-20}{-10}{1}
\end{tabular}
\caption{\textbf{Face-driven animation.} Each column sends the yaw, pitch and eye closure of a face (top) to the face input of a character (bottom), and the eyes look at a cursor placed in a random direction (arrow). Labels give yaw, pitch and eye closure.}
\label{fig:supp-face}
\end{figure*}

\subsection{Ablation}
\begin{figure}[t]
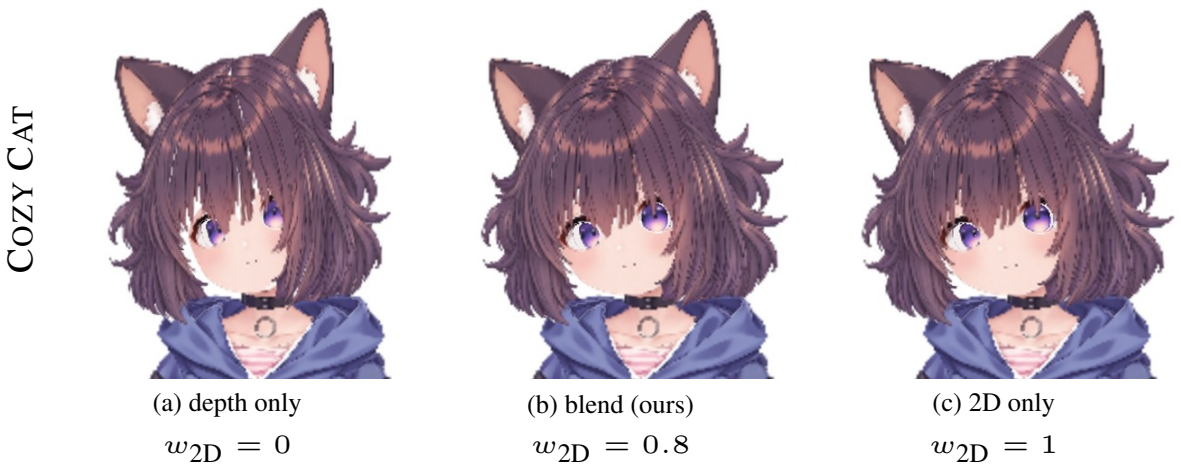

\centering
\newcommand{\ai}[1]{\arxivfigure[width=0.3\linewidth]{\figpath/abl/#1}}
\newcommand{\al}[2]{\makebox[0.3\linewidth]{\shortstack{\tiny #1\\[0.5pt]\tiny #2}}}
\setlength{\tabcolsep}{0.5pt}
\renewcommand{\arraystretch}{0.5}
\begin{tabular}{cccc}
\rotatebox{90}{\scriptsize\hspace{2.8em}\cname{Cozy Cat}} & \ai{head_fine_cozy_0.jpg} & \ai{head_fine_cozy_1.jpg} & \ai{head_fine_cozy_2.jpg}\\[1pt]
 & \al{(a) depth only}{$w_{\text{2D}}=0$} & \al{(b) blend (ours)}{$w_{\text{2D}}=0.8$} & \al{(c) 2D only}{$w_{\text{2D}}=1$}
\end{tabular}
\caption{\textbf{Head-turn ablation} at yaw $-30^\circ$. Depth alone~(a) makes the turn look mechanical, and 2D targets alone~(c) keep the face flat like paper. \cref{fig:supp-head} shows two more characters.}
\label{fig:abl-head}
\end{figure}

\begin{figure}[t]
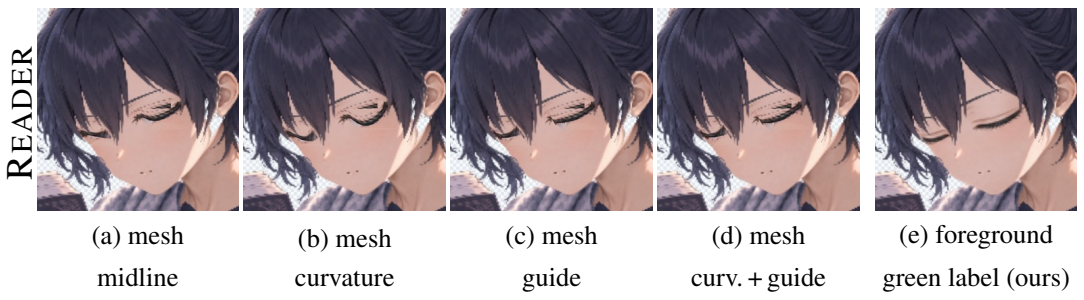

\centering
\newcommand{\bi}[1]{\arxivfigure[width=0.16\linewidth]{\figpath/abl/#1}}
\newcommand{\bl}[2]{\makebox[0.16\linewidth]{\shortstack{\tiny #1\\[0.5pt]\tiny #2}}}
\setlength{\tabcolsep}{0.5pt}
\renewcommand{\arraystretch}{0.5}
\begin{tabular}{ccccc@{\hspace{3pt}}c}
\rotatebox{90}{\scriptsize\hspace{0.8em}\cname{Reader}} & \bi{eye_reader_m0_3.jpg} & \bi{eye_reader_m1_3.jpg} & \bi{eye_reader_m2_3.jpg} & \bi{eye_reader_m3_3.jpg} & \bi{eye_reader_sq_3.jpg}\\[1pt]
 & \bl{(a) mesh}{midline} & \bl{(b) mesh}{curvature} & \bl{(c) mesh}{guide} & \bl{(d) mesh}{curv.\,+\,guide} & \bl{(e) foreground}{green label (ours)}
\end{tabular}
\caption{\textbf{Blink ablation} at the fully closed frame. Meshes move the lids to (a)~the eye midline, (b)~arcs set by an author, or points marked on six blink frames that the image model (c)~draws or (d)~redraws from~(b), and squeeze the drawn lashes. The generated foreground~(e) draws a closed lid. \cref{fig:supp-eyes} shows two more characters.}
\label{fig:abl-eyes}
\end{figure}

\label{sec:exp-ablation}

\paragraph{Part placement.}
EfficientLoFTR and the SIFT variants place parts about equally well, and both cover more visible pixels than the LightGlue matchers and RoMa v2 (\cref{tab:registration}).

\paragraph{Garment openings.}
Target points and paired examples let the image model find the rear cloth with fewer attempts and tokens (\cref{tab:opening}). Removing the points raises the rejection rate, and removing the examples as well raises it further.

\paragraph{Keyframe refinement.}
Refinement brings the rendered points closer to their tracks and raises the similarity to the video slightly (\cref{tab:refine,fig:supp-refine}), yet side by side the refined and authored animations are hard to tell apart. A keyframe at every frame fits the tracks further but also follows their noise, which makes the motion jitter.

\begin{table}[!tb]
\centering
\footnotesize
\setlength{\tabcolsep}{2.5pt}
\begin{tabular}{@{}lccccc@{}}
\toprule
Keyframes & Track\,$\downarrow$ & Accel.\,$\downarrow$ & PSNR\,$\uparrow$ & SSIM\,$\uparrow$ & LPIPS\,$\downarrow$\\
\midrule
Authored, every 12 frames & 4.05 & \textbf{0.056} & 11.31 & 0.291 & 0.344\\
Refined, every 12 frames & 1.81 & 0.074 & 11.75 & 0.322 & 0.327\\
Refined, every frame & \textbf{1.53} & 0.286 & \textbf{11.80} & \textbf{0.328} & \textbf{0.325}\\
Without harness & & & 9.26 & 0.253 & 0.435\\
\bottomrule
\end{tabular}
\caption{\textbf{Keyframe refinement} averaged over the eight characters. Track is the mean distance in pixels between rendered points and their optical-flow tracks. Accel.~is the mean second difference of the rendered point trajectories in px/frame$^2$, which grows with jitter. Both need our mesh points and are empty without the harness.}
\label{tab:refine}
\end{table}

\paragraph{Hair refinement.}
Refined strands let physics move the bangs during head turns and wind, which coarse hair layers cannot (\cref{fig:hair}).

\paragraph{Blink foreground.}
Mesh deformations of the original eye texture must squeeze the drawn lashes into a closed lid, whereas the generated foreground draws the closed lid and covers the original eyeballs (\cref{fig:abl-eyes}).

\paragraph{Joint blending.}
Blending the skin weights across a joint keeps the base of a turning tail behind the jacket, while rigid weights let it poke out (\cref{fig:supp-blend}).

\paragraph{Head turn.}
Blending the depth projection with the 2D target avoids the failure of either estimate alone (\cref{fig:abl-head}).

\section{Limitations and Conclusion}
\label{sec:conclusion}
Waifu2D has limitations. Layer splits at openings, such as sleeve cuffs around the hands, still fail at times. Unlike reconstruction methods, Waifu2D regenerates parts and approximates motion with sparse keyframes, so it matches neither the original illustration nor the generated video pixel by pixel. Agents repeatedly check and repair the same errors, so one character costs 5.0 to 6.5 million uncached tokens (\cref{sec:supp-tokens}), and reducing this time and cost is future work.

We presented \name, a video-to-simulator that turns a single illustration into an executable, interactive 2D character. An agentic harness builds its assets with a generated video as a motion reference, and a real-time runtime executes them with residual physics that is exact without input. Together, the two parts let models that cannot animate in one pass produce rigs that follow the video and extend beyond it.

\section*{LLM Usage Statement}
VLMs and generative models are components of the method (\cref{sec:assets,sec:exp-impl}). Authors and reviewers (gpt-6-astra) write and check the character data, an image model (gpt-image-2) generates the reference, parts, opening labels and blink frames, a video model (Seedance~2.5) generates the motion reference, and diffusion models generate the input illustrations. Claude (Anthropic) helped draft and edit sections of this manuscript from the authors' notes and implementation, and Codex (OpenAI) helped write the evaluation and figure scripts.

{
    \small
    \bibliographystyle{ieeenat_fullname}
    \bibliography{references}
}

\clearpage
\iftoggle{cvprfinal}{%
  \twocolumn[{
    \centering
    {\Large\bfseries\thetitle\par}
    \vspace{0.5em}
    {\Large Supplementary Material\par}
    \vspace{0.5em}
    {\large\begin{tabular}{c}\paperbyline\end{tabular}\par}
    \vspace{1em}
  }]%
}{\setcounter{page}{1}\maketitlesupplementary}
\appendix
\makeatletter
\setlength{\@fptop}{0pt}\setlength{\@fpsep}{12pt plus 2pt}\setlength{\@fpbot}{0pt plus 1fil}\setlength{\@dblfptop}{0pt}\setlength{\@dblfpsep}{12pt plus 2pt}\setlength{\@dblfpbot}{0pt plus 1fil}
\makeatother
\crefalias{section}{appendix}\crefalias{subsection}{appendix}\crefalias{subsubsection}{appendix}

This supplement follows the structure of the paper. \cref{sec:supp-harness} details the agentic harness, \cref{sec:supp-assets} the modules of Asset Preparation and \cref{sec:supp-runtime} the runtime of Rendering \& Simulation. \cref{sec:supp-exp} gives further settings, costs and experiments.

\section{\texorpdfstring{Agentic harness}{Agentic harness}}

\label{sec:supp-harness}

\cref{sec:harness} runs every module of Asset Preparation as a loop. An author acts, tools execute and verify the result, and on failure a new author repairs it. Three rules keep this loop focused and bounded.

\begin{itemize}
\item \emph{Contexts.} Every author and reviewer starts without history. Its prompt contains only the contract of its own task, states the verified size of every attached image and fixes the output to the JSON schema of the task.
\item \emph{Review scope.} A reviewer may report only the error categories of its module. A review that cites any other category is discarded and repeated on the same images, without regenerating the output.
\item \emph{Failure limit.} Failures are counted separately for each part, check and kind of issue. After eight failures of the same kind, the module continues with its latest usable result and labels it \texttt{passed:false}, and later modules receive this label. An author output that does not compile leaves no usable result, so its repair continues past this limit.
\end{itemize}

\FloatBarrier
\section{\texorpdfstring{Asset Preparation}{Asset Preparation}}

\label{sec:supp-assets}

This appendix follows the modules of \cref{sec:assets}. It shows the JSON that the inventory and animation authors write, the placement and opening ablations, and the details of keyframe refinement, physical parameters and per-layer depth.

\subsection{\texorpdfstring{Part layers}{Part layers}}

\label{sec:supp-json}

\paragraph{Inventory entry.} The inventory author of \cref{sec:parts} writes one JSON for the whole character, with the fields of \cref{tab:inventory}. The excerpt below is the entry of the \cname{Blue Whale} tail, with its polygons truncated. Its description tells the image model how much hidden surface to complete.
{\scriptsize
\begin{verbatim}
{"id": "tail", "label": "Whale tail",
 "description": "... Complete only short attachment
   margins behind the right skirt edge and hem ...",
 "category": "body",
 "motion": {"kind": "soft", "bone": "tail"},
 "visible_polygons":
   [[[439,401],[461,406],[483,405],[496,411], ...]],
 "completion_polygons":
   [[[418,401],[440,398],[453,417],[446,432], ...]],
 "forbidden_polygons": [],
 "order": 5, "opening": false, "body_semantics": [],
 "back_order": 5, "front_order": 5}
\end{verbatim}}
\begin{table}[!htbp]
\centering
\footnotesize
\setlength{\tabcolsep}{3pt}
\begin{tabular}{@{}>{\raggedright\arraybackslash}p{0.40\linewidth}>{\raggedright\arraybackslash}p{0.46\linewidth}p{0.09\linewidth}@{}}
\toprule
Field & Meaning & Type\\
\midrule
\texttt{bones[]}: \texttt{id}, \texttt{parent}, \texttt{pivot} & hierarchy with parents listed first, and rest joint position, used only for partitioning & px\\
\texttt{semantics[]}: \texttt{id}, \texttt{label}, \texttt{description} & part name and text, including what to complete & text\\
\texttt{category} & material: body, hair, garment, accessory, prop or face & enum\\
\texttt{motion}: \texttt{kind}, \texttt{bone} & bone, soft or static, and the owning bone (null if static) & enum\\
\texttt{visible\_polygons} & polygons around the visible pixels, several islands allowed & px\\
\texttt{completion\_polygons} & polygons around the hidden surface to complete, may be empty & px\\
\texttt{forbidden\_polygons} & polygons around foreign artwork to exclude & px\\
\texttt{order} & draw order, the higher order owns shared visible pixels & rank\\
\texttt{opening} & true if a body part passes through this garment & flag\\
\texttt{body\_semantics} & body parts that pass through the opening & ids\\
\texttt{back\_order}, \texttt{front\_order} & draw orders of the rear and near cloth layers & rank\\
\texttt{observations}, \texttt{limitations} & evidence behind the choices, and what the image does not show & text\\
\bottomrule
\end{tabular}
\caption{\textbf{Inventory fields} written by the inventory author (\cref{sec:parts}). Coordinates are pixels on the reference $T$, with $x$ to the right and $y$ down.}
\label{tab:inventory}
\end{table}

\paragraph{Placement metrics.}
\label{sec:supp-placement}
After the image model returns a part, RANSAC fits a similarity transform to feature matches between the returned image and the part's visible pixels in $T$ (\cref{sec:parts}). We place the same returned image of each of 314 parts with six matchers (\cref{tab:registration}). A paired Wilcoxon test over parts finds no significant difference in visible coverage between EfficientLoFTR and the SIFT variants ($p=0.70$). The LightGlue matchers cover significantly fewer visible pixels ($p=0.01$).

\begin{table*}[t]
\centering
\footnotesize
\setlength{\tabcolsep}{3pt}
\begin{tabular}{@{}lcccc@{\hspace{10pt}}cccc@{}}
\toprule
 & \multicolumn{4}{c}{Median over parts} & \multicolumn{4}{c}{Mean over parts}\\
Matcher + RANSAC & Visible\,$\uparrow$ & Opacity\,$\uparrow$ & Hidden\,$\uparrow$ & MAE\,$\downarrow$ & Visible\,$\uparrow$ & Opacity\,$\uparrow$ & Hidden\,$\uparrow$ & MAE\,$\downarrow$\\
\midrule
SIFT~\cite{lowe2004sift}, ratio test & 93.56{\tiny$\pm$1.4} & 93.46{\tiny$\pm$1.2} & 58.04{\tiny$\pm$5.2} & 35.52{\tiny$\pm$3.1} & \textbf{87.42}{\tiny$\pm$1.8} & \textbf{87.17}{\tiny$\pm$1.9} & 55.15{\tiny$\pm$3.1} & 41.69{\tiny$\pm$2.7}\\
SIFT, visible region & 93.56{\tiny$\pm$1.3} & 93.57{\tiny$\pm$1.2} & 55.74{\tiny$\pm$5.9} & \textbf{35.50}{\tiny$\pm$3.3} & 87.39{\tiny$\pm$1.8} & 87.15{\tiny$\pm$1.8} & 54.76{\tiny$\pm$3.1} & \textbf{41.58}{\tiny$\pm$2.6}\\
SIFT + LightGlue~\cite{lindenberger2023lightglue} & 91.22{\tiny$\pm$1.9} & 91.63{\tiny$\pm$1.9} & 53.42{\tiny$\pm$5.2} & 37.34{\tiny$\pm$3.8} & 85.29{\tiny$\pm$2.0} & 85.07{\tiny$\pm$2.0} & 52.55{\tiny$\pm$3.2} & 43.50{\tiny$\pm$2.8}\\
SuperPoint~\cite{detone2018superpoint} + LightGlue & 91.12{\tiny$\pm$1.6} & 91.29{\tiny$\pm$1.7} & 54.58{\tiny$\pm$4.9} & 38.62{\tiny$\pm$3.2} & 86.05{\tiny$\pm$1.8} & 85.86{\tiny$\pm$1.8} & 53.47{\tiny$\pm$3.1} & 43.25{\tiny$\pm$2.6}\\
EfficientLoFTR~\cite{wang2024eloftr} (ours) & \textbf{93.57}{\tiny$\pm$1.7} & \textbf{93.71}{\tiny$\pm$1.2} & 56.06{\tiny$\pm$5.6} & 36.98{\tiny$\pm$2.9} & 87.39{\tiny$\pm$1.8} & 87.14{\tiny$\pm$1.8} & 54.35{\tiny$\pm$3.1} & 42.09{\tiny$\pm$2.7}\\
RoMa v2~\cite{edstedt2025romav2} & 92.98{\tiny$\pm$1.9} & 92.75{\tiny$\pm$2.0} & \textbf{61.96}{\tiny$\pm$5.4} & 42.47{\tiny$\pm$3.7} & 85.52{\tiny$\pm$2.1} & 85.25{\tiny$\pm$2.1} & \textbf{59.33}{\tiny$\pm$3.4} & 46.81{\tiny$\pm$2.8}\\
\bottomrule
\end{tabular}
\caption{\textbf{Placement ablation} on 314 parts of the eight characters. All rows fit the same similarity transform with RANSAC and differ only in how they find matching points. Both SIFT rows keep matches that pass a ratio test. The first searches the whole returned image, and the other rows search only near the part's visible region in $T$. The LightGlue rows match SIFT or learned SuperPoint keypoints with a learned matcher. EfficientLoFTR matches without a keypoint detector, and RoMa v2 predicts a dense match for every pixel. Visible coverage (\%) is the share of visible source pixels that the placed part covers, opacity weights it by source alpha, and hidden coverage measures the author-estimated hidden region. MAE compares visible colors. $\pm$ gives half the width of the 95\% bootstrap interval over parts. RoMa v2 covers the most hidden region at the highest MAE. Every matcher leaves 15 to 22 parts below half coverage, which pulls the means below the medians.}
\label{tab:registration}
\end{table*}

\subsection{\texorpdfstring{Garment openings}{Garment openings}}

\label{sec:supp-opening}

\begin{figure*}[t]
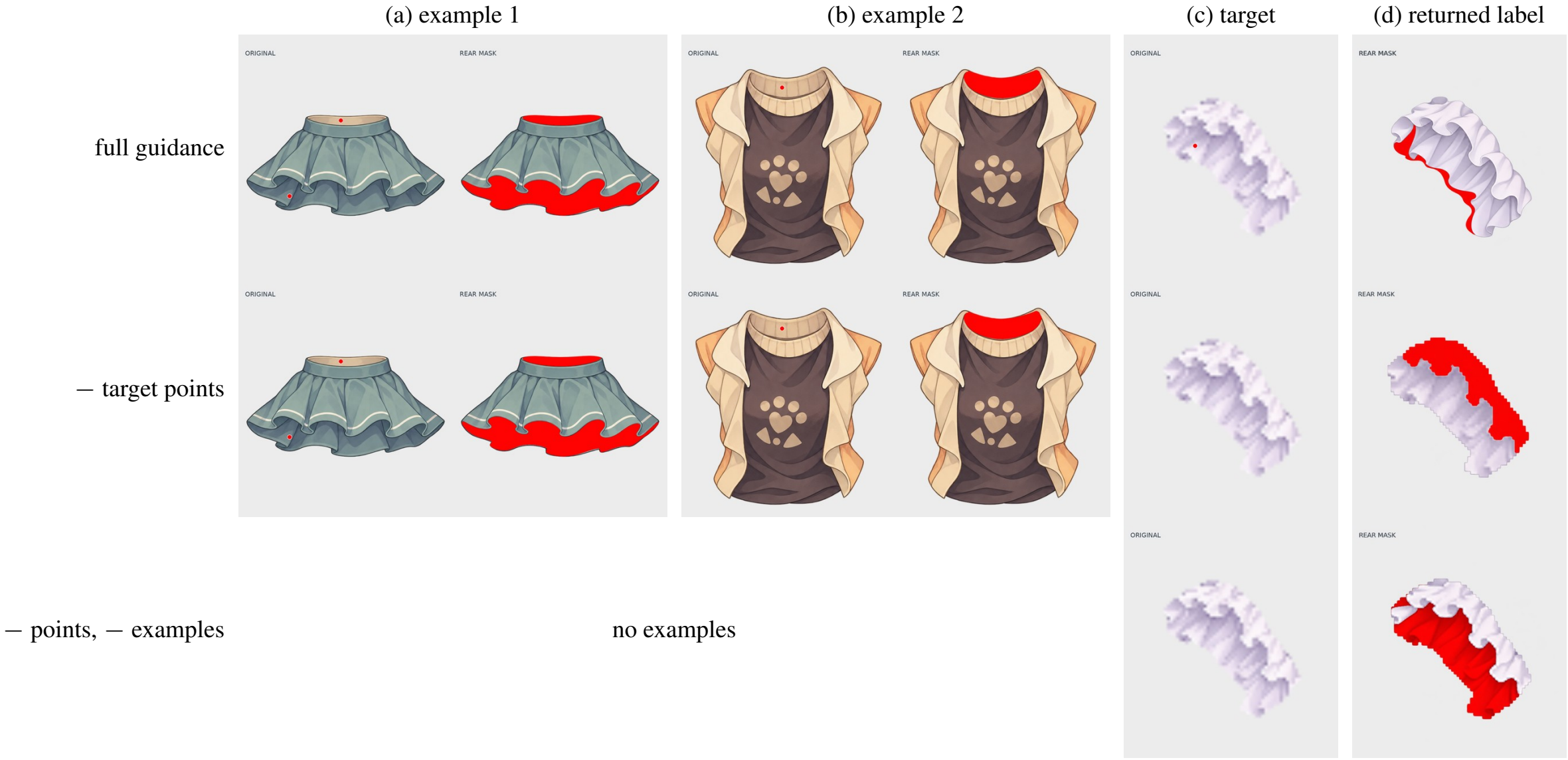

\centering
\newcommand{\oc}[1]{\raisebox{-0.5\height}{\arxivfigure[height=2.4cm]{\figpath/opening_cond/#1.jpg}}}
\setlength{\tabcolsep}{2pt}
\renewcommand{\arraystretch}{1.0}
\begin{tabular}{@{}r cccc@{}}
 & \scriptsize (a) example 1 & \scriptsize (b) example 2 & \scriptsize (c) target & \scriptsize (d) returned label\\
\scriptsize full guidance & \oc{full_example1} & \oc{full_example2} & \oc{full_target} & \oc{full_returned}\\
\scriptsize $-$ target points & \oc{no_points_example1} & \oc{no_points_example2} & \oc{no_points_target} & \oc{no_points_returned}\\
\scriptsize $-$ points, $-$ examples & \multicolumn{2}{c}{\scriptsize no examples} & \oc{no_examples_target} & \oc{no_examples_returned}
\end{tabular}
\caption{\textbf{Opening guidance} for the left wrist frill of \cname{Blue Whale}. (a,\,b)~Each paired example shows a garment and beside it the same garment with its rear cloth in red. (c)~On the target, red points mark the visible rear cloth. (d)~The image model returns the target with the rear cloth it finds painted red. The second row removes the points, and the third row also the examples.}
\label{fig:opening-cond}
\end{figure*}

To split a garment at an opening, an author marks points on its visible rear cloth, and an image model paints this cloth red on a board laid out like two paired examples (\cref{sec:openings}). We remove the points and then also the examples on all 14 openings of four characters (\cref{fig:opening-cond}). Each removal raises the number of attempts and the share of labels that the reviewer rejects (\cref{tab:opening}).

\begin{table}[!htbp]
\centering
\footnotesize
\setlength{\tabcolsep}{2.5pt}
\begin{tabular}{@{}lcccc@{}}
\toprule
Condition & Attempts\,$\downarrow$ & Tokens\,$\downarrow$ & Rejected\,$\downarrow$ & Limit\,$\downarrow$\\
\midrule
Full guidance & \textbf{2.14} & \textbf{42.6k} & \textbf{14/27 (52\%)} & \textbf{1}\\
$-$ target points & 2.93 & 62.9k & 30/41 (73\%) & 3\\
$-$ points, $-$ examples & 3.43 & 62.4k & 37/48 (77\%) & 3\\
\bottomrule
\end{tabular}
\caption{\textbf{Opening split ablation} on all 14 openings of \cname{Blue Whale}, \cname{Wine Cat}, \cname{Cozy Cat} and \cname{Green Cat}. Attempts and tokens are means per opening up to the selected split. Rejected counts reviewer rejections among the reviewed attempts, since code rejects three full-guidance images with a wrong aspect ratio before review. Limit counts openings still rejected after eight attempts. Full guidance needs the fewest attempts and 32\% fewer tokens.}
\label{tab:opening}
\end{table}

\subsection{\texorpdfstring{Rig and keyframes}{Rig and keyframes}}

\paragraph{Animation.} The animation author of \cref{sec:anim} writes the skeleton, the part owners and the keyframes of every bone and brush in one JSON, with the fields of \cref{tab:anim}. The excerpt below shows one bone and one brush. \cref{fig:supp-brush} shows how a pin keeps the root of a tail in place while a brush bends the tail.
{\scriptsize
\begin{verbatim}
{"case": "character",
 "bones": [{"id": "head", "parent": "neck",
   "pivot": [310, 203], "blend_radius": 0,
   "angles": [0,2.1,5.8,8.2,4.6,0.7,-0.8,-0.4,0],
   "x": [0,0,0,0,0,0,0,0,0],
   "y": [0,0,0,0,0,0,0,0,0]}],
 "owners": [{"part": "rear_hair_sl",
             "bone": "hair_rear_sl"}],
 "brushes": [{"part": "rear_hair_sl", "controls": [
   {"id": "rear_sl_curls", "center": [165, 329],
    "radii": [62, 66],
    "dx": [0,-1.2,-2.4,-3.1,-0.4,1.8,1.4,0.2,0],
    "dy": [0,0.3,0.8,1.3,1,-0.4,-0.8,-0.2,0],
    "pins": [{"center": [227,202],
              "radii": [31,36]}]}]}],
 "observations": ["At 0.5 s the raised palm moves
   inward toward the face ..."],
 "limitations": ["The face remains rigid ... cannot
   reproduce the 2.0 s blink ..."]}
\end{verbatim}}

\begin{table}[!htbp]
\centering
\footnotesize
\setlength{\tabcolsep}{3pt}
\begin{tabular}{@{}p{0.375\linewidth}p{0.435\linewidth}p{0.13\linewidth}@{}}
\toprule
Field & Meaning & Unit\\
\midrule
\texttt{bones[].id/parent} & hierarchy, parents listed first & --\\
\texttt{pivot} & joint position in the rest pose (canvas) & px\\
\texttt{angles} & local rotation relative to parent, positive clockwise & degrees\\
\texttt{x}, \texttt{y} & local translation from rest & px\\
\texttt{blend\_radius} & joint blend band (0--100), 0 binds rigidly & px\\
\texttt{owners} & bone of each part, shared by front and back & --\\
\texttt{brushes[].controls} & ellipse center, two radii, nine offsets, pins & px\\
\texttt{observations}, \texttt{limitations} & motion seen at given times, and what static textures cannot do & text\\
\bottomrule
\end{tabular}
\caption{\textbf{Animation fields} written by the animation author (\cref{sec:anim}). Every array holds one value per keyframe, at frames $0,12,\dots,96$.}
\label{tab:anim}
\end{table}

\begin{figure*}[t]
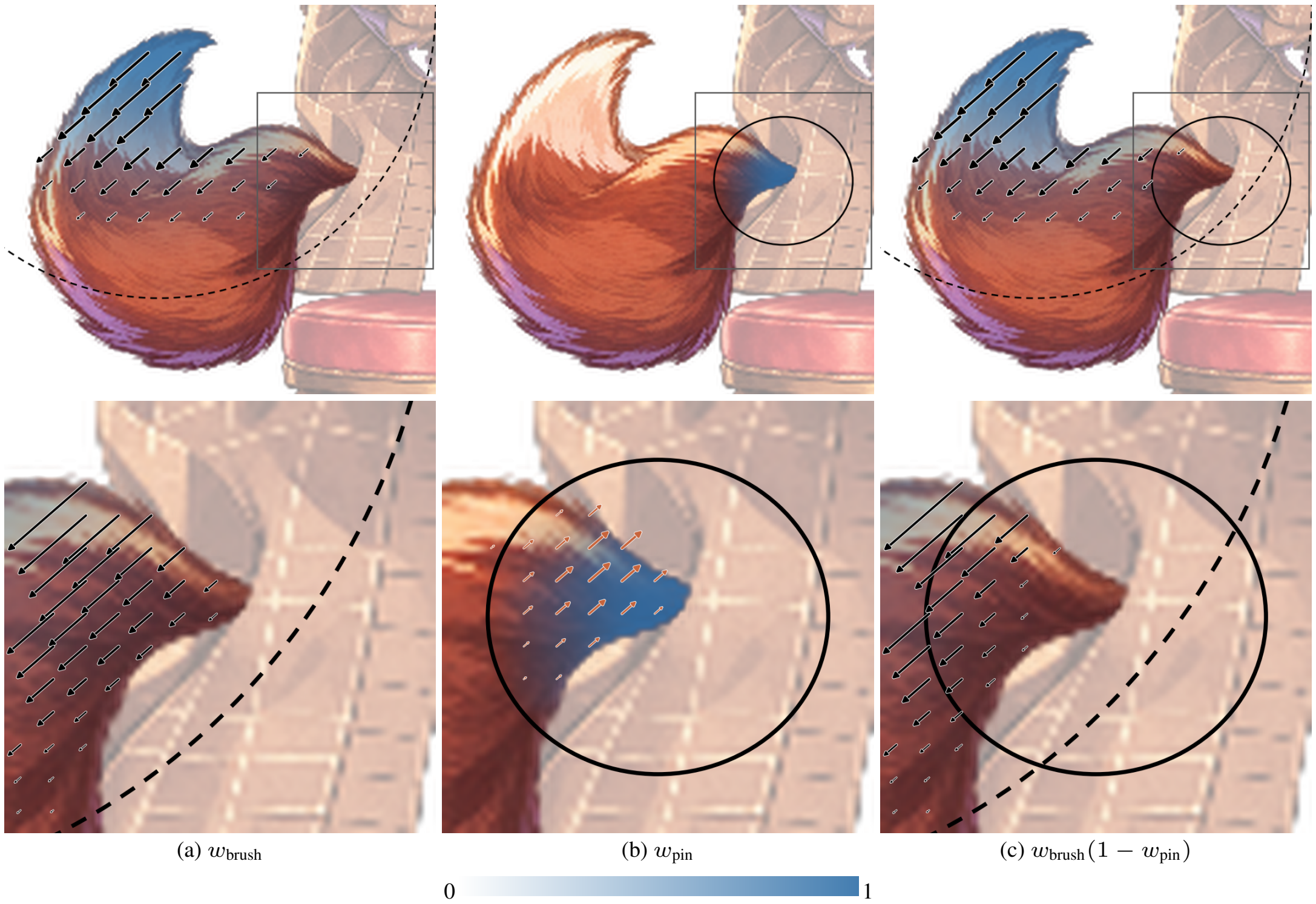

\centering
\setlength{\tabcolsep}{1pt}
\renewcommand{\arraystretch}{0.6}
\newcommand{\bw}[1]{\arxivfigure[width=0.27\textwidth]{\figpath/brush_wine_#1.png}}
\begin{tabular}{ccc}
\bw{w} & \bw{wpin} & \bw{applied}\\
\bw{w_zoom} & \bw{wpin_zoom} & \bw{applied_zoom}\\
\scriptsize (a) $w_{\text{brush}}$ & \scriptsize (b) $w_{\text{pin}}$ & \scriptsize (c) $w_{\text{brush}}(1-w_{\text{pin}})$
\end{tabular}\\[3pt]
{\scriptsize 0\,}\raisebox{0.2ex}{\arxivfigure[width=0.25\textwidth,height=0.6em]{}}{\scriptsize\,1}
\caption{\textbf{Brush and pin weights} (\cref{eq:brush}) on the \cname{Wine Cat} tail at keyframe 36, where the brush offset is $\mathbf o_{\text{brush}}=(-30,26)$\,px. Blue opacity shows each weight. (a)~Arrows show $w_{\text{brush}}\mathbf o_{\text{brush}}$ inside the brush (dashed ellipse). (b)~Orange arrows show the pin's correction $-w_{\text{brush}}w_{\text{pin}}\mathbf o_{\text{brush}}$ inside the pin (solid ellipse). (c)~Arrows show their sum. The bottom row enlarges the tail root, where the pin removes up to 4.8\,px of offset.}
\label{fig:supp-brush}
\end{figure*}

\begin{figure*}[t]
\centering
\arxivfigure[width=\textwidth]{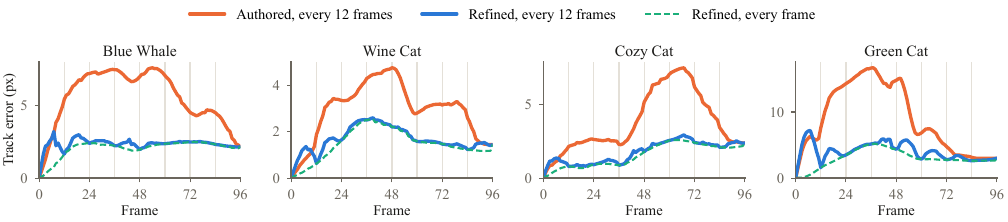}
\caption{\textbf{Track error over time} for the authored and refined keyframes of four characters, as the mean distance between rendered points and their optical-flow tracks per frame. Gray lines mark the keyframes. Authored keyframes drift furthest during large motions, such as the tail swing of \cname{Green Cat} around frame~36. Refined keyframes every 12 frames come close to refining every frame.}
\label{fig:supp-refine}
\end{figure*}

\paragraph{Keyframe refinement over time.}
\label{sec:supp-refine}
The optional refinement of \cref{sec:anim} adjusts the authored keyframes so that points on the rendered character follow their optical-flow tracks. \cref{fig:supp-refine} plots the remaining distance per frame. Authored keyframes drift furthest during large motions, where refinement helps most, and refining every 12 frames comes close to refining every frame.

\subsection{\texorpdfstring{Physical parameters}{Physical parameters}}

\label{sec:supp-phys}

The physics author of \cref{sec:physparams} sets the parameters in \cref{tab:phys}. The material parameters decide how cage nodes follow their targets, lose energy and catch the wind (\cref{eq:forces}), and how stiff the cage stays (\cref{sec:supp-xpbd}). The joint parameters decide how quickly a joint reaches a user pose (\cref{eq:motor}) and how strongly it reacts to the physics (\cref{eq:xpbd}).

\begin{table}[!htbp]
\centering
\footnotesize
\setlength{\tabcolsep}{4pt}
\begin{tabular}{@{}lll@{}}
\toprule
Symbol & Meaning & Unit\\
\midrule
\multicolumn{3}{@{}l}{\emph{Each material}}\\
$m$ & node mass & \\
$c_{\text{damp}}$ & damping & s$^{-1}$\\
$c_{\text{drag}}$ & wind drag & \\
$k_{\text{shape}}$ & shape stiffness & s$^{-2}$\\
 & constraint compliances, offset limits & \\
\multicolumn{3}{@{}l}{\emph{Each joint}}\\
$I_{\text{joint}}$ & inertia & \\
 & angle limits & \\
$k_{\text{pose}},k_{\text{react}}$ & pose and reaction stiffness & s$^{-2}$\\
$c_{\text{pose}},c_{\text{react}}$ & pose and reaction damping & s$^{-1}$\\
\bottomrule
\end{tabular}
\caption{\textbf{Physical parameters} that the physics author sets. Each soft part also receives a cage with pinned nodes.}
\label{tab:phys}
\end{table}

\subsection{\texorpdfstring{Head and eye assets}{Head and eye assets}}

\label{sec:supp-depth}

\paragraph{Per-layer depth.}
{The head turn of \cref{sec:head} rotates every head vertex with its depth $z$, which \cref{sec:headassets} derives from monocular depth. Marigold~V2~\cite{pavlovic2026marigoldv2} predicts a relative depth $D_{\text{layer}}$ for each head layer and $D_{\text{composite}}$ for the composite of all head layers. Each $D_{\text{layer}}$ has its own unknown scale and offset, and $D_{\text{composite}}$ misses surfaces hidden behind other layers, such as rear hair behind the face. We therefore align each layer to the composite where the composite shows it. \emph{Visible pixels.} The composite shows a layer where the layer is opaque and the layers in front of it are transparent. With the layer's opacity $\alpha_{\text{layer}}$ and the transmittance $\tau_{\text{front}}=\prod_{\text{front}}(1-\alpha)$ of the layers in front, each of opacity $\alpha$, these pixels form the set below. A bracket $[\cdot]$ is 1 where its condition holds and 0 elsewhere, and erosion drops the edge pixels, whose depth is unreliable,
\begin{equation}
\Omega_{\text{visible}}=\erode\big([\alpha_{\text{layer}}>0.95]\wedge[\tau_{\text{front}}>0.95]\big).
\end{equation}
\emph{Alignment.} An affine map gives $D_{\text{layer}}$ the mean and standard deviation of $D_{\text{composite}}$ on $\Omega_{\text{visible}}$. The scale $s$ matches the spread and the offset $b$ the level. The map then applies to the whole layer, including its hidden surfaces,
\begin{equation}
\begin{gathered}
D_{\text{aligned}}=s\,D_{\text{layer}}+b,\qquad s=\frac{\operatorname{std}(D_{\text{composite}}\,|\,\Omega_{\text{visible}})}{\operatorname{std}(D_{\text{layer}}\,|\,\Omega_{\text{visible}})},\\
b=\operatorname{mean}(D_{\text{composite}}-s\,D_{\text{layer}}\,|\,\Omega_{\text{visible}}).
\end{gathered}
\end{equation}
\emph{Vertex depth.} We smooth the aligned depth, measure it from the face and scale it to the vertex depth $z_{\text{layer}}$ in canvas pixels,
\begin{equation}
z_{\text{layer}}=z_{\text{face}}+z_{\text{relief}}\,\frac{D_{\text{face}}-G_\sigma*D_{\text{aligned}}}{D_{\text{range}}},
\end{equation}
where $G_\sigma$ is a Gaussian smoothing of width $\sigma$, applied after the interior depth is extended to the silhouette. Here $D_{\text{face}}$ is the median of $D_{\text{aligned}}$ over the face layer, and $D_{\text{range}}$ is the spread of $D_{\text{composite}}$ between its 5th and 95th percentiles over the opaque composite. The head author sets the relief span $z_{\text{relief}}$, the thickness of the head in pixels, and the face depth $z_{\text{face}}$, which places the face along the depth axis. Each mesh vertex of a head layer samples $z_{\text{layer}}$ at its rest position.}

\FloatBarrier
\section{\texorpdfstring{Rendering \& Simulation}{Rendering \& Simulation}}

\label{sec:supp-runtime}

The runtime of \cref{sec:runtime} executes the assets at every frame. This appendix completes its pose blending, head turn and residual physics and describes its face input.

\subsection{\texorpdfstring{Skeletal animation}{Skeletal animation}}

\label{sec:supp-motor}

\paragraph{Blending user poses.}
{A joint that the user drags and releases should hold its new pose without a jump and stay within the range that the animation uses. The edit sets an absolute local angle $\theta_{\text{edit}}$, which replaces the animated angle $\theta_{\text{anim}}$. A damped motor moves the user offset $\theta_{\text{user}}$, with angular velocity $\dot\theta_{\text{user}}$, toward the offset that reaches this angle,
\begin{equation}
\begin{gathered}
\dot\theta_{\text{user}}\leftarrow\dot\theta_{\text{user}}+\Delta t\big(k_{\text{pose}}(\theta_{\text{goal}}-\theta_{\text{user}})-c_{\text{pose}}\dot\theta_{\text{user}}\big),\\
\theta_{\text{user}}\leftarrow\theta_{\text{user}}+\Delta t\,\dot\theta_{\text{user}},\\
\theta_{\text{local}}=\clip\big(\theta_{\text{anim}}+\theta_{\text{user}}+\theta_{\text{react}}\big),
\end{gathered}
\label{eq:motor}
\end{equation}
where $\theta_{\text{goal}}=\theta_{\text{edit}}-\theta_{\text{anim}}-\theta_{\text{react}}$ is that offset and $\theta_{\text{react}}$ is the physics reaction (\cref{sec:physics}). The final local angle $\theta_{\text{local}}$ adds both offsets to the animated angle, and the clip keeps it within the range that the animation reaches. Inverse kinematics solves the angles of a chain toward a target by cyclic coordinate descent within these ranges and passes them to the same motor.}

\begin{figure}[!htbp]
\centering
\setlength{\tabcolsep}{1.5pt}
\renewcommand{\arraystretch}{0.6}
\begin{tabular}{ccc}
\arxivfigure[width=0.32\linewidth]{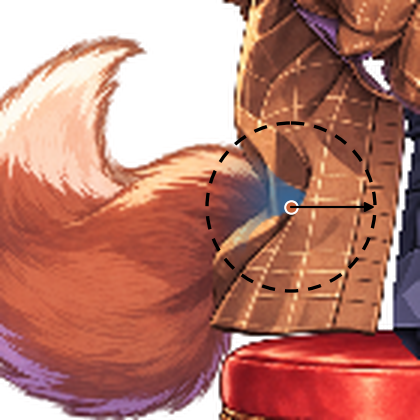} & \arxivfigure[width=0.32\linewidth]{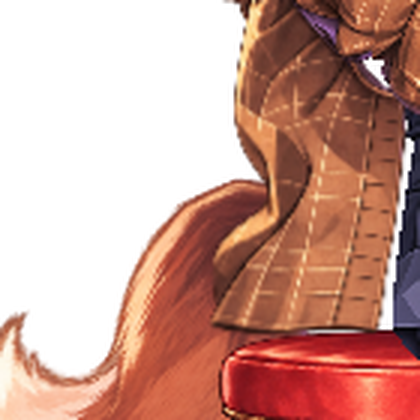} & \arxivfigure[width=0.32\linewidth]{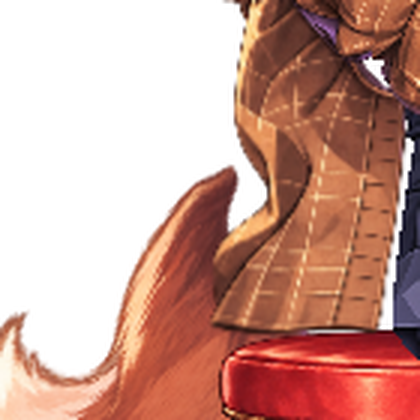}\\
\scriptsize (a) rest, $r_{\text{blend}}=28$\,px & \scriptsize (b) frame 40, blended & \scriptsize (c) frame 40, rigid
\end{tabular}
\caption{\textbf{Joint blending} at the \cname{Wine Cat} tail root. (a)~Rest pose with the tail pivot (dot) and blend radius $r_{\text{blend}}$ (dashed circle). Blue shows the parent weight $1-w_{\text{bone}}$. (b)~At frame 40 the tail turns about $50^\circ$ and its base stays behind the jacket. (c)~When every vertex follows only its own bone, the top of the tail base pokes out above the jacket.}
\label{fig:supp-blend}
\end{figure}

\paragraph{Joint blending.}
Near a joint, a vertex follows its own bone and the parent bone with weights that blend over the joint's radius $r_{\text{blend}}$ (\cref{sec:skeleton}). At the tail root of \cname{Wine Cat}, this blending keeps the base of the turning tail behind the jacket (\cref{fig:supp-blend}).

\subsection{\texorpdfstring{Head turn}{Head turn}}

\label{sec:supp-turn}

The pitch offsets $\Delta_-$ and $\Delta_+$ of \cref{sec:head} come from a function with a few parameters that the head author sets. The function shifts rows of the face by different amounts. The eye band moves as one block while the mouth and chin move less, so the face proportions change when the head looks up or down. Three windows select the face column, the eye band and the lower face,
\begin{equation}
\begin{gathered}
e_{\text{face}}=\exp\!\big(-((x-x_{\text{face}})/W_{\text{face}})^4\big),\\
e_{\text{eye}}=\exp\!\big(-((y-y_{\text{eye}})/H_{\text{eye}})^4\big),\\
e_{\text{low}}=\exp\!\big(-((y-y_{\text{low}})/H_{\text{low}})^2\big).
\end{gathered}
\end{equation}
Each pitch offset $\Delta_\pm=(\delta_x,\delta_y)$ widens the lower face and shifts the face column and the eye band,
\begin{equation}
\begin{gathered}
\delta_x=k_{\text{widen}}(x-x_{\text{face}})\,e_{\text{low}}\,e_{\text{face}},\\
\delta_y=\big(\Delta y_{\text{face}}+\Delta y_{\text{eye}}\,e_{\text{eye}}\big)\,e_{\text{face}}.
\end{gathered}
\end{equation}
The author sets the window centers and widths, and the widening $k_{\text{widen}}$ and the shifts $\Delta y_{\text{face}}$ and $\Delta y_{\text{eye}}$ separately for up ($\Delta_+$) and down ($\Delta_-$).

\cref{tab:head} separates the head-turn parameters that the author sets from those fixed in code.

\begin{table}[!htbp]
\centering
\footnotesize
\setlength{\tabcolsep}{3pt}
\begin{tabular}{@{}p{0.47\linewidth}p{0.49\linewidth}@{}}
\toprule
Set by the author & Fixed in code\\
\midrule
$\ge$12 landmarks (rest, left, right), yaw reference angle $\theta^{\text{ref}}_{\text{yaw}}$ & Marigold~V2 inference, visible-region moment matching\\
relief span $z_{\text{relief}}$, face depth $z_{\text{face}}$, smoothing $\sigma$, erosion, pivot & orthographic yaw and pitch projection\\
pitch reference angle $\theta^{\text{ref}}_{\text{pitch}}$, pitch offset parameters & thin-plate splines~\cite{bookstein1989tps}, quadratic interpolation, soft saturation\\
yaw/pitch limits, cursor range & blend weight $w_{\text{2D}}=0.8$\\
 & 512 head board, existing mesh\\
\bottomrule
\end{tabular}
\caption{\textbf{Head-turn parameters.}}
\label{tab:head}
\end{table}
{\emph{Saturation.} Beyond the reference angles, the parabola of \cref{sec:head} would grow without bound. It therefore evaluates $t(u)$ instead of $u$,
\begin{equation}
t(u)=\begin{cases}u, & |u|\le1,\\ \sgn(u)\,\big[1+(1-e^{-5(|u|-1)})/5\big], & \text{else}.\end{cases}
\end{equation}
Within the reference angles $t(u)=u$. Beyond them, $t$ keeps the sign of $u$ ($\sgn$) but grows ever more slowly and saturates, so the 2D offsets stay bounded.

\emph{Head layers.} A head layer turns in the frame of the head bone, before this bone moves it with the body,
\begin{equation}
p_i=S_{\text{head}}\big(p^{\text{turn}}_i+J_i\,d_i\big),\label{eq:headskin}
\end{equation}
where $S_{\text{head}}$ is $S_b$ of the head bone (\cref{eq:skin}). The turned position $p^{\text{turn}}_i$ applies \cref{eq:turn} to the rest vertex with the animated head angles plus the head offset $\mathbf o_{\text{head}}$, a yaw and a pitch angle from the user. The vector $d_i$ is the animated motion of the vertex relative to the head bone, which comes from child bones such as hair and from brushes. The Jacobian $J_i$ of the head turn carries this motion through the turn.}

\paragraph{\texorpdfstring{Linear keyform blending.}{Linear keyform blending.}}
\label{sec:supp-trajectory}
A Live2D model usually stores each head-turn axis as three keyforms, at both extreme angles and at rest. Bunraku~\cite{chen2026bunraku} keeps the rest pose and predicts the two extremes. The runtime blends each vertex linearly between the two nearest keyforms. A turning head moves its vertices along curves, so linear blending departs from the turn between keyforms. We measure this departure on one head drawn as a single texture ($705{\times}612$\,px) with a hand-built shallow depth surface. The reference projects the surface at every 0.5$^\circ$ of a turn from $-35^\circ$ to $+35^\circ$. The variant samples this projection at equally spaced keyforms and blends each vertex linearly between them (\cref{tab:trajectory}).

\begin{table}[!htbp]
\centering
\footnotesize
\begin{tabular}{@{}ccccc@{}}
\toprule
 & \multicolumn{2}{c}{Orthographic} & \multicolumn{2}{c}{Perspective}\\
Keyforms & max (px) & RMS (px) & max (px) & RMS (px)\\
\midrule
2 & 59.70 & 13.56 & 59.02 & 15.10\\
3 & 14.96 & 3.44 & 17.63 & 3.80\\
5 & 3.84 & 0.86 & 4.62 & 0.95\\
9 & 0.96 & 0.22 & 1.16 & 0.24\\
17 & 0.24 & 0.05 & 0.29 & 0.06\\
\bottomrule
\end{tabular}
\caption{\textbf{Deviation of linear keyform blending} from the continuous head turn, for an orthographic and a perspective projection. Three keyforms, at both extremes and at rest, correspond to Bunraku. Denser keyforms reduce the error, but the velocity still jumps at every keyform.}
\label{tab:trajectory}
\end{table}

\subsection{\texorpdfstring{Face input}{Face input}}

\label{sec:supp-face}

A face input lets a performer drive the character, as in VTubing (\cref{fig:supp-face}). Face capture reports a head yaw, a head pitch and an eye closure between 0 for open and 1 for closed. The two angles replace the cursor as the head-turn angles of \cref{sec:head}. The closure replaces the authored blink and selects the blink-foreground frame between the open and the closed frame. For \cref{fig:supp-face}, we pose the canonical face mesh of MediaPipe~\cite{kartynnik2019facemesh} and send its values to a character, whose eyes still follow a cursor.

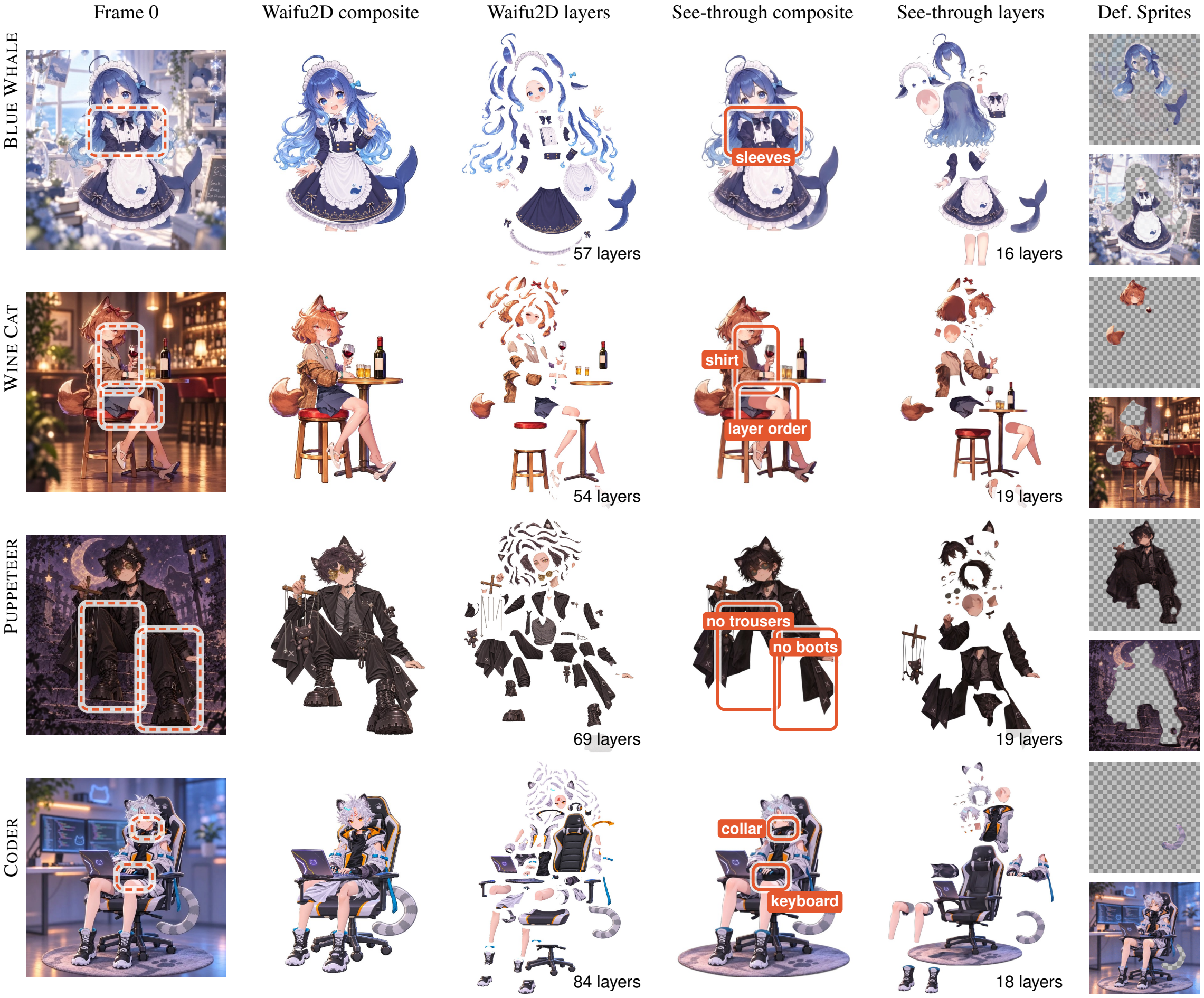
\begin{figure*}[t]
\centering
\setlength{\tabcolsep}{2pt}
\tikzset{stbad/.style={draw=stmark,line width=1.1pt},stref/.style={draw=stmark,line width=0.9pt,dash pattern=on 2.4pt off 1.6pt},
  sthalo/.style={draw=white,line width=2.6pt,opacity=0.8},
  sttag/.style={fill=stmark,text=white,font=\sffamily\bfseries\fontsize{5.5}{6}\selectfont,inner sep=1.3pt,rounded corners=1.2pt},
  stcount/.style={anchor=south east,font=\sffamily\fontsize{6}{7}\selectfont,inner sep=1.2pt,fill=white,fill opacity=0.85,text opacity=1,rounded corners=1pt}}
\newcommand{\stim}[4]{\begin{tikzpicture}[baseline=(cell.center)]
  \node[inner sep=0,minimum width=0.983in,minimum height=1.192in,anchor=south west] (cell) at (0,0) {};
  \node[inner sep=0] (img) at (cell.center) {\arxivfigure[width=0.983in,height=1.192in,keepaspectratio]{\figpath/#1.jpg}};
  \begin{scope}[shift={(img.south west)},x={($(img.south east)-(img.south west)$)},y={($(img.north west)-(img.south west)$)}]\begin{scope}\clip (0,0) rectangle (1,1);#2\end{scope}\begin{pgfinterruptboundingbox}#3\end{pgfinterruptboundingbox}\end{scope}
  #4\end{tikzpicture}}
\newcommand{\bad}[4]{\pgfmathsetmacro\stxa{max(#1-#3,0.075)}\pgfmathsetmacro\stya{max(#2-#4,0.07)}\pgfmathsetmacro\stxb{min(#1+#3,0.925)}\pgfmathsetmacro\styb{min(#2+#4,0.93)}\draw[sthalo,rounded corners=2.5pt] ([shift={(-3pt,-3pt)}]\stxa,\stya) rectangle ([shift={(3pt,3pt)}]\stxb,\styb);\draw[stbad,rounded corners=2.5pt] ([shift={(-3pt,-3pt)}]\stxa,\stya) rectangle ([shift={(3pt,3pt)}]\stxb,\styb);}
\newcommand{\refm}[4]{\pgfmathsetmacro\stxa{max(#1-#3,0.075)}\pgfmathsetmacro\stya{max(#2-#4,0.07)}\pgfmathsetmacro\stxb{min(#1+#3,0.925)}\pgfmathsetmacro\styb{min(#2+#4,0.93)}\draw[sthalo,rounded corners=2.5pt] ([shift={(-3pt,-3pt)}]\stxa,\stya) rectangle ([shift={(3pt,3pt)}]\stxb,\styb);\draw[stref,rounded corners=2.5pt] ([shift={(-3pt,-3pt)}]\stxa,\stya) rectangle ([shift={(3pt,3pt)}]\stxb,\styb);}
\newcommand{\sttagm}[3]{\node[sttag,#1] at (#2) {#3};}
\newcommand{\dspc}[1]{\begin{tikzpicture}[baseline=(cell.center)]
  \node[inner sep=0,minimum width=0.592in,minimum height=1.192in,anchor=south west] (cell) at (0,0) {};
  \node[inner sep=0,anchor=north] at ($(cell.north)+(0,-0.025in)$) {\arxivfigure[width=0.548in]{\figpath/dsprite_#1_0.png}};
  \node[inner sep=0,anchor=south] at ($(cell.south)+(0,0.025in)$) {\arxivfigure[width=0.548in]{\figpath/dsprite_#1_1.png}};\end{tikzpicture}}
\newcommand{\cnt}[1]{\node[stcount] at ($(cell.south east)+(-1.5pt,1.5pt)$) {#1 layers};}
\newcommand{\row}[9]{\rotatebox{90}{\scriptsize #2} & \stim{st_orig_full_#1}{#5}{}{} & \stim{ours_full_#1}{}{}{} & \stim{exploded_#1}{}{}{\cnt{#3}} & \stim{st_asm_full_#1}{#6}{#7}{} & \stim{exploded_st_#1}{#8}{#9}{\cnt{#4}}}
\setlength{\tabcolsep}{1.5pt}
\begin{tabular}{@{}cc@{\hspace{5pt}}cc@{\hspace{5pt}}cc@{\hspace{5pt}}c@{}}
 & \scriptsize Frame 0 & \scriptsize Waifu2D composite & \scriptsize Waifu2D layers & \scriptsize See-through composite & \scriptsize See-through layers & \scriptsize Def.\ Sprites\\
\row{ds}{\cname{Blue Whale}}{57}{16}{\refm{0.5033046875}{0.5908125}{0.1485859375}{0.0779375}}{\bad{0.5033046875}{0.5908125}{0.1485859375}{0.0779375}}{\sttagm{anchor=north}{0.5033046875,0.512875}{sleeves}}{}{} & \dspc{ds}\\[3pt]
\row{wine-cat}{\cname{Wine Cat}}{54}{19}{\refm{0.4690578125}{0.663790625}{0.0657578125}{0.1247671875}\refm{0.523740625}{0.4345671875}{0.109365625}{0.06576875}}{\bad{0.4690578125}{0.663790625}{0.0657578125}{0.1247671875}\bad{0.523740625}{0.4345671875}{0.109365625}{0.06576875}}{\sttagm{anchor=east}{0.4033,0.663790625}{shirt}\sttagm{anchor=north}{0.523740625,0.3687984375}{layer order}}{}{} & \dspc{winecat}\\[3pt]
\row{hongwen}{\cname{Puppeteer}}{69}{19}{\refm{0.4296875}{0.39375}{0.1125}{0.2234375}\refm{0.71328125}{0.26015625}{0.11328125}{0.22890625}}{\bad{0.4296875}{0.39375}{0.1125}{0.2234375}\bad{0.71328125}{0.26015625}{0.11328125}{0.22890625}}{\sttagm{anchor=north}{0.4296875,0.6171875}{no trousers}\sttagm{anchor=north}{0.71328125,0.4890625}{no boots}}{}{} & \dspc{hongwen}\\[3pt]
\row{tira-coding}{\cname{Coder}}{84}{18}{\refm{0.6015625}{0.74609375}{0.03125}{0.01171875}\refm{0.540625}{0.503125}{0.046875}{0.0203125}}{\bad{0.6015625}{0.74609375}{0.03125}{0.01171875}\bad{0.540625}{0.503125}{0.046875}{0.0203125}}{\sttagm{anchor=east}{0.52,0.74609375}{collar}\sttagm{anchor=north west}{0.52,0.435}{keyboard}}{}{} & \dspc{tiracoding}
\end{tabular}
\caption{\textbf{Additional layer decomposition} of the other four characters. Boxes and columns follow \cref{fig:layers}.}
\label{fig:supp-layers}
\end{figure*}

\subsection{\texorpdfstring{Residual physics}{Residual physics}}

\label{sec:supp-xpbd}

{\cref{sec:physics} ends each physics step with three stages, which we detail here.

\emph{3. Constraints.} XPBD~\cite{macklin2016xpbd} restores the cage shape by correcting node positions directly. Its stiffness follows the compliance that the physics author sets for each material and does not depend on the time step or the number of iterations, so stiff hair and cloth stay stable at a real-time step. Distance, bend-angle, area, leash and strain-limit constraints take their rest values from the current targets instead of the rest pose. The cage therefore keeps the animated shape, and only the residual is corrected.

\emph{4. Joint coupling.} Pinned nodes stay fixed, but their targets move with the joint angles. We therefore add the reaction angle $\theta_{\text{react}}$ of each joint as an extra unknown in every XPBD update. Each correction is shared between the free nodes and the joints by how easily each moves (\cref{eq:xpbd}), so pulling a strand also turns the head or arm it hangs from. The reaction angles enter the final joint angle $\theta_{\text{local}}$ of \cref{eq:motor}. Our real-time runtime keeps them at zero by default (\cref{tab:runtime}).

\emph{5. Output.} The velocity becomes $v_{\text{sim}}=(x_{\text{sim}}-x_{\text{pred}})/\Delta t$. Each displayed vertex adds the offsets $x_{\text{sim}}-x_{\text{target}}$ of the cage nodes it is bound to, weighted by its binding weights $w_{\text{bind}}$, to its target position, $p_{\text{display}}=p_{\text{target}}+\sum_{\text{nodes}}w_{\text{bind}}\,(x_{\text{sim}}-x_{\text{target}})$.}

{\emph{XPBD update.} Each constraint $C$ measures how far the cage departs from the target shape. For two linked nodes, the distance constraint is $C=\lVert x_{\text{sim}}^{(2)}-x_{\text{sim}}^{(1)}\rVert-\lVert x_{\text{target}}^{(2)}-x_{\text{target}}^{(1)}\rVert$. Every iteration corrects each constraint with the XPBD update~\cite{macklin2016xpbd}, which we extend by one sum over the joint reactions,}
{\begin{equation}
\Delta\lambda=\frac{-C-\tilde\alpha\lambda}{\sum_{\text{free}}w_{\text{node}}\lVert\nabla C\rVert^2+\sum_{\text{joints}}w_{\text{joint}}\,g_{\text{joint}}^2+\tilde\alpha},\label{eq:xpbd}
\end{equation}}
{where $\lambda$ accumulates the corrections of the step and $\tilde\alpha$ is the constraint compliance divided by $\Delta t^2$. A free node with inverse mass $w_{\text{node}}$ moves by $w_{\text{node}}\nabla C\,\Delta\lambda$, where $\nabla C$ is the gradient of $C$ with respect to the node position. The term $g_{\text{joint}}=\sum_{\text{pinned}}(\partial x_{\text{target}}/\partial\theta_{\text{react}})^\top\nabla C$ measures how much the reaction angle of a joint changes $C$ through the pinned nodes, and the reaction angle changes by $w_{\text{joint}}\,g_{\text{joint}}\Delta\lambda$. The joint weight $w_{\text{joint}}=1/\big(I_{\text{joint}}(1+\Delta t\,c_{\text{react}}+\Delta t^2k_{\text{react}})\big)$ is the inverse inertia $I_{\text{joint}}$ of the joint, reduced by its reaction stiffness $k_{\text{react}}$ and damping $c_{\text{react}}$ over one step (\cref{tab:phys}). Without the joint sum, \cref{eq:xpbd} is the original XPBD update.}

\section{\texorpdfstring{Experiments}{Experiments}}

\label{sec:supp-exp}

This appendix lists the remaining settings and the cost of one character, then extends the comparisons and ablations of \cref{sec:exp}.

\subsection{\texorpdfstring{Implementation settings}{Implementation settings}}

\label{sec:supp-impl}

{These settings complete \cref{sec:exp-impl} and follow the modules in order.}

\emph{Motion reference.} The RANSAC fit that aligns $T$ with frame~0 holds out a third of its SIFT matches for validation.

\emph{Part layers.} Placement uses at most 3000 EfficientLoFTR matches per part.

\emph{Garment openings.} The author marks points on a $1254{\times}1254$ upscaled render of the assembled parts, and the image model paints on a $2048{\times}1152$ board built from a 1024-pixel zoom of the garment.

\emph{Rig and keyframes.} The animation author sees the video frames at the nine keyframes as a $3{\times}3$ grid. Brushes use the hardness $h_{\text{hard}}=0.15$ and pins $h_{\text{hard}}=0.25$. Meshes use 15\,px edge spacing at a 512\,px analysis scale.

\emph{Head and eye assets.} Head layers share a $512{\times}512$ board, and the head author marks at least 12 landmarks. The blink foreground has six frames (open, closing, nearly closed, closed, reopening, open), which the image model redraws from six copies of the face on a $3{\times}2$ sheet.

\emph{Residual physics.} Each physics step runs eight XPBD iterations.

\subsection{\texorpdfstring{Token usage}{Token usage}}

\label{sec:supp-tokens}

\cref{tab:tokens} breaks down the tokens, cost and time of one character by module. It counts every call, including failed attempts, repairs and repeated reviews. One character uses 5.0 to 6.5 million uncached tokens, and the reviews of part layers take the largest share. Much of this spending repeats earlier work. In 896 of the 2089 visual reviews (43\%), the reviewer repeats an issue it already reported for the same part, and 72\% of the text tokens are spent after the first failed check of a part.

Cost applies OpenAI's standard API prices to each recorded call, \$10, \$1 and \$50 per million uncached input, cached input and output tokens of gpt-6-astra, and \$8 and \$30 per million image input and output tokens of gpt-image-2. Time sums the call durations, because the calls run one after another and text calls run no tools. Neither cost nor time includes the video and depth models or the execution of tools.

\begin{table}[!htbp]
\centering
\scriptsize
\setlength{\tabcolsep}{1.3pt}
\begin{tabular}{@{}lrrrrrr@{}}
\toprule
 & \multicolumn{4}{c}{Tokens ($10^3$)} & & \\
\cmidrule(lr){2-5}
Module & Authors & Reviewers & Images & Cached & Cost (\$) & Time (h)\\
\midrule
Setup & 10 & 0 & 0 & 1 & 0.1 & ${<}0.1$\\
Reference $T$ & 0 & 11 & 2--5 & 1 & 0.2--0.3 & ${<}0.1$\\
Part layers & 73 & 1844 & 433--1473 & 640 & 59--66 & 8.6\\
Garment openings & 133 & 224 & 41--148 & 84 & 9.4--10.2 & 1.3\\
Rig and keyframes & 319 & 119 & 0 & 278 & 12 & 3.4\\
Physical parameters & 85 & 16 & 0 & 37 & 2.0 & 0.4\\
Eye parts & 66 & 31 & 3--4 & 6 & 2.3 & 0.3\\
Blink and gaze & 141 & 284 & 11--52 & 18 & 7.7--8.0 & 0.9\\
Hair refinement & 413 & 558 & 89--321 & 248 & 22--23 & 2.9\\
Head turn & 102 & 22 & 0 & 3 & 3.1 & 0.4\\
\midrule
Total & 1340 & 3109 & 579--2003 & 1315 & 117--127 & 18.1\\
Min--max & 711--2038 & 1809--5222 & 366--4003 & 527--2085 & 73--207 & 9.3--26.5\\
\bottomrule
\end{tabular}
\caption{\textbf{Token usage, cost and time} of one character by module, as the mean over the eight characters. The last row gives the minimum to maximum over characters. Token columns count uncached input plus output, and Cached is the cached text input they exclude. Image tokens and costs are ranges because the image service does not report cached input. The 153 calls without a usage record are not counted.}
\label{tab:tokens}
\end{table}

\subsection{\texorpdfstring{Additional layer decomposition}{Additional layer decomposition}}

\label{sec:supp-layers}

\cref{fig:supp-layers} repeats \cref{fig:layers} on the other four characters.

\subsection{\texorpdfstring{Additional ablations}{Additional ablations}}

\label{sec:supp-abl}

\begin{figure}[!htbp]
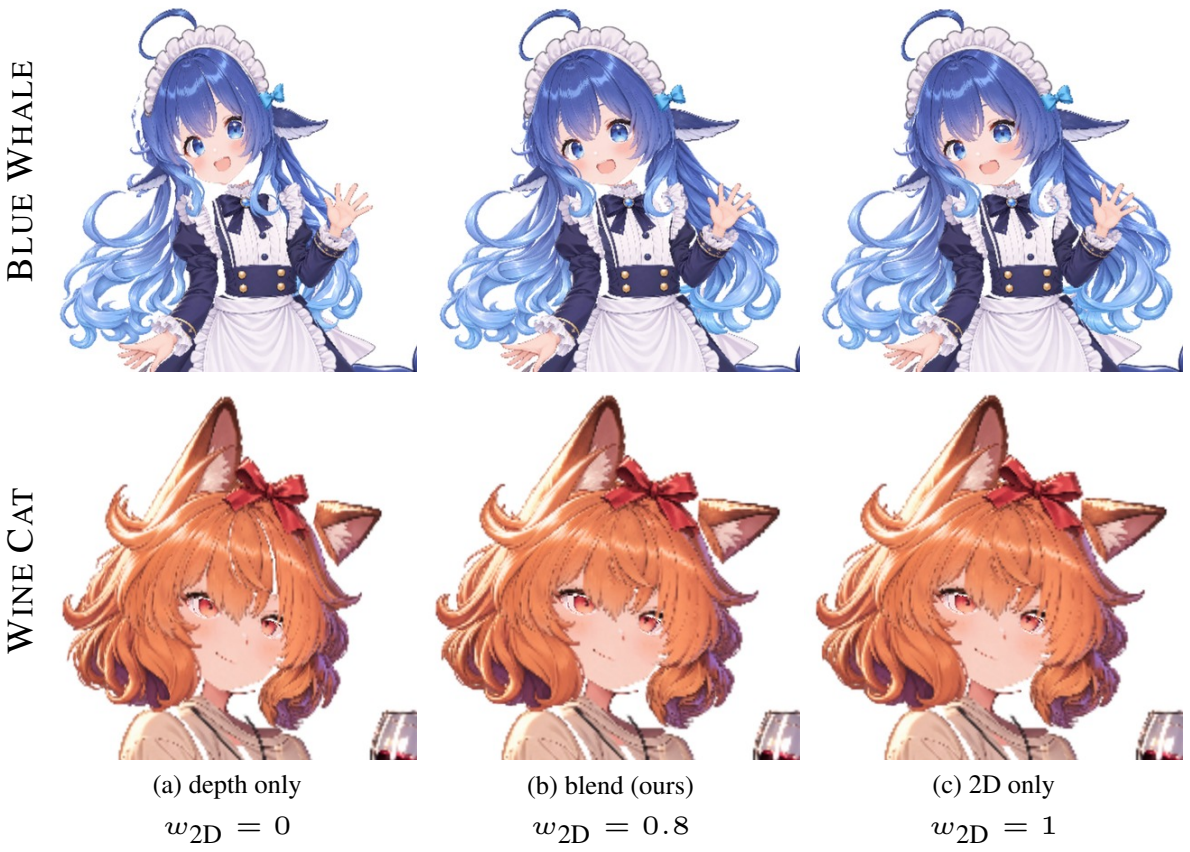

\centering
\newcommand{\ai}[1]{\arxivfigure[width=0.3\linewidth]{\figpath/abl/#1}}
\newcommand{\al}[2]{\makebox[0.3\linewidth]{\shortstack{\tiny #1\\[0.5pt]\tiny #2}}}
\setlength{\tabcolsep}{0.5pt}
\renewcommand{\arraystretch}{0.5}
\begin{tabular}{cccc}
\rotatebox{90}{\scriptsize\hspace{2.4em}\cname{Blue Whale}} & \ai{head_fine_ds_0.jpg} & \ai{head_fine_ds_1.jpg} & \ai{head_fine_ds_2.jpg}\\
\rotatebox{90}{\scriptsize\hspace{2.8em}\cname{Wine Cat}} & \ai{head_fine_wine_0.jpg} & \ai{head_fine_wine_1.jpg} & \ai{head_fine_wine_2.jpg}\\[1pt]
 & \al{(a) depth only}{$w_{\text{2D}}=0$} & \al{(b) blend (ours)}{$w_{\text{2D}}=0.8$} & \al{(c) 2D only}{$w_{\text{2D}}=1$}
\end{tabular}
\caption{\textbf{Additional head-turn ablation} of two more characters at yaw $-30^\circ$. Columns follow \cref{fig:abl-head}.}
\label{fig:supp-head}
\end{figure}

\begin{figure}[!htbp]
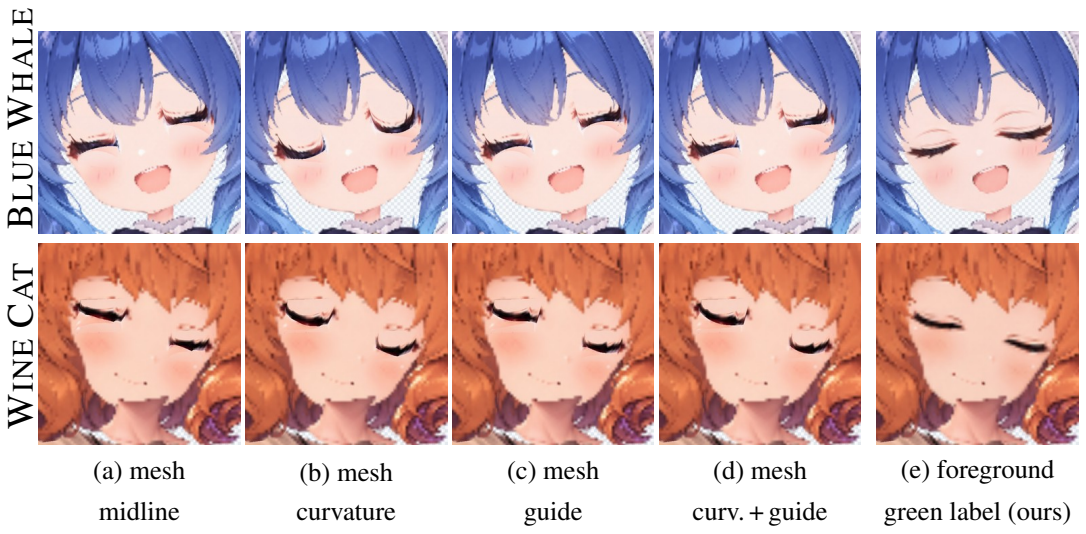

\centering
\newcommand{\bi}[1]{\arxivfigure[width=0.16\linewidth]{\figpath/abl/#1}}
\newcommand{\bl}[2]{\makebox[0.16\linewidth]{\shortstack{\tiny #1\\[0.5pt]\tiny #2}}}
\setlength{\tabcolsep}{0.5pt}
\renewcommand{\arraystretch}{0.5}
\begin{tabular}{ccccc@{\hspace{3pt}}c}
\rotatebox{90}{\scriptsize\hspace{0.1em}\cname{Blue Whale}} & \bi{eye_ds_m0_3.jpg} & \bi{eye_ds_m1_3.jpg} & \bi{eye_ds_m2_3.jpg} & \bi{eye_ds_m3_3.jpg} & \bi{eye_ds_sq_3.jpg}\\
\rotatebox{90}{\scriptsize\hspace{0.4em}\cname{Wine Cat}} & \bi{eye_wine_m0_3.jpg} & \bi{eye_wine_m1_3.jpg} & \bi{eye_wine_m2_3.jpg} & \bi{eye_wine_m3_3.jpg} & \bi{eye_wine_sq_3.jpg}\\[1pt]
 & \bl{(a) mesh}{midline} & \bl{(b) mesh}{curvature} & \bl{(c) mesh}{guide} & \bl{(d) mesh}{curv.\,+\,guide} & \bl{(e) foreground}{green label (ours)}
\end{tabular}
\caption{\textbf{Additional blink ablation} of two more characters at the fully closed frame. Columns follow \cref{fig:abl-eyes}.}
\label{fig:supp-eyes}
\end{figure}

\begin{figure}[!htbp]
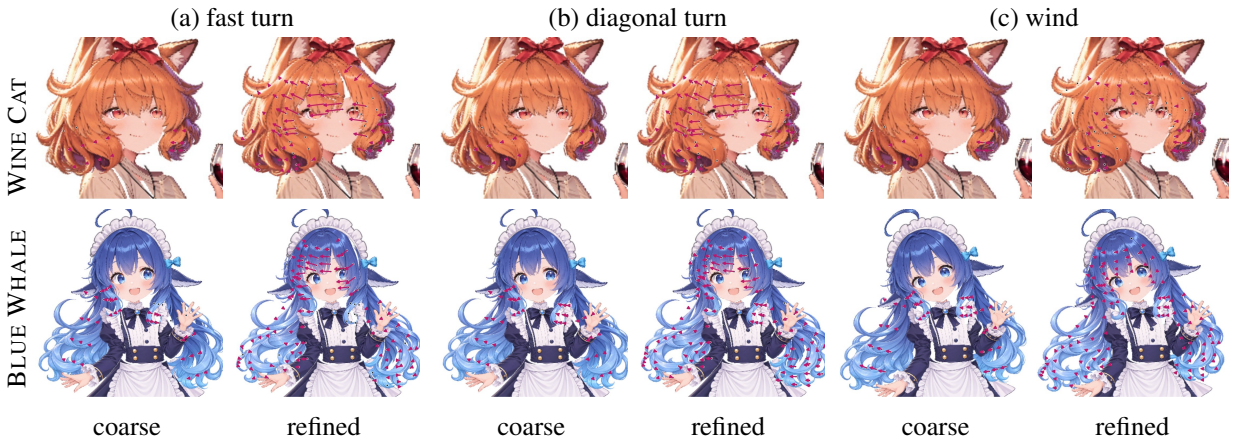

\centering
\newcommand{\hw}[1]{\arxivfigure[width=0.152\linewidth]{\figpath/hair/hair_wine-cat_#1.jpg}}
\newcommand{\hd}[1]{\arxivfigure[width=0.152\linewidth]{\figpath/hair/hair_ds_#1.jpg}}
\setlength{\tabcolsep}{0.5pt}
\renewcommand{\arraystretch}{0.6}
\begin{tabular}{@{}c cc@{\hspace{3pt}}cc@{\hspace{3pt}}cc@{}}
 & \multicolumn{2}{c}{\tiny (a) fast turn} & \multicolumn{2}{c}{\tiny (b) diagonal turn} & \multicolumn{2}{c}{\tiny (c) wind}\\
\rotatebox{90}{\tiny\hspace{0.05em}\cname{Wine Cat}} & \hw{coarse_0049} & \hw{fine_0049} & \hw{coarse_0230} & \hw{fine_0230} & \hw{coarse_0424} & \hw{fine_0424}\\
\rotatebox{90}{\tiny\hspace{0.3em}\cname{Blue Whale}} & \hd{coarse_0051} & \hd{fine_0051} & \hd{coarse_0229} & \hd{fine_0229} & \hd{coarse_0447} & \hd{fine_0447}\\
 & \tiny coarse & \tiny refined & \tiny coarse & \tiny refined & \tiny coarse & \tiny refined
\end{tabular}
\caption{\textbf{Hair refinement ablation} of two characters. Arrows run from each hair node's target to its simulated position. Refined strands follow (a)~a fast turn, (b)~a diagonal turn and (c)~wind, while coarse hair layers barely move.}
\label{fig:hair}
\end{figure}

\cref{fig:supp-head,fig:supp-eyes} repeat the head-turn and blink ablations of \cref{sec:exp-ablation} on two more characters. \cref{fig:hair} shows the hair refinement ablation.

\paragraph{\texorpdfstring{Runtime speed.}{Runtime speed.}}
The physics runs 120 steps per second, so each step must finish within $1/120$\,s, or 8.3\,ms. A step poses the rig, that is, computes all bone transforms and the hair and cloth targets from the joint angles, and then runs 8 XPBD iterations. With the joint coupling of \cref{sec:supp-xpbd}, hair and cloth also turn the bones they hang from. This coupling needs the derivatives of the targets with respect to the joint angles, and every iteration that changes a joint angle needs a new pose and new derivatives.

We speed up the runtime in two ways and keep the authored assets, the step size and the iteration count. First, within one step the optimized runtime reuses the samples of bones, brushes and rest shapes, re-evaluates only the surfaces that depend on moved bones, and differentiates targets analytically for joints without reaction. It also skips a new pose while no joint angle has moved by more than $10^{-12}$\,rad and no target by more than $10^{-9}$\,px since the last pose. A final pose then checks the targets within $10^{-9}$\,px, or the step reruns without skipping. Over 22,800 steps, its output matches the unoptimized runtime within $10^{-10}$\,px. Second, our runtime uses one-way driving by default. Animation, user poses and inverse kinematics set the bones, physics moves hair and cloth around their targets, and the reaction angles stay zero, so no iteration needs a new pose or derivatives. Two-way coupling remains an option.

\cref{tab:runtime} compares the three runtimes. The unoptimized runtime exceeds the budget, and the optimized runtime meets it in play. During a head turn, hair that hangs from the head makes two-way coupling pose the rig after every iteration, so even the optimized runtime exceeds the budget and the head turn stutters. One-way driving always meets the budget and moves rendered vertices by at most 3.0\,px.

\begin{table}[t]
\centering
\footnotesize
\setlength{\tabcolsep}{4pt}
\begin{tabular}{@{}llcccc@{}}
\toprule
Input & Runtime & FPS\,$\uparrow$ & Step (ms)\,$\downarrow$ & Poses & FD\\
\midrule
\multirow{3}{*}{\begin{tabular}{@{}l@{}}\cname{Blue Whale}\\play\end{tabular}} & unoptimized & 5.2 & 32.9 & 4.9 & 705\\
 & two-way & 21.9 & 5.8 & 1.5 & 28\\
 & one-way & 36.6 & 3.2 & 1 & 0\\
\midrule
\multirow{3}{*}{\begin{tabular}{@{}l@{}}\cname{Blue Whale}\\head turn\end{tabular}} & unoptimized & 2.5 & 51.6 & 9 & 1287\\
 & two-way & 7.9 & 14.2 & 10 & 198\\
 & one-way & 28.5 & 4.7 & 1 & 0\\
\midrule
\multirow{3}{*}{\begin{tabular}{@{}l@{}}\cname{Wine Cat}\\play\end{tabular}} & unoptimized & 17.5 & 8.5 & 1 & 82\\
 & two-way & 47.4 & 3.1 & 1 & 2\\
 & one-way & 55.6 & 2.0 & 1 & 0\\
\midrule
\multirow{3}{*}{\begin{tabular}{@{}l@{}}\cname{Wine Cat}\\head turn\end{tabular}} & unoptimized & 15.9 & 9.8 & 1 & 82\\
 & two-way & 45.3 & 3.9 & 1 & 2\\
 & one-way & 49.3 & 2.8 & 1 & 0\\
\bottomrule
\end{tabular}
\caption{\textbf{Runtime speed} on the same input. Unoptimized is the runtime before the optimizations above, with two-way coupling. Two-way and one-way use the optimized runtime. Play loops the 4\,s animation of each character, in which the head tilts by up to $11^\circ$ (\cname{Blue Whale}) or $16^\circ$ (\cname{Wine Cat}) and returns while the tail swings. Head turn adds a cursor that the head turns toward. The cursor jumps to a new point every second for Step, Poses and FD, and stays still for FPS. FPS is the frame rate of the full viewer in Chromium with software WebGL, as the mean of two runs. Step is the mean CPU time of one physics step. Poses counts the rig poses of one step, including the final check, and FD its finite-difference pairs for target derivatives. All timings come from one machine.}
\label{tab:runtime}
\end{table}

\subsection{\texorpdfstring{Repeated self-review in one context}{Repeated self-review in one context}}

\label{sec:supp-rounds}

\begin{figure}[!htbp]
\centering
\tikzset{stbad/.style={draw=stmark,line width=1.1pt},stref/.style={draw=stmark,line width=0.9pt,dash pattern=on 2.4pt off 1.6pt},
  sthalo/.style={draw=white,line width=2.6pt,opacity=0.8},
  sttag/.style={fill=stmark,text=white,font=\sffamily\bfseries\fontsize{5.5}{6}\selectfont,inner sep=1.3pt,rounded corners=1.2pt}}
\newcommand{\rdim}[2]{\begin{tikzpicture}[baseline=(img.center)]
  \node[inner sep=0] (img) at (0,0) {\arxivfigure[width=0.26\linewidth]{\figpath/fxloop/#1_head.jpg}};
  \begin{scope}[shift={(img.south west)},x={($(img.south east)-(img.south west)$)},y={($(img.north west)-(img.south west)$)}]#2\end{scope}
  \end{tikzpicture}}
\newcommand{\hairbox}[1]{\draw[sthalo,rounded corners=2.5pt] (0.20,0.11) rectangle (0.40,0.55);\draw[#1,rounded corners=2.5pt] (0.20,0.11) rectangle (0.40,0.55);}
\newcommand{\eyebox}[1]{\draw[sthalo,rounded corners=2.5pt] (0.42,0.36) rectangle (0.76,0.78);\draw[#1,rounded corners=2.5pt] (0.42,0.36) rectangle (0.76,0.78);}
\newcommand{\rlab}[3]{\shortstack{\scriptsize Round #1\\[1pt]\tiny #2\,dB, SSIM #3}}
\newcommand{\hairtag}{\node[sttag,anchor=north] at (0.30,0.10) {no hair swing};\node[sttag,anchor=south] at (0.59,0.80) {eyes redrawn};}
\setlength{\tabcolsep}{1pt}
\renewcommand{\arraystretch}{0.6}
\begin{tabular}{ccc}
\rdim{video}{\hairbox{stref}\eyebox{stref}} & \rdim{r01}{\hairbox{stbad}\eyebox{stbad}\hairtag} & \rdim{r02}{\hairbox{stbad}\eyebox{stbad}}\\
\scriptsize Video & \rlab{1}{18.17}{0.627} & \rlab{2}{18.17}{0.627}\\[3pt]
\rdim{r04}{\hairbox{stbad}\eyebox{stbad}} & \rdim{r07}{\hairbox{stbad}\eyebox{stbad}} & \rdim{r10}{\hairbox{stbad}\eyebox{stbad}\hairtag}\\
\rlab{4}{17.96}{0.618} & \rlab{7}{18.04}{0.622} & \rlab{10}{18.02}{0.622}
\end{tabular}\\[4pt]
\begin{tikzpicture}[x=0.052\linewidth,y=1cm]
\draw[black!55,line width=0.5pt,-{Stealth[length=3pt]}] (0,0) -- (14.2,0);
\foreach \h in {0,2,...,14}{\draw[black!55,line width=0.4pt] (\h,0) -- (\h,-0.06);\node[font=\sffamily\fontsize{5.5}{6}\selectfont,text=black!60,anchor=north] at (\h,-0.07) {\h};}
\node[font=\sffamily\fontsize{5.5}{6}\selectfont,text=black!60,anchor=west] at (14.3,-0.13) {agent hours};
\node[font=\sffamily\fontsize{5.5}{6}\selectfont,text=black!60,anchor=east] at (-0.15,0.11) {round};
\node[font=\sffamily\fontsize{5.5}{6}\selectfont,text=black!60,anchor=east] at (-0.15,0.35) {tokens};
\fill[stmark] (1.57,0) circle (1.6pt);\node[font=\sffamily\fontsize{5.5}{6}\selectfont,text=black,anchor=south] at (1.57,0.06) {\bfseries 1};
\node[font=\sffamily\fontsize{5.5}{6}\selectfont,anchor=south] at (1.57,0.30) {20M};
\fill[stmark] (3.12,0) circle (1.6pt);\node[font=\sffamily\fontsize{5.5}{6}\selectfont,text=black,anchor=south] at (3.12,0.06) {\bfseries 2};
\node[font=\sffamily\fontsize{5.5}{6}\selectfont,anchor=south] at (3.12,0.30) {40M};
\fill[black!45] (4.30,0) circle (1.1pt);\node[font=\sffamily\fontsize{5.5}{6}\selectfont,text=black!50,anchor=south] at (4.30,0.06) {3};
\fill[stmark] (5.28,0) circle (1.6pt);\node[font=\sffamily\fontsize{5.5}{6}\selectfont,text=black,anchor=south] at (5.28,0.06) {\bfseries 4};
\node[font=\sffamily\fontsize{5.5}{6}\selectfont,anchor=south] at (5.28,0.30) {77M};
\fill[black!45] (6.51,0) circle (1.1pt);\node[font=\sffamily\fontsize{5.5}{6}\selectfont,text=black!50,anchor=south] at (6.51,0.06) {5};
\fill[black!45] (7.64,0) circle (1.1pt);\node[font=\sffamily\fontsize{5.5}{6}\selectfont,text=black!50,anchor=south] at (7.64,0.06) {6};
\fill[stmark] (9.54,0) circle (1.6pt);\node[font=\sffamily\fontsize{5.5}{6}\selectfont,text=black,anchor=south] at (9.54,0.06) {\bfseries 7};
\node[font=\sffamily\fontsize{5.5}{6}\selectfont,anchor=south] at (9.54,0.30) {151M};
\fill[black!45] (10.55,0) circle (1.1pt);\node[font=\sffamily\fontsize{5.5}{6}\selectfont,text=black!50,anchor=south] at (10.55,0.06) {8};
\fill[black!45] (11.70,0) circle (1.1pt);\node[font=\sffamily\fontsize{5.5}{6}\selectfont,text=black!50,anchor=south] at (11.70,0.06) {9};
\fill[stmark] (13.13,0) circle (1.6pt);\node[font=\sffamily\fontsize{5.5}{6}\selectfont,text=black,anchor=south] at (13.13,0.06) {\bfseries 10};
\node[font=\sffamily\fontsize{5.5}{6}\selectfont,anchor=south] at (13.13,0.30) {209M};
\end{tikzpicture}
\caption{\textbf{Repeated self-review in one context} on a character outside the eight, at frame 30 of each round. The drawing settles in round 1. The hair never swings out as in the video, although the reviewer reports weak hair motion in every round. Solid boxes mark errors, and dashed boxes the same regions of the video. PSNR and SSIM compare whole frames, including the background that the agent copies from the video, so they are not comparable with \cref{tab:video}. The timeline marks the cumulative agent hours and tokens after each round.}
\label{fig:supp-rounds}
\end{figure}
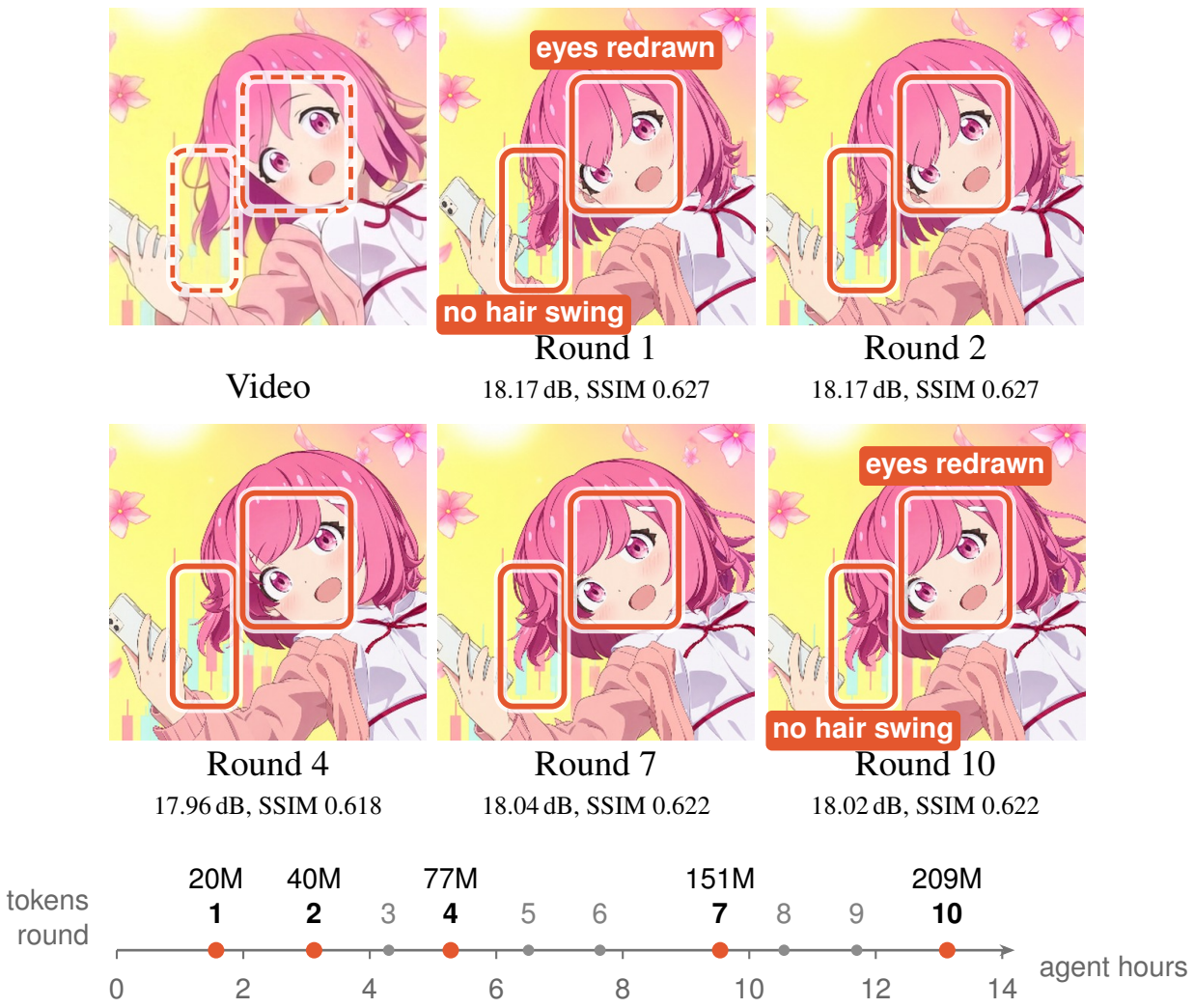

Our harness starts a new author for every repair. A simpler design keeps one agent and lets it revise its own character. We test this design on a character outside the eight. One agent receives the generated video with our authoring tools, schemas and runtime, and builds the whole character in a single context. After each of ten rounds, a reviewer writes notes, and the same agent revises the character. The character stops improving after the first round, although the ten rounds use 209 million tokens in 13 agent hours (\cref{fig:supp-rounds}).

\subsection{\texorpdfstring{Characters without the harness}{Characters without the harness}}

\label{sec:supp-noharness}

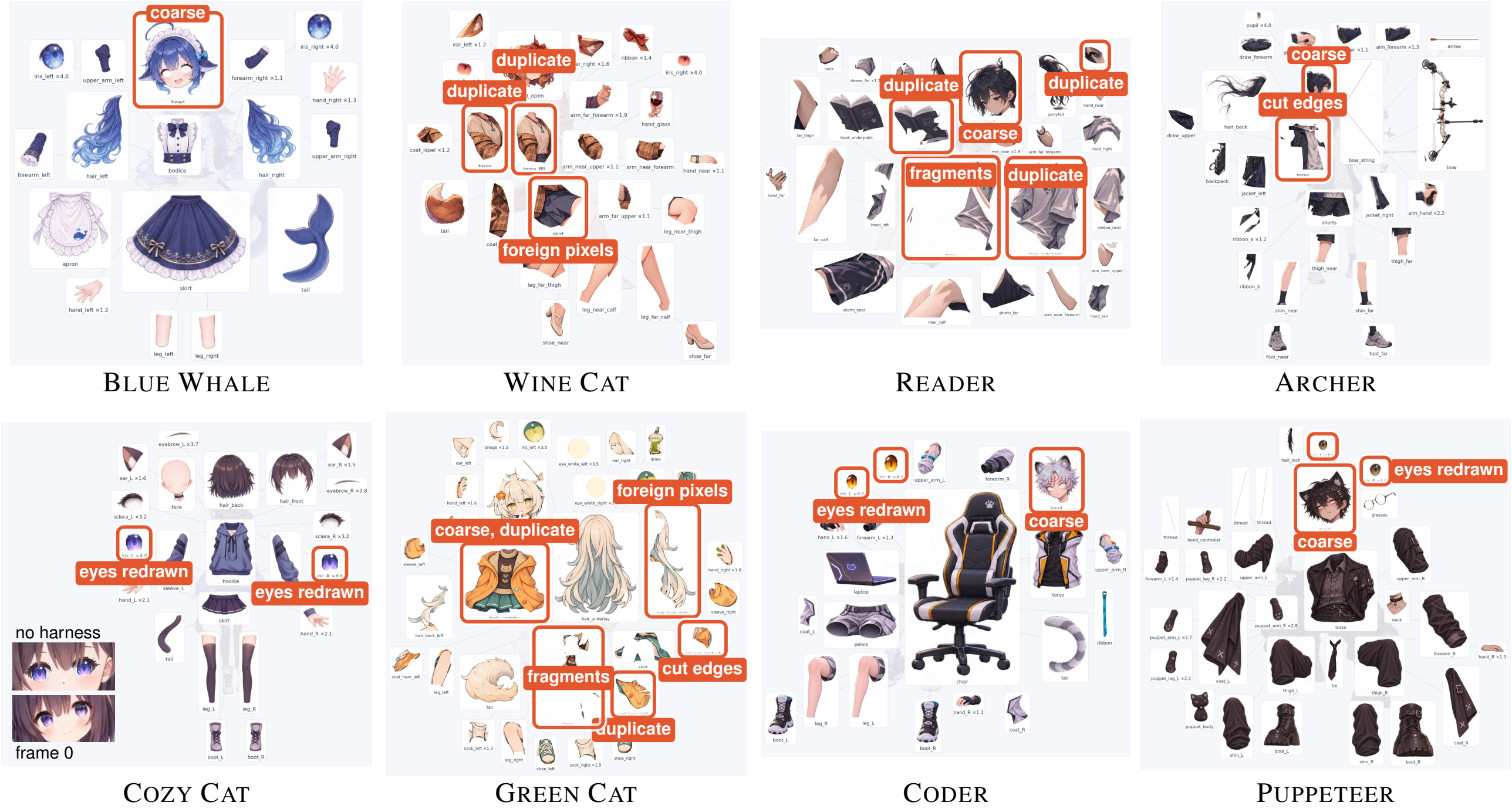
\begin{figure*}[p]
\centering
\def\nhTileWidth{0.239\textwidth}\def\nhTileHeight{4.1cm}
\tikzset{stbad/.style={draw=stmark,line width=1.1pt},sthalo/.style={draw=white,line width=2.6pt,opacity=0.8},
  sttag/.style={fill=stmark,text=white,font=\sffamily\bfseries\fontsize{5.5}{6}\selectfont,inner sep=1.3pt,rounded corners=1.2pt}}
\newcommand{\nhim}[3]{\begin{tikzpicture}[baseline=(img.center)]\gdef\nhTagCount{0}
  \node[inner sep=0,anchor=south west] (img) at (0,0) {\arxivfigure[#1]{\figpath/noharness/#2.jpg}};
  \node[inner sep=0,minimum width=\nhTileWidth,minimum height=\nhTileHeight] (tile) at (img.center) {};
  \begin{scope}[x={(img.south east)},y={(img.north west)}]#3\end{scope}\end{tikzpicture}}
\newcommand{\bad}[4]{\draw[sthalo] (#1,#2) ellipse [x radius=#3,y radius=#4];\draw[stbad] (#1,#2) ellipse [x radius=#3,y radius=#4];}
\newcommand{\cardbox}[4]{\draw[sthalo,rounded corners=2pt] (#1,#2) rectangle (#3,#4);\draw[stbad,rounded corners=2pt] (#1,#2) rectangle (#3,#4);}
\newcommand{\ptr}[2]{\draw[white,line width=2.4pt,-{Stealth[length=5pt]}] (#1) -- (#2);\draw[stmark,line width=1.3pt,-{Stealth[length=4.5pt]}] (#1) -- (#2);}
\newcommand{\nhbounds}[1]{%
  \pgfextractx{\dimen0}{\pgfpointanchor{#1}{west}}\edef\nhax{\the\dimen0}%
  \pgfextractx{\dimen0}{\pgfpointanchor{#1}{east}}\edef\nhbx{\the\dimen0}%
  \pgfextracty{\dimen0}{\pgfpointanchor{#1}{south}}\edef\nhay{\the\dimen0}%
  \pgfextracty{\dimen0}{\pgfpointanchor{#1}{north}}\edef\nhby{\the\dimen0}}
\newcommand{\sttagm}[3]{\begingroup
  \node[sttag,#1,overlay,fill=none,draw=none] (tagmeasure) at (#2) {\phantom{#3}};
  \pgfextractx{\dimen0}{\pgfpointdiff{\pgfpointanchor{tile}{west}}{\pgfpointanchor{tagmeasure}{west}}}%
  \pgfextractx{\dimen2}{\pgfpointdiff{\pgfpointanchor{tile}{east}}{\pgfpointanchor{tagmeasure}{east}}}%
  \pgfmathsetlengthmacro{\nhtagdx}{max(1pt-\the\dimen0,0pt)-max(\the\dimen2+1pt,0pt)}%
  \pgfextracty{\dimen0}{\pgfpointdiff{\pgfpointanchor{tile}{south}}{\pgfpointanchor{tagmeasure}{south}}}%
  \pgfextracty{\dimen2}{\pgfpointdiff{\pgfpointanchor{tile}{north}}{\pgfpointanchor{tagmeasure}{north}}}%
  \pgfmathsetlengthmacro{\nhtagdy}{max(1pt-\the\dimen0,0pt)-max(\the\dimen2+1pt,0pt)}%
  \nhbounds{tile}\let\nhtileay\nhay\let\nhtileby\nhby
  \gdef\nhChosen{0}\xdef\nhFinalDy{\nhtagdy}%
  \foreach\nhoffset in {0,10,-10,20,-20,30,-30,40,-40,50,-50,60,-60,70,-70,80,-80}{%
    \ifnum\nhChosen=0
      \pgfmathsetlengthmacro{\nhtestdy}{\nhtagdy+\nhoffset pt}%
      \node[sttag,#1,overlay,fill=none,draw=none,xshift=\nhtagdx,yshift=\nhtestdy] (tagcandidate) at (#2) {\phantom{#3}};
      \nhbounds{tagcandidate}\let\nhAx\nhax\let\nhBx\nhbx\let\nhAy\nhay\let\nhBy\nhby
      \pgfmathtruncatemacro{\nhinside}{(\nhAy>=\nhtileay+0.95pt)*(\nhBy<=\nhtileby-0.95pt)}%
      \xdef\nhFree{\nhinside}%
      \ifnum\nhTagCount>0
        \foreach\nhprevious in {1,...,\nhTagCount}{%
          \nhbounds{tag-\nhprevious}%
          \pgfmathtruncatemacro{\nhcollision}{(\nhAx<\nhbx+1pt)*(\nhBx>\nhax-1pt)*(\nhAy<\nhby+1pt)*(\nhBy>\nhay-1pt)}%
          \ifnum\nhcollision=1\gdef\nhFree{0}\fi}%
      \fi
      \ifnum\nhFree=1\gdef\nhChosen{1}\xdef\nhFinalDy{\nhtestdy}\fi
    \fi}%
  \ifnum\nhChosen=0\typeout{NH-COLLISION-UNRESOLVED: #3}\fi
  \pgfmathtruncatemacro{\nhnext}{\nhTagCount+1}\xdef\nhTagCount{\nhnext}%
  \node[sttag,#1,xshift=\nhtagdx,yshift=\nhFinalDy] (tag-\nhTagCount) at (#2) {#3};
  \pgfextractx{\dimen0}{\pgfpointdiff{\pgfpointanchor{tile}{west}}{\pgfpointanchor{tag-\nhTagCount}{west}}}%
  \pgfextractx{\dimen2}{\pgfpointdiff{\pgfpointanchor{tag-\nhTagCount}{east}}{\pgfpointanchor{tile}{east}}}%
  \pgfextracty{\dimen4}{\pgfpointdiff{\pgfpointanchor{tile}{south}}{\pgfpointanchor{tag-\nhTagCount}{south}}}%
  \pgfextracty{\dimen6}{\pgfpointdiff{\pgfpointanchor{tag-\nhTagCount}{north}}{\pgfpointanchor{tile}{north}}}%
  \typeout{NH-TAG: #3 | \the\dimen0,\the\dimen2,\the\dimen4,\the\dimen6}%
\endgroup}
\setlength{\tabcolsep}{1.5pt}
\begin{tabular}{@{}cccc@{}}
\nhim{height=4.1cm,width=0.239\textwidth,keepaspectratio}{exploded_ds}{\cardbox{0.353}{0.71}{0.6}{0.968}\sttagm{anchor=south}{0.476,0.968}{coarse}} & \nhim{height=4.1cm,width=0.239\textwidth,keepaspectratio}{exploded_wine-cat}{\cardbox{0.187}{0.534}{0.318}{0.715}\sttagm{anchor=south}{0.252,0.715}{duplicate}\cardbox{0.338}{0.527}{0.467}{0.715}\sttagm{anchor=south}{0.402,0.715}{duplicate}\cardbox{0.39}{0.349}{0.562}{0.516}\sttagm{anchor=north}{0.476,0.349}{foreign pixels}} & \nhim{height=4.1cm,width=0.239\textwidth,keepaspectratio}{exploded_koke-book}{\cardbox{0.54}{0.701}{0.7}{0.951}\sttagm{anchor=north}{0.62,0.701}{coarse}\cardbox{0.665}{0.245}{0.873}{0.589}\sttagm{anchor=south}{0.769,0.589}{duplicate}\cardbox{0.385}{0.243}{0.643}{0.593}\sttagm{anchor=south}{0.514,0.593}{fragments}\cardbox{0.352}{0.606}{0.517}{0.788}\sttagm{anchor=south}{0.434,0.788}{duplicate}\cardbox{0.864}{0.884}{0.94}{0.987}\sttagm{anchor=north}{0.902,0.884}{duplicate}} & \nhim{height=4.1cm,width=0.239\textwidth,keepaspectratio}{exploded_koke-bow}{\cardbox{0.432}{0.692}{0.529}{0.826}\sttagm{anchor=south}{0.48,0.826}{coarse}\cardbox{0.352}{0.51}{0.511}{0.682}\sttagm{anchor=south}{0.431,0.682}{cut edges}}\\
\small\cname{Blue Whale} & \small\cname{Wine Cat} & \small\cname{Reader} & \small\cname{Archer}\\[3pt]
\nhim{height=4.1cm,width=0.239\textwidth,keepaspectratio}{exploded_cozy-cat}{\cardbox{0.315}{0.597}{0.404}{0.694}\sttagm{anchor=north}{0.359,0.597}{eyes redrawn}\cardbox{0.841}{0.538}{0.931}{0.635}\sttagm{anchor=north}{0.886,0.538}{eyes redrawn}\node[anchor=south west,inner sep=0] (eo) at (0.03,0.07) {\arxivfigure[width=1.15cm]{}};
\node[anchor=south west,inner sep=0] (en) at (0.03,0.22) {\arxivfigure[width=1.15cm]{}};
\node[anchor=north west,font=\sffamily\fontsize{5.5}{6}\selectfont,inner sep=1pt] at (eo.south west) {frame 0};
\node[anchor=south west,font=\sffamily\fontsize{5.5}{6}\selectfont,inner sep=1pt] at (en.north west) {no harness};} & \nhim{height=4.1cm,width=0.239\textwidth,keepaspectratio}{exploded_green-cat}{\cardbox{0.211}{0.424}{0.45}{0.638}\sttagm{anchor=south}{0.331,0.638}{coarse, duplicate}\cardbox{0.627}{0.162}{0.744}{0.286}\sttagm{anchor=north}{0.686,0.162}{duplicate}\cardbox{0.721}{0.437}{0.868}{0.745}\sttagm{anchor=south}{0.794,0.745}{foreign pixels}\cardbox{0.813}{0.327}{0.942}{0.424}\sttagm{anchor=north}{0.877,0.327}{cut edges}\cardbox{0.411}{0.134}{0.602}{0.409}\sttagm{anchor=north}{0.507,0.134}{fragments}} & \nhim{height=4.1cm,width=0.239\textwidth,keepaspectratio}{exploded_tira-coding}{\cardbox{0.728}{0.75}{0.869}{0.946}\sttagm{anchor=north}{0.798,0.75}{coarse}\cardbox{0.204}{0.793}{0.29}{0.886}\cardbox{0.309}{0.845}{0.395}{0.946}\sttagm{anchor=north}{0.30,0.793}{eyes redrawn}} & \nhim{height=4.1cm,width=0.239\textwidth,keepaspectratio}{exploded_hongwen}{\cardbox{0.419}{0.673}{0.578}{0.866}\sttagm{anchor=north}{0.499,0.673}{coarse}\cardbox{0.454}{0.883}{0.531}{0.955}\cardbox{0.596}{0.81}{0.674}{0.888}\sttagm{anchor=west}{0.684,0.849}{eyes redrawn}}\\
\small\cname{Cozy Cat} & \small\cname{Green Cat} & \small\cname{Coder} & \small\cname{Puppeteer}\\[3pt]
\end{tabular}
\caption{\textbf{Parts without the harness} as the agent delivers them. Boxes mark layers that merge several parts (coarse), content repeated in two layers (duplicate), pixels of other parts (foreign pixels), cut edges and scattered fragments. The inset compares the redrawn eyes of \cname{Cozy Cat} with frame~0.}
\label{fig:nh-parts}
\end{figure*}

\begin{figure*}[p]
\centering
\tikzset{stbad/.style={draw=stmark,line width=1.1pt},sthalo/.style={draw=white,line width=2.6pt,opacity=0.8},
  sttag/.style={fill=stmark,text=white,font=\sffamily\bfseries\fontsize{5.5}{6}\selectfont,inner sep=1.3pt,rounded corners=1.2pt}}
\newcommand{\nhim}[3]{\begin{tikzpicture}[baseline=(img.center)]\gdef\nhTagCount{0}
  \node[inner sep=0,anchor=south west] (img) at (0,0) {\arxivfigure[#1]{\figpath/noharness/#2.jpg}};
  \node[inner sep=0,minimum width=\nhTileWidth,minimum height=\nhTileHeight] (tile) at (img.center) {};
  \begin{scope}[x={(img.south east)},y={(img.north west)}]#3\end{scope}\end{tikzpicture}}
\newcommand{\bad}[4]{\pgfmathsetmacro\stxa{max(#1-#3,0.04)}\pgfmathsetmacro\stya{max(#2-#4,0.03)}\pgfmathsetmacro\stxb{min(#1+#3,0.96)}\pgfmathsetmacro\styb{min(#2+#4,0.97)}\draw[sthalo,rounded corners=2.5pt] ([shift={(-3pt,-3pt)}]\stxa,\stya) rectangle ([shift={(3pt,3pt)}]\stxb,\styb);\draw[stbad,rounded corners=2.5pt] ([shift={(-3pt,-3pt)}]\stxa,\stya) rectangle ([shift={(3pt,3pt)}]\stxb,\styb);}
\newcommand{\cardbox}[4]{\draw[sthalo,rounded corners=2pt] (#1,#2) rectangle (#3,#4);\draw[stbad,rounded corners=2pt] (#1,#2) rectangle (#3,#4);}
\newcommand{\ptr}[2]{\draw[white,line width=2.4pt,-{Stealth[length=5pt]}] (#1) -- (#2);\draw[stmark,line width=1.3pt,-{Stealth[length=4.5pt]}] (#1) -- (#2);}
\tikzset{stref/.style={draw=stmark,line width=0.9pt,dash pattern=on 2.4pt off 1.6pt}}
\newcommand{\refm}[4]{\pgfmathsetmacro\stxa{max(#1-#3,0.04)}\pgfmathsetmacro\stya{max(#2-#4,0.03)}\pgfmathsetmacro\stxb{min(#1+#3,0.96)}\pgfmathsetmacro\styb{min(#2+#4,0.97)}\draw[sthalo,rounded corners=2.5pt] ([shift={(-3pt,-3pt)}]\stxa,\stya) rectangle ([shift={(3pt,3pt)}]\stxb,\styb);\draw[stref,rounded corners=2.5pt] ([shift={(-3pt,-3pt)}]\stxa,\stya) rectangle ([shift={(3pt,3pt)}]\stxb,\styb);}
\newcommand{\nhbounds}[1]{%
  \pgfextractx{\dimen0}{\pgfpointanchor{#1}{west}}\edef\nhax{\the\dimen0}%
  \pgfextractx{\dimen0}{\pgfpointanchor{#1}{east}}\edef\nhbx{\the\dimen0}%
  \pgfextracty{\dimen0}{\pgfpointanchor{#1}{south}}\edef\nhay{\the\dimen0}%
  \pgfextracty{\dimen0}{\pgfpointanchor{#1}{north}}\edef\nhby{\the\dimen0}}
\newcommand{\sttagm}[3]{\begingroup
  \node[sttag,#1,overlay,fill=none,draw=none] (tagmeasure) at (#2) {\phantom{#3}};
  \pgfextractx{\dimen0}{\pgfpointdiff{\pgfpointanchor{tile}{west}}{\pgfpointanchor{tagmeasure}{west}}}%
  \pgfextractx{\dimen2}{\pgfpointdiff{\pgfpointanchor{tile}{east}}{\pgfpointanchor{tagmeasure}{east}}}%
  \pgfmathsetlengthmacro{\nhtagdx}{max(1pt-\the\dimen0,0pt)-max(\the\dimen2+1pt,0pt)}%
  \pgfextracty{\dimen0}{\pgfpointdiff{\pgfpointanchor{tile}{south}}{\pgfpointanchor{tagmeasure}{south}}}%
  \pgfextracty{\dimen2}{\pgfpointdiff{\pgfpointanchor{tile}{north}}{\pgfpointanchor{tagmeasure}{north}}}%
  \pgfmathsetlengthmacro{\nhtagdy}{max(1pt-\the\dimen0,0pt)-max(\the\dimen2+1pt,0pt)}%
  \nhbounds{tile}\let\nhtileay\nhay\let\nhtileby\nhby
  \gdef\nhChosen{0}\xdef\nhFinalDy{\nhtagdy}%
  \foreach\nhoffset in {0,10,-10,20,-20,30,-30,40,-40,50,-50,60,-60,70,-70,80,-80}{%
    \ifnum\nhChosen=0
      \pgfmathsetlengthmacro{\nhtestdy}{\nhtagdy+\nhoffset pt}%
      \node[sttag,#1,overlay,fill=none,draw=none,xshift=\nhtagdx,yshift=\nhtestdy] (tagcandidate) at (#2) {\phantom{#3}};
      \nhbounds{tagcandidate}\let\nhAx\nhax\let\nhBx\nhbx\let\nhAy\nhay\let\nhBy\nhby
      \pgfmathtruncatemacro{\nhinside}{(\nhAy>=\nhtileay+0.95pt)*(\nhBy<=\nhtileby-0.95pt)}%
      \xdef\nhFree{\nhinside}%
      \ifnum\nhTagCount>0
        \foreach\nhprevious in {1,...,\nhTagCount}{%
          \nhbounds{tag-\nhprevious}%
          \pgfmathtruncatemacro{\nhcollision}{(\nhAx<\nhbx+1pt)*(\nhBx>\nhax-1pt)*(\nhAy<\nhby+1pt)*(\nhBy>\nhay-1pt)}%
          \ifnum\nhcollision=1\gdef\nhFree{0}\fi}%
      \fi
      \ifnum\nhFree=1\gdef\nhChosen{1}\xdef\nhFinalDy{\nhtestdy}\fi
    \fi}%
  \ifnum\nhChosen=0\typeout{NH-COLLISION-UNRESOLVED: #3}\fi
  \pgfmathtruncatemacro{\nhnext}{\nhTagCount+1}\xdef\nhTagCount{\nhnext}%
  \node[sttag,#1,xshift=\nhtagdx,yshift=\nhFinalDy] (tag-\nhTagCount) at (#2) {#3};
  \pgfextractx{\dimen0}{\pgfpointdiff{\pgfpointanchor{tile}{west}}{\pgfpointanchor{tag-\nhTagCount}{west}}}%
  \pgfextractx{\dimen2}{\pgfpointdiff{\pgfpointanchor{tag-\nhTagCount}{east}}{\pgfpointanchor{tile}{east}}}%
  \pgfextracty{\dimen4}{\pgfpointdiff{\pgfpointanchor{tile}{south}}{\pgfpointanchor{tag-\nhTagCount}{south}}}%
  \pgfextracty{\dimen6}{\pgfpointdiff{\pgfpointanchor{tag-\nhTagCount}{north}}{\pgfpointanchor{tile}{north}}}%
  \typeout{NH-TAG: #3 | \the\dimen0,\the\dimen2,\the\dimen4,\the\dimen6}%
\endgroup}
\begin{minipage}[t]{0.492\textwidth}
\centering
\def\nhTileWidth{0.18\linewidth}\def\nhTileHeight{2.05cm}
\setlength{\tabcolsep}{0.35pt}
\begin{tabular}[t]{@{}ccccc@{\hspace{2pt}}c@{}}
 & \fontsize{5.5}{6}\selectfont (a) frame 0 & \fontsize{5.5}{6}\selectfont (b) rest & \fontsize{5.5}{6}\selectfont (c) drag 1 & \fontsize{5.5}{6}\selectfont (d) drag 2 & \begin{tabular}{@{}c@{}}\fontsize{5.5}{6}\selectfont (e) cursor\\\fontsize{5.5}{6}\selectfont left, right\end{tabular}\\
\raisebox{-0.5\height}{\rotatebox{90}{\scriptsize\cname{Blue Whale}}} & \nhim{height=2.05cm,width=0.18\linewidth,keepaspectratio}{ds_frame0}{\refm{0.38}{0.755}{0.1}{0.035}} & \nhim{height=2.05cm,width=0.18\linewidth,keepaspectratio}{ds_rest}{\bad{0.43}{0.772}{0.13}{0.035}\sttagm{anchor=south}{0.43,0.81}{eyes redrawn}\sttagm{anchor=south}{0.5,0.015}{frontal pose}} & \nhim{height=2.05cm,width=0.18\linewidth,keepaspectratio}{ds_wrist}{\bad{0.655}{0.602}{0.11}{0.089}\ptr{0.672,0.598}{0.489,0.686}\sttagm{anchor=south}{0.655,0.691}{hand detaches}} & \nhim{height=2.05cm,width=0.18\linewidth,keepaspectratio}{ds_cloth}{\bad{0.416}{0.263}{0.44}{0.142}\ptr{0.201,0.195}{0.052,0.242}\sttagm{anchor=north}{0.416,0.121}{rigid skirt flap}} & \begingroup\def\nhTileWidth{0.15\linewidth}\def\nhTileHeight{1cm}\begin{tabular}{@{}c@{}}\nhim{height=1cm,width=0.15\linewidth,keepaspectratio}{ds_turn_left}{}\\[1pt]\nhim{height=1cm,width=0.15\linewidth,keepaspectratio}{ds_turn_right}{}\end{tabular}\endgroup\\[3pt]
\raisebox{-0.5\height}{\rotatebox{90}{\scriptsize\cname{Wine Cat}}} & \nhim{height=2.05cm,width=0.18\linewidth,keepaspectratio}{wine-cat_frame0}{} & \nhim{height=2.05cm,width=0.18\linewidth,keepaspectratio}{wine-cat_rest}{} & \nhim{height=2.05cm,width=0.18\linewidth,keepaspectratio}{wine-cat_wrist}{\bad{0.458}{0.627}{0.254}{0.114}\ptr{0.557,0.572}{0.355,0.666}\sttagm{anchor=north}{0.458,0.513}{sleeve tears}} & \nhim{height=2.05cm,width=0.18\linewidth,keepaspectratio}{wine-cat_cloth}{\bad{0.331}{0.477}{0.103}{0.11}\ptr{0.304,0.421}{0.468,0.481}\sttagm{anchor=north}{0.331,0.367}{hem shears}} & \begingroup\def\nhTileWidth{0.15\linewidth}\def\nhTileHeight{1cm}\begin{tabular}{@{}c@{}}\nhim{height=1cm,width=0.15\linewidth,keepaspectratio}{wine-cat_turn_left}{}\\[1pt]\nhim{height=1cm,width=0.15\linewidth,keepaspectratio}{wine-cat_turn_right}{}\end{tabular}\endgroup\\[3pt]
\raisebox{-0.5\height}{\rotatebox{90}{\scriptsize\cname{Cozy Cat}}} & \nhim{height=2.05cm,width=0.18\linewidth,keepaspectratio}{cozy-cat_frame0}{\refm{0.54}{0.794}{0.12}{0.03}} & \nhim{height=2.05cm,width=0.18\linewidth,keepaspectratio}{cozy-cat_rest}{\bad{0.515}{0.794}{0.13}{0.03}\sttagm{anchor=south}{0.515,0.83}{eyes redrawn}} & \nhim{height=2.05cm,width=0.18\linewidth,keepaspectratio}{cozy-cat_head}{\bad{0.505}{0.851}{0.276}{0.157}\ptr{0.514,0.794}{0.514,0.945}\sttagm{anchor=north}{0.505,0.694}{head detaches}} & \nhim{height=2.05cm,width=0.18\linewidth,keepaspectratio}{cozy-cat_wrist}{\bad{0.811}{0.564}{0.13}{0.136}\ptr{0.834,0.475}{0.407,0.602}\sttagm{anchor=north}{0.811,0.428}{arm folds}} & \begingroup\def\nhTileWidth{0.15\linewidth}\def\nhTileHeight{1cm}\begin{tabular}{@{}c@{}}\nhim{height=1cm,width=0.15\linewidth,keepaspectratio}{cozy-cat_turn_left}{}\\[1pt]\nhim{height=1cm,width=0.15\linewidth,keepaspectratio}{cozy-cat_turn_right}{}\end{tabular}\endgroup\\[3pt]
\raisebox{-0.5\height}{\rotatebox{90}{\scriptsize\cname{Green Cat}}} & \nhim{height=2.05cm,width=0.18\linewidth,keepaspectratio}{green-cat_frame0}{} & \nhim{height=2.05cm,width=0.18\linewidth,keepaspectratio}{green-cat_rest}{} & \nhim{height=2.05cm,width=0.18\linewidth,keepaspectratio}{green-cat_wrist}{\bad{0.37}{0.536}{0.107}{0.099}\ptr{0.45,0.558}{0.321,0.62}\sttagm{anchor=south}{0.37,0.635}{sleeve tears}} & \nhim{height=2.05cm,width=0.18\linewidth,keepaspectratio}{green-cat_cloth}{\bad{0.732}{0.359}{0.179}{0.102}\ptr{0.755,0.322}{0.884,0.377}\sttagm{anchor=north}{0.732,0.257}{coat tears}} & \begingroup\def\nhTileWidth{0.15\linewidth}\def\nhTileHeight{1cm}\begin{tabular}{@{}c@{}}\nhim{height=1cm,width=0.15\linewidth,keepaspectratio}{green-cat_turn_left}{}\\[1pt]\nhim{height=1cm,width=0.15\linewidth,keepaspectratio}{green-cat_turn_right}{}\end{tabular}\endgroup
\end{tabular}
\end{minipage}\hfill\begin{minipage}[t]{0.492\textwidth}
\centering
\def\nhTileWidth{0.18\linewidth}\def\nhTileHeight{2.05cm}
\setlength{\tabcolsep}{0.35pt}
\begin{tabular}[t]{@{}ccccc@{\hspace{2pt}}c@{}}
 & \fontsize{5.5}{6}\selectfont (a) frame 0 & \fontsize{5.5}{6}\selectfont (b) rest & \fontsize{5.5}{6}\selectfont (c) drag 1 & \fontsize{5.5}{6}\selectfont (d) drag 2 & \begin{tabular}{@{}c@{}}\fontsize{5.5}{6}\selectfont (e) cursor\\\fontsize{5.5}{6}\selectfont left, right\end{tabular}\\
\raisebox{-0.5\height}{\rotatebox{90}{\scriptsize\cname{Reader}}} & \nhim{height=2.05cm,width=0.18\linewidth,keepaspectratio}{koke-book_frame0}{} & \nhim{height=2.05cm,width=0.18\linewidth,keepaspectratio}{koke-book_rest}{} & \nhim{height=2.05cm,width=0.18\linewidth,keepaspectratio}{koke-book_wrist}{\bad{0.698}{0.502}{0.224}{0.214}\ptr{0.676,0.542}{0.566,0.613}\sttagm{anchor=north}{0.698,0.288}{arm breaks}} & \nhim{height=2.05cm,width=0.18\linewidth,keepaspectratio}{koke-book_cloth}{\bad{0.705}{0.312}{0.136}{0.084}\ptr{0.752,0.269}{0.846,0.323}\sttagm{anchor=north}{0.705,0.228}{hem tears}} & \begingroup\def\nhTileWidth{0.15\linewidth}\def\nhTileHeight{1cm}\begin{tabular}{@{}c@{}}\nhim{height=1cm,width=0.15\linewidth,keepaspectratio}{koke-book_turn_left}{}\\[1pt]\nhim{height=1cm,width=0.15\linewidth,keepaspectratio}{koke-book_turn_right}{}\end{tabular}\endgroup\\[3pt]
\raisebox{-0.5\height}{\rotatebox{90}{\scriptsize\cname{Archer}}} & \nhim{height=2.05cm,width=0.18\linewidth,keepaspectratio}{koke-bow_frame0}{} & \nhim{height=2.05cm,width=0.18\linewidth,keepaspectratio}{koke-bow_rest}{} & \nhim{height=2.05cm,width=0.18\linewidth,keepaspectratio}{koke-bow_wrist}{\bad{0.731}{0.73}{0.267}{0.277}\ptr{0.69,0.708}{0.497,0.773}\sttagm{anchor=north}{0.731,0.453}{loose fragment}} & \nhim{height=2.05cm,width=0.18\linewidth,keepaspectratio}{koke-bow_cloth}{\bad{0.584}{0.527}{0.08}{0.073}\ptr{0.586,0.485}{0.78,0.542}\sttagm{anchor=north}{0.584,0.454}{hem tears}} & \begingroup\def\nhTileWidth{0.15\linewidth}\def\nhTileHeight{1cm}\begin{tabular}{@{}c@{}}\nhim{height=1cm,width=0.15\linewidth,keepaspectratio}{koke-bow_turn_left}{}\\[1pt]\nhim{height=1cm,width=0.15\linewidth,keepaspectratio}{koke-bow_turn_right}{}\end{tabular}\endgroup\\[3pt]
\raisebox{-0.5\height}{\rotatebox{90}{\scriptsize\cname{Coder}}} & \nhim{height=2.05cm,width=0.18\linewidth,keepaspectratio}{tira-coding_frame0}{\refm{0.544}{0.819}{0.076}{0.027}\refm{0.4266}{0.4175}{0.299}{0.0678}} & \nhim{height=2.05cm,width=0.18\linewidth,keepaspectratio}{tira-coding_rest}{\bad{0.539}{0.814}{0.083}{0.027}\sttagm{anchor=south}{0.539,0.841}{eyes redrawn}\bad{0.4266}{0.4175}{0.299}{0.0678}\sttagm{anchor=north}{0.4266,0.3497}{shorts redrawn}} & \nhim{height=2.05cm,width=0.18\linewidth,keepaspectratio}{tira-coding_wrist}{\bad{0.366}{0.554}{0.095}{0.061}\ptr{0.383,0.535}{0.223,0.611}\sttagm{anchor=north}{0.366,0.493}{hand detaches}} & \nhim{height=2.05cm,width=0.18\linewidth,keepaspectratio}{tira-coding_cloth}{\bad{0.726}{0.423}{0.123}{0.055}\ptr{0.707,0.389}{0.866,0.448}\sttagm{anchor=north}{0.726,0.368}{hem shears}} & \begingroup\def\nhTileWidth{0.15\linewidth}\def\nhTileHeight{1cm}\begin{tabular}{@{}c@{}}\nhim{height=1cm,width=0.15\linewidth,keepaspectratio}{tira-coding_turn_left}{}\\[1pt]\nhim{height=1cm,width=0.15\linewidth,keepaspectratio}{tira-coding_turn_right}{}\end{tabular}\endgroup\\[3pt]
\raisebox{-0.5\height}{\rotatebox{90}{\scriptsize\cname{Puppeteer}}} & \nhim{height=2.05cm,width=0.18\linewidth,keepaspectratio}{hongwen_frame0}{} & \nhim{height=2.05cm,width=0.18\linewidth,keepaspectratio}{hongwen_rest}{} & \nhim{height=2.05cm,width=0.18\linewidth,keepaspectratio}{hongwen_wrist}{\bad{0.817}{0.526}{0.149}{0.207}\ptr{0.858,0.379}{0.719,0.445}\sttagm{anchor=north}{0.817,0.319}{arm behind coat}} & \nhim{height=2.05cm,width=0.18\linewidth,keepaspectratio}{hongwen_cloth}{\bad{0.883}{0.194}{0.103}{0.084}\ptr{0.864,0.109}{1.003,0.166}\sttagm{anchor=north}{0.883,0.11}{rigid flap}} & \begingroup\def\nhTileWidth{0.15\linewidth}\def\nhTileHeight{1cm}\begin{tabular}{@{}c@{}}\nhim{height=1cm,width=0.15\linewidth,keepaspectratio}{hongwen_turn_left}{}\\[1pt]\nhim{height=1cm,width=0.15\linewidth,keepaspectratio}{hongwen_turn_right}{}\end{tabular}\endgroup
\end{tabular}
\end{minipage}
\caption{\textbf{Interaction without the harness} in the interactive page each agent delivers. (a)~Frame~0 of the video. (b)~The page at rest. (c,\,d)~Two cursor drags, with arrows from press to release and boxes around the changed pixels. Dragged parts detach, fold or tear, and cloth bends as a rigid sheet. (e)~Moving the cursor left or right only shifts, scales or skews the flat head layers.}
\label{fig:nh-drag}
\end{figure*}
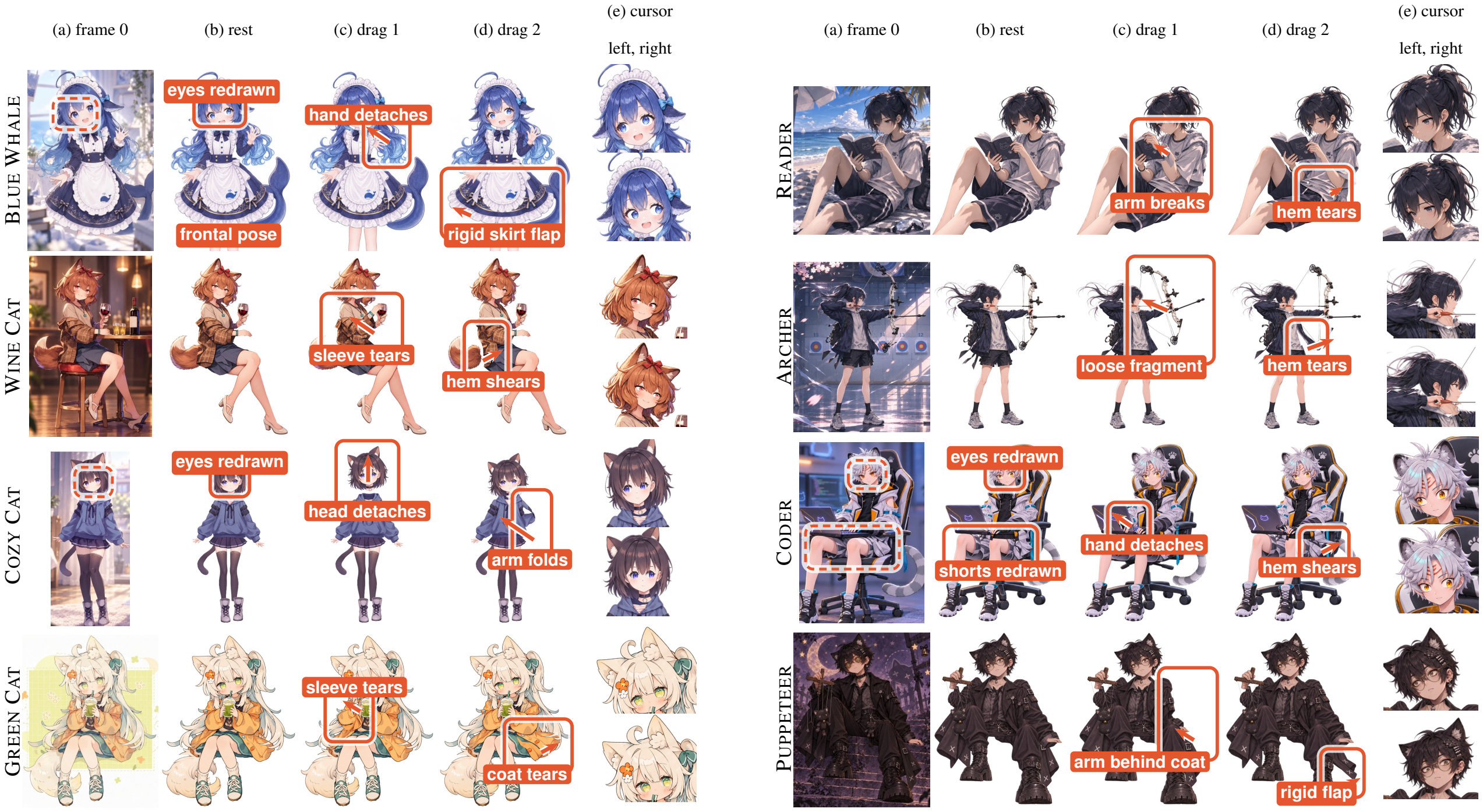

\cref{fig:nh-parts,fig:nh-drag} show the parts and interactive pages that the agent without our harness (\cref{sec:exp-compare}) delivers for the eight characters.

\end{document}